\documentclass[11pt]{article}
\usepackage[a4paper,margin=2.6cm]{geometry}
\usepackage[T1]{fontenc}
\usepackage{lmodern}
\usepackage{amsmath,amssymb,amsthm}
\usepackage{mathtools}
\usepackage{booktabs}
\usepackage{array}
\usepackage{enumitem}
\PassOptionsToPackage{hyphens}{url}
\usepackage[hidelinks]{hyperref}
\usepackage{aliascnt}
\usepackage{etoolbox}
\usepackage[capitalise,noabbrev]{cleveref}

\newtheorem{theorem}{Theorem}[section]

\newtheorem{introtheorem}{Theorem}

\newaliascnt{lemma}{theorem}
\newtheorem{lemma}[lemma]{Lemma}
\aliascntresetthe{lemma}
\crefname{lemma}{Lemma}{Lemmas}
\newaliascnt{corollary}{theorem}
\newtheorem{corollary}[corollary]{Corollary}
\aliascntresetthe{corollary}
\crefname{corollary}{Corollary}{Corollaries}
\newaliascnt{proposition}{theorem}
\newtheorem{proposition}[proposition]{Proposition}
\aliascntresetthe{proposition}
\crefname{proposition}{Proposition}{Propositions}
\theoremstyle{definition}
\newaliascnt{definition}{theorem}
\newtheorem{definition}[definition]{Definition}
\aliascntresetthe{definition}
\crefname{definition}{Definition}{Definitions}
\newaliascnt{example}{theorem}
\newtheorem{example}[example]{Example}
\aliascntresetthe{example}
\crefname{example}{Example}{Examples}
\theoremstyle{remark}
\newaliascnt{remark}{theorem}
\newtheorem{remark}[remark]{Remark}
\aliascntresetthe{remark}
\crefname{remark}{Remark}{Remarks}
\newcommand{\remarkend}{\leavevmode\unskip\penalty9999 \hbox{}\nobreak\hfill\quad\hbox{$\lrcorner$}}
\AtBeginEnvironment{remark}{\pushQED{\remarkend}}
\AtEndEnvironment{remark}{\popQED}
\AtBeginEnvironment{example}{\pushQED{\remarkend}}
\AtEndEnvironment{example}{\popQED}

\DeclareMathOperator{\poly}{poly}

\newcommand{\Ring}{R}
\newcommand{\Z}{\mathbb{Z}}
\newcommand{\Q}{\mathbb{Q}}
\newcommand{\one}{\mathbf{1}}
\newcommand{\bits}{\{0,1\}}
\newcommand{\cI}{\mathcal{I}}
\newcommand{\cC}{\mathcal{C}}
\newcommand{\Dom}{\mathrm{Dom}}

\newcommand{\bound}[2]{2^{O(#1/\sqrt{\log(2+#2)})}}

\title{Counting Connected and Acyclic Sets\\ in Subexponential Time via Ring CSPs}
\author{Serge Gaspers\\[2pt]\small UNSW Sydney, Australia}
\date{}

\begin{document}
\maketitle
\begin{abstract}
  We count the vertex sets of a graph with $n$ vertices that induce
  connected subgraphs, by size and by total cost for polynomially bounded
  integer vertex costs, in time $2^{O(n(\log\log n)^2/\sqrt{\log n})}$,
  independently of the number of edges. More generally, for a Ring CSP whose
  Boolean variables sit on the vertices, we compute the partition
  function, the sum over all assignments of the product of the constraint
  values, by the number of components of the subgraph induced by the
  vertices whose variable is set to~$1$. This counts node-weighted Steiner trees
  and connected dominating sets, among others. For a directed graph with
  $n$ vertices, Stanley's reciprocity theorem lets order polynomials
  evaluated at $-1$ detect acyclic and strongly connected subgraphs: in
  the same time and for every number of arcs, we count the directed
  feedback vertex sets and the vertex sets inducing strongly connected
  subgraphs, by size and cost. Constraints on many variables in Tandon's
  construction let us add any polynomial number of constraints with
  values $0$ and $1$ on at most $d$ vertices each, for a fixed $d\ge3$,
  in a time that is still $2^{o(n)}$. Counting edges as well, we compute
  the Tutte polynomial of graphs with parallel edges and count feedback
  arc sets and multicuts in time subexponential in the number of vertices
  plus edges. All algorithms are deterministic, use polynomial space and
  build on our adaptation to Ring CSPs of a theorem of Tandon, for
  integer variables and constraints that compare them.
\end{abstract}

\section{Introduction}\label{sec:intro}

A \emph{Ring CSP} (RCSP) is a constraint satisfaction problem whose
constraints take values in a commutative ring~$\Ring$. It was introduced
by Scott and Sorkin~\cite{ScottSorkin2009}. Its variables have finite
domains, and each \emph{constraint} maps the assignments of a few
variables to an element of~$\Ring$. The \emph{partition function} of an
instance is the sum, over all assignments, of the product of the
constraint values (\cref{sec:prelim}).
The Anthropic and
OpenAI ETH preprints~\cite{Claude2026ETH,OpenAI2026ETH} refuted the
Exponential Time Hypothesis and its counting version, \#ETH.
Gaspers~\cite{Gaspers2026RingCSP} generalises their algorithms to Ring
CSPs. The \emph{width} of a constraint is the logarithm of the number of
assignments of its variables. For an instance with total width $L$ (the
sum of the widths) and largest constraint width $B_{\rm w}$, his
algorithm computes the partition function with $\bound{L}{L/B_{\rm w}}$
additions and multiplications in~$\Ring$ (\cref{thm:engine}). This is subexponential in $L$
if $B_{\rm w}=o(L)$.

Many problems combine local constraints with one condition that is not
local. For example, a set of vertices or edges must be connected, or
acyclic. The test case is the Tutte polynomial $T(G;x,y)$
(\cref{sec:prelim}). Evaluating it is \#P-hard at every point except
those on the hyperbola $(x-1)(y-1)=1$ and eight further
points~\cite{JaegerVertiganWelsh1990}.

Consider the subgraph induced by the vertices whose variable is set
to~$1$. We count assignments by the number of components of this
subgraph and, in directed graphs, by whether it is acyclic. To do so, we
reduce to our adaptation (\cref{thm:tandon}) of a theorem of
Tandon~\cite{Tandon2026}. We then apply this to the graph problems of
\cref{tab:applications}. Our adaptation of Tandon's theorem computes the
partition function of a Ring CSP whose variables take integer values and
whose constraints only compare them. Its running time does not depend on
the domain sizes. One of its two bounds depends only on the number of
variables and the number of constraints other than comparisons. All our algorithms are
deterministic and use polynomial space.
\begin{table}[tp]
  \centering
  \footnotesize
  \setlength{\tabcolsep}{3pt}
  \begin{tabular}{@{}>{\raggedright\arraybackslash}p{0.465\textwidth}
      >{\raggedright\arraybackslash}p{0.405\textwidth}
    >{\raggedright\arraybackslash}p{0.10\textwidth}@{}}
    \toprule
    Counted exactly & Problems solved & Statements\\
    \midrule
    \multicolumn{3}{@{}l}{\emph{Time $2^{O(n(\log\log n)^2/\sqrt{\log n})}$,
    through \cref{thm:tandon}}}\\
    Connected vertex sets, by size and vertex cost; also those that intersect
    each of $O(n)$ given sets, dominate, cover all edges, or have
    prescribed numbers of vertices in given classes
    & \textsc{Node-Weighted Steiner Tree}, \textsc{Group Steiner Tree}
    with $O(n)$ terminal sets, \textsc{Connected Dominating Set},
    \textsc{Connected Vertex Cover}, \textsc{Graph Motif}
    & \labelcref{cor:connected-sets}, \labelcref{cor:class-counts}\\
    Vertex sets containing a given set of terminals and intersecting given sets, by size, vertex cost
    and numbers of components of $r$ subgraphs; vertex sets connecting
    given pairs, by vertex cost
    & \textsc{Steiner Tree} with $r$ edge costs;
    \textsc{Node-Weighted Steiner Forest}
    & \labelcref{cor:steiner-cost-values}, \labelcref{thm:steiner-forest}\\
    Partitions into $r$ connected parts, by part sizes; vertex separators,
    multiway cuts and odd cycle transversals, by size, cost and numbers of
    components
    & balanced connected partitions; \textsc{Node Multiway Cut}, any number
    of terminals; weighted, independent and connected \textsc{Odd Cycle
    Transversal}
    & \labelcref{cor:connected-partitions}, \labelcref{cor:connected-separators},
    \labelcref{cor:oct}\\
    Directed feedback vertex sets, also weakly connected or independent,
    and vertex cuts between sets, by size and cost; vertex multiway cuts
    for $p$ terminals (with $n\lceil\log p\rceil$ in place of $n$ in the time
    bound); acyclic
    $k$-colourings, $k$ fixed
    & \textsc{Directed Feedback Vertex Set}; \textsc{Directed Multiway
    Cut}; dichromatic number
    & \labelcref{cor:dfvs}, \labelcref{cor:directed-counts},
    \labelcref{cor:directed-multiway-cuts}\\
    Vertex sets containing given terminals that induce strongly connected
    or root-reachable subgraphs, by size and vertex cost
    & node-weighted \textsc{Strongly Connected Steiner Subgraph} and
    \textsc{Directed Steiner Tree}
    & \labelcref{thm:strong-sets}, \labelcref{cor:rooted-sets}\\
    Vertex orders, by number of non-first vertices before all their
    neighbours; mode selections with an order obeying active precedences
    (modes, bits, restrictions for $n$)
    & successive vertex orderings; events with modes and conditional
    precedences
    & \labelcref{cor:successive-orderings}, \labelcref{cor:modes}\\
    \midrule
    \multicolumn{3}{@{}l}{\emph{Time
        $2^{O(n(\log\log n)^{1-1/d}/(\log n)^{1/(2d)})}$, $d\ge3$ fixed,
    through \cref{thm:components-clauses}}}\\
    Connected sets satisfying any number of conditions on at most $d$
    vertices each, or with neighbour counts in given sets capped at $d-1$,
    by size and cost
    & \textsc{Group Steiner Tree}, sets of at most $d$ vertices;
    claw-free subgraphs; \textsc{Longest Induced Path}
    & \labelcref{cor:connected-local}, \labelcref{cor:connected-H-free},
    \labelcref{cor:sigma-rho-dense}\\
    \midrule
    \multicolumn{3}{@{}l}{\emph{Time
        $2^{O(S'(\log\log S')^2/(\sqrt{\log S'}\,\log\log\log S'))}$ with
    $S'=n+m$, through \cref{thm:tandon}}}\\
    Connected vertex sets, by edges inside and leaving, or with prescribed
    neighbour counts at every vertex; partitions into $r$ connected parts,
    by edges between parts; connected feedback vertex sets
    & \textsc{Maximum Connected Cut}, connected induced $k$-regular
    subgraphs, \textsc{Largest Bond}, \textsc{Connected Feedback Vertex
    Set}
    & \labelcref{cor:connected-sets}, \labelcref{cor:sigma-rho},
    \labelcref{cor:connected-partitions},
    \labelcref{rem:connected-fvs}\,$^\dagger$\\
    Vertex orders, by cost of the backward arcs; partitions into $j$
    blocks, by costs of edges between and inside blocks
    & \textsc{Feedback Arc Set}, \textsc{Minimum $k$-Cut}, \textsc{Max
    $k$-Cut}, \textsc{Correlation Clustering}
    & \labelcref{cor:fas}, \labelcref{cor:partitions}\\
    Edge sets, by size and number of components; edge sets connecting
    given pairs, by cost
    & Tutte, chromatic and flow polynomials; \textsc{Steiner Forest}
    & \labelcref{cor:tutte}, \labelcref{cor:steiner-forest-edges}\\
    Acyclic, strongly connected, root-reachable and separating spanning
    arc sets, by size and cost
    & \textsc{Min.\ Strongly Connected Spanning Subgraph}; arc cuts;
    directed Hamiltonian cycles, \textsc{Asymmetric TSP}
    & \labelcref{thm:arc-sets}\\
    Acyclic $k$-colourings, every $k$; partitions into $i$ strongly
    connected parts
    & dichromatic number
    & \labelcref{cor:directed-colourings}\\
    Edge sets separating terminals and $p$ pairs, by size, cost and
    number of components, $S'=n+m+p$
    & \textsc{Multiway Cut}, \textsc{Multicut}
    & \labelcref{cor:edge-multiway-cuts}, \labelcref{cor:multicuts},
    \labelcref{cor:all-multicuts}\\
    \bottomrule
  \end{tabular}
  \caption{Problems for a graph $G$ with $n$ vertices, $m$ edges and no
    isolated vertices, or a directed graph with $n$ vertices and $m$
    arcs; $r$ is fixed (in \cref{cor:steiner-cost-values} it may grow,
    with $rn$ in place of $n$) and costs lie in $\{0,\dots,n^{O(1)}\}$.
    The graph is simple, except in
    \cref{cor:steiner-forest-edges,cor:tutte,cor:edge-multiway-cuts,cor:all-multicuts,cor:directed-colourings}
    (loops and parallel edges or arcs) and \cref{thm:arc-sets} (loops, $n^{O(1)}$ parallel
    arcs). The row marked $\dagger$ also has the time
    $2^{O(n(\log\log n)^2/\sqrt{\log n}+m/\sqrt{\log(2+m)})}$, through
    \cref{thm:tandon-width}, which is the smaller bound only for
    $\omega(n\log\log\log n)$ edges. For simple graphs, the Tutte
    polynomial is computed in the time of its block by
  Tandon~\cite[Sec.~4.8]{Tandon2026}.}
  \label{tab:applications}
\end{table}

\paragraph{Connectivity.}
Our first theorem counts assignments by the number of components of the
subgraph that the selected vertices induce, in a time that does not depend
on the number of edges.

Its instances, which we call \emph{component RCSP instances}
(\cref{def:component-data}), are as follows. There is a set $X$ of
variables, each with the values $0$ and~$1$, and a set of constraints.
Each constraint depends on a set of variables, its scope, and gives every
assignment of its scope a rational value. Some constraints are
\emph{clauses}, with value $1$ if a disjunction of two literals holds and
$0$ otherwise; there may be any number of them. Every other constraint
has at most $B$ variables in its scope, and the sizes of these scopes add
up to the \emph{total width}~$L$. Finally, a simple graph $G$ with $n$
vertices has a variable $x_v\in X$ at every vertex~$v$, and the same
variable may be at several vertices. The \emph{weight} of an assignment
of $X$ is the product of the values of all constraints, and the
assignment \emph{selects} the vertices $v$ with $x_v=1$. The
\emph{component polynomial} is the sum, over all assignments, of the
weight times $y^k$, where $k$ is the number of components of the subgraph
of $G$ that the selected vertices induce. So its coefficient of $y^k$ is
the sum of the weights of the assignments whose selected vertices induce
a subgraph with $k$ components. The variables and constraints form an
instance of Ring CSP over~$\Q$ (\cref{sec:prelim}).

\begin{introtheorem}[\cref{thm:components}]
  Let $B\ge1$ be fixed. For a component RCSP instance with one graph, let
  $S=\lvert X\rvert+L+n$. If the instance has a binary encoding of length
  $S^{O(1)}$, then the component polynomial can be computed in
  polynomial space and time
  $2^{O(S(\log\log(4+S))^2/\sqrt{\log(2+S)})}$.
\end{introtheorem}

\noindent The idea behind \cref{thm:components} is to turn a global
property, the number of components, into local conditions that only
compare integers. Every vertex receives an interval of colours: a single
colour if its variable is set to~$1$, and all $q$ colours otherwise.
Requiring adjacent intervals to intersect makes every component of the
selected vertices use one colour, so each assignment is counted $q^k$
times. Interpolation in~$q$ then recovers the count for each~$k$. An
edge contributes only comparisons, and the first bound of our adaptation
of Tandon's theorem (\cref{thm:tandon}) does not depend on the number of
comparisons. This is why the running time of \cref{thm:components} does
not depend on the number of edges: the bound for a dense graph is the
same as for a sparse one. Subdividing every edge gives the Tutte
polynomial of graphs with parallel edges and edge weights
(\cref{cor:tutte}). This extends Tandon's computation for simple,
unweighted graphs~\cite[Sec.~4.8]{Tandon2026}. Letting several graphs
share the variables gives the other counts of the first block of
\cref{tab:applications}. By a disjoint
sparsification~\cite{Gaspers2026RingCSP,OpenAI2026ETH},
\cref{thm:components-clauses} adds any polynomial number of constraints
with values $0$ and $1$ on at most $d$ variables each, for a fixed
$d\ge3$. The exponent of the running time becomes somewhat larger. This
gives the second block.

The proof of \cref{thm:components-clauses} uses \emph{wide} constraints.
The constraints of \cref{thm:tandon} are order-invariant and have at
most a fixed number $B$ of variables each. A wide constraint need not be
order-invariant, and the number of its variables is not bounded; its
variables are Boolean variables and auxiliary variables with arbitrary
finite domains, and its width is the logarithm of the number of
assignments of its variables (\cref{def:wide}). \Cref{thm:tandon-width}, which works inside Tandon's
construction as written out in \cref{sec:own-encoding}, computes the partition function
of the instances of \cref{thm:tandon} to which wide constraints are added.
Its running time depends on the wide constraints in one of two ways.
Let $L$ be the total width of the wide constraints, and let $N$ be the
number of integer variables plus the number of order-invariant
constraints other than comparisons plus~$L$. If every
wide constraint has width at most $N^{1-\varepsilon}$ for a fixed
$\varepsilon>0$, then the wide constraints add $O(L/\sqrt{\log(2+L)})$
to the exponents of the running times of \cref{thm:tandon}, so the
running time depends on them only through~$L$. Otherwise the exponent
can also grow with the largest width of a wide constraint.

Wide constraints give the time of the row marked $\dagger$ in
\cref{tab:applications}. They also give sums that we do not obtain from
\cref{thm:tandon} alone. Let every vertex $v$ have a rational-valued
function $f_v$, computable in polynomial time, and let the functions have
a given common denominator of polynomial bit length. We compute the sum,
over the connected vertex sets $U$, of $\prod_{v\in V(G)}f_v(U\cap
N_G[v])$. If the maximum degree $\Delta$ is at most
$(n+m)^{1-\varepsilon}$ for a fixed $\varepsilon>0$, this takes the time
of that row. For larger~$\Delta$, the logarithms in the denominators of
that time are replaced by $\log(2+(n+m)/\Delta)$.

\paragraph{Orders and partitions.}
Tandon counts the linear extensions of a partial order on $n$ elements
deterministically, in polynomial space and in time
$2^{O(n(\log\log n)^2/\sqrt{\log n})}$. To do so, he lets the elements
take values in $\{0,\dots,q-1\}$, with ties allowed. We extend this to
sums over linear orders and over ordered partitions
(\cref{thm:order-csp}). The summand is a product of comparisons and of
$r$ further constraints that depend only on the order type of their
elements. Costs are recorded in the exponent of an indeterminate. The
maps onto $j$ values are the ordered partitions into $j$ blocks, and a
binomial inversion over these maps (\cref{lem:surjections}) gives the
sum over the ordered partitions. The running time is
$2^{O((n+r)(\log\log(n+r))^2/\sqrt{\log(n+r)})}$. Weighted
\textsc{Permutation CSP} is a special case.

In particular, we obtain the following counts (\cref{def:cost-counts}).
Let $G$ be a graph and $H$ a directed graph, each with $n$ vertices, in
which every edge or arc has an integer cost. The \emph{cut cost} of a
partition of $V(G)$ is the total cost of the edges whose ends lie in
different blocks. The \emph{partition counts} of $G$ are the numbers of
partitions of $V(G)$ into $j$ nonempty blocks of cut cost~$h$, for all
$j\in[n]$ and all integers $h$. An arc from $u$ to $v$ goes
\emph{backwards} in a linear order of $V(H)$ if $v$ does not come
after~$u$. The \emph{order counts} of $H$ are the numbers of linear
orders of $V(H)$ whose backward arcs have total cost~$h$, for all
integers~$h$.

\begin{introtheorem}[\cref{cor:fas,cor:partitions}]
  Let $C\ge1$ be fixed, let $G$ be a simple graph and $H$ a directed
  graph without parallel arcs, each with $n$ vertices, at most $m$ edges
  or arcs and costs in $\{0,\dots,n^C\}$, and let $S'=n+m$. The partition
  counts of $G$ and the order counts of $H$ can be computed in polynomial
  space and in time
  $2^{O(S'(\log\log(4+S'))^2/(\sqrt{\log(2+S')}\,\log\log\log(16+S')))}$.
\end{introtheorem}

\noindent The least $h$ with a nonzero count is the optimum of
\textsc{Minimum $k$-Cut} for $k=j$ (also with $k$ in the input) and of
\textsc{Feedback Arc Set}. In the same time, \cref{cor:partitions} solves
\textsc{Max $k$-Cut} and \textsc{Correlation Clustering}. It also counts
the flats of each rank of the cycle matroid of a graph.
\Cref{cor:edge-multiway-cuts} counts edge multiway cuts.
\Cref{cor:all-multicuts} counts multicuts for $p$ pairs, with $n+m+p$ in
place of~$S'$; this gives the number of minimum multicuts
(\cref{cor:multicuts}). These bounds are $2^{o(n+m)}$ for every density.
They are $2^{o(n)}$ only for graphs with
$o(n\sqrt{\log n}\,\log\log\log n/(\log\log n)^2)$ edges.

Our results on directed graphs rest on the reciprocity theorem for
order polynomials of Stanley~\cite{StanleyEC1}. Let $H$ be a directed
graph with $p$ vertices. For a positive integer $q$, count the maps $a$
from $V(H)$ to $\{1,\dots,q\}$ with $a(u)<a(v)$ for every arc from $u$
to~$v$. This number is a polynomial in~$q$. By Stanley's theorem, its
value at $q=-1$ is $(-1)^p$ if $H$ has no directed cycle, and $0$
otherwise. Now require $a(u)\le a(v)$ for every arc instead. Then the
value at $q=-1$ is nonzero if and only if every arc lies on a directed
cycle (\cref{lem:reciprocity}). So comparisons on the arcs can detect
whether $H$ is acyclic, and whether every arc of $H$ lies on a directed
cycle.

These comparisons, together with the component counts of
\cref{thm:components}, let \cref{thm:tandon} give the following counts,
for any number of arcs (\cref{def:cost-counts}). Let $H$ be a directed
graph in which every vertex has an integer cost, and let
$T\subseteq V(H)$. The \emph{feedback vertex set counts} of $H$ are the
numbers of sets $Y\subseteq V(H)$ of size $s$ and total cost $h$ for
which $H-Y$ has no directed cycle, for all integers $s$ and~$h$. These
sets $Y$ are the directed feedback vertex sets. The \emph{strong-set
counts} of $H$ and $T$ are the numbers of sets $U\supseteq T$ of size $s$
and total cost $h$ for which $H[U]$ is nonempty and strongly connected,
for all integers $s$ and~$h$.

\begin{introtheorem}[\cref{cor:dfvs,thm:strong-sets}]
  Let $C\ge1$ be fixed, let $H$ be a directed graph with $n$ vertices
  and no parallel arcs, each vertex with a cost in $\{0,\dots,n^C\}$, and
  let $T\subseteq V(H)$. The feedback vertex set counts of $H$ and the
  strong-set counts of $H$ and $T$ can be computed in polynomial space and
  time $2^{O(n(\log\log(4+n))^2/\sqrt{\log(2+n)})}$.
\end{introtheorem}

\noindent More generally, let $H$ be a directed graph on the same
vertices. The same comparisons restrict the sums of \cref{thm:components}
to the assignments whose selected vertices induce a subgraph of $H$ with
one of the following properties (\cref{thm:directed}): it is acyclic; it
is nonempty and strongly connected; a given vertex $r$ reaches all its
vertices; or it has no directed path from a set $W$ to a set~$T$. The
running time is that of \cref{thm:components}, with the vertices and
arcs of $H$ added to $S$ and~$m$. This counts vertex cuts between two
sets and directed vertex multiway cuts. It also counts selections of
modes for events whose active precedences admit a linear order. The
bounds are those of \cref{tab:applications}
(\cref{cor:directed-counts,cor:directed-multiway-cuts,cor:modes}).
\Cref{cor:directed-colourings} computes the chromatic polynomial of a
directed graph. Its value at $k$ is the number of $k$-colourings with
acyclic colour classes. Finally, \cref{cor:directed-clauses} adds to
\cref{thm:directed} what \cref{thm:components-clauses} adds to
\cref{thm:components}, by \cref{cor:directed-width}.

\paragraph{Technical contributions.}

Besides standard facts, we import only the theorem of Gaspers
(\cref{thm:engine}) and the sparsification lemma of Gaspers
(\cref{lem:sparsification}).
 The results that we import from Gaspers~\cite{Gaspers2026RingCSP}
and from Tandon~\cite{Tandon2026} are in preprints that have not yet been
refereed. \Cref{thm:tandon} adapts Tandon's
theorem to Ring CSPs. The underlying theorem and the construction behind
it are Tandon's. \cref{sec:own-encoding} gives a self-contained proof in the language
of Ring CSPs. It follows Tandon's approach and writes out in full
several steps that Tandon's text states briefly.
Tandon~\cite{Tandon2026} counts linear extensions, and
\cref{thm:order-csp} is a consequence of his weighted grid theorem
(\cref{sec:orders}). He also computes the Tutte polynomial of simple
graphs~\cite[Sec.~4.8]{Tandon2026} in polynomial space and in the time
of \cref{cor:tutte}; \cref{cor:tutte} adds edge weights, loops and
parallel edges. The interval colourings of \cref{thm:components} play
the role of the colourings in the identity of Fortuin and
Kasteleyn~\cite{FortuinKasteleyn1972}, for components of induced
subgraphs instead of spanning subgraphs.

Three things are new here. The first is the first bound of
\cref{thm:components}, which does not depend on the number of edges. It
comes from encoding component counts by intervals of colours, with two
comparisons per edge. The second is the use of order polynomials at~$-1$
(\cref{lem:reciprocity}) for directed acyclicity and strong connectivity
(\cref{thm:directed}). The third is wide constraints in Tandon's
construction (\cref{thm:tandon-width}). We also use a disjoint
sparsification to remove from~$S$ the constraints with values $0$ and
$1$ on boundedly many variables (\cref{thm:components-clauses}). The paragraph \hyperref[sec:lean]{Formalisation in Lean} at the end of the paper says which parts of the paper are proved in Lean.

\paragraph{Comparison with earlier work.}
\Cref{sec:comparison} compares our bounds with the earlier algorithms that
we know of (\cref{tab:connected-prior,tab:orders-prior}). Most of them
find an optimum and count no solutions. Consider \textsc{Steiner Tree},
\textsc{Connected Dominating Set} and \textsc{Connected Vertex Cover}
with vertex costs of $O(\log n)$ bits. Among the deterministic
polynomial-space algorithms for these problems whose bounds depend on $n$
alone, \cref{cor:connected-sets} has the smallest exponent that we know
of. Mundhra's concurrent
preprint~\cite{Mundhra2026} finds a minimum directed feedback vertex set
deterministically for unit costs in time $2^{o(n)}$, with no explicit
bound. We know of no earlier algorithm that counts directed feedback
vertex sets in time $2^{o(n)}$. \Cref{cor:dfvs} does so with an explicit
bound and in polynomial space.

\paragraph{Dense graphs.}
Since \#ETH fails, the \#ETH lower bounds for the Tutte
polynomial~\cite{DellEtAl2014} no longer apply. Fix a rational point of the hyperbola $(x-1)(y-1)=2$ other than
$(-1,0)$ and $(0,-1)$. Suppose that the Tutte polynomial at this point
can be computed in time $2^{o(n)}m^{O(1)}$ for multigraphs with $n$
vertices and $m$ edges. Then the maximum cuts of every simple graph with
$n$ vertices can be counted in time $2^{o(n)}$ (\cref{prop:dense}). We
know of no algorithm that does so.

\section{Preliminaries}\label{sec:prelim}

Logarithms are binary, $[i]=\{1,\dots,i\}$ for integers $i\ge0$, and
$\one[\cdot]$ is the indicator of a statement.

\paragraph{Rings.}
Throughout, $\Ring$ is a commutative ring with multiplicative identity~$1$. Examples used
below are the integers $\Z$, the
rationals $\Q$, the integers modulo $N$, written $\Z/N\Z$, and the
polynomials $\Ring[z_1,\dots,z_s]$ in indeterminates $z_1,\dots,z_s$ with
coefficients in $\Ring$, whose exponents record sizes or costs.

\paragraph{Ring CSPs.}
Scott and Sorkin~\cite{ScottSorkin2009} introduced Ring CSPs with
constraints on at most two variables and mentioned their extension to
scopes of any size, which we use. An
\emph{instance} $\cI$ of Ring CSP over $\Ring$ consists of a finite set $X$ of variables,
each $x\in X$ with a finite domain $\Dom_x$, and a finite set $\cC$ of
constraints. Each constraint $c$ has a \emph{scope} $S_c\subseteq X$ and a
\emph{constraint function} $f_c\colon\Dom(S_c)\to\Ring$, where
$\Dom(S)=\prod_{x\in S}\Dom_x$ is the set of assignments to $S\subseteq X$.
The \emph{partition function} of $\cI$ is
\[
  Z(\cI)=\sum_{\varphi\in \Dom(X)}\ \prod_{c\in\cC}f_c(\varphi|_{S_c}).
\]
The \emph{width} of a variable $x$ is $w(x)=\log|\Dom_x|$, that of a set
$S$ of variables is $w(S)=\sum_{x\in S}w(x)$, and that of a constraint $c$
is $w(S_c)$; the \emph{total width} of $\cI$ is $\sum_{c\in\cC}w(S_c)$.

\begin{example}[independent sets]\label{ex:independent}
  Let $G$ be a graph with $n$ vertices and $m$ edges, none of which is a
  loop. Our instance has a variable $x_v$ with domain $\bits$ for every
  vertex~$v$. For every edge $uv$, it has a constraint of width $2$ with
  value $0$ if $x_u=x_v=1$ and $1$ otherwise. For every vertex $v$, it
  has a constraint of width $1$ with value $z$ if $x_v=1$ and $1$
  otherwise. Its total width is $2m+n$. Over $\Z[z]$, its partition
  function is $\sum_Uz^{|U|}$ over the independent sets $U$ of~$G$. With
  $z=1$, it is their number over $\Z$, and the parity of this number over
  $\Z/2\Z$.
\end{example}

\paragraph{Model of computation.}
We measure time and space as Gaspers~\cite{Gaspers2026RingCSP} does. Over
an arbitrary ring we count \emph{arithmetic operations}, or
\emph{operations} for short: the steps of a deterministic random-access
machine on which an addition or a multiplication in $\Ring$ and an
evaluation of a constraint function of the input are single steps. An
algorithm whose bound is stated in operations accesses $\Ring$ only through
these steps, starting from $0$, $\pm1$ and values of constraint functions,
and neither the algorithm nor the constants in its bound depend on~$\Ring$.
The \emph{running time} is the bit complexity on a concrete input. The
\emph{space} of an algorithm is its working memory: in bits and elements of
$\Ring$ when it is stated with a number of operations, and in bits when it
is stated with a running time; the input, the output and the evaluations of
constraint functions of the input are not counted. Polynomial space is
space polynomial in the input size. Bounds in terms of the total
width are stated for instances in which every variable has at least two
values and lies in some scope and every constraint has positive width, so
that the numbers of variables and of constraints are at most the total
width. Other instances are brought to this form with a number of
operations linear in the input size: variables with one value are
substituted into their constraints, and then variables in no scope and
constraints of width $0$ are removed. The partition function is that of
the remaining instance times the domain sizes of the removed variables and
the values of the removed constraints, or $0$ if a domain is empty.

\paragraph{Algorithmic statements.}
In this paper, every algorithm that a statement asserts or assumes is
deterministic. The objects that a statement gives, such as instances,
graphs and costs, form the input, in a binary encoding. Integers that
index the computed quantity, such as a size $s$ or a cost $h$, are given
in binary. A polynomial is output as its list of coefficients. A
hypothesis that the input has an encoding of length $P^{O(1)}$ means
length at most $P^{c}$ for a constant~$c$. The constants in the
conclusion may then depend on $c$ and on the quantities that the
statement declares fixed. ``$Q$ can be computed in
polynomial space, in time $T_1$ and in time $T_2$'' means that, for each
$i\in\{1,2\}$, an algorithm computes $Q$ in time $O(T_i)$ and in space
polynomial in the input length.

\begin{theorem}[Ring CSPs~\cite{Gaspers2026RingCSP}]\label{thm:engine}
  The partition function of an instance of Ring CSP with total width $L$ and
  largest constraint width $B_{\rm w}$ can be computed with
  $\bound{L}{L/B_{\rm w}}$ operations and in space $L^{O(1)}$.
\end{theorem}

For the space, Gaspers~\cite{Gaspers2026RingCSP} states a bound polynomial
in the input size and in the bit length of a ring element, whose proof
gives space $\poly(L)$ when a ring element counts as one unit. The exponent
$L/\sqrt{\log(2+L/B_{\rm w})}$ is nondecreasing in $L$ and in $B_{\rm w}$ and is
multiplied by $a$ when $L$ and $B_{\rm w}$ are both multiplied by a real
$a\ge1$, so the bound holds when upper
bounds on $L$ and $B_{\rm w}$ are known up to constant factors.

\paragraph{Graphs and the Tutte polynomial.}
Graphs are finite, undirected unless they are called directed, and may
have loops and parallel edges unless they are called simple. For a graph $G$ we write $V(G)$ and $E(G)$
for its vertex and edge sets, $n=|V(G)|$, $m=|E(G)|$, $d_G(v)$ for the
degree of a vertex $v$, where a loop counts twice, $N_G(v)$ and
$N_G[v]=N_G(v)\cup\{v\}$ for its open and closed neighbourhoods,
$G[U]$ for the subgraph induced by $U\subseteq V(G)$ and
$G-U=G[V(G)\setminus U]$. A directed
graph $H$ has a vertex set $V(H)$ and arcs, each from a vertex $u$ to a
vertex $v$; it may have loops ($u=v$), and parallel arcs only where
stated; $H[U]$ and $H-Y$ are defined as for graphs. For $A\subseteq E(G)$ let $k(A)$ be the number of
connected components of the spanning subgraph $(V(G),A)$. The \emph{Tutte
polynomial} of $G$ is
$T(G;x,y)=\sum_{A\subseteq E(G)}(x-1)^{k(A)-k(E(G))}(y-1)^{|A|-n+k(A)}$.
For edge weights $\omega=(\omega_e)_{e\in E(G)}$ in $\Ring$ and $q\in\Ring$,
the \emph{multivariate Tutte polynomial}~\cite{Sokal2005} is
\[
  Z_G(q,\omega)=\sum_{A\subseteq E(G)}q^{k(A)}\prod_{e\in A}\omega_e ,
\]
so that $(x-1)^{k(E(G))}(y-1)^{n}\,T(G;x,y)=Z_G\bigl((x-1)(y-1),\omega\bigr)$
when $\omega_e=y-1$ for every edge~$e$.

\paragraph{Costs.}
Vertex costs are integers of polynomial size: in a statement with
\emph{vertex costs}, $C\ge1$ is a fixed integer, the constants in
$O$-notation may depend on it, every vertex $v$ of a graph or directed
graph with $n$ vertices has a cost $\kappa_v\in\{0,\dots,n^C\}$, and
$\kappa(U)=\sum_{v\in U}\kappa_v$ for every set $U$ of vertices. Edge
costs and arc costs are defined in the same way, with $\kappa_e$ for an
edge or arc~$e$ and $\kappa(A)=\sum_{e\in A}\kappa_e$ for every set $A$
of edges or arcs.

\paragraph{Component RCSP instances.}
The instances of
\cref{sec:component-polynomial,sec:connected-applications,sec:directed}
combine a Ring CSP with Boolean variables and graphs whose vertices carry
these variables.
A \emph{clause} is a constraint on at most two Boolean variables whose
function is the indicator of a disjunction of two literals, such as
$x\vee x'$ or $\neg x\vee x'$; a literal may be repeated, and $x\vee x$
forces $x=1$. For a graph $H$ we write $k(H)$ for its number of
components, which is $0$ if $H$ has no vertices.

\begin{definition}[component RCSP instance]\label{def:component-data}\label{prop:several-graphs}
  Let $B\ge1$ and $t\ge0$ be integers. A \emph{component RCSP instance}
  consists of the following.
  \begin{itemize}
    \item An instance $\cI$ of Ring CSP over $\Q$ with a set $X$ of
      Boolean variables and a set $\cC_\vee\subseteq\cC$ of clauses. The
      constraints of $\cC\setminus\cC_\vee$ have at most $B$ variables
      each and total width~$L$.
    \item For every $i\in[t]$, a simple graph $G_i$ with $n_i$ vertices
      and $m_i$ edges, and a variable $x^i_v\in X$ for every vertex $v$
      of~$G_i$. The same variable may serve vertices of several graphs.
  \end{itemize}
  Let $n=n_1+\dots+n_t$, $m=m_1+\dots+m_t$ and $S=\lvert X\rvert+L+n$. For
  $\varphi\in\Dom(X)$ and $i\in[t]$, let
  $k_i(\varphi)=k\bigl(G_i[\{v\in V(G_i):\varphi(x^i_v)=1\}]\bigr)$. The
  \emph{component polynomial} is
  \[
    P_\cI(y_1,\dots,y_t)=\sum_{\varphi\in\Dom(X)}y_1^{k_1(\varphi)}\cdots
    y_t^{k_t(\varphi)}\prod_{c\in\cC}f_c(\varphi|_{S_c})\
    \in\Q[y_1,\dots,y_t].
  \]
\end{definition}

The second kind of instance adds constraints with values in $\bits$ on a
bounded number of variables, in any number, which do not count towards
the total width.

\begin{definition}[component RCSP instance with bounded indicators]\label{def:component-data-indicators}
  Let $d\ge2$, $B\ge1$ and $t\ge0$ be integers. A \emph{component RCSP instance with
  $d$-bounded indicators} is given as in \cref{def:component-data},
  except that $\cC$ has a further set $\cC_d$, disjoint from $\cC_\vee$,
  of constraints with values in $\bits$ on at most $d$ variables each, in
  any number. The bound $B$ and the total width $L$ apply to the
  constraints of $\cC\setminus(\cC_\vee\cup\cC_d)$, and
  $S=\lvert X\rvert+L+n$ with this~$L$. The numbers $k_i(\varphi)$ and
  the component polynomial $P_\cI$, a product over all constraints
  of~$\cC$, are defined as in \cref{def:component-data}.
\end{definition}

\paragraph{Counts by cost.}
Several of our results count partitions, linear orders or vertex sets by
size and total cost.

\begin{definition}[counts by cost]\label{def:cost-counts}
  Let $G$ be a graph and $H$ a directed graph, each with $n$ vertices.
  \begin{enumerate}[label=(\roman*)]
    \item\label{it:cost-counts-partitions} If every edge $e$ of $G$ has an
      integer cost $\kappa_e$, the \emph{cut cost} of a partition of
      $V(G)$ is the sum of $\kappa_e$ over the edges $e$ whose ends lie in
      different blocks. The \emph{partition counts} of $G$ are, for all
      $j\in[n]$ and all integers $h$, the numbers of partitions of $V(G)$
      into $j$ nonempty blocks of cut cost~$h$.
    \item\label{it:cost-counts-orders} An arc from $u$ to $v$ goes
      \emph{backwards} in a linear order of $V(H)$ if $v$ does not come
      after~$u$; a loop always goes backwards. If every arc $e$ of $H$ has
      an integer cost $\kappa_e$, the \emph{order counts} of $H$ are, for
      all integers $h$, the numbers of linear orders of $V(H)$ whose
      backward arcs have total cost~$h$.
    \item\label{it:cost-counts-sets} Let every vertex $v$ of $H$ have an
      integer cost $\kappa_v$, and let $T\subseteq V(H)$. The
      \emph{feedback vertex set counts} of $H$ are, for all integers $s$
      and~$h$, the numbers of sets $Y\subseteq V(H)$ with $|Y|=s$ and
      $\kappa(Y)=h$ for which $H-Y$ has no directed cycle. The
      \emph{strong-set counts} of $H$ and $T$ are, for all integers $s$
      and~$h$, the numbers of sets $U\supseteq T$ with $|U|=s$ and
      $\kappa(U)=h$ for which $H[U]$ is nonempty and strongly connected.
  \end{enumerate}
\end{definition}

\paragraph{Running-time exponents.}
For an integer $S\ge1$ let $\ell(S)=\lceil\log(S+2)\rceil$,
$\lambda(S)=\lceil\log(2\ell(S))\rceil$,
\[
  \hat\tau(S)=\frac{S\,\lambda(S)^2}{\sqrt{\ell(S)}}
  =O\Bigl(\frac{S\,(\log\log S)^2}{\sqrt{\log S}}\Bigr)
  \quad\text{and}\quad
  \tau(S)=\frac{\hat\tau(S)}{\log(2\lambda(S))}
  =O\Bigl(\frac{S\,(\log\log S)^2}{\sqrt{\log S}\,\log\log\log S}\Bigr).
\]
If $S'=O(S)$, then $\hat\tau(S')=O(\hat\tau(S))$ and
$\tau(S')=O(\tau(S))$; we use this without further mention.

\paragraph{Constraints that compare.}
A variable with $q$ values has width $\log q$, but the bounds of
Tandon~\cite{Tandon2026} do not depend on $q$ if the constraints only
compare integer values.

\begin{definition}[order-invariant constraint]\label{def:order-invariant}
  Let $c$ be a constraint whose variables have sets of integers as domains.
  Two assignments $a,a'\in\Dom(S_c)$ have the same \emph{order type} if,
  for all variables $x,x'\in S_c$, we have $a(x)<a(x')$ if and only if
  $a'(x)<a'(x')$. The constraint $c$ is \emph{order-invariant} if its value
  depends only on the order type of its argument, that is, $f_c(a)=f_c(a')$
  for all assignments $a$ and $a'$ with the same order type. It is a \emph{comparison}
  if it has two variables $x$ and $x'$ and either $f_c(a)=\one[a(x)\le
  a(x')]$ for all $a$, or $f_c(a)=\one[a(x)<a(x')]$ for all~$a$.
\end{definition}

Over the rationals, the relations with this property are the temporal
constraints of CSP theory~\cite{BodirskyKara2010}. A constraint that has
one value if its two variables are equal and another if they differ is
order-invariant. An order-invariant constraint cannot read a Boolean
variable $x$ on its own, but it can compare $x$ with a variable $\bot$ with
domain $\{0\}$: $x=1$ if and only if $\bot<x$.

\begin{theorem}[adapted from Tandon~\cite{Tandon2026}]\label{thm:tandon}
  Let $B\ge1$ and $C\ge1$ be fixed. Let $\cI$ be an instance of Ring CSP
  over $\Q$ with $n_0$ variables, each with an interval of integers between
  $0$ and $n_0^{C}$ as its domain, whose constraints are $m_0$ comparisons
  and $r$ further order-invariant constraints on at most $B$ variables
  each. If $\cI$ has a
  binary encoding of length $n_0^{O(1)}$, then $Z(\cI)$ can be computed
  in polynomial space, in time $2^{O(\hat\tau(n_0+r))}$
  and in time $2^{O(\tau(n_0+m_0+r))}$.
\end{theorem}

\newcommand{\TandonReading}{%
  Tandon considers maps $a$ from $n$ \emph{tasks} to
  $\{0,\dots,q-1\}$, with allowed intervals for every task that carry
  polynomial weights, under bounds on their numbers and degrees that one
  interval of weight~$1$ per task satisfies; $m$ \emph{comparisons}
  $a(x)<a(x')$ or $a(x)\le a(x')$ of tasks; and a Boolean circuit of
  bounded fan-in on \emph{pair tests}, each of which gives it the outcome
  $<$,~$=$~or~$>$ for the values of two tasks, in which every gate has a
  rational weight for each of its outputs. For inputs of length $n^{O(1)}$
  and a circuit of size $r'$, counting its tests, its gates and the
  connections between them, he computes ``the sum of products of weights
  over accepted maps'', that is, over the maps in the intervals that
  satisfy the comparisons and that the circuit accepts, in polynomial space
  and in time
  $2^{O(\min\{n+r',(n+m+r')/\log(2\lambda)\}\lambda^2/\sqrt{\ell})}\poly(n)$,
  where his statement writes $L$ for $\ell$ and defines $L$ and $\lambda$
  only in his theorem on linear extensions. We read his statement on these
  two points as follows.
  \begin{enumerate}[label=(\alph*)]
    \item The weight of a map is the product of the weights of its
      intervals at its values and of the weight of every gate at the
      output that the gate computes.
    \item The quantities $\ell$ and $\lambda$ are $\ell(n)$ and $\lambda(n)$, as in his
      theorem on linear extensions.
  \end{enumerate}
  We take the $n_0$ variables of $\cI$ as tasks, their domains as
  intervals of weight~$1$, $q=n_0^C+1$ and the $m_0$ comparisons of~$\cI$.
  For every constraint $c$ that is not a comparison, the circuit tests the
  pairs of variables of~$S_c$; their outcomes are the relations
  $a(x)<a(x')$ for $x,x'\in S_c$, which fix the order type of~$a|_{S_c}$.
  For every order type $o$ of the assignments in $\Dom(S_c)$, a gate
  $g_{c,o}$ outputs $1$ if and only if the outcomes are those of~$o$, with
  weight $f_c(o)$, the value of $f_c$ on type~$o$, at output~$1$. All
  other weights are~$1$, and the output gate is the constant~$1$. At every
  map, for every~$c$, exactly one gate $g_{c,o}$ outputs~$1$, so, as $f_c$
  depends only on the order type (\cref{def:order-invariant}), the weight
  of the map under reading~(a) is the product of these $f_c(a|_{S_c})$,
  and his sum is $Z(\cI)$. With at most $B^2$ pairs and $3^{B^2}$ order
  types per~$c$, $r'=O(r+1)$, and the input has length $n_0^{O(1)}$ and is
  computed in polynomial time. As the encoding gives $m_0,r\le
  n_0^{O(1)}$, the numbers $\ell(n_0)$, $\lambda(n_0)$ and
  $\log(2\lambda(n_0))$ of reading~(b) change by constant factors from
  $n_0$ to $n_0+m_0+r$, so his running time, $\poly(n_0)$ included, is
  $2^{O(\hat\tau(n_0+r))}$ and $2^{O(\tau(n_0+m_0+r))}$.}

\begin{proof}
  Here $\cI$ is an instance as in \cref{def:wide} with only integer variables
  and order constraints, the same arity bound $B$ and no wide constraint, so $L=0$, and
  \cref{thm:tandon-width} with $\varepsilon=1/2$ gives polynomial space and
  both times. The proof of \cref{thm:tandon-width} (\cref{sec:wide-proof})
  uses neither \cref{thm:tandon} nor Tandon's theorem~\cite{Tandon2026};
  see \cref{enc:uses}.
\end{proof}

\noindent \Cref{thm:tandon} also follows from the weighted grid theorem of
Tandon~\cite[Sec.~2]{Tandon2026}, read on two points that his statement
leaves implicit; \cref{sec:tandon-statement} discusses them, and the
proof above does not depend on these readings. That his algorithm makes
no random choice, which his statement does not say, is explained
in~\cref{sec:own-encoding}.

The circuits on outcomes of comparisons of Tandon's
theorem~\cite{Tandon2026}, which \cref{thm:tandon} leaves out, can be
added back for constraints with two values, with their gates in place of
the bound $B$ on the arity. For example, the constraint with value $1$ if
$x_0$ takes a largest value among $x_0,\dots,x_k$, and $0$ otherwise, is
the conjunction of the negated outcomes $\one[a(x_0)<a(x_i)]$, a circuit
with $k-1$ gates for $k\ge2$.

A \emph{circuit constraint} $c$ is given by rationals $q^0_c$ and
$q^1_c$ and a Boolean circuit with $g_c$ gates, each computing a given
function of at most two inputs, whose inputs are outcomes
$\one[a(x)<a(x')]$ for $x,x'\in S_c$; its value is $f_c(a)=q^o_c$ for the
output $o$ of the circuit at~$a$.

\begin{proposition}[comparison circuits]\label{rem:comparison-circuits}
  Let $\cI$ be as in \cref{thm:tandon}, except that some of the $r$
  further constraints, of any arity, are circuit constraints, with $g$
  gates in total, and the encoding, of length $n_0^{O(1)}$, includes the
  circuits. Then $Z(\cI)$ can be computed in polynomial space, in time
  $2^{O(\hat\tau(n_0+r+g))}$ and in time $2^{O(\tau(n_0+m_0+r+g))}$. The
  same holds for the order constraints of \cref{thm:tandon-width}, with
  $S=n_0+r+g$.
\end{proposition}

\begin{proof}
  Drop the inputs that no gate reads and that are not the output. Add a
  variable $\bot$ with domain $\{0\}$. For each circuit constraint~$c$,
  add a variable $b$ with domain $\bits$ for every distinct input
  $\one[a(x)<a(x')]$ of its circuit, and a variable $b_\gamma$ with
  domain $\bits$ for every gate~$\gamma$. Add the following order
  constraints, and then delete~$c$.
  \begin{itemize}
    \item For every input, a constraint on $\{x,x',b,\bot\}$ with values
      $0$ and~$1$. Its value is $1$ if and only if $\bot<b$ holds exactly
      when $x<x'$.
    \item For every gate $\gamma$, a constraint on $b_\gamma$, $\bot$ and
      the variables of its inputs, with values $0$ and~$1$. Its value is
      $1$ if and only if $\one[\bot<b_\gamma]$ is the function of $\gamma$
      at the values $\one[\bot<b']$ of its inputs~$b'$.
    \item A constraint on the variable $b_o$ of the output and $\bot$,
      with value $q^1_c$ if $\bot<b_o$ and $q^0_c$ otherwise.
  \end{itemize} Each new constraint
  has at most four variables and is order-invariant, as its value depends
  only on the outcomes of comparisons between its variables. Let $a$ be
  an assignment of the old variables. Exactly one extension of $a$ gives
  all new constraints with values $0$ and $1$ the value~$1$: the one with
  $\bot=0$ and every $b$ and $b_\gamma$ set to the value of its input or
  gate at~$a$. At this extension, the constraint of the output has the
  value $f_c(a)$. So $Z(\cI)$ is unchanged. Every input is now read by a
  gate or is the output, so a circuit constraint has at most
  $\max\{2g_c,1\}$ distinct inputs. Hence it gets at most $3g_c+2$ new
  variables and as many new constraints. The domains $\bits$ and $\{0\}$
  lie in $\{0,\dots,n_0^C\}$. So \cref{thm:tandon} with $\max\{B,4\}$ in
  place of $B$, respectively \cref{thm:tandon-width}, applies to an
  instance with $O(n_0+r+g)$ variables and further constraints.
\end{proof}

Comparisons that follow from others can be dropped. Let $\mathcal H$ be
a set of comparisons on a set of variables, and let $D$ be the directed
graph on these variables with an arc from $x$ to $x'$ for every comparison
$\one[a(x)\le a(x')]$ or $\one[a(x)<a(x')]$ of $\mathcal H$,
\emph{strict} in the second case. Let $D^*$ be the directed graph obtained
from $D$ by contracting every strongly connected component to one vertex,
with an arc from $A$ to $B\ne A$ if $D$ has an arc from a vertex of $A$ to
a vertex of $B$, strict if one of these arcs is strict. An arc $(A,B)$ of
$D^*$ is \emph{implied} if $D^*$ has a path from $A$ to $B$ of length at
least two that contains a strict arc if $(A,B)$ is strict. Let
$m_{\rm red}(\mathcal H)$ be the number of arcs of $D^*$ that are not
implied.

\begin{proposition}[implied comparisons]\label{rem:implied-comparisons}
  In polynomial time, either no assignment satisfies all comparisons of
  $\mathcal H$, and then the partition function is~$0$, or $\mathcal H$
  can be replaced by a set $\mathcal H'$ of at most
  $\lvert V(D)\rvert+m_{\rm red}(\mathcal H)$ comparisons on the same
  variables that are satisfied by the same assignments. Hence, in the
  second bounds of \cref{thm:tandon,thm:tandon-width,lem:polynomial-values},
  $m_0$ can be replaced by $n_0+m_{\rm red}$ for the set of the $m_0$
  comparisons, and in \cref{thm:order-csp}, $\lvert\mathcal H\rvert$ by
  $n+m_{\rm red}(\mathcal H)$.
\end{proposition}

\begin{proof}
  As in Tandon~\cite[Sec.~2]{Tandon2026}, we reject strongly connected
  components with a strict arc. Suppose that a strongly connected
  component of $D$ contains a strict arc from $x$ to~$x'$. Then a path
  from $x'$ to $x$ in $D$ gives $a(x')\le a(x)<a(x')$ for every
  assignment $a$ that satisfies $\mathcal H$, so there is no such
  assignment. Otherwise let $\mathcal H'$ consist of the following
  comparisons. For every strongly connected component $\{x_1,\dots,x_k\}$
  with $k\ge2$, it has the comparisons
  $\one[a(x_1)\le a(x_2)],\dots,\one[a(x_{k-1})\le a(x_k)],\one[a(x_k)\le a(x_1)]$.
  For every arc $(A,B)$ of $D^*$ that is not implied, it has one
  comparison of $\mathcal H$ from a variable of $A$ to a variable of~$B$,
  strict if $(A,B)$ is strict. If $a$ satisfies $\mathcal H$, then every
  strongly connected component, whose arcs are not strict, has one value,
  so $a$ satisfies $\mathcal H'$. Let $a$ satisfy $\mathcal H'$; then every
  strongly connected component $A$ has one value~$a(A)$. We show by
  induction on the number of arcs of a longest path from $A$ to $B$ in
  $D^*$, which is acyclic, that $a(A)\le a(B)$ for every arc $(A,B)$ of
  $D^*$, with $a(A)<a(B)$ if the arc is strict. If $(A,B)$ is not implied, a
  comparison of $\mathcal H'$ gives this. Otherwise take a path
  $A=C_0,\dots,C_k=B$ with $k\ge2$ as in the definition. For each $i$, a
  longest path from $C_i$ to $C_{i+1}$ is shorter than a longest path from
  $A$ to $B$. Indeed, it extends to a path from $A$ to $B$ through $C_i$
  and $C_{i+1}$ with at least one more arc. So the induction hypothesis
  applies to every $(C_i,C_{i+1})$, and the chain gives $a(A)\le a(B)$,
  strict if $(A,B)$ is strict. Every comparison of $\mathcal H$ either
  lies inside a component, where it is not strict, or is an arc of $D$
  between two components, so $a$ satisfies $\mathcal H$. The construction takes polynomial time.
  In the statements named above, the comparisons take the values $0$ and $1$, so
  replacing them by $\mathcal H'$ does not change the partition function or
  the sum, and the new instance satisfies the same hypotheses.
\end{proof}

\begin{remark}[max items]\label{rem:max-items}
  New variables that take the largest value of a set of variables can
  express some sets of comparisons with far fewer constraints, such as
  interval orders, but not every set.
  Let $T$ be a nonempty set of variables. A \emph{max item} $w=\max T$ is
  a new variable whose domain is the least interval containing the domains
  of the variables of~$T$. It comes with the comparisons
  $\one[a(x)\le a(w)]$ for $x\in T$ and the circuit constraint
  (\cref{rem:comparison-circuits}) $\one[a(w)\le a(x)\text{ for some
  }x\in T]$. These constraints are nonzero, and then $1$, exactly at
  $a(w)=\max_{x\in T}a(x)$. There, $a(w)\le a(y)$, or $a(w)<a(y)$, holds
  if and only if it holds for all $x\in T$ in place of~$w$. A
  \emph{representation} of a set $\mathcal H$ of comparisons consists of
  max items $w_j=\max T_j$, $j\in[k]$ ($T_j$ may contain $w_i$, $i<j$),
  and comparisons $\mathcal H'$ that hold at these values if and only if
  $\mathcal H$ does; its \emph{size} is $k+\sum_j\lvert
  T_j\rvert+\lvert\mathcal H'\rvert$. Let $\sigma(\mathcal H)\le m_0$ be
  the least size of a representation of a set $\mathcal H$ of $m_0$
  comparisons. By
  \cref{prop:max-items-bounds}, $\sigma(\mathcal H)$ can replace $m_0$ in
  the second bounds of
  \cref{thm:tandon,thm:tandon-width,lem:polynomial-values}, and
  $\lvert\mathcal H\rvert$ in \cref{thm:order-csp}. By
  \cref{prop:interval-orders}, interval orders on $n$ variables have
  $\sigma\le4n$, though $m_{\rm red}$ can be $n^2/4$. So the linear
  extensions of an interval order with $r$ further constraints are counted
  in time $2^{O(\tau(n+r))}$, not $2^{O(\hat\tau(n+r))}$. For $r=0$, a
  weak order with levels $L_1,\dots,L_k$ has $\prod_i\lvert L_i\rvert!$
  linear extensions. So weak orders matter here only with further
  constraints. For interval orders, in contrast, counting the linear
  extensions is polynomial-time equivalent to computing permanents of
  $0/1$ matrices with consecutive ones in every
  row~\cite[Thms.~3.4 and~7.1]{Loots2026}. Chan and
  Pak~\cite[Sec.~12.1]{ChanPak2025} know of no complexity result for
  this count.
  By \cref{prop:max-items-lower}, not every set has a small
  representation: some sets of comparisons have $\sigma=\Omega(n_0^2/\log
  n_0)$, which is within a factor $O(\log n_0)$ of their $m_0\le n_0^2/4$.
\end{remark}

The following propositions prove the claims of \cref{rem:max-items}.

\begin{proposition}[max items in the bounds]\label{prop:max-items-bounds}
  If a representation of size $\sigma(\mathcal H)$ of the set $\mathcal H$
  of the $m_0$ comparisons is given, then $\sigma(\mathcal H)$ can replace
  $m_0$ in the second bounds of
  \cref{thm:tandon,thm:tandon-width,lem:polynomial-values}, and
  $\lvert\mathcal H\rvert$ in \cref{thm:order-csp}.
\end{proposition}

\begin{proof}
  The given representation in place of $\mathcal H$ keeps the partition
  function and leaves $n_0+k$ variables, with domains in
  $\{0,\dots,n_0^C\}$, and at most $\sigma(\mathcal H)$ comparisons, new
  further constraints and gates each; so the claim follows from
  \cref{rem:comparison-circuits} (for \cref{lem:polynomial-values}
  applied to the instances over $\Q$ of its proof). In
  \cref{thm:order-csp}, surjections keep their sets of values, as every
  max item takes a value of a variable of~$V$.
\end{proof}

\begin{proposition}[interval orders]\label{prop:interval-orders}
  Let $\mathcal H$ be an interval order on a set $V$ of $n$ variables (such
  as a weak order), given by the strict comparisons
  $\one[a(x)<a(y)]$ for its pairs $x\prec y$. Then
  $\sigma(\mathcal H)\le4n$, and the sums of \cref{thm:order-csp} with
  this $\mathcal H$, in particular the linear extensions of $\mathcal H$
  with $r$ further constraints, can be computed in time
  $2^{O(\tau(n+r))}$.
\end{proposition}

\begin{proof}
  Sort the variables as $v_1,\dots,v_n$ by the left ends of intervals
  representing $\mathcal H$, so that the predecessor sets
  $P_i=\{x:x\prec v_i\}$ are nested, $P_1\subseteq\dots\subseteq P_n$,
  and $v_i\notin P_i$. For $P_i\ne\emptyset$ let $w_i=\max(\{w_{i-1}\}\cup
  P_i\setminus P_{i-1})$, omitting $w_{i-1}$ if $P_{i-1}=\emptyset$. By
  induction on~$i$, $a(w_i)=\max_{x\in P_i}a(x)$, so the comparisons
  $\one[a(w_i)<a(v_i)]$ for $P_i\ne\emptyset$ hold if and only if
  $\mathcal H$ does. There are at most $n$ max items and $n$ comparisons,
  and $\sum_i\lvert T_i\rvert\le2n$, as every variable lies in
  $P_i\setminus P_{i-1}$ for at most one $i$; so $\sigma(\mathcal
  H)\le4n$. The representation is computed in polynomial time, and
  \cref{prop:max-items-bounds} gives the time bound.
\end{proof}

\begin{proposition}[sets without a small representation]\label{prop:max-items-lower}
  Let the domains of the $n_0$ variables contain $\{0,1\}$. Some sets of
  comparisons $\one[a(x)\le a(x')]$ from one half of the variables to the
  other have $\sigma=\Omega(n_0^2/\log n_0)$. For fixed $\varepsilon>0$
  and $m\le n_0^{2-\varepsilon}$, some sets of $m$ such comparisons have
  $\sigma=\Omega(\varepsilon m)$.
\end{proposition}

\begin{proof}
  The $2^{n_0^2/4}$ sets of these comparisons are distinct on $0/1$
  assignments, so no representation serves two of them, and there are at
  most $(n_0+s)^{O(s)}$ representations of size~$s$; so some of these
  sets have $\sigma=\Omega(n_0^2/\log n_0)$. Likewise, counting the
  $\binom{n_0^2/4}{m}$ sets of $m$ such comparisons gives
  $\sigma=\Omega(\varepsilon m)$ for some.
\end{proof}

\section{The component polynomial}\label{sec:component-polynomial}

\paragraph{Sizes and costs.}
Most counts below are refined by the number and the total cost of
selected variables.
Let $C\ge1$ be fixed, and let $\cI$ be an instance of Ring CSP over $\Q$
with a set $X$ of variables. Let $N\ge1$, and let $W$ be a set of at most
$N$ Boolean variables of $\cI$, each $x\in W$ with a value $\theta_x\in\bits$
and a \emph{cost} $\kappa_x\in\{0,\dots,N^C\}$. For an assignment
$\varphi$, let $W_\varphi$ be the set of variables $x\in W$ with
$\varphi(x)=\theta_x$, and $\kappa(W_\varphi)=\sum_{x\in W_\varphi}\kappa_x$.
For integers $j$ and $j'$, let $\cI[j,j']$ be $\cI$ with, for every
$x\in W$, a further constraint on $x$ with value $jj'^{\kappa_x}$ at
$\theta_x$ and $1$ at $1-\theta_x$. For a commutative ring
$\Ring\supseteq\Q$, a map $\mu\colon\Dom(X)\to\Ring$ and an instance
$\mathcal J$ with the variables $X$, let
$\Psi(\mathcal J)=\sum_{\varphi\in\Dom(X)}\mu(\varphi)\prod_{c}f_c(\varphi|_{S_c})$,
over the constraints $c$ of $\mathcal J$, and for integers $s$ and $h$ let
$\Psi_{s,h}$ be the part of the sum $\Psi(\cI)$ over the
assignments $\varphi$ with $\lvert W_\varphi\rvert=s$ and
$\kappa(W_\varphi)=h$.

\begin{lemma}[sizes and costs]\label{lem:size-cost}
  For every commutative ring $\Ring\supseteq\Q$ and every
  $\mu\colon\Dom(X)\to\Ring$:
  \begin{enumerate}[label=(\roman*)]
    \item\label{it:size-cost-combination} There are rationals
      $\gamma^{s,h}_{j,j'}$, depending only on $N$, $C$, $s$ and $h$ and
      computable in time $N^{O(1)}$, such that, for all integers $s$ and
      $h$,
      \[
        \Psi_{s,h}=\sum_{j\in[N+1]}\ \sum_{j'\in[N^{C+1}+1]}
        \gamma^{s,h}_{j,j'}\,\Psi(\cI[j,j']).
      \]
    \item\label{it:size-cost-instance} The instance $\cI[j,j']$ has the
      variables of $\cI$ and at most $N$ further constraints, each on one
      variable of~$W$; its total width grows by at most $N$ and its
      encoding by $N^{O(1)}$ bits.
  \end{enumerate}
\end{lemma}

\begin{proof}
  At $\varphi$, the further constraints have the product
  $j^{\lvert W_\varphi\rvert}j'^{\kappa(W_\varphi)}$. So
  $\Psi(\cI[j,j'])=\sum_{s,h}j^sj'^h\Psi_{s,h}$ is a polynomial in $j$ and
  $j'$ over $\Ring$ of degrees at most $N$ and $N^{C+1}$.
  Interpolation on the grid $[N+1]\times[N^{C+1}+1]$ gives its
  coefficients. Let $(\nu_{s,j})$, with rows $s=0,\dots,N$ and columns
  $j\in[N+1]$, be the inverse of the matrix $(j^s)$ with rows $j$ and
  columns~$s$. Define $(\nu'_{h,j'})$ in the same way for
  $h=0,\dots,N^{C+1}$ and $j'\in[N^{C+1}+1]$. Then
  $\gamma^{s,h}_{j,j'}=\nu_{s,j}\nu'_{h,j'}$ for $s$ and $h$ in these
  ranges. For $s$ and $h$ outside these ranges, $\Psi_{s,h}=0$, and we
  set $\gamma^{s,h}_{j,j'}=0$.
  These matrices depend only on $N$ and $C$ and are inverted in time
  $N^{O(1)}$. A value $jj'^{\kappa_x}$ has $O(N^C\log N)$ bits.
\end{proof}

Each polynomial of \cref{thm:components,cor:components-csp,thm:components-clauses,thm:directed,cor:directed-clauses}
and \cref{cor:components-width,cor:directed-width} below is $\Psi(\cI)$ for
$\Ring=\Q[y_1,\dots,y_t]$ and
$\mu(\varphi)=y_1^{k_1(\varphi)}\cdots y_t^{k_t(\varphi)}$, times
$\one[D_\varphi\text{ has }\Pi]$ for the polynomials $P_\Pi$. The instance
$\cI[j,j']$ satisfies the hypotheses of the same statement with $L+N$ in
place of $L$; in \cref{cor:components-width,cor:directed-width} this needs $W\subseteq
X_\vee$, so that the variables outside $X_\vee$ stay determined. Hence,
for $N=O(S)$ with $S$ as in each statement, every bound of these
statements holds for every~$\Psi_{s,h}$. In \cref{cor:components-width,cor:directed-width}
this conclusion uses that $\ell_{\rm w}(S,L+N,\max\{B_{\rm w},1\})\ge\ell_{\rm w}(S,L,B_{\rm w})$ for the largest width $B_{\rm w}$, that $N=O(S\lambda(S)^2)$, and,
in their last sentences, $(L+N)/\sqrt{\log(2+L+N)}\le L/\sqrt{\log(2+L)}+O(\tau(S))$.
By default, $N=n$.

\paragraph{Components of an induced subgraph.}
We now compute the component polynomial of a component RCSP instance
(\cref{def:component-data}).

\begin{theorem}[component polynomial]\label{thm:components}
  Let $B\ge1$ be fixed and $t\ge1$, and let a component RCSP instance
  (\cref{def:component-data}) have an encoding of length $S^{O(1)}$. Then
  $P_\cI$ can be computed in polynomial space, in time
  $2^{O(\hat\tau(S)+t\ell(S))}$ and in time
  $2^{O(\tau(S+\lvert\cC_\vee\rvert+m)+t\ell(S))}$.
\end{theorem}

For $t=1$ we write $G$, $x_v$, $k(\varphi)$ and $P_\cI(y)$. The term
$t\ell(S)$ comes only from the number of evaluation points. As
$\ell(S)=O(\tau(S))$, the bounds are $2^{O(\hat\tau(S))}$ and
$2^{O(\tau(S+\lvert\cC_\vee\rvert+m))}$ for fixed~$t$.

\begin{proof}
  We evaluate $P_\cI$ at the points $\mathbf q$ as partition functions of
  instances of \cref{thm:tandon}, in which colourings that are constant on
  components count $q_i^{k_i(\varphi)}$, and interpolate.
  A constraint with empty scope multiplies $P_\cI$ by a constant, and a
  clause that contains a literal and its negation has value $1$ at every
  assignment. Assume that there are no such constraints, so that at most
  $L$ constraints are not in $\cC_\vee$. A graph $G_i$ without vertices has
  $k_i(\varphi)=0$ at every $\varphi$, so $P_\cI$ does not depend on $y_i$;
  we delete these graphs and renumber the others, so that $t\le n\le S$
  (if none remains, $P_\cI=Z(\cI)$, and the construction below has no
  variables $\top_i$ and no colour variables). Let $\mathbf q=(q_1,\dots,q_t)$
  with $q_i\in[n_i+1]$. We construct an instance $\cI_{\mathbf q}$ of Ring
  CSP over $\Q$ with $Z(\cI_{\mathbf q})=P_\cI(q_1,\dots,q_t)$. Its
  variables are as follows.
  \begin{itemize}
    \item The variables of $\cI$, with domain $\bits$, and a variable
      $\bar x$ with domain $\bits$ for every variable $x$ of~$\cI$.
    \item Variables $\bot$ and $\top_1,\dots,\top_t$ with domains $\{0\}$
      and $\{q_1+1\},\dots,\{q_t+1\}$.
    \item For every $i$ and every vertex $v$ of $G_i$, two \emph{colour
      variables}: $\sigma^{i-}_v$ with domain $\{0,\dots,q_i\}$ and
      $\sigma^{i+}_v$ with domain $\{1,\dots,q_i+1\}$.
    \item $S$ further variables with domain $\{0\}$ in no constraint, so
      that the domains fit \cref{thm:tandon}.
  \end{itemize} Its constraints are as follows.
  \begin{enumerate}[label=(\roman*)]
    \item\label{it:components-constraints} For every constraint $c$ of
      $\cI$ that is not in $\cC_\vee$, a constraint with scope
      $S_c\cup\{\bot\}$ whose value is the value of $f_c$ on the variables
      of~$S_c$.
    \item\label{it:components-negations} For every variable $x$ of $\cI$,
      a constraint on $x$ and $\bar x$ with value $\one[x\ne\bar x]$.
    \item\label{it:components-clauses} For every clause of $\cC_\vee$, the
      comparison $x'\le x''$, where $x'$ is the
      variable for the negation of its first literal and $x''$ the variable
      for its second literal; the variable for a literal $x$ is $x$, and
      the variable for a literal $\neg x$ is~$\bar x$.
    \item\label{it:components-vertices} For every $i$ and every vertex $v$
      of $G_i$, a constraint on $x^i_v$, $\bot$, $\top_i$, $\sigma^{i-}_v$
      and $\sigma^{i+}_v$ with value $1$ if $x^i_v=\bot$,
      $\sigma^{i-}_v=\bot$ and $\sigma^{i+}_v=\top_i$, or if
      $x^i_v\ne\bot$ and $\sigma^{i-}_v=\sigma^{i+}_v$, and $0$
      otherwise.
    \item\label{it:components-edges} For every $i$ and every edge $uv$ of
      $G_i$, the comparisons $\sigma^{i-}_u\le\sigma^{i+}_v$ and
      $\sigma^{i-}_v\le\sigma^{i+}_u$.
  \end{enumerate}
  The constraints of \ref{it:components-constraints},
  \ref{it:components-negations} and \ref{it:components-vertices} are
  order-invariant, since a variable $x$ of $\cI$ has value $1$ if and only if
  $\bot<x$ and the other conditions are equalities between variables.

  Consider an assignment of $\cI_{\mathbf q}$ at which no constraint of
  \ref{it:components-negations} to \ref{it:components-edges} has
  value~$0$, and let $\varphi$ be its restriction to the variables
  of~$\cI$. By \ref{it:components-negations}, every variable $\bar x$ has
  the value of $\neg x$. The comparison of a clause in
  \ref{it:components-clauses} is violated if and only if $x'=1$ and $x''=0$,
  that is, if both literals of the clause are false; hence $\varphi$
  satisfies the clauses of $\cC_\vee$. Let $U_i$ be the set of vertices
  $v$ of $G_i$ with $\varphi(x^i_v)=1$. By \ref{it:components-vertices}, a
  vertex $v\notin U_i$ has $\sigma^{i-}_v=0$ and $\sigma^{i+}_v=q_i+1$,
  and a vertex $v\in U_i$ has $\sigma^{i-}_v=\sigma^{i+}_v\in[q_i]$; call
  this value the colour of~$v$. The two comparisons of an edge $uv$ of
  $G_i$ in \ref{it:components-edges} hold if $u\notin U_i$ or
  $v\notin U_i$, and for $u,v\in U_i$ they hold if and only if $u$ and $v$
  have the same colour. Conversely, every assignment $\varphi$ of $\cI$
  that satisfies the clauses of $\cC_\vee$, together with, for every $i$,
  a colouring of $U_i$ with colours in $[q_i]$ that is constant on every
  component of $G_i[U_i]$, determines one such assignment of
  $\cI_{\mathbf q}$. There are $q_1^{k_1(\varphi)}\cdots
  q_t^{k_t(\varphi)}$ of these tuples of colourings, and the product of
  the constraints of $\cI_{\mathbf q}$ is
  $\prod_{c\in\cC}f_c(\varphi|_{S_c})$. Therefore
  $Z(\cI_{\mathbf q})=P_\cI(q_1,\dots,q_t)$.

  The instance $\cI_{\mathbf q}$ has between $S$ and $5S+t$ variables,
  $\lvert\cC_\vee\rvert+2m$ comparisons and at most $S$ further
  constraints, each on at most $\max\{B+1,5\}$ variables. Its domains are
  intervals of integers between $0$ and $\max_in_i+2$, which is at most
  its number of variables, and it has an encoding of length $S^{O(1)}$.
  By \cref{thm:tandon}, $Z(\cI_{\mathbf q})$ is computed in polynomial
  space, in time $2^{O(\hat\tau(S))}$ and in time
  $2^{O(\tau(S+\lvert\cC_\vee\rvert+m))}$. As $P_\cI$ has degree at most
  $n_i$ in $y_i$, every coefficient of $P_\cI$ is a linear combination of
  its values at the $\prod_i(n_i+1)\le(S+1)^t=2^{O(t\ell(S))}$ points
  $\mathbf q$, with coefficients that are products of entries of the
  inverses of the matrices $(q^a)$ with rows $q\in[n_i+1]$ and columns $a=0,\dots,n_i$, as
  in the proof of \cref{lem:size-cost}. These inverses are computed in time
  $S^{O(1)}$, and every value $P_\cI(\mathbf q)$ is a sum of at most
  $2^{\lvert X\rvert}$ products of constraint values and of $q_i\le S+1$,
  so it has $S^{O(1)}$ bits. Computing the coefficients one at a time, each
  from all $2^{O(t\ell(S))}$ values, keeps the space polynomial and gives the
  two running times.
\end{proof}

As in the identity of Fortuin and Kasteleyn~\cite{FortuinKasteleyn1972},
which writes weighted colourings as a sum over edge sets, the colours write
the factor $q^{k}$ as a sum of products of constraints on the edges.

\paragraph{Selected edges.}
If the assignment selects edges instead of vertices, we subdivide every
edge. For simple graphs and unit weights, \cref{cor:tutte} below is due to
Tandon (see after its proof).

\begin{corollary}[selected edges]\label{cor:components-csp}
  Let $B\ge1$ be fixed. Let $\cI$ be an instance of Ring CSP over $\Q$ with
  a set $X$ of Boolean variables, total width $L$ and constraints on at
  most $B$ variables each. Let $V$ be a finite set of vertices and $E$ a
  finite list of edges with ends in $V$, and let $x_e$ be a variable of
  $\cI$ for every $e\in E$. For an assignment $\varphi$, let $k(\varphi)$ be the number of
  components of the graph with vertex set $V$ and the edges $e$ with
  $\varphi(x_e)=1$. If $\cI$ has a binary encoding of length $S^{O(1)}$ for
  $S=L+|V|+|E|$, then the polynomial
  \[
    \sum_{\varphi\in\Dom(X)}y^{k(\varphi)}\prod_{c\in\cC}f_c(\varphi|_{S_c})
    \ \in\Q[y]
  \]
  can be computed in polynomial space and time $2^{O(\tau(S))}$.
\end{corollary}

\begin{proof}
  A variable that lies in no scope and is $x_e$ for no edge $e$ multiplies
  the polynomial by~$2$; assume that there are none, so that $\cI$ has at
  most $L+|E|$ variables. Let $G'$ be the simple graph with vertex set
  $V\cup E$ in which every $e\in E$ is adjacent to its ends. For every
  $v\in V$, add to $\cI$ a variable $x_v$ and a constraint on $x_v$ with
  value $1$ at $x_v=1$ and value $0$ at $x_v=0$. At an assignment $\varphi$
  with $x_v=1$ for every $v\in V$, the selected vertices of $G'$ are the
  elements of $V$ and the edges $e$ with $\varphi(x_e)=1$, and they induce
  a subgraph of $G'$ with $k(\varphi)$ components. The polynomial of the
  statement is therefore the component polynomial of the new instance and
  $G'$. The new instance has at most $S$ variables and total width
  $L+|V|$, and $G'$ has $|V|+|E|$ vertices and at most $2|E|$ edges. Apply
  the second bound of \cref{thm:components} with $\cC_\vee=\emptyset$.
\end{proof}

\begin{corollary}[multivariate Tutte polynomial]\label{cor:tutte}
  Let $G$ be a graph with $n$ vertices and $m$ edges, possibly with loops
  and parallel edges, and rational edge weights $\omega$ with a binary
  encoding of length $(n+m)^{O(1)}$. The polynomial $Z_G(q,\omega)\in\Q[q]$
  and the coefficients of the Tutte polynomial $T(G;x,y)$ can be computed in polynomial space
  and time $2^{O(\tau(n+m))}$.
\end{corollary}

\begin{proof}
  Take a variable $x_e$ and a constraint on $x_e$ with value $\omega_e$ at
  $x_e=1$ and value $1$ at $x_e=0$, for every edge~$e$. This instance has
  total width $m$, and the polynomial of \cref{cor:components-csp} for it
  is $Z_G(y,\omega)$. For the Tutte polynomial, compute $Z_G(q,\omega)$
  with all weights equal to $j$ for each $j\in[m+1]$ and interpolate in
  $j$. This gives the number of sets $A\subseteq E(G)$ with $k(A)=i$ and
  $|A|=h$ for all $i$ and $h$. These are the coefficients of $T(G;x,y)$ in
  powers of $x-1$ and~$y-1$. Binomial expansion gives those in powers of
  $x$ and $y$ in time $(n+m)^{O(1)}$.

  For $m=n^{O(1)}$, the bound holds with the number of pairs of distinct
  adjacent vertices in place of~$m$.\label{rem:parallel-edges} Indeed,
  $k(A)$ does not depend on the loops in~$A$. For a class $E'$ of parallel
  edges, it depends only on whether $A$ intersects~$E'$. So a loop $e$ is
  a factor $1+\omega_e$ of $Z_G(q,\omega)$, and $E'$ acts as one edge of
  weight $\prod_{e\in E'}(1+\omega_e)-1$, of binary length $n^{O(1)}$.
  This holds also when all weights equal some $j\in[m+1]$.
\end{proof}

Tandon~\cite[Sec.~4.8]{Tandon2026} proves the case of simple graphs and
unit weights, that is, he computes the Tutte polynomial of a simple graph
with $n$ vertices and $m$ edges, deterministically, in polynomial space
and in time $2^{O(\tau(n+m))}$, by a different route (Kruskal trees in his count for a fixed graph,
instead of interval colourings). Edge weights, loops and parallel edges,
and the sums of \cref{cor:components-csp} with further constraints, are
not stated in~\cite{Tandon2026}.

The polynomial $Z_G$ contains the chromatic polynomial and the flow polynomial of
$G$~\cite{Sokal2005} and the number $T(G;2,0)$ of acyclic orientations of
$G$~\cite{Stanley1973}. It also contains the all-terminal reliability: if
every edge $e$ of a connected graph $G$ is present independently with a
rational probability $p_e<1$, the probability that the present edges
connect all vertices is $\prod_e(1-p_e)$ times the coefficient of $q$ in
$Z_G(q,\omega)$ for $\omega_e=p_e/(1-p_e)$.

\subsection{Constraints on bounded sets of variables}\label{sec:clauses}

In \cref{thm:components}, the clauses of $\cC_\vee$ enter neither $S$ nor
the first bound, but a constraint on three or more variables counts
towards~$L$. A disjoint sparsification
(\cref{lem:sparsification}) removes this dependence for constraints with
values $0$ and $1$ on a bounded number of variables, with a running-time
exponent larger than $\hat\tau(S)$. For integers $d\ge3$ and $S\ge1$, with $\ell(S)$ and
$\lambda(S)$ as in \cref{sec:prelim}, let
\[
  \psi_d(S)=\frac{S\,\lambda(S)^{1-1/d}}{\ell(S)^{1/(2d)}}
  =O\Bigl(\frac{S\,(\log\log S)^{1-1/d}}{(\log S)^{1/(2d)}}\Bigr);
\]
then $\psi_d(S')=O(\psi_d(S))$ if $S'=O(S)$. A \emph{$d$-CNF} over a set $X$ of Boolean variables is a finite set of
disjunctions of at most $d$ literals over $X$, each disjunction a set of
literals; an assignment satisfies it if it makes a literal of every
disjunction true, and a variable $x$ \emph{occurs} in a disjunction that
contains $x$ or~$\neg x$.

\begin{lemma}[disjoint sparsification~{\cite[Sec.~7.2]{Gaspers2026RingCSP}}]\label{lem:sparsification}
  Let $d\ge2$ be fixed. A deterministic algorithm, given a $d$-CNF $F$
  over a set $X$ of $N$ Boolean variables and a real $\sigma$ with
  $0<\sigma\le1$, lists $d$-CNFs $F_1,\dots,F_r$ over $X$, one at a
  time, with the following properties.
  \begin{enumerate}[label=(\roman*)]
    \item\label{it:sparsification-partition} An assignment of $X$
      satisfies $F$ if and only if it satisfies some $F_l$, and it satisfies
      no two of them.
    \item\label{it:sparsification-size} $r\le2^{\sigma N+d}$, and the
      algorithm runs in time $2^{\sigma N}(N+2)^{O_d(1)}$ and in space
      $(N+2)^{O_d(1)}$.
    \item\label{it:sparsification-occurrences} Every $F_l$ has at most
      $B_\sigma N$ literal occurrences, that is, its disjunctions have at
      most $B_\sigma N$ literals in total, for a number
      $B_\sigma=O_d\bigl((\sigma^{-1}\log(2/\sigma))^{d-1}\bigr)$.
  \end{enumerate}
\end{lemma}

Section~7.2 of Gaspers~\cite{Gaspers2026RingCSP} (Proposition~52 and
the paragraph after it) derives this from the container lemma of Campos
and Samotij~\cite{CamposSamotij2026}. It lists at most $2^{\sigma N+d}$
formulas with property~\ref{it:sparsification-partition}, in the time
of~\ref{it:sparsification-size}. Each formula has at most $N+3\gamma N$
disjunctions, where $\gamma$ is the number of its Proposition~52 with
$\sigma/2$ in place of~$\varepsilon$; so
$\gamma=O_d\bigl((\sigma^{-1}\log(2/\sigma))^{d-1}\bigr)$. For $N<d$ it
lists $F$ itself, which has at most $4^N<4^d$ disjunctions. As a disjunction has at most $d$ literals,
\ref{it:sparsification-occurrences} holds with
$B_\sigma=\max\{d(1+3\gamma),d4^d\}$. The space bound holds for the
following reason. The proof enumerates the candidate fingerprints of its
two query rules in nested loops, one at a time, and checks each by one
run of the rule. Each run takes time, hence space, $(N+2)^{O_d(1)}$.
Splitting a set of satisfying assignments into disjoint parts goes back
to Dell, Husfeldt, Marx, Taslaman and Wahl\'en~\cite[App.~A]{DellEtAl2014}.
The OpenAI ETH preprint~\cite[Lem.~6.3 and App.~A]{OpenAI2026ETH} proves
a version that also bounds the occurrences of each variable.

Constraints with values in $\bits$ on two Boolean variables are
already products of clauses. Indeed, let $c$ be a constraint with values
in $\bits$ on Boolean variables, and let $b$ be an assignment of $S_c$
with $f_c(b)=0$. Let $\delta_{c,b}$ be the disjunction of the literals $x$
with $b(x)=0$ and $\neg x$ with $b(x)=1$, for $x\in S_c$. It is false
exactly at the assignments that agree with $b$ on~$S_c$. So $f_c$ is the
product of the indicators of the disjunctions~$\delta_{c,b}$. If $\lvert S_c\rvert\le2$, these indicators
are clauses (with a repeated literal if $\lvert S_c\rvert=1$), or $S_c$ is
empty and $f_c=0$. So \cref{thm:components,thm:directed} already allow any
number of constraints with values in $\bits$ on at most two variables each,
without counting them in~$S$, and we take $d\ge3$ in the next theorem.

\begin{theorem}[bounded constraints with values $0$ and $1$]\label{thm:components-clauses}
  Let $d\ge3$ and $B\ge1$ be fixed and $t\ge1$. If a component RCSP instance with
  $d$-bounded indicators (\cref{def:component-data-indicators}) has an
  encoding of length $S^{O(1)}$, then $P_\cI$ can be
  computed in polynomial space, in time $2^{O(\psi_d(S)+t\ell(S))}$ and in
  time $2^{O(\hat\tau(S+\lvert\cC_d\rvert)+t\ell(S))}$.
\end{theorem}

\Cref{cor:directed-clauses} gives the same bounds for the polynomials
$P_\Pi$ of \cref{thm:directed}.

\begin{proof}
  We split the assignments by \cref{lem:sparsification} and apply
  \cref{cor:components-width} to every listed formula. Let $P=P_\cI$, and let
  $\omega(\varphi)=\mu(\varphi)\prod_{c\notin\cC_d}f_c(\varphi|_{S_c})$ for
  $\varphi\in\Dom(X)$, where
  $\mu(\varphi)=y_1^{k_1(\varphi)}\cdots y_t^{k_t(\varphi)}$. Then
  $P=\sum_{\varphi}\omega(\varphi)\prod_{c\in\cC_d}f_c(\varphi|_{S_c})$.

  \emph{A $d$-CNF.} If some $\delta_{c,b}$ with $c\in\cC_d$ is empty, that
  is, $S_c$ is empty and $f_c=0$, then $P=0$. Otherwise, the disjunctions
  $\delta_{c,b}$ for $c\in\cC_d$ form a $d$-CNF $F$ over $X$ with
  $M\le2^d\lvert\cC_d\rvert$ disjunctions, and
  $\prod_{c\in\cC_d}f_c(\varphi|_{S_c})=\one[\varphi\text{ satisfies }F]$
  for every $\varphi$.

  \emph{The parameter.} Write $\ell=\ell(S)$ and $\lambda=\lambda(S)$. As
  $\ell/\lambda^{2d+2}$ tends to infinity, there is a constant $S_0$,
  depending on $d$ and $B$, such that $\lambda^{2d+2}\le\ell$,
  $1+c_d\sqrt\ell\le S$ and $\max\{B,d\}\le\sqrt S$ for $S\ge S_0$, where
  $c_d$ is the constant below. For $S<S_0$ the encoding of $\cI$ has
  bounded length and $P$ is computed by enumeration of $\Dom(X)$ in
  constant time. Let $S\ge S_0$, let $s$ be the largest integer with
  $s^{2d}\lambda^{2d-2}\le\ell$, and let $\sigma=1/s$. Then $s\ge1$, as
  $\lambda^{2d-2}\le\lambda^{2d+2}\le\ell$, and $s=\lfloor x\rfloor\ge x/2$ for
  $x=\ell^{1/(2d)}/\lambda^{(d-1)/d}$, so that
  \[
    \sigma N\le\frac{2S\lambda^{(d-1)/d}}{\ell^{1/(2d)}}=2\psi_d(S)
  \]
  for $N=\lvert X\rvert\le S$. By
  \cref{lem:sparsification}\ref{it:sparsification-occurrences} there is a
  constant $c_d$, depending on $d$ only, with $B_\sigma\le
  c_d(s\log(2s))^{d-1}$; we may take $B_\sigma\ge1$. As $s\le x\le\ell$ and $\log(2s)\le\log(2\ell)\le\lambda$,
  \begin{equation}\label{eq:clauses-B}
    B_\sigma\le c_d(x\lambda)^{d-1}
    =c_d\,\ell^{(d-1)/(2d)}\lambda^{(d-1)/d}\le c_d\sqrt\ell ,
  \end{equation}
  where the last step uses $\lambda^{2(d-1)}\le\ell$.

  \emph{The formulas.} Apply \cref{lem:sparsification} to $F$ and $\sigma$,
  and let $F_1,\dots,F_r$ be the formulas that it lists. By
  \ref{it:sparsification-partition},
  $\one[\varphi\text{ satisfies }F]=\sum_{l\in[r]}\one[\varphi\text{
  satisfies }F_l]$ for every $\varphi\in\Dom(X)$; multiplying by
  $\omega(\varphi)$ and summing over~$\varphi$ gives
  \[
    P=\sum_{l\in[r]}P_l,\qquad
    P_l=\sum_{\varphi\in\Dom(X)}\omega(\varphi)\,\one[\varphi\text{ satisfies }F_l].
  \]
  Let $\cI_l$ be $\cI$ with the constraints of $\cC_d$ replaced as
  follows. For every disjunction $\delta$ of $F_l$, $\cI_l$ has one
  constraint on the variables that occur in~$\delta$, with value $1$ if
  $\delta$ is true and $0$ otherwise. If $F_l$ has an empty disjunction,
  then $P_l=0$. A disjunction that contains a literal and its negation is
  omitted. A disjunction of at
  most two literals is a clause, and its constraint joins~$\cC_\vee$; the
  other constraints of disjunctions have at most $d$ variables each. The
  instance $\cI_l$ has the variables $X$, the graphs $G_1,\dots,G_t$
  and the constraints of $\cI$ outside $\cC_d$, so $P_l$ is the
  polynomial $P_{\cI_l}$. Its
  constraints outside the clauses have at most $\max\{B,d\}$ variables each
  and total width
  \[
    L_l\le L+\sum_{\delta}\lvert\delta\rvert\le L+B_\sigma N
  \]
  by
  \ref{it:sparsification-occurrences}, where $\delta$ runs over the
  disjunctions of $F_l$ with at least three literals, each with as many
  variables as literals. Hence $L_l\le(1+B_\sigma)S$, and $S\le
  S_l\le(1+B_\sigma)S\le S^2$ for the number $S_l$ of
  \cref{thm:components} for $\cI_l$, by
  \eqref{eq:clauses-B} and the choice of $S_0$. A $d$-CNF over $X$ has at most $(2N+1)^d$
  disjunctions, so $\cI_l$ has an encoding of length $S^{O(1)}\le
  S_l^{O(1)}$. Let $\Delta$ be the product, over the constraints
  $c\notin\cC_d$, of the least common denominator of the values of~$f_c$.
  It has at most as many bits as the encoding of~$\cI$, and it is a
  common denominator of all values of constraints of~$\cI_l$.

  \emph{One formula.} Let $\cI'_l$ be $\cI_l$ with the clause
  $x\vee\neg x$ for every $x\in X$; these clauses have value~$1$, so
  $P_l$ is also the polynomial $P_{\cI'_l}$. We apply
  \cref{cor:components-width} with $\varepsilon=1/2$ to~$\cI'_l$. Every
  variable lies in a clause, so $X_\vee=X$, the condition on the variables
  outside $X_\vee$ is void, and the parameter $S'$ there is
  $n+\lvert X\rvert\le S$. The
  constraints outside the clauses have total width $L_l$ and largest width
  at most $\max\{B,d\}\le\sqrt S\le(S'+L_l)^{1/2}$, as $L_l\ge L$; their
  values have the common denominator $\Delta$, and each is computed in
  time $S^{O(1)}$. So \cref{cor:components-width} computes every coefficient of $P_l$ in space
  $(S'+L_l)^{O(1)}=S^{O(1)}$ and in time
  $2^{O(\hat\tau(S')+L_l/\sqrt{\log(2+L_l)}+t\ell(S))}$. As
  $\ell(S'')\ge\log(S''+2)\ge\ell(S'')/2$ for every $S''\ge1$, and
  $u/\sqrt{\log(u+2)}$ is increasing for $u\ge0$, we have
  $\hat\tau(S')\le\lambda^2S'/\sqrt{\log(S'+2)}\le\lambda^2S/\sqrt{\log(S+2)}\le\sqrt2\,\hat\tau(S)$
  and
  \[
    \frac{L_l}{\sqrt{\log(2+L_l)}}\le\frac{(1+B_\sigma)S}{\sqrt{\log(S+2)}}
    \le\frac{\sqrt2\,(1+B_\sigma)S}{\sqrt\ell}
    \le\sqrt2\,\bigl(\hat\tau(S)+c_d\psi_d(S)\bigr),
  \]
  as $B_\sigma S/\sqrt\ell\le c_dS\lambda^{(d-1)/d}/\ell^{1/(2d)}=c_d\psi_d(S)$
  by \eqref{eq:clauses-B}.
  Finally $\hat\tau(S)\le\psi_d(S)$, as $\lambda^{2d+2}\le\ell\le\ell^{d-1}$.
  So every coefficient of every $P_l$ takes time $2^{O(\psi_d(S)+t\ell(S))}$,
  with a constant that depends on $d$, $B$ and the exponent of the
  encoding length.

  \emph{Time.} By \ref{it:sparsification-size}, $\sigma N\le2\psi_d(S)$
  and $N\le S$, there are at most $2^{2\psi_d(S)+d}$ formulas~$F_l$, and
  listing them takes time $2^{2\psi_d(S)}S^{O_d(1)}$; building $F$ and
  each $\cI'_l$ takes time $S^{O(1)}$. We compute the
  coefficients of $P$ one at a time, each by one run of the listing; $P$ has degree at most $n_i$ in $y_i$, so
  there are at most $(S+1)^t=2^{O(t\ell(S))}$ coefficients. As
  $\log S=O(\psi_d(S))$, the time is $2^{O(\psi_d(S)+t\ell(S))}$.

  \emph{Space.} The formulas $F_l$ are listed one at a time in space
  $S^{O_d(1)}$ by \ref{it:sparsification-size}. For each of them we compute the current
  coefficient of $P_l$ in space polynomial in~$S$ and add it to an
  accumulator. By \ref{it:sparsification-partition}, the accumulator is
  always a coefficient of a sum of $\omega(\varphi)$ over a set of
  assignments; as every $\Delta\prod_{c\notin\cC_d}f_c(\varphi|_{S_c})$ is an
  integer with at most as many bits as the encodings of $\cI$ and $\Delta$
  together, so with $S^{O(1)}$ bits, it is $1/\Delta$
  times an integer with $S^{O(1)}+N+1$ bits. \Cref{lem:sparsification} and
  \cref{cor:components-width} are deterministic.

  \emph{The bound in $S+\lvert\cC_d\rvert$.} With the constraints of
  $\cC_d$ among the further constraints, $\cI$ satisfies the hypotheses of
  \cref{thm:components} with
  $\max\{B,d\}$ for $B$ and $L+d\lvert\cC_d\rvert$ for $L$, and its $S$
  there is at most $d(S+\lvert\cC_d\rvert)$. As $\hat\tau(a)\le\sqrt2\,\hat\tau(b)$
  for $1\le a\le b$ (by the argument above for $S'\le S$),
  $\hat\tau(db)=O(\hat\tau(b))$, and $\ell(d(S+\lvert\cC_d\rvert))=O(\ell(S))$
  since $\lvert\cC_d\rvert\le S^{O(1)}$ by the encoding length, the first
  bound there gives the time
  $2^{O(\hat\tau(S+\lvert\cC_d\rvert)+t\ell(S))}$ in polynomial space.
\end{proof}

\section{Connected sets, partitions and separators}\label{sec:connected-applications}

\paragraph{Selected vertex sets.}
The proofs of this section select a set $U$ of vertices by Boolean
variables and count the sets $U$ by size, cost and numbers of components;
a signed variable for each set $F$ of a family requires $U$ to intersect~$F$
(Principal-Ideal~\cite{PrincipalIdeal2026CDS} handles domination in this
way, with the weight $1$ modulo~$2$ where we use~$-1$).

For the next lemma, let $\cI$, $X$, $\cC_\vee$, $L$, $G_1,\dots,G_t$,
$n$, $m$ and $k_i(\varphi)$ be as in \cref{thm:components}, let $V$ be a
finite set, $\theta\in\bits$, $x_v$ for $v\in V$ pairwise distinct
variables of $\cI$, $\mathcal F$ a family of subsets of~$V$, and
$\kappa_v$ an integer cost for every $v\in V$. For $\varphi\in\Dom(X)$ let
$U_\varphi=\{v\in V:\varphi(x_v)=\theta\}$, and for integers $s$, $h$ and
$\mathbf a=(a_1,\dots,a_t)$ let
\[
  \Phi_\cI(s,h,\mathbf a)=\sum_{\varphi}\prod_{c\in\cC}f_c(\varphi|_{S_c}),
\]
the sum over the $\varphi\in\Dom(X)$ with $\lvert U_\varphi\rvert=s$,
$\kappa(U_\varphi)=h$, $k_i(\varphi)=a_i$ for $i\in[t]$, and
$U_\varphi\cap F\ne\emptyset$ for $F\in\mathcal F$.

\begin{lemma}[vertex encoding]\label{lem:vertex-encoding}
  Let $B,C\ge1$ be fixed and $t\ge1$, and for the data above let
  $S=\lvert X\rvert+L+n+\lvert\mathcal F\rvert$. For the $S$ of each
  part, let $\kappa_v\in\{0,\dots,S^C\}$ for every $v\in V$ and
  $S'=S+\lvert\cC_\vee\rvert+\sum_{F\in\mathcal F}\lvert
  F\rvert+m$.
  \begin{enumerate}[label=(\roman*)]
    \item\label{it:vertex-encoding-components} If $\cI$ has a binary
      encoding of length $S^{O(1)}$, then every $\Phi_\cI(s,h,\mathbf a)$
      can be computed in polynomial space, in time
      $2^{O(\hat\tau(S)+t\ell(S))}$ and in time
      $2^{O(\tau(S')+t\ell(S))}$.
    \item\label{it:vertex-encoding-clauses} If, for a fixed
      $d\ge2$, $\cI$, $\cC_\vee$, $L$ and the graphs $G_i$ form component
      data with $d$-bounded indicators
      (\cref{def:component-data-indicators}) instead, then this can be done in polynomial space and
      in time $2^{O(\psi_d(S)+t\ell(S))}$ if $d\ge3$ and
      $2^{O(\hat\tau(S)+t\ell(S))}$ if $d=2$.
    \item\label{it:vertex-encoding-wide} Suppose instead that $\cI$,
      $X_\vee$ and $L$ are as in \cref{cor:components-width}, with largest
      width $B_{\rm w}$ of the constraints outside $\cC_\vee$, that
      $x_v\in X_\vee$ for every $v\in V$, and let
      $S=n+\lvert X_\vee\rvert+\lvert\mathcal F\rvert$. With the
      exponents $E_{\rm w}$ and $E'_{\rm w}$ of \cref{sec:wide} for these
      $S$, $L$ and $B_{\rm w}$, every $\Phi_\cI(s,h,\mathbf a)$ can be
      computed in space $(S+L)^{O(1)}$, in time
      $2^{O(E_{\rm w}+t\ell(S))}$ and in time
      $2^{O(E'_{\rm w}(S')+t\ell(S))}$.
  \end{enumerate}
\end{lemma}

\begin{proof}
  Let $\cI'$ be $\cI$ with, for every $F\in\mathcal F$, a Boolean variable
  $x'_F$, a constraint on $x'_F$ with value $-1$ at $x'_F=1$ and $1$ at
  $x'_F=0$, and for every $u\in F$ the clause $\neg x'_F\vee\neg x_u$ if
  $\theta=1$ and $\neg x'_F\vee x_u$ if $\theta=0$. For fixed
  $\varphi\in\Dom(X)$, these clauses allow $x'_F=1$ if and only if $F\cap
  U_\varphi=\emptyset$, so the sum over the variables $x'_F$ of the product
  of the new constraints is $(1-1)^g$ for the number $g$ of sets of
  $\mathcal F$ disjoint from $U_\varphi$: it is $1$ if $U_\varphi$ intersects
  every set of $\mathcal F$ and $0$ otherwise. The variables $x'_F$ belong
  to no vertex. Hence, for $W=\{x_v:v\in V\}$, $\theta_{x_v}=\theta$, the
  costs $\kappa_v$, $N=S\ge\lvert V\rvert$, $\Ring=\Q[y_1,\dots,y_t]$ and
  $\mu(\varphi)=y_1^{k_1(\varphi)}\cdots y_t^{k_t(\varphi)}$, the sum
  $\Psi_{s,h}$ of \cref{lem:size-cost} for $\cI'$ is
  $\sum_{\mathbf a}\Phi_\cI(s,h,\mathbf a)\,y_1^{a_1}\cdots y_t^{a_t}$, as
  the variables $x_v$ are distinct.

  The instance $\cI'$ has $\lvert X\rvert+\lvert\mathcal F\rvert$
  variables, at most $\lvert\cC_\vee\rvert+\sum_F\lvert F\rvert$ clauses
  and further constraints on at most $B$ variables each of total width
  $L+\lvert\mathcal F\rvert$, so its number $\lvert X\rvert+L+n$ of
  \cref{thm:components} is at most $2S$, and it has an encoding of
  length $S^{O(1)}$. By the text after
  \cref{lem:size-cost}, the bounds of \cref{thm:components} for $\cI'$ hold
  for $\Psi_{s,h}$; this gives \ref{it:vertex-encoding-components}, and the
  same text with \cref{thm:components-clauses} gives
  \ref{it:vertex-encoding-clauses} for $d\ge3$. For $d=2$, every
  constraint of $\cC_2$ with nonempty scope is a product of clauses (text
  before \cref{thm:components-clauses}); replacing it by these clauses,
  and counting the constraints of $\cC_2$ with empty scope, of width~$0$,
  among the further constraints, changes neither $S$ nor the sums
  $\Phi_\cI(s,h,\mathbf a)$, and the
  deterministic algorithm of \ref{it:vertex-encoding-components} gives the
  time $2^{O(\hat\tau(S)+t\ell(S))}$. In \ref{it:vertex-encoding-wide},
  we may assume $\emptyset\notin\mathcal F$, as otherwise every
  $\Phi_\cI(s,h,\mathbf a)$ is $0$. Then
  $\cI'$ is as in \cref{cor:components-width} with $x'_F\in X_\vee$, so
  that its number $n+\lvert X_\vee\rvert$ is $S$, and with the constraints
  on the variables $x'_F$, of width $1$ and values $\pm1$, as further
  constraints; these keep the variables outside $X_\vee$ determined and
  make the largest width $\max\{B_{\rm w},1\}$. Its total width is
  $L+\lvert\mathcal F\rvert$, and $\lvert\mathcal F\rvert\le S$, so
  $\ell_{\rm w}(S,L+\lvert\mathcal F\rvert,\max\{B_{\rm w},1\})\ge\ell_{\rm w}(S,L,B_{\rm w})$
  and the numerators of $E_{\rm w}$ and $E'_{\rm w}(S')$ grow by at most
  $S$. As
  $W\subseteq X_\vee$, the text after \cref{lem:size-cost} gives
  \ref{it:vertex-encoding-wide}.
\end{proof}

For $t=1$ we write $\Phi_\cI(s,h,a)$; for fixed $t$ the term $t\ell(S)$ is
$O(\tau(S))$, as after \cref{thm:components}. A set $U$ is nonempty and induces
a connected subgraph if and only if $k(G[U])=1$, and contains $K\subseteq V$
if and only if it intersects every set $\{v\}$ with $v\in K$.

\paragraph{Connected vertex sets.}
For a simple graph $G$ and $U\subseteq V(G)$ let $e(U)$ be the number of
edges of $G[U]$ and $\partial(U)$ the number of edges of $G$ with exactly
one end in~$U$.

\begin{corollary}[connected vertex sets]\label{cor:connected-sets}
  Let $G$ be a simple graph with $n$ vertices, $m$ edges and vertex
  costs, and let $\mathcal F$ be a family of sets of vertices of~$G$.
  \begin{enumerate}[label=(\roman*)]
    \item\label{it:connected-sets-n} For all integers $s\ge1$ and $h$, each
      of the following numbers can be computed in polynomial space and
      time $2^{O(\hat\tau(n+\lvert\mathcal F\rvert))}$: the number of sets
      $U\subseteq V(G)$ with $|U|=s$ and $\kappa(U)=h$ for which $G[U]$ is
      connected and $U$ intersects every set of~$\mathcal F$; and the numbers of
      those sets $U$ that are dominating sets, respectively vertex covers,
      of~$G$.
    \item\label{it:connected-sets-nm} For all integers $s\ge1$, $i$ and
      $j$, each of the following
      numbers can be computed in polynomial space, in time
      $2^{O(\hat\tau(n)+m/\sqrt{\log(2+m)})}$ and in time
      $2^{O(\tau(n+m))}$: the number of sets $U\subseteq V(G)$ with
      $|U|=s$, $e(U)=i$ and $\partial(U)=j$ for which $G[U]$ is
      connected; for every $K\subseteq V(G)$, the number of those sets $U$
      with $K\subseteq U$; and the numbers of those sets $U$ that are
      dominating sets, respectively vertex covers, of~$G$.
  \end{enumerate}
\end{corollary}

\begin{proof}
  Take a variable $x_v$ for every vertex $v$, and apply
  \cref{lem:vertex-encoding} with $V=V(G)$, $\theta=1$, the costs
  $\kappa_v$ and the graph $G$, so that $U_\varphi$ is the set $U$ of
  vertices $v$ with $x_v=1$; each number is $\Phi_\cI(s,h,1)$ for the
  following instances $\cI$ and families. For \ref{it:connected-sets-n},
  the instance has no constraints and the family is $\mathcal F$. For the
  dominating sets, add the closed neighbourhoods $N_G[v]$, which a set
  intersects if and only if it is dominating, to the family. For
  the vertex covers, add the clause $x_u\vee x_v$ for every edge $uv$.
  Then $L=0$, $S\le3n+\lvert\mathcal F\rvert$ and the first bound of
  \cref{lem:vertex-encoding}\ref{it:vertex-encoding-components} applies.

  For \ref{it:connected-sets-nm}, let $\kappa_v=0$, let $j_2,j_3\in[m+1]$,
  add for every edge $uv$ a constraint on $x_u$ and $x_v$ with value $j_2$
  if $x_u=x_v=1$, value $j_3$ if $x_u\ne x_v$, and value $1$ otherwise, and
  impose the other conditions as above, with the family
  $\{\{v\}:v\in K\}$. These constraints multiply the term of $U$ by
  $j_2^{e(U)}j_3^{\partial(U)}$, so $\Phi_\cI(s,0,1)$ is a polynomial in
  $j_2$ and $j_3$ of degree at most $m$ in each, and interpolation gives
  the numbers. Here $L=2m$, the family has at most $2n$ sets of total size
  at most $3n+2m$, and there are at most $m$ clauses, so the second bound
  of \cref{lem:vertex-encoding}\ref{it:vertex-encoding-components} is
  $2^{O(\tau(n+m))}$. For the first bound, apply
  \cref{lem:vertex-encoding}\ref{it:vertex-encoding-wide} and
  \cref{lem:wide-exponents} with $\varepsilon=1/2$ and $n$ above a
  constant: $X_\vee$ consists of the
  variables $x_v$, so all variables lie in $X_\vee$, $S\le4n$, and the
  constraints outside the clauses have at most two variables each and
  total width $2m$.
\end{proof}

\Cref{cor:connected-sets}\ref{it:connected-sets-n} solves several
problems. For each of the following, the smallest $h$ with a nonzero
count, for some~$s$, is the optimum, and the corresponding counts are the
numbers of optimal solutions: node-weighted
\textsc{Group Steiner Tree}
($\mathcal F$ the given sets), \textsc{Node-Weighted Steiner Tree}
($\mathcal F=\{\{v\}:v\in K\}$), the weighted \textsc{Connected
Dominating Set} and \textsc{Connected Vertex Cover}, the problems of Hajiaghayi
and Mittal~\cite[Cor.~6.7]{HajiaghayiMittal2026}, \textsc{Connected
$r$-Dominating Set} (the sets of vertices at distance at most $r$ from
each vertex) and \textsc{Tropical Connected Set} (the colour classes).
For \textsc{Maximum-Weight Connected Subgraph} with weights
$p_v\in\{-n^C,\dots,n^C\}$, take $\mathcal F=\emptyset$ and the costs
$p_v+n^C\le n^{C+1}$ (for $n\ge2$), so that $U$ has weight $h-sn^C$.
For \textsc{Weakly Connected Dominating Set}, apply~\ref{it:connected-sets-n}
to the following graph on $V(G)$: two vertices are adjacent if they are
adjacent in $G$ or have a common neighbour in~$G$. The family
$\mathcal F$ consists of the closed neighbourhoods in~$G$~\cite[proof of
Cor.~6.7]{HajiaghayiMittal2026}. Conflicts between pairs of vertices are
clauses $\neg x_u\vee\neg x_v$, which do not enter $S$ in
\cref{lem:vertex-encoding}, so~\ref{it:connected-sets-n}
holds with any set of conflicts. In~\ref{it:connected-sets-nm}, the
largest $j$ with a nonzero count is the optimum of \textsc{Maximum
Connected Cut}~\cite{DuarteEtAl2021}, and sets with $i=s-1$ induce
trees.

\paragraph{Degree conditions.}
For sets $\sigma$ and $\rho$ of nonnegative integers, a
\emph{$(\sigma,\rho)$-set} of Telle~\cite{Telle1994,TelleProskurowski1997}
is a set $U$ of vertices such that every vertex of $U$ has a number of
neighbours in $U$ that lies in $\sigma$, and every other vertex a number
that lies in~$\rho$. With prefix sums over neighbours as auxiliary
variables, \cref{cor:components-width} counts the connected
ones, also with a pair of sets for every vertex.

\begin{corollary}[connected $(\sigma,\rho)$-sets]\label{cor:sigma-rho}
  Let $G$ be a simple graph with $n$ vertices, $m$ edges and vertex
  costs, let $k\ge0$ be an integer, and for every vertex $v$ let
  $\sigma_v,\rho_v\subseteq\{0,\dots,k+1\}$. For
  $U\subseteq V(G)$ and a vertex $v$, let $d_U(v)=\min\{\lvert N_G(v)\cap
  U\rvert,k+1\}$. For all integers $s\ge1$, $i$ and $h$, the number of
  sets $U\subseteq V(G)$ with $|U|=s$, $e(U)=i$ and $\kappa(U)=h$ such
  that $G[U]$ is connected, $d_U(v)\in\sigma_v$ for every $v\in U$ and
  $d_U(v)\in\rho_v$ for every $v\notin U$ can be computed in polynomial
  space, in time $2^{O(\hat\tau(n)+m/\sqrt{\log(2+m)})}$ and in time
  $2^{O(\tau(n+m))}$.
\end{corollary}

In $\sigma_v$ and $\rho_v$, the value $k+1$ means at least $k+1$
neighbours in~$U$; the bounds do not depend on~$k$.

\begin{proof}
  Let $j_2\in[m+1]$. Take a variable $x_v$ for every vertex $v$, let $U$
  be the set of vertices $v$ with $x_v=1$, and add for every edge $uv$ a
  constraint on $x_u$ and $x_v$ with value $j_2$ if
  $x_u=x_v=1$ and value $1$ otherwise. For a vertex $v$ of degree $0$, add
  a constraint on $x_v$ with value $\one[0\in\sigma_v]$ at $x_v=1$ and
  value $\one[0\in\rho_v]$ at $x_v=0$. For a vertex $v$ of degree $d\ge1$,
  let $k_v=\min\{k,d\}$ and $\beta_v=\lceil\log(k_v+2)\rceil$, and cut its
  neighbours, in a fixed order, into $t_v=\lceil d/\beta_v\rceil$ blocks
  $N_{v,1},\dots,N_{v,t_v}$ of at most $\beta_v$ consecutive neighbours. Add
  \emph{prefix-sum counters} $z_{v,1},\dots,z_{v,t_v}$, auxiliary variables
  with domain $\{0,\dots,k_v+1\}$; for every $\ell\in[t_v]$ a constraint on
  $z_{v,\ell-1}$, $z_{v,\ell}$ and the variables $x_u$ with $u\in N_{v,\ell}$, with
  value $\one[z_{v,\ell}=\min\{k_v+1,z_{v,\ell-1}+\sum_{u\in N_{v,\ell}}x_u\}]$, where
  $z_{v,0}$ stands for $0$; and a constraint on $x_v$ and $z_{v,t_v}$ with
  value $\one[z_{v,t_v}\in\sigma_v]$ at $x_v=1$ and
  $\one[z_{v,t_v}\in\rho_v]$ at $x_v=0$. At an assignment with nonzero
  product, $z_{v,t_v}=\min\{k_v+1,\lvert N_G(v)\cap U\rvert\}$, which is
  $d_U(v)$ both if $k_v=k$ and if $k_v=d<k$, since then $\lvert N_G(v)\cap
  U\rvert\le d<k_v+1$. So the product is
  $j_2^{e(U)}$ if $U$ satisfies the conditions on
  $d_U$, and $0$ otherwise; the variables~$x_v$ determine the counters.

  A block constraint of $v$ has width at most $2\log(k_v+2)+\beta_v\le3\beta_v$,
  and there are at most $d/\beta_v+1$ of them; as $\beta_v\le d+1$, the
  constraints of $v$ have total width at most $7d+5$, the total width is
  $L\le5n+16m$, and the largest width is at most $3\lceil\log(n+1)\rceil$,
  since $k_v\le n-1$. Apply
  \cref{lem:vertex-encoding}\ref{it:vertex-encoding-wide} with $V=V(G)$,
  $\theta=1$, the costs $\kappa_v$ and $\mathcal F=\emptyset$, and
  \cref{lem:wide-exponents} with $\varepsilon=1/2$, for $n$ above a
  constant: there are no clauses, $X_\vee$ consists of the variables
  $x_v$, the counters are determined, $S=2n$ and
  $S'=2n+m\le S^2$. The number sought is the coefficient of $j_2^i$ in
  $\Phi_\cI(s,h,1)$, of degree at most $m$ in $j_2$, and
  interpolation gives it. The first of the two bounds so obtained is the
  first bound of the statement, since
  $L/\sqrt{\log(2+L)}=O(n/\sqrt{\log(2+n)}+m/\sqrt{\log(2+m)})$ and
  $n/\sqrt{\log(2+n)}=O(\hat\tau(n))$, and its second bound is
  $2^{O(\tau(2n+m)+L/\sqrt{\log(2+L)})}=2^{O(\tau(n+m))}$.
\end{proof}

\Cref{cor:sigma-rho} counts many kinds of connected sets. Let
$\sigma_v=\rho_v=\{0,\dots,k+1\}$ unless said otherwise. Then
\begin{itemize}
  \item $\sigma_v=\{2\}$ with $k=2$ gives the induced cycles by length;
  \item $\sigma_v=\{1,2\}$ with $k=2$ and $i=s-1$ gives the induced paths
    with at least two vertices;
  \item $\sigma_v=\{k\}$ gives the connected induced $k$-regular
    subgraphs;
  \item $\sigma_v=\{k,k+1\}$ gives the connected induced subgraphs of
    minimum degree at least~$k$;
  \item $\rho_v=\{1\}$ with $k=1$ gives the connected perfect dominating
    sets; and
  \item $\rho_v=\{k,k+1\}$ gives the connected $k$-dominating sets.
\end{itemize} With $k=n-1$, every vertex has
$d_U(v)=\lvert N_G(v)\cap U\rvert$, so the corollary counts the connected
$(\sigma,\rho)$-sets for all sets $\sigma$ and $\rho$ of nonnegative
integers.

Within the same bounds, the proof also counts by $\partial(U)$, with a
value $j_4$ on the edges $uv$ with $x_u\ne x_v$. The conditions on
$d_U(v)$ can be replaced by rational weights of polynomial bit length
that depend on $d_U(v)$ and on whether $v\in U$. More generally, the
conditions of every vertex $v$ can be replaced by any function of
$U\cap N_G[v]$ with rational values that is computed in polynomial time
and has a given common denominator of polynomial bit length. Such a
function is one wide constraint on the variables $x_u$ with
$u\in N_G[v]$, of width $d_G(v)+1$. So
\cref{lem:vertex-encoding}\ref{it:vertex-encoding-wide} applies with
$S=2n$, with $n+2m\le L\le n+4m$ (counting the edge constraints), and
with largest width at most $\Delta+2$, where $\Delta$ is the maximum
degree of~$G$. As $\ell_{\rm w}$ is nondecreasing in $L$ and
nonincreasing in its last argument, this gives the time
$2^{O((n\lambda(n)^2+m)/\sqrt{\ell_{\rm w}(2n,n+2m,\Delta+2)})}$ for every
$\Delta$, and, by \cref{lem:wide-exponents}, both bounds of
\cref{cor:sigma-rho} if $\Delta\le(n+m)^{1-\varepsilon}$ for a fixed
$\varepsilon>0$, with $\min\{\varepsilon,1\}/2$ in place of~$\varepsilon$.
Without connectivity, Chen, Jiang and Zhu~\cite[Cor.~7.2]{ChenJiangZhu2026}
count the $(\sigma,\rho)$-sets of each size deterministically, in
polynomial space and in time $2^{O(n\log\log n/\sqrt{\log n})}$,
independent of~$m$. Their result requires $\sigma$ and $\rho$ to be fixed,
the same for every vertex, and each finite or cofinite.

\paragraph{Class counts and graph motifs.}
Circuits of adders on the variables of the vertices count the connected
sets with prescribed numbers of vertices in given classes.

\begin{corollary}[connected sets with class counts]\label{cor:class-counts}
  Let $G$ be a simple graph with $n$ vertices, $m$ edges and vertex costs
  whose vertex set is partitioned into classes $V_1,\dots,V_t$, let
  $k\ge0$ be an integer, and for every $i\in[t]$ let
  $\mathcal A_i\subseteq\{0,\dots,k+1\}$. For
  all integers $s\ge1$ and $h$, the number of sets $U\subseteq V(G)$ with
  $|U|=s$ and $\kappa(U)=h$ such that $G[U]$ is connected and
  $\min\{\lvert U\cap V_i\rvert,k+1\}\in\mathcal A_i$ for every $i\in[t]$ can
  be computed in polynomial space, in time $2^{O(\hat\tau(n))}$ and in time
  $2^{O(\tau(n+m))}$.
\end{corollary}

\begin{proof}
  If some class $V_i$ is empty and $0\notin\mathcal A_i$, all numbers are
  $0$; empty classes with $0\in\mathcal A_i$ are dropped, so that every class
  is nonempty. Take a Boolean variable $x_v$ for every vertex $v$, and let
  $U$ be the set of vertices $v$ with $x_v=1$. For every class $V_i$ we add Boolean
  \emph{gate variables} and constraints on them, as follows; let $n_i=\lvert
  V_i\rvert$ and $\beta_i=\lfloor\log n_i\rfloor+1$.

  \emph{Adders.} The variables $x_v$ with $v\in V_i$ are \emph{bits} of
  weight~$0$. For $w=0,1,2,\dots$ in turn, as long as at least two bits
  have weight $w$, replace three of them, or the last two, by a
  \emph{full adder}, or a \emph{half adder}: two new gate variables, a bit
  $d$ of weight $w$ and a bit $d'$ of weight $w+1$, and a constraint on
  the replaced bits, $d$ and $d'$ with value $1$ if the sum of the
  replaced bits is $d+2d'$ and value $0$ otherwise. Bits of weight $w\ge1$ arise only from the
  adders at weight $w-1$. Let $c_w$ be the number of bits of weight $w$
  when the adders at weight $w$ begin. A full adder lowers this number by
  two and a half adder by one, so these adders are $\lfloor c_w/2\rfloor$ in number
  and leave one bit of weight $w$ if $c_w\ge1$. Hence $c_0=n_i$ and
  $c_{w+1}=\lfloor c_w/2\rfloor$, so $c_w=\lfloor n_i/2^w\rfloor$, which
  is positive exactly for $w<\beta_i$; the adders are
  $\sum_{w\ge1}\lfloor n_i/2^w\rfloor<n_i$ in number, and at the end there
  is exactly one bit $b_w$ of weight $w$ for every $w<\beta_i$.

  \emph{Multiplexers.} Let $g_i(c)=1$ if $\min\{c,k+1\}\in\mathcal A_i$ and
  $g_i(c)=0$ otherwise, for every integer $c\ge0$. For $\ell\in[\beta_i]$
  and $p\in\{0,\dots,2^{\beta_i-\ell}-1\}$, add a gate variable $o_{\ell,p}$
  and a \emph{multiplexer}: for $\ell=1$, a constraint on $b_0$ and
  $o_{1,p}$ with value $1$ if $o_{1,p}=g_i(2p+b_0)$ and value $0$
  otherwise; for $\ell\ge2$, a constraint on $b_{\ell-1}$,
  $o_{\ell-1,2p}$, $o_{\ell-1,2p+1}$ and $o_{\ell,p}$ with value $1$ if
  $o_{\ell,p}=o_{\ell-1,2p+b_{\ell-1}}$ and value $0$ otherwise. These are
  $2^{\beta_i}-1\le2n_i-1$ multiplexers, as $2^{\beta_i-1}\le n_i$. Finally,
  add a constraint on $o_{\beta_i,0}$ with value $1$ at $o_{\beta_i,0}=1$
  and value $0$ at $o_{\beta_i,0}=0$.

  Fix the values of the variables $x_v$. The variables other than the new
  gate variables of an adder or a multiplexer are variables $x_v$ or gate
  variables added before it, and its constraint has value $1$ if and only if
  its new gate variables take the values that these determine. So exactly one
  assignment of the gate variables of $V_i$ gives all adders and
  multiplexers of $V_i$ the value $1$, and every other assignment gives
  one of them the value~$0$. At this assignment, the sum of $2^w$ times
  the value of a bit of weight $w$, over the bits present, does not change
  when an adder replaces bits, so $\sum_{w<\beta_i}2^wb_w=\lvert U\cap
  V_i\rvert<2^{\beta_i}$, and $b_0,\dots,b_{\beta_i-1}$ are the binary
  digits of $\lvert U\cap V_i\rvert$. By induction on $\ell$,
  $o_{\ell,p}=g_i(2^\ell p+\sum_{w<\ell}2^wb_w)$, so the last constraint
  has the value $g_i(\lvert U\cap V_i\rvert)$, and the sum, over the
  assignments of the gate variables of $V_i$, of the product of the
  constraints added for $V_i$ is $1$ if $\min\{\lvert U\cap
  V_i\rvert,k+1\}\in\mathcal A_i$ and $0$ otherwise.

  The gate variables of different classes are distinct, so the product of
  all constraints, summed over the gate variables, is $1$ if $U$ satisfies the
  conditions on the classes and $0$ otherwise, and the number of the
  statement is $\Phi_\cI(s,h,1)$ in \cref{lem:vertex-encoding} with $V=V(G)$,
  $\theta=1$, the costs $\kappa_v$, the graph $G$ and $\mathcal F=\emptyset$.
  A class $V_i$ has fewer than $n_i$ adders,
  with two gate variables each, at most $2n_i-1$ multiplexers, with one
  each, and one further constraint, on at most five, four and one
  variables, respectively. So $\cI$ has at most $5n$ variables, all Boolean, no clauses,
  constraints on at most five variables each and total width at most
  $\sum_i(5n_i+4(2n_i-1)+1)\le13n$, and its values have binary encodings
  of length $n^{O(1)}$. \Cref{lem:vertex-encoding}\ref{it:vertex-encoding-components}
  with $B=5$ and $S\le19n$ gives the bounds.
\end{proof}

With the classes as colour classes, $k=\max_iM_i$ and $\mathcal A_i=\{M_i\}$, the
counts are the numbers of solutions of \textsc{Graph Motif} for the
multiset of colours with multiplicities $M_i$, by size and cost. With
$k=1$, the sets $\mathcal A_i=\{0,1\}$ give the colourful connected sets,
which contain at most one vertex of every class, and $\mathcal A_i=\{1\}$ the connected
sets that contain exactly one vertex of every class. The conditions of
\cref{cor:sigma-rho,cor:class-counts} can be combined, within the bounds
of \cref{cor:sigma-rho}.

\paragraph{Several connected parts.}
With one copy of the graph for every part, \cref{thm:components} counts the
partitions of a graph into connected parts.

\begin{corollary}[connected partitions]\label{cor:connected-partitions}
  Let $r\ge2$ be fixed and let $G$ be a simple graph with $n$ vertices and
  $m$ edges. For all integers $s_1,\dots,s_r\ge1$, the number of tuples
  $(V_1,\dots,V_r)$ of pairwise disjoint sets with union $V(G)$ such that
  $|V_i|=s_i$ and $G[V_i]$ is connected for every $i\in[r]$ can be computed
  in polynomial space and time $2^{O(\hat\tau(n))}$. For every integer $j$,
  the number of these tuples for which exactly $j$ edges of $G$ have their
  ends in two different sets can be computed in polynomial space, in time
  $2^{O(\hat\tau(n)+m/\sqrt{\log(2+m)})}$ and in time $2^{O(\tau(n+m))}$.
\end{corollary}

\begin{proof}
  Take a variable $x_{v,i}$ for every vertex $v$ and every $i\in[r]$, and
  for every vertex $v$ a constraint on $x_{v,1},\dots,x_{v,r}$ with value
  $1$ if exactly one of them is set to~$1$ and value $0$ otherwise. Let
  $V_i$ be the set of vertices $v$ with $x_{v,i}=1$, and let $G'$ consist
  of $r$ disjoint copies of $G$, where the copy of $v$ in the $i$th copy
  has the variable $x_{v,i}$. At an assignment $\varphi$ with nonzero
  product, $V_1,\dots,V_r$ partition $V(G)$, and the selected vertices
  induce in the $i$th copy a copy of $G[V_i]$, so
  $k(\varphi)=\sum_ik(G[V_i])$; if no set $V_i$ is empty, this number is
  $r$ if and only if every $G[V_i]$ is connected. Apply
  \cref{lem:vertex-encoding} with $V=V(G)\times[r]$, the variables
  $x_{(v,i)}=x_{v,i}$, $\theta=1$, the graph $G'$, $\mathcal F=\emptyset$
  and the cost $(n+1)^{i-1}\le(rn)^r$ of $(v,i)$. If $s_i>n$ for some $i$, both numbers are $0$. Otherwise $\kappa(U_\varphi)=\sum_i(n+1)^{i-1}\lvert V_i\rvert$ determines $\lvert V_1\rvert,\dots,\lvert V_r\rvert$, as these and $s_1,\dots,s_r$ lie in $\{0,\dots,n\}$, and the first number is $\Phi_\cI(n,h,r)$ for
  $h=\sum_i(n+1)^{i-1}s_i$. The instance has $rn$ variables and total
  width $rn$, and $G'$ has $rn$ vertices, so $S=3rn$ and the first bound
  of \cref{lem:vertex-encoding}\ref{it:vertex-encoding-components}
  applies. For the second number, let $j_0\in[m+1]$, add for every edge
  $uv$ of $G$ a constraint on the variables $x_{u,i}$ and $x_{v,i}$,
  $i\in[r]$, with value $1$ if $x_{u,i}=x_{v,i}=1$ for some $i$ and value
  $j_0$ otherwise, and interpolate in $j_0$. The total width is
  $rn+2rm$, so $S=O(n+m)$ for fixed $r$ and the second bound applies; the
  constraints have at most $2r$ variables each and all variables are
  variables of vertices of $G'$, so
  \cref{lem:vertex-encoding}\ref{it:vertex-encoding-wide} with $S=2rn$
  and \cref{lem:wide-exponents} with $\varepsilon=1/2$, for $n$ above a
  constant, give the first bound.
\end{proof}

An edge cut of a connected graph is minimal under inclusion if and only
if both of its sides induce connected subgraphs. So, for $r=2$ and a
connected graph $G$, \cref{cor:connected-partitions} counts the minimal
edge cuts, or bonds, of each size, each twice. The largest $j$ with a
nonzero count is the optimum of \textsc{Largest
Bond}~\cite{DuarteEtAl2021}. With parts of sizes $\lfloor n/2\rfloor$ and
$\lceil n/2\rceil$, it counts the \emph{connected bisections}, each twice
if $n$ is even, also by the number of edges between the parts.

Vertex costs can be handled for $r=2$. Apply \cref{lem:vertex-encoding}
to the first instance of the proof, with $V=V(G)\times\{1\}$ and the cost
$\kappa_v$ for $(v,1)$. For $1\le s\le n-1$, this counts the pairs of the
first number with $|V_1|=s$ by $\kappa(V_1)$, in polynomial space and
time $2^{O(\hat\tau(n))}$. The balanced connected $2$-partition problem
$\mathrm{BCP}_2$ maximises the smaller weight of the two parts. Its
optimum is the largest $\min\{h,\kappa(V(G))-h\}$ with a nonzero
count.

\paragraph{Steiner forests.}
A set $U$ of vertices \emph{connects} a set $D$ of pairs of
vertices if, for every pair $\{u,u'\}\in D$, both $u$ and $u'$ lie in $U$
and in the same component of $G[U]$; a pair $\{u,u\}$ only requires
$u\in U$. Whether $U$ connects $D$ is determined by the numbers of components of
$G[U]$ and of a second graph in which the pairs are edges, which
\cref{thm:components} with $t=2$ counts.

\begin{theorem}[Steiner forests]\label{thm:steiner-forest}
  Let $G$ be a simple graph with $n$ vertices, $m$ edges and vertex
  costs, and let $D$ be a set of pairs of vertices. For every integer
  $h$, the number of sets $U\subseteq V(G)$ with $\kappa(U)=h$ that
  connect $D$ can be computed in polynomial space, in time
  $2^{O(\hat\tau(n))}$ and in time $2^{O(\tau(n+m))}$.
\end{theorem}

\begin{proof}
  Let $T$ be the set of vertices that lie in a pair of $D$, and let $G_D$
  be the simple graph obtained from $G$ by adding an edge between the two
  vertices of every pair of $D$ whose vertices are distinct and not
  adjacent in~$G$. Take a variable $x_v$ for every vertex $v$, and apply
  \cref{lem:vertex-encoding} with no constraints, $V=V(G)$, $\theta=1$, the
  costs $\kappa_v$, $\mathcal F=\{\{v\}:v\in T\}$, $t=2$, $G_1=G$ and
  $G_2=G_D$, where $v$ has the variable $x_v$ in both graphs. Then
  $\Phi_\cI(s,h,a_1,a_2)$ is the number of sets $U\supseteq T$ with
  $|U|=s$, $\kappa(U)=h$, $k(G[U])=a_1$ and $k(G_D[U])=a_2$.
  For $U\supseteq T$, the graph $G_D[U]$ arises from $G[U]$ by adding the
  edges between the vertices of the pairs of~$D$. If the two vertices of
  every pair lie in one component of $G[U]$, these edges do not change the
  components. Otherwise, adding first an edge whose ends lie in different
  components lowers the number of components by one, and the further
  edges do not raise it. Hence $k(G_D[U])\le k(G[U])$, with equality
  if and only if $U$ connects $D$. So the number is
  the sum of $\Phi_\cI(s,h,a,a)$ over $s$ and $a\ge0$. Here $L=0$,
  $\lvert\mathcal F\rvert\le n$ and $G_1$, $G_2$ have $n$ vertices each,
  so $S\le4n$ in the first bound of
  \cref{lem:vertex-encoding}\ref{it:vertex-encoding-components}.

  For the second bound, let $D'$ be the edge set of a spanning forest of
  the graph with vertex set $V(G)$ whose edges are the pairs of $D$ with
  distinct vertices. Two vertices are joined by a path of pairs of $D$
  if and only if they are joined by a path of pairs of $D'$, and lying in one
  component of $G[U]$ is an equivalence relation on $U$, so a set
  $U\supseteq T$ connects $D$ if and only if it connects $D'$. With $D'$ in
  place of $D$ in the definition of $G_2$, but $T$ unchanged, the
  argument above holds as written, $\cC_\vee=\emptyset$, the sets of
  $\mathcal F$ have at most $n$ elements together, and $G_1$ and $G_2$ have together at most $2m+n-1$ edges, so the
  second bound of \cref{lem:vertex-encoding} is
  $2^{O(\tau(4n+n+2m+n))}=2^{O(\tau(n+m))}$.
\end{proof}

The smallest $h$ with a nonzero count is the optimum of the node-weighted
version of \textsc{Steiner Forest}. With a vertex for every edge, the
theorem also counts edge sets.

\begin{corollary}[edge-weighted Steiner forests]\label{cor:steiner-forest-edges}
  Let $G$ be a graph with $n$ vertices, $m$ edges and edge costs, and let
  $D$ be a set of pairs of vertices. For every integer $h$, the number of sets $A\subseteq E(G)$
  with $\kappa(A)=h$ such that the two vertices of every pair
  of $D$ lie in one component of $(V(G),A)$ can be computed in polynomial
  space and time $2^{O(\tau(n+m))}$.
\end{corollary}

\begin{proof}
  Apply the second bound of \cref{thm:steiner-forest} to the simple
  graph $G'$ with vertex set
  $V(G)\cup E(G)$ in which every edge $e$ of $G$ is adjacent to its ends,
  with cost $0$ at the vertices of $G$ and $\kappa_e$ at~$e$, and to the
  pairs of $D$ and the pairs $\{v,v\}$ for $v\in V(G)$. A set that
  connects these pairs is $V(G)\cup A$ for some $A\subseteq E(G)$, of cost
  $\sum_{e\in A}\kappa_e$, and the components of $G'[V(G)\cup A]$ are
  those of $(V(G),A)$, each with the edges of $A$ with an end in it. The graph
  $G'$ has
  $n+m$ vertices, $2m$ edges and costs at most $n^C\le(n+m)^C$.
\end{proof}

The smallest $h$ with a nonzero count in \cref{cor:steiner-forest-edges}
is the optimum of \textsc{Steiner Forest} with edge costs, and with
$D=\{\{u,t\}:t\in K\}$ for a terminal set $K$ and some $u\in K$ it is
the optimum of \textsc{Steiner Tree} with edge costs.

\paragraph{Few edge costs.}
An optimal Steiner tree with edge costs can be replaced by a minimum
spanning tree of the subgraph induced by its vertex
set~\cite[Lem.~2.3]{HajiaghayiMittal2026}. If the edge costs take $r$
values, the cost of this spanning tree is determined by the numbers of
components of $r$ subgraphs, which \cref{thm:components} with $t=r$
counts; $r$ need not be fixed.

\begin{corollary}[few edge costs]\label{cor:steiner-cost-values}
  Let $r\ge1$. Let $G$ be a simple graph with $n$ vertices and
  vertex costs, whose edge set is partitioned into sets
  $E_1,\dots,E_r$, let $K\subseteq V(G)$, and let $\mathcal F$ be a family
  of sets of vertices of~$G$. For $i\in[r]$ let $G_i=(V(G),E_1\cup\dots\cup
  E_i)$.
  \begin{enumerate}[label=(\roman*)]
    \item\label{it:steiner-cost-values-count} For all integers $s$, $h$
      and $a_1,\dots,a_r$, the number of sets $U\subseteq V(G)$ that
      contain $K$, intersect every set of $\mathcal F$ and have $|U|=s$,
      $\kappa(U)=h$ and $k(G_i[U])=a_i$ for every $i\in[r]$ can be
      computed in polynomial space and time
      $2^{O(\hat\tau(rn+\lvert\mathcal F\rvert))}$.
    \item\label{it:steiner-cost-values-cost} If $w_1<\dots<w_r$ are real
      numbers and every edge of $E_i$ has cost $w_i$, then the least
      total vertex and edge cost of a tree in $G$ that contains $K$ and
      intersects every set of $\mathcal F$ equals the least value of
      $h+\sum_{i=1}^rw_i(a_{i-1}-a_i)$, where $a_0=s$, over the tuples
      $(s,h,a_1,\dots,a_r)$ with $a_r=1$ whose number
      in~\ref{it:steiner-cost-values-count} is nonzero.
  \end{enumerate}
\end{corollary}

\begin{proof}
  If $E_i=\emptyset$, then $G_i=G_{i-1}$, where $G_0=(V(G),\emptyset)$ has
  $k(G_0[U])=|U|$, so the number is $0$ unless $a_i=a_{i-1}$ (with
  $a_0=s$), and then it is the number for the partition without $E_i$
  and the tuple without $a_i$; the term $w_i(a_{i-1}-a_i)$ of the cost is
  then $0$. So we may assume that every $E_i$ is nonempty, and hence $r\le
  n^2$. Take a variable $x_v$ for every vertex $v$. The number is
  $\Phi_\cI(s,h,a_1,\dots,a_r)$ in \cref{lem:vertex-encoding} for the
  instance with no constraints, $V=V(G)$, $\theta=1$, the costs $\kappa_v$,
  the family $\mathcal F\cup\{\{v\}:v\in K\}$, $t=r$ and the graphs
  $G_1,\dots,G_r$, where $v$ has the variable $x_v$ in every graph. Here
  $L=0$ and $S\le(r+2)n+\lvert\mathcal F\rvert\le3(rn+\lvert\mathcal
  F\rvert)$, and for~\ref{it:steiner-cost-values-count} the first bound of
  \cref{lem:vertex-encoding}\ref{it:vertex-encoding-components} is
  $2^{O(\hat\tau(S)+r\ell(S))}$. We show $r\ell(S)=O(\hat\tau(S))$; as
  $\hat\tau(S)\ge S/\sqrt{\ell(S)}$, it suffices that $r\ell(S)^{3/2}=O(S)$.
  If $\ell(S)^{3/2}\le n$, then $r\ell(S)^{3/2}\le rn\le S$. Otherwise
  $r\le n^2<\ell(S)^3$, so $r\ell(S)^{3/2}<\ell(S)^{9/2}=O(2^{\ell(S)})=O(S)$,
  as $2^{\ell(S)}<2(S+2)$.

  For~\ref{it:steiner-cost-values-cost}, let $U$ be a set with $a_r=k(G[U])=1$, and let $a_0=|U|$
  and $a_i=k(G_i[U])$. Abel summation gives
  $\sum_{i=1}^rw_i(a_{i-1}-a_i)=w_1(a_0-1)+\sum_{i=2}^r(w_i-w_{i-1})(a_{i-1}-1)$.
  A tree $T$ with vertex set $U$ has $a_0-1$ edges. For $i\in[r]$, its
  edges in $E_1\cup\dots\cup E_i$ form a forest in $G_i[U]$, so there are
  at most $a_0-a_i$ of them. Hence at least $a_{i-1}-1$ edges of $T$ lie
  outside $E_1\cup\dots\cup E_{i-1}$ for $i\ge2$. An edge of $E_j$ has
  cost $w_j=w_1+\sum_{i=2}^j(w_i-w_{i-1})$. So the edge cost of $T$ is
  $w_1(a_0-1)+\sum_{i=2}^r(w_i-w_{i-1})\lvert E(T)\setminus(E_1\cup\dots\cup E_{i-1})\rvert$,
  and, as $w_i>w_{i-1}$, it is at least $\sum_iw_i(a_{i-1}-a_i)$.
  Equality holds for the following tree. Choose a spanning forest of
  $G_1[U]$. For $i=2,\dots,r$ in turn, extend it by edges of $G_i[U]$ to a
  spanning forest of $G_i[U]$. Every edge of $G_{i-1}[U]$ joins two
  vertices of one component of the forest, so the added edges lie in
  $E_i$. Hence the tree has $a_{i-1}-a_i$ edges in $E_i$ for every~$i$. So
  the least cost of a tree with vertex set $U$ is
  $\kappa(U)+\sum_iw_i(a_{i-1}-a_i)$. A nonempty set $U$ is the vertex set
  of a tree if and only if $k(G[U])=1$, and the minimum is taken over at most
  $(n+1)^{r+1}(n^{C+1}+1)=2^{O(\hat\tau(S))}$ tuples, as $r\le n^2$ and $r\ell(S)=O(\hat\tau(S))$.
\end{proof}

With $r$ edge-cost values, \cref{cor:steiner-cost-values} thus gives the
optimum of \textsc{Steiner Tree} and of \textsc{Group Steiner Tree} with
edge and vertex costs, with the number of vertex sets of the optimal
trees, in time $2^{O(\hat\tau(rn+\lvert\mathcal F\rvert))}$, which is
$2^{o(n)}$ for $r=o(\sqrt{\log n}/(\log\log n)^2)$ and $\lvert\mathcal
F\rvert=O(n)$, and $2^{O(\hat\tau(n+\lvert\mathcal F\rvert))}$ for fixed~$r$.
\Cref{tab:connected-prior} compares it with Hajiaghayi and
Mittal~\cite{HajiaghayiMittal2026}. The
minimum spanning forest of an induced subgraph does not give
\textsc{Steiner Forest}: on the path $abcd$ with edge costs $1$, $5$ and
$1$ and the pairs $\{a,b\}$ and $\{c,d\}$, every set that connects the
pairs induces the whole path, of
cost $7$, whereas the edges $ab$ and $cd$ connect both pairs at cost~$2$.

\paragraph{Odd cycle transversals.}
The number of components also corrects a count of certificates.

\begin{corollary}[odd cycle transversals]\label{cor:oct}
  Let $G$ be a simple graph with $n$ vertices and vertex costs. For all
  integers $s$ and $h$, each of the following numbers can be computed in
  polynomial space and time $2^{O(\hat\tau(n))}$:
  \begin{itemize}
    \item the number of sets $U\subseteq V(G)$ with $|U|=s$ and
      $\kappa(U)=h$ for which $G-U$ is bipartite;
    \item the number of those sets $U$ that are independent in~$G$;
    \item the number of those sets $U$ that are nonempty and induce a
      connected subgraph of~$G$.
  \end{itemize}
\end{corollary}

\begin{proof}
  Take three variables $x_v$, $x^0_v$ and $x^1_v$ for every vertex $v$,
  with a constraint on them that has value $1$ if all three are set to~$0$ or if $x_v=1$
  and exactly one of $x^0_v$ and $x^1_v$ is set to~$1$, and value $0$
  otherwise. For every edge $uv$, add the
  clauses $\neg x^0_u\vee\neg x^0_v$ and $\neg x^1_u\vee\neg x^1_v$. Let
  $U$ be the set of vertices $v$ with $x_v=0$. For a set $U$, the
  assignments with nonzero product are the proper $2$-colourings of $G-U$,
  where $x^i_v=1$ says that $v$ has colour~$i$. There are $2^{k(G-U)}$ of
  them if $G-U$ is bipartite and none otherwise, each with product $1$.
  Apply \cref{lem:vertex-encoding} with $V=V(G)$, $\theta=0$, the costs
  $\kappa_v$, $\mathcal F=\emptyset$ and the graph $G$ with the variables
  $x_v$; its selected vertices induce $G-U$. Then $\Phi_\cI(s,h,a)$ is
  $2^a$ times the number of sets $U$ with $|U|=s$, $\kappa(U)=h$ and
  $k(G-U)=a$ for which $G-U$ is bipartite. So
  $\sum_a2^{-a}\Phi_\cI(s,h,a)$ is the first number. Here $\lvert X\rvert=3n$,
  $L=3n$ and $S=7n$, and the first bound of
  \cref{lem:vertex-encoding}\ref{it:vertex-encoding-components} applies.
  For the independent sets $U$, add the clause $x_u\vee x_v$ for every
  edge $uv$. For the sets $U$ that induce a connected subgraph, add for
  every vertex $v$ a variable $x'_v$ and a constraint on $x_v$ and $x'_v$
  with value $1$ if $x_v\ne x'_v$ and value $0$ otherwise. Then $x'_v=1$
  if and only if $v\in U$. Take $t=2$, with the graph $G$ with the
  variables $x'_v$ as~$G_2$. The number is
  $\sum_a2^{-a}\Phi_\cI(s,h,a,1)$. Here $\lvert X\rvert=4n$, $L=5n$ and
  $S=11n$.
\end{proof}

With a variable for every edge and
\cref{cor:components-csp} in place of \cref{thm:components}, the
proof counts the bipartite spanning subgraphs of $G$ by
their number of edges, in polynomial space and time
$2^{O(\tau(n+m))}$.

\paragraph{Connected separators and multiway cuts.}
Two copies of the graph, one with the variables of the selected vertices
and one with those of the others, count vertex separators by the number of
components that they induce. For two distinct
nonadjacent vertices $u$ and $w$ of a graph $G$, a \emph{connected $u$--$w$
vertex separator} is a nonempty set $U\subseteq V(G)\setminus\{u,w\}$ such
that $G[U]$ is connected and $u$ and $w$ lie in different components of
$G-U$. For connected graphs, Narayanaswamy and
Sadagopan~\cite{NarayanaswamySadagopan2015} call these sets connected
$(s,t)$-vertex separators.

\begin{corollary}[vertex separators and multiway cuts]\label{cor:connected-separators}
  Let $G$ be a simple graph with $n$ vertices and vertex costs. For all
  integers $s$, $h$, $a$ and $b$, each of the following numbers can be
  computed in polynomial space and time $2^{O(\hat\tau(n))}$:
  \begin{itemize}
    \item the number of sets $U\subseteq V(G)$ with $|U|=s$ and
      $\kappa(U)=h$ for which $G[U]$ has exactly $a$ components and $G-U$
      exactly $b$ components;
    \item for a set $T$ of $p\ge2$ pairwise nonadjacent vertices, the
      number of sets $U\subseteq V(G)\setminus T$ with $|U|=s$ and
      $\kappa(U)=h$ for which $G[U]$ has exactly $a$ components and the
      vertices of $T$ lie in $p$ different components of $G-U$.
  \end{itemize}
\end{corollary}

\begin{proof}
  Take two variables $x_v$ and $x'_v$ for every vertex $v$, with a
  constraint on them that has value $1$ if $x_v\ne x'_v$ and value $0$
  otherwise; for the second number, the
  constraints of the vertices $v\in T$ have value $0$ also if $x_v=1$
  and $x'_v=0$. At an assignment with nonzero product, let $U$ be the set
  of vertices $v$ with $x_v=1$, so that $x'_v=1$ if and only if $v\notin U$.
  Apply \cref{lem:vertex-encoding} with $V=V(G)$, $\theta=1$, the costs
  $\kappa_v$, $\mathcal F=\emptyset$, the graph $G$ with the variables $x_v$
  as $G_1$ and the graph $G$ with the variables $x'_v$ as $G_2$. The first
  number is $\Phi_\cI(s,h,a,b)$; the instance has $2n$ variables, no
  clauses and total width $2n$, so $S=6n$.
  For the second number, write $T=\{t_1,\dots,t_p\}$ and add as $G_3$ the
  graph obtained from $G$ by adding the edges $t_it_{i+1}$ for $i\in[p-1]$,
  with the variables $x'_v$; it is simple, since the vertices of $T$ are
  pairwise nonadjacent, and $S=7n$. The sets $U$ that occur are disjoint
  from $T$, and we claim that for every graph $J$ with $T\subseteq V(J)$,
  adding these $p-1$ edges to $J$ lowers the number of components by at
  most $p-1$, with equality if and only if the vertices of $T$ lie in $p$
  different components of~$J$. Add the edges in the order
  $t_1t_2,\dots,t_{p-1}t_p$. Before $t_it_{i+1}$ is added, the components
  are those of $J$ with the components of $t_1,\dots,t_i$ merged into one,
  so this edge lowers the number of components by one if the component of
  $t_{i+1}$ in $J$ contains none of $t_1,\dots,t_i$, and by zero
  otherwise. So the
  number is the sum of $\Phi_\cI(s,h,a,c,c-p+1)$ over $c\ge1$. In both
  cases the first bound of
  \cref{lem:vertex-encoding}\ref{it:vertex-encoding-components} applies.
\end{proof}

Summed over $b\ge2$, the first number counts the sets $U$ for which
$G[U]$ has $a$ components and $G-U$ is disconnected; for a connected
graph, these are the $a$-cuts of Ito, Kami\'nski, Paulusma and
Thilikos~\cite{ItoEtAl2011}, and for $a=1$ the \emph{connected vertex cuts}; the
first number itself counts their $(a,b)$-cuts. With
$T=\{u,w\}$ and $a=1$, the second number is that of the connected
$u$--$w$ vertex separators, for which the decision problem with a bound
on the size is NP-complete~\cite{NarayanaswamySadagopan2015}. We
know of no other exact algorithm for a connected vertex cut or a connected
$u$--$w$ vertex separator of least size that is faster than enumerating
the $2^n$ vertex sets on every graph with $n$ vertices. Summed over
$a\ge0$, the second number is that of the \emph{node multiway cuts} for
$T$, the sets $U\subseteq V(G)\setminus T$ such that no two vertices of
$T$ lie in one component of $G-U$.

A \emph{connected feedback vertex set} of a graph $G$ is a set
$U\subseteq V(G)$ for which $G[U]$ is connected and $G-U$ is a forest.
The first instance of the proof of \cref{cor:connected-separators}, with
a constraint on every edge, also counts these sets.

\begin{proposition}[connected feedback vertex sets]\label{rem:connected-fvs}
  Let $G$ be a simple graph with $n$ vertices, $m$ edges and vertex costs.
  For all integers $s$ and $h$, the number of connected feedback vertex
  sets $U$ of $G$ with $|U|=s$ and $\kappa(U)=h$ can be computed in
  polynomial space, in time $2^{O(\tau(n+m))}$ and in time
  $2^{O(\hat\tau(n)+m/\sqrt{\log(2+m)})}$.
\end{proposition}

\begin{proof}
  With a further constraint on every edge $uv$, of value $j_2\in[m+1]$ if
  neither $u$ nor $v$ lies in $U$ and $1$ otherwise, the first instance of
  the proof of \cref{cor:connected-separators}, with interpolation
  in~$j_2$, counts the sets $U$ also by
  the number $e(V(G)\setminus U)$ of edges of $G-U$. The graph $G-U$ is a
  forest if and only if it has $n-|U|-e(V(G)\setminus U)$ components, so this
  counts the connected feedback vertex sets by size and cost, in polynomial
  space, in time $2^{O(\tau(n+m))}$ by
  \cref{lem:vertex-encoding}\ref{it:vertex-encoding-components}, and in time
  $2^{O(\hat\tau(n)+m/\sqrt{\log(2+m)})}$ by
  \cref{lem:vertex-encoding}\ref{it:vertex-encoding-wide} with $S=4n$ and
  $L=2n+2m$ and \cref{lem:wide-exponents}.
\end{proof}

\subsection{Constraints on bounded sets of vertices}\label{sec:connected-clauses}

For a set
$R$ of vertices and a set $\mathcal A$ of subsets of $R$, a set $U$
\emph{respects} the pair $(R,\mathcal A)$ if $U\cap R\in\mathcal A$.

\begin{corollary}[connected sets with bounded conditions]\label{cor:connected-local}
  Let $d\ge2$ be fixed, let $G$ be a simple graph with $n$ vertices and
  vertex costs, and let $\mathcal R$ be a set of pairs $(R,\mathcal A)$ of
  a set $R$ of at most $d$ vertices of $G$ and a set $\mathcal A$ of
  subsets of~$R$. For all integers $s\ge1$ and $h$, the number of sets
  $U\subseteq V(G)$ with $|U|=s$ and $\kappa(U)=h$ for which $G[U]$ is
  connected and $U$ respects every pair of $\mathcal R$ can be computed
  in polynomial space and in time $2^{O(\psi_d(n))}$
  if $d\ge3$ and $2^{O(\hat\tau(n))}$ if $d=2$.
\end{corollary}

\begin{proof}
  As there are at most $(n+1)^d$ sets $R$ and $2^{2^d}$ sets $\mathcal A$
  for each, $\lvert\mathcal R\rvert\le(n+1)^d2^{2^d}$. Take a variable $x_v$
  for every vertex $v$, let $U$ be the set of vertices $v$ with $x_v=1$,
  and for every pair $(R,\mathcal A)\in\mathcal R$ add a constraint on the
  variables $x_v$ with $v\in R$, with value
  $\one[\{v\in R:x_v=1\}\in\mathcal A]$. These constraints form
  a set $\cC_d$ as in \cref{lem:vertex-encoding}\ref{it:vertex-encoding-clauses}, and their product is $1$
  if $U$ respects every pair and $0$ otherwise. So the number is
  $\Phi_\cI(s,h,1)$ in \cref{lem:vertex-encoding} with $V=V(G)$, $\theta=1$,
  the costs $\kappa_v$, $\mathcal F=\emptyset$ and the graph $G$. The
  instance has $n$ variables, no clauses, no constraints outside $\cC_d$
  and an encoding of length $n^{O(1)}$, so $S=2n$ and
  \cref{lem:vertex-encoding}\ref{it:vertex-encoding-clauses} applies.
\end{proof}

With the pairs $(F,\{A\subseteq F:A\ne\emptyset\})$, the sets $U$ intersect every
set $F$ of a family $\mathcal F$ of sets of at most $d$ vertices, as in
\cref{cor:connected-sets}\ref{it:connected-sets-n}, whose bound
$2^{O(\hat\tau(n+\lvert\mathcal F\rvert))}$ this improves for $d\ge3$ when
$\lvert\mathcal F\rvert$ is of larger order than
$n\,\ell(n)^{1/2-1/(2d)}/\lambda(n)^{1+1/d}$. So
\cref{cor:connected-local} counts the solutions of node-weighted
\textsc{Group Steiner Tree} in which each given set has at most $d$ vertices, and the
connected hitting sets of a hypergraph on $V(G)$ with edges of at most $d$
vertices, by size and cost; with the pairs $(F,\{A\subseteq F:A\ne F\})$ it
counts the connected sets that contain no edge of such a hypergraph. By
\cref{lem:vertex-encoding}\ref{it:vertex-encoding-clauses}, constraints
with values in $\bits$ on at most $d$ variables each, in any number, can be
added to every proof of this section
that uses \cref{lem:vertex-encoding}\ref{it:vertex-encoding-components},
and its bound $2^{O(\hat\tau(S))}$ then becomes $2^{O(\psi_d(S))}$ if
$d\ge3$ and stays if $d=2$.

\begin{corollary}[connected sets without small subgraphs]\label{cor:connected-H-free}
  Let $\mathcal H$ be a fixed finite set of simple graphs, each with at most $p$
  vertices, where $p\ge2$ is fixed, and let $G$ be a simple graph with $n$ vertices
  and vertex costs. For all integers $s\ge1$ and $h$, consider the sets
  $U\subseteq V(G)$ with $|U|=s$ and $\kappa(U)=h$ for which $G[U]$ is
  connected. The number of those for which $G[U]$ has no induced
  subgraph isomorphic to a graph of $\mathcal H$ can be computed in
  polynomial space and in time $2^{O(\psi_p(n))}$ if $p\ge3$ and
  $2^{O(\hat\tau(n))}$ if $p=2$. The same holds for the number of those
  for which $G[U]$ has no subgraph isomorphic to a graph of~$\mathcal H$.
\end{corollary}

\begin{proof}
  A subgraph of $G[U]$ isomorphic to a graph $H\in\mathcal H$ has a vertex set
  $R\subseteq U$ with $\lvert V(H)\rvert$ vertices and is a subgraph of
  $G[R]$, and it is induced if and only if $G[R]$ is isomorphic to~$H$. So
  $G[U]$ has an induced subgraph, respectively a subgraph, isomorphic to a
  graph of $\mathcal H$ if and only if $U$ contains a set $R$ of vertices such
  that $G[R]$ is isomorphic to, respectively has a spanning subgraph
  isomorphic to, a graph of $\mathcal H$ with $\lvert R\rvert$ vertices.
  Let $\mathcal R$ consist of the pairs $(R,\{A\subseteq R:A\ne R\})$ for
  these sets $R$; a set $U$ respects them if and only if it contains none of
  them. Testing all sets $R$ of at most $p$ vertices against the graphs of
  $\mathcal H$ by trying all bijections takes time $O(n^pp!\,p^2)$, and
  \cref{cor:connected-local} with $k=p$ gives the numbers.
\end{proof}

For instance, $\mathcal H=\{K_{1,3}\}$ gives the connected induced claw-free
subgraphs, $\mathcal H=\{P_4\}$ the connected induced cographs, where $P_4$ is
the path with four vertices, and $\mathcal H=\{C_3,\dots,C_{g-1}\}$ with the
second number the connected induced subgraphs of girth at least $g$, for a
fixed~$g\ge4$.

\paragraph{Degree conditions on dense graphs.}
Threshold bits of Chen, Jiang and Zhu~\cite[Lem.~7.1]{ChenJiangZhu2026}
record the number of neighbours of a vertex in $U$ up to a fixed cutoff
$D$ with disjunctions on at most $D+1$ variables, of which a dense graph has
many. For a set $U$ of vertices of a simple graph $G$ and a vertex $v$, let
$d^D_U(v)=\min\{\lvert N_G(v)\cap U\rvert,D\}$.

\begin{corollary}[connected $(\sigma,\rho)$-sets on dense graphs]\label{cor:sigma-rho-dense}
  Let $D\ge1$ be fixed, let $G$ be a simple graph with $n$ vertices and
  vertex costs, and for every vertex $v$ let
  $\sigma_v,\rho_v\subseteq\{0,\dots,D\}$. For all integers $s\ge1$, $h$
  and $i$, the number of sets $U\subseteq V(G)$ with $|U|=s$,
  $\kappa(U)=h$ and $\sum_{v\in U}d^D_U(v)=i$ such that $G[U]$ is connected,
  $d^D_U(v)\in\sigma_v$ for every $v\in U$ and $d^D_U(v)\in\rho_v$ for every
  $v\notin U$ can be computed in polynomial space and in
  time $2^{O(\psi_{D+1}(n))}$ if $D\ge2$, and in time $2^{O(\hat\tau(n))}$ if $D=1$.
\end{corollary}

The value $D$ in $\sigma_v$ or $\rho_v$ means at least $D$ neighbours
in~$U$. If $D\notin\sigma_v$ for every vertex $v$, then
$d^D_U(v)=\lvert N_G(v)\cap U\rvert$ for $v\in U$ and $i=2e(U)$.

\begin{proof}
  Let $j_2\in[Dn+1]$. Take a variable $x_v$ for every vertex $v$, let $U$
  be the set of vertices $v$ with $x_v=1$, and take Boolean \emph{threshold
  bits} $z_{v,1},\dots,z_{v,D}$ for every vertex~$v$. For every vertex
  $v$, every $j\in[D]$ and every set $A\subseteq N_G(v)$ with $|A|=j$, add
  the constraint on $z_{v,j}$ and the variables $x_w$ with $w\in A$ that is
  the indicator of the disjunction
  $z_{v,j}\vee\bigvee_{w\in A}\neg x_w$~\cite[(27)]{ChenJiangZhu2026}. For
  $a\in\{0,\dots,D\}$ let $\gamma^1_v(a)=\one[a\in\sigma_v]j_2^a$ and
  $\gamma^0_v(a)=\one[a\in\rho_v]$, and let $\gamma^0_v(D+1)=\gamma^1_v(D+1)=0$.
  For every vertex $v$, add a constraint $g_v$ on $x_v$ and
  $z_{v,1},\dots,z_{v,D}$ whose value is $\gamma^b_v(a)-\gamma^b_v(a+1)$ if
  $x_v=b$, $z_{v,j}=1$ for $j\le a$ and $z_{v,j}=0$ for $j>a$, for some
  $a\in\{0,\dots,D\}$, and $0$ otherwise.

  Fix the values of the variables $x_v$, and let $v$ be a vertex and
  $a=d^D_U(v)$. For $j\le a$, some set $A\subseteq N_G(v)\cap U$ has $j$
  vertices, and its disjunction forces $z_{v,j}=1$. For $j>a$, we have
  $a<D$, so $\lvert N_G(v)\cap U\rvert=a<j$, every set $A$ with $j$ vertices
  contains a vertex outside $U$, and the disjunctions of $z_{v,j}$ are true.
  So the disjunctions of $v$ allow exactly the bits with $z_{v,j}=1$ for
  $j\le a$ and $z_{v,j}\in\bits$ for $j>a$, and the sum of $g_v$ over these
  bits telescopes:
  \[
    \sum_{a'=a}^{D}\bigl(\gamma^b_v(a')-\gamma^b_v(a'+1)\bigr)=\gamma^b_v(a)
  \]
  for $b=\one[v\in U]$. The bits of $v$ lie only in the constraints
  of~$v$, so the sum over all bits of the product of all these constraints
  is $\prod_v\gamma^{\one[v\in U]}_v(d^D_U(v))$, which is
  $j_2^{\sum_{v\in U}d^D_U(v)}$ if $U$ satisfies the conditions on $d^D_U$ and
  $0$ otherwise.

  So the number is the coefficient of $j_2^i$ in $\Phi_\cI(s,h,1)$, a
  polynomial in $j_2$ of degree at most $Dn$, in \cref{lem:vertex-encoding}
  with $V=V(G)$, $\theta=1$, the costs $\kappa_v$, $\mathcal F=\emptyset$
  and the graph $G$, and interpolation gives it. The disjunctions are at
  most $Dn^{D+1}$ in number, each on at most $D+1$ variables, with values
  in $\bits$; the constraints $g_v$ have $D+1$ variables each and total
  width $(D+1)n$; the instance has $(D+1)n$ variables and an encoding of
  length $n^{O(1)}$, so $S=(2D+3)n$. For $D\ge2$,
  \cref{lem:vertex-encoding}\ref{it:vertex-encoding-clauses} with $d=D+1$,
  the disjunctions as $\cC_d$ and $B=D+1$ gives the bound. For $D=1$,
  every disjunction $z_{v,1}\vee\neg x_w$ is a clause, and the first bound
  of \cref{lem:vertex-encoding}\ref{it:vertex-encoding-components}
  applies.
\end{proof}

Several counts of \cref{cor:sigma-rho} follow in a time independent
of~$m$. Let $\rho_v=\{0,\dots,D\}$ unless said otherwise. Then
\begin{itemize}
  \item $D=3$ and $\sigma_v=\{2\}$ give the induced cycles by length;
  \item $D=3$, $\sigma_v=\{1,2\}$ and $i=2(s-1)$ give the induced paths
    with at least two vertices;
  \item $D=r+1$ and $\sigma_v=\{r\}$ give the connected induced
    $r$-regular subgraphs;
  \item $D=2$ and $\rho_v=\{1\}$ give the connected perfect dominating
    sets; and
  \item $D=r$ and $\rho_v=\{r\}$ give the connected $r$-dominating sets.
\end{itemize}
Each takes time $2^{O(\psi_{D+1}(n))}$, or $2^{O(\hat\tau(n))}$ if $D=1$.
For $D\ge2$ and $m=O(n)$, both exponents of \cref{cor:sigma-rho} for
these conditions are of smaller order than $\psi_{D+1}(n)$. Both are of
larger order if and only if $m/(\psi_{D+1}(n)\sqrt{\ell(n)})$ tends to
infinity. As after
\cref{cor:sigma-rho}, the conditions can be replaced by rational weights
$\gamma^1_v$ and $\gamma^0_v$ of polynomial bit length.

\section{Orders and partitions}\label{sec:orders}

\paragraph{Polynomial values.}
Costs are recorded in the exponents of an indeterminate~$z$.

\begin{lemma}[polynomial values]\label{lem:polynomial-values}
  Let $B\ge1$ and $C\ge1$ be fixed. Let $\cI$ be an instance of Ring CSP
  over $\Q[z]$ as in \cref{thm:tandon}, except that the values of its $r$
  further constraints are polynomials in $z$ of degree at most $n_0^C$.
  If $\cI$ has a binary encoding of length $n_0^{O(1)}$, then
  $Z(\cI)\in\Q[z]$ can be computed in polynomial space, in time
  $2^{O(\hat\tau(n_0+r))}$ and in time $2^{O(\tau(n_0+m_0+r))}$.
\end{lemma}

\begin{proof}
  The polynomial $Z(\cI)$ has degree at most $d=rn_0^C$, and $r$ is at
  most the length of the encoding, so $d=n_0^{O(1)}$. For
  $t\in\{0,\dots,d\}$, let $\cI_t$ be the instance over $\Q$ obtained by
  substituting $t$ for $z$ in every constraint value. Its constraints are
  order-invariant, its values have binary encodings of length
  $n_0^{O(1)}$, and $Z(\cI_t)$ is the value of $Z(\cI)$ at $z=t$. By
  \cref{thm:tandon}, these $d+1$ values are computed within the stated
  bounds, and $Z(\cI)$ is obtained from them by Lagrange interpolation in
  polynomial space and time.
\end{proof}

\paragraph{Linear orders and ordered partitions.}
For a set $V$ of $n$ elements, the surjections from $V$ to
$\{0,\dots,n-1\}$ are the bijections, which we identify with the linear
orders of~$V$. For $j\le n$, the surjections to $\{0,\dots,j-1\}$ are
the ordered partitions of $V$ into $j$ nonempty blocks (weak orders with
$j$ levels), block $i$ being the set of elements with value~$i$.
The following device is adapted from Tandon~\cite{Tandon2026}, who uses
it to count linear extensions.

\begin{lemma}[adapted from Tandon~\cite{Tandon2026}]\label{lem:surjections}
  Let $V$ be a set of $n\ge1$ variables, and let $\cC$ be a set of
  constraints with scopes in $V$ whose constraint functions are defined
  on all assignments of integers, take values in a commutative ring
  $\Ring$ and are order-invariant. For an integer $q\ge0$, let
  $\cI^{(q)}$ be the instance with variables $V$, each with domain
  $\{0,\dots,q-1\}$, and constraints~$\cC$. For $j\in\{0,\dots,n\}$, let
  $Z_j$ be the sum, over the surjections $a$ from $V$ to $\{0,\dots,j-1\}$, of
  $\prod_{c\in\cC}f_c(a|_{S_c})$. Then
  \[
    Z(\cI^{(q)})=\sum_{j=0}^{n}\binom qj Z_j
    \quad\text{and}\quad
    Z_j=\sum_{i=0}^{j}(-1)^{j-i}\binom ji Z(\cI^{(i)}).
  \]
\end{lemma}

\begin{proof}
  Let $a\colon V\to\{0,\dots,q-1\}$ have the set $J$ of values, with
  $|J|=j$, and let $\pi\colon J\to\{0,\dots,j-1\}$ be the increasing
  bijection. The map $\pi\circ a$ is a surjection to $\{0,\dots,j-1\}$ and has the
  same order type as $a$ on every set of variables, so every constraint has
  the same value at both. Conversely, a set $J\subseteq\{0,\dots,q-1\}$ with
  $|J|=j$ and a surjection $b$ from $V$ to $\{0,\dots,j-1\}$ give the map
  $\pi^{-1}\circ b$ with the set $J$ of values. Grouping the maps by their
  sets of values gives the first identity, as no map has more than $n$
  values. The second follows, since
  $\sum_{i=0}^{j}(-1)^{j-i}\binom ji\binom ij'=\binom j{j'}(1-1)^{j-j'}$,
  which is $1$ for $j'=j$ and $0$ for $j'<j$.
\end{proof}

\begin{theorem}[orders and ordered partitions]\label{thm:order-csp}
  Let $B\ge1$ and $C\ge1$ be fixed. Let $V$ be a set of $n$ variables,
  let $\mathcal H$ be a set of comparisons between variables of $V$, and
  let $\cC$ be a set of $r$ order-invariant constraints, each on at most
  $B$ variables of $V$, whose constraint functions are defined on all
  assignments of integers and take values in $\Q[z]$ of degree at most
  $n^C$. If $\mathcal H$ and $\cC$ have a binary encoding of length
  $n^{O(1)}$, then the following holds for every $j\in[n]$. Consider the
  surjections $a$ from $V$ to $\{0,\dots,j-1\}$ that satisfy the
  comparisons of~$\mathcal H$. The sum of $\prod_{c\in\cC}f_c(a|_{S_c})$
  over these surjections can be computed in polynomial space,
  in time $2^{O(\hat\tau(n+r))}$ and in time
  $2^{O(\tau(n+\lvert\mathcal H\rvert+r))}$.
\end{theorem}

\begin{proof}
  The comparisons are order-invariant. For $i\in[j]$, the instance with
  variables $V$, each with domain $\{0,\dots,i-1\}\subseteq\{0,\dots,n^C\}$,
  the comparisons of $\mathcal H$ and the constraints of $\cC$ satisfies
  the hypotheses of \cref{lem:polynomial-values} with $n_0=n$ and
  $m_0=\lvert\mathcal H\rvert$, so its partition function is computed
  within the stated bounds; for $i=0$ the partition function is~$0$. By
  \cref{lem:surjections}, applied to the comparisons and the constraints
  together, the sum of the statement is a combination of these $j+1$
  partition functions with integer coefficients.
\end{proof}

The weighted grid theorem of Tandon~\cite{Tandon2026} already allows any
comparisons together with weights that depend on the outcomes of tests of
pairs, and \cref{thm:order-csp} is a consequence of it. With all values $1$ and
$j=n$, the sum is the number of linear extensions of the partial
order that $\mathcal H$ generates, and computing it within these bounds is the main theorem of
Tandon. If every constraint $c$ has the values $z^{\kappa_c(a)}$ for
integers $\kappa_c(a)\in\{0,\dots,n^C\}$, the lowest power of $z$ with a
nonzero coefficient is the least total cost $\sum_c\kappa_c(a)$ of a
linear order that satisfies $\mathcal H$, and its coefficient is the
number of these orders: a weighted, counting version of
\textsc{Permutation CSP} of arity~$B$ (\cref{tab:orders-prior}). The
exponent $\hat\tau(n+r)$ is $o(n)$ if and only if $r=o(n\sqrt{\log n}/(\log\log n)^2)$.

\paragraph{Feedback sets.}
In a directed graph, an arc from $u$ to $v$ goes backwards in a linear
order of the vertices if $v$ does not come after $u$
(\cref{def:cost-counts}\ref{it:cost-counts-orders}); a loop always goes
backwards. A set of arcs intersects every directed cycle if and only if the
other arcs all go forwards in some linear order, so the least cost of a
feedback arc set is the least cost of the backward arcs of a linear order.

\begin{corollary}[feedback arc sets]\label{cor:fas}
  Let $H$ be a directed graph with $n$ vertices, $m$ arcs, no parallel
  arcs and arc costs, and let $P$ be a set of pairs of vertices. For every integer $h$, the number of linear orders of $V(H)$
  in which $u$ comes before $u'$ for every pair $(u,u')\in P$ and the
  backward arcs have total cost $h$ can be computed in polynomial space,
  in time $2^{O(\hat\tau(n+m))}$ and in time $2^{O(\tau(n+m+\lvert P\rvert))}$.
\end{corollary}

\begin{proof}
  Apply \cref{thm:order-csp} with $V=V(H)$, $j=n$, the comparisons
  $a(u)<a(u')$ for $(u,u')\in P$, and for every arc $e$ from $u$
  to $v$ the constraint on $a(u)$ and $a(v)$ with value $z^{\kappa_e}$ if
  $a(u)\ge a(v)$ and $1$ otherwise. Then $r=m\le n^2$,
  $\lvert\mathcal H\rvert=\lvert P\rvert$, and the coefficient of $z^h$
  is the count.
\end{proof}

For $P=\emptyset$, these numbers are the order counts of $H$
(\cref{def:cost-counts}\ref{it:cost-counts-orders}). The least $h$ with a
nonzero count, for $P=\emptyset$, is the optimum of
\textsc{Feedback Arc Set} with arc costs, and $\sum_e\kappa_e-h$ is the
optimum of \textsc{Maximum Acyclic Subgraph}; parallel arcs of a multigraph
with $n^{O(1)}$ arcs are merged first, adding their costs. A constraint
on every given triple gives \textsc{Betweenness} and
\textsc{Cyclic Ordering} in time $2^{O(\tau(n+r))}$ for $r$ triples.
\Cref{cor:fas} counts linear orders; \cref{thm:arc-sets} counts
feedback arc sets by size and cost. By
\cref{rem:implied-comparisons}, $\lvert P\rvert$ in the second bound of
\cref{cor:fas} can be replaced by the number of arcs of the transitive
reduction of $(V(H),P)$ if $(V(H),P)$ is acyclic, and the count is $0$
otherwise.

\paragraph{Successive vertex orderings.}
A linear order of the vertices of a graph is a \emph{successive vertex
ordering} if every vertex other than the first has a neighbour that comes
before it, or equivalently, if every initial segment induces a connected
subgraph~\cite{FangEtAl2023}. A vertex is \emph{bad} in a linear order if
it is not the first and comes before all its neighbours, so the successive
vertex orderings are the linear orders without bad
vertices~\cite{AgrawalErturkLouis2026}. For distinct vertices $s$ and $t$,
an \emph{st-numbering} is a linear order of the vertices with first vertex
$s$ and last vertex $t$ in which every other vertex has a neighbour before
it and a neighbour after it.

\begin{corollary}[successive vertex orderings]\label{cor:successive-orderings}
  Let $G$ be a simple graph with $n$ vertices.
  \begin{enumerate}[label=(\roman*)]
    \item\label{it:successive-bad} For every integer $k$, the number of
      linear orders of $V(G)$ with exactly $k$ bad vertices, and the
      number of those with a given first vertex, can be computed in
      polynomial space and time $2^{O(\hat\tau(n))}$.
    \item\label{it:successive-st} For distinct vertices $s$ and $t$, the
      number of st-numberings of $G$ can be computed in polynomial space
      and time $2^{O(\hat\tau(n))}$.
  \end{enumerate}
\end{corollary}

\begin{proof}
  For~\ref{it:successive-bad}, take two variables $a_v$ and $c_v$ for
  every vertex $v$ and a variable $\bot$, and let $W$ be the set of these
  $2n+1$ variables. Let $\mathcal H$ consist of the comparisons $\bot<a_v$
  for every vertex $v$ and $c_v<a_u$ for every vertex $v$ and every
  $u\in N_G(v)$. For every vertex $v$, let $g_v$ be the constraint on
  $c_v$, $a_v$ and $\bot$ with value $1$ if $c_v=\bot$, value $z-1$ if
  $c_v=a_v\ne\bot$, and value $0$ otherwise. The constraint $g_v$ depends
  only on which of its variables are equal, so it is order-invariant. By
  \cref{thm:order-csp} with $j=n+1$ and $r=n$, the sum of
  $\prod_vg_v(a)$ over the surjections $a$ from $W$ to $\{0,\dots,n\}$
  that satisfy $\mathcal H$ is computed in polynomial space and time
  $2^{O(\hat\tau(3n+1))}=2^{O(\hat\tau(n))}$.

  If no $g_v$ has value $0$ at such a surjection $a$, then
  $a(c_v)\in\{a(\bot),a(a_v)\}$ for every vertex $v$, so $\bot$ and the
  variables $a_v$ take the $n+1$ values, each once; by the comparisons
  $\bot<a_v$, $a(\bot)=0$ and $\pi\colon v\mapsto a(a_v)$ is a bijection
  from $V(G)$ to $[n]$, that is, a linear order. Conversely, for a linear
  order $\pi$, put $a(\bot)=0$ and $a(a_v)=\pi(v)$; every choice of
  $a(c_v)\in\{0,\pi(v)\}$ for all $v$ gives a surjection. The value $0$
  of $c_v$ satisfies the comparisons of $c_v$ and gives $g_v=1$; the value
  $\pi(v)$ satisfies them if and only if $v$ comes before all its neighbours,
  and gives $g_v=z-1$; every other value gives $g_v=0$. As $c_v$ lies
  only in $g_v$ and in its own comparisons, $\pi$ contributes
  $z^{p(\pi)}$, where $p(\pi)$ is the number of vertices that come before
  all their neighbours: the first vertex and the bad vertices. Hence the
  coefficient of $z^{k+1}$ is the number of linear orders with exactly $k$
  bad vertices. For a given first vertex
  $f$, add to $\mathcal H$ the comparisons $a_f<a_w$ for all vertices
  $w\ne f$, which keep exactly the linear orders with first vertex~$f$.

  For~\ref{it:successive-st}, take a variable $a_v$ for every vertex
  $v$, two variables $c_v$ and $d_v$ for every vertex $v\notin\{s,t\}$,
  and two variables $\bot$ and $\top$, in all $3n-2$ variables. The
  comparisons are $\bot<a_v<\top$ for every vertex $v$, $a_s<a_w$ for
  $w\ne s$, $a_w<a_t$ for $w\ne t$, and $c_v<a_u$ and $a_u<d_v$ for every
  vertex $v\notin\{s,t\}$ and every $u\in N_G(v)$. For every vertex
  $v\notin\{s,t\}$, a constraint on $c_v$, $a_v$ and $\bot$ has value $1$
  if $c_v=\bot$, value $-1$ if $c_v=a_v\ne\bot$ and value $0$ otherwise,
  and a constraint on $d_v$, $a_v$ and $\top$ has value $1$ if
  $d_v=\top$, value $-1$ if $d_v=a_v\ne\top$ and value $0$ otherwise.
  Apply \cref{thm:order-csp} with $j=n+2$ and $r=2n-4$. As above, the
  surjections to $\{0,\dots,n+1\}$ with a nonzero product have
  $a(\bot)=0$ and $a(\top)=n+1$, and they give the linear orders $\pi$
  with first vertex $s$ and last vertex $t$. Such an order contributes
  the product, over the vertices $v\notin\{s,t\}$, of $1-\one[v\text{ has
  no neighbour before it}]$ and $1-\one[v\text{ has no neighbour after
  it}]$, which is $1$ if $\pi$ is an st-numbering and $0$ otherwise.
\end{proof}

For $k=0$, \cref{cor:successive-orderings}~\ref{it:successive-bad} gives
the number of successive vertex orderings, in a time bound that does not
depend on the number of edges: the variable $c_v$ replaces a constraint on
$d_G(v)+1$ variables by comparisons, which do not enter the bound of
\cref{thm:order-csp}. A \emph{shelling} of a graph, a linear order of its
edges in which every edge other than the first shares an end with an
earlier edge, is a successive vertex ordering of the line
graph~\cite{FangEtAl2023}, so the shellings of a graph with $m$ edges are
counted in time $2^{O(\hat\tau(m))}$. Counting successive vertex
orderings (already for bipartite graphs), st-numberings and shellings is
\#P-complete~\cite{ArenasSchildSubercaseaux2026}.

\paragraph{Cuts and clusterings.}
If the constraints only test labels for equality, a partition may have
any number of labelled blocks.

\begin{corollary}[cuts and clusterings]\label{cor:partitions}
  Let $C\ge1$ be fixed, and let $G$ be a simple graph with $n$ vertices
  and $m$ edges, in which every edge $e$ has costs
  $\kappa^{\ne}_e,\kappa^{=}_e\in\{0,\dots,n^C\}$. For a partition of
  $V(G)$, let its cost be the sum of $\kappa^{\ne}_e$ over the edges $e$
  whose ends lie in different blocks and of $\kappa^{=}_e$ over the other
  edges.
  \begin{enumerate}[label=(\roman*)]
    \item\label{it:partitions-count} For every $j\in[n]$ and every
      integer $h$, the number of partitions of $V(G)$ into $j$ nonempty
      blocks of cost $h$ can be computed in polynomial space and time
      $2^{O(\tau(n+m))}$.
    \item\label{it:partitions-terminals} For a set
      $\{u_1,\dots,u_p\}\subseteq V(G)$ of terminals, the least cost of a
      partition of $V(G)$ in which no two terminals lie in the same block
      can be computed in polynomial space and time
      $2^{O(\tau(n+m))}$.
    \item\label{it:partitions-pairs} For a set $D$ of $p$ pairs of
      vertices, the least cost of a partition of $V(G)$ in which the two
      vertices of every pair lie in different blocks can be computed in
      polynomial space and time $2^{O(\tau(n+m+p))}$.
    \item\label{it:partitions-connected} For a set $D$ of $p\ge0$ pairs of
      vertices, every $j\in[n]$ and every integer $h$, the number of
      partitions of $V(G)$ into $j$ nonempty blocks of cost $h$ that each
      induce a connected subgraph of $G$ and in which the two vertices of
      every pair of $D$ lie in different blocks can be computed in
      polynomial space and time $2^{O(\tau(n+m+p))}$.
  \end{enumerate}
\end{corollary}

\begin{proof}
  For every vertex $v$ take a label $a_v$, and for every edge $uv$ the
  constraint on $a_u$ and $a_v$ with value $z^{\kappa^{\ne}_{uv}}$ if
  $a_u\ne a_v$ and value $z^{\kappa^{=}_{uv}}$ if $a_u=a_v$. This constraint
  is order-invariant. For~\ref{it:partitions-count}, apply
  \cref{thm:order-csp} with $V=\{a_v:v\in V(G)\}$, $\mathcal H=\emptyset$
  and $r=m$: a partition into $j$ nonempty blocks arises from $j!$ surjections
  to $\{0,\dots,j-1\}$, one for each order of its blocks, so the
  coefficient of $z^h$ is $j!$ times the number of the statement. For the
  other parts, give every label the domain $\{0,\dots,n-1\}$. A labelling
  defines the partition whose blocks are the sets of vertices with the
  same label, its cost is the cost of this partition, and every partition
  arises from some labelling. For \ref{it:partitions-terminals}, add the
  comparisons $a_{u_i}<a_{u_{i+1}}$ for $i\in[p-1]$, which hold for some
  labelling of a partition if and only if the partition separates the
  terminals, and apply \cref{lem:polynomial-values} with $n_0=n$,
  $m_0=p-1$ and $r=m$. For \ref{it:partitions-pairs}, add, for every pair
  $\{u,u'\}\in D$, the \emph{pair constraint} on $a_u$ and $a_{u'}$ with
  value $1$ if $a_u\ne a_{u'}$ and value $0$ otherwise, and apply
  \cref{lem:polynomial-values} with $n_0=n$, $m_0=0$ and $r=m+p$. In both cases the
  coefficients are nonnegative, and the least power of $z$ with a nonzero
  coefficient is the least cost.

  For~\ref{it:partitions-connected}, let $G_a$ be the graph on $V(G)$
  whose edges are the edges $uv$ of $G$ with $a_u=a_v$. The number
  $k(G_a)$ of components of $G_a$ is the sum of the numbers of components
  of the subgraphs induced by the blocks of the partition of~$a$. So it is
  at least the number of blocks, with equality if and only if every block
  induces a connected subgraph. Let $s\in[n+1]$, and let $f(a)$ be $s^{k(G_a)}$
  times the product of the edge constraints and of the pair constraints
  of the pairs of $D$ at~$a$. For
  $q\in\{0,\dots,n\}$, the sum of $f(a)$ over the maps
  $a\colon V(G)\to\{0,\dots,q-1\}$ is the partition function of the
  following instance. Its variables are the labels, each with domain
  $\{0,\dots,q-1\}$, and a colour $\sigma_v$ with domain $\{1,\dots,s\}$
  for every vertex~$v$. Its constraints are the pair constraints and, for
  every edge $uv$, a constraint on $a_u$, $a_v$, $\sigma_u$ and
  $\sigma_v$. This constraint has value $0$ if $a_u=a_v$ and
  $\sigma_u\ne\sigma_v$, and the value of the edge constraint
  otherwise.
  Indeed, the colourings with nonzero product are those that are constant
  on every component of~$G_a$. These
  constraints are order-invariant, so \cref{lem:polynomial-values} with
  $n_0=2n$, $m_0=0$ and $r=m+p$ computes this partition function. As
  $f(a)$ depends only on which labels are equal, $f$ is an order-invariant
  constraint on all labels. So \cref{lem:surjections}, applied to $f$
  alone, gives the sum of $f(a)$ over the surjections $a$ to
  $\{0,\dots,j-1\}$. The coefficient of $z^h$ in this sum is a polynomial
  in $s$ of degree at most~$n$. Its coefficient of $s^j$ is $j!$ times
  the number of the statement, and we interpolate in~$s$.
\end{proof}

With $\kappa^{=}_e=0$ for every edge $e$, the cost of a partition is its
cut cost with $\kappa_e=\kappa^{\ne}_e$, so
part~\ref{it:partitions-count} computes the partition counts of $G$
(\cref{def:cost-counts}\ref{it:cost-counts-partitions}). It also gives the optimum
of \textsc{Minimum $k$-Cut}, for $k=j$ part of the input, with the number
of optimal partitions, and the largest cost with a nonzero count gives
\textsc{Max $k$-Cut} with exactly $k$ nonempty blocks.
Part~\ref{it:partitions-terminals} gives \textsc{Multiway Cut} with edge
costs and any number of terminals: the edges between the blocks of a
partition that separates the terminals separate them, and the components
left by a separating set of edges form such a partition of no larger
cost. Part~\ref{it:partitions-pairs} gives \textsc{Multicut} in the
same way. With $\kappa^{\ne}_e$ the cost of separating a pair $e$
labelled $+$, $\kappa^{=}_e$ the cost of joining a pair labelled $-$, and
other costs $0$, the least cost over all $j$ is the optimum
of \textsc{Correlation Clustering} with $m$ labelled pairs. The flats of
the cycle matroid of $G$ are the sets of edges inside the blocks of the
partitions into connected blocks, a partition into $j$ blocks giving a
flat of rank $n-j$, so part~\ref{it:partitions-connected} counts the
flats by rank and, with $\kappa^{\ne}_e=1$ and $\kappa^=_e=0$, by the
number of edges outside.

\paragraph{Multicuts and multiway cuts.}
A \emph{multicut} of a set $D$ of pairs of vertices of a graph $G$ is a
set $F\subseteq E(G)$ such that the two vertices of every pair of $D$ lie
in different components of $(V(G),E(G)\setminus F)$. A Boolean variable
for every edge, with the colours of the proof of
\cref{cor:partitions}~\ref{it:partitions-connected}, counts all
multicuts, for any costs, by size, cost and number of components.

\begin{corollary}[multicuts and multiway cuts]\label{cor:all-multicuts}
  Let $G$ be a graph with $n$ vertices, $m$ edges and edge costs, possibly
  with loops and parallel edges, let $D$ be a set of $p\ge0$ pairs of
  vertices, and let $T\subseteq V(G)$ be a set of $p'\ge0$ vertices. For
  all integers $s$, $h$ and $c$, the number of sets $F\subseteq E(G)$ with
  $|F|=s$ and $\kappa(F)=h$ such that $(V(G),E(G)\setminus F)$ has $c$
  components, the two vertices of every pair of $D$ lie in different
  components and the vertices of $T$ lie in $p'$ different components can
  be computed in polynomial space and time $2^{O(\tau(n+m+p))}$.
\end{corollary}

\begin{proof}
  Write $T=\{t_1,\dots,t_{p'}\}$. For $F\subseteq E(G)$ let
  $A=E(G)\setminus F$, let $k(A)$ be the number of components of
  $(V(G),A)$, and call $F$ \emph{separating} if it has the two properties
  of the statement for $D$ and~$T$. For integers $q,y\ge1$ and $w$, let
  $\cI_{q,y,w}$ be the instance over $\Q[z]$ with a label $a_v$ with
  domain $\{0,\dots,q-1\}$ and a colour $\sigma_v$ with domain
  $\{1,\dots,y\}$ for every vertex $v$, a Boolean variable $x_e$ for every
  edge $e$, a variable $\bot$ with domain $\{0\}$, and the following
  constraints. For every edge $e$ with ends $u$ and $v$ ($u=v$ for a
  loop), the constraint on $a_u$, $a_v$, $\sigma_u$, $\sigma_v$, $x_e$
  and $\bot$ has value $wz^{\kappa_e}$ if $x_e=0$, and, if $x_e=1$, value
  $1$ if $a_u=a_v$ and $\sigma_u=\sigma_v$ and value $0$ otherwise. For
  every pair $\{u,u'\}$ of $D$, the pair constraint on $a_u$ and $a_{u'}$
  has value $1$ if $a_u\ne a_{u'}$ and value $0$ otherwise. Finally, take
  the comparisons $a_{t_i}<a_{t_{i+1}}$ for $i\in[p'-1]$. All these
  constraints are order-invariant, as $x_e=1$ if and only if $\bot<x_e$, and
  each has at most six variables.

  Fix the values of the variables $x_e$, and let $F$ be the set of edges
  $e$ with $x_e=0$. The constraints of the edges of $A$ are nonzero
  if and only if the labels and the colours are constant on every component
  of $(V(G),A)$. For a vertex $v$ let $K_v$ be its component, and let
  $N_A(q)$ be the number of maps $b$ from the set of components of
  $(V(G),A)$ to $\{0,\dots,q-1\}$ with $b(K_u)\ne b(K_{u'})$ for every
  pair $\{u,u'\}$ of $D$ and $b(K_{t_i})<b(K_{t_{i+1}})$ for every
  $i\in[p'-1]$. Then the sum of the product of the constraints over the
  labels and colours is $w^{|F|}z^{\kappa(F)}y^{k(A)}N_A(q)$, so
  \[
    Z(\cI_{q,y,w})=\sum_{F\subseteq E(G)}w^{|F|}z^{\kappa(F)}y^{k(A)}N_A(q).
  \]
  If $F$ is not separating, then $N_A(q)=0$ for all $q$: either some pair
  of $D$ lies in one component, or two terminals $t_i$ and $t_j$ with
  $i<j$ lie in one component, which contradicts
  $b(K_{t_i})<\dots<b(K_{t_j})$. Let $F$ be separating. By
  inclusion--exclusion over the set $D'\subseteq D$ of pairs whose two
  components receive equal values,
  $N_A(q)=\sum_{D'\subseteq D}(-1)^{\lvert D'\rvert}M_{D'}(q)$, where
  $M_{D'}(q)$ is the number of maps $b$ that satisfy the comparisons and
  are constant on the classes of the equivalence relation on the
  components generated by the pairs $\{K_u,K_{u'}\}$ for $\{u,u'\}\in D'$.
  If two terminals lie in components of one class, then $M_{D'}(q)=0$.
  Otherwise, with $c'$ classes, choosing the $p'$ values of the classes of
  $K_{t_1},\dots,K_{t_{p'}}$, which must increase, and any values of the
  other $c'-p'$ classes gives $M_{D'}(q)=\binom q{p'}q^{c'-p'}$. For
  $D'=\emptyset$ we have $c'=k(A)$, and for $D'\ne\emptyset$ we have
  $c'<k(A)$, as every pair of $D$ joins two different components. So, for
  all $q\ge1$, $N_A(q)$ is the value of a polynomial in $q$ of degree at
  most $k(A)$ whose coefficient of $q^{k(A)}$ is $1/p'!$.

  Replacing every $N_A(q)$ by its polynomial makes the right-hand side of
  the identity above a polynomial $P$ in $q$, $y$, $w$ and $z$, of degree
  at most $n$ in $q$ and in $y$ and at most $m$ in $w$. Only the sets $F$
  with $|F|=s$, $\kappa(F)=h$ and $k(A)=c$ contribute to the coefficient
  of $y^cw^sz^h$, their polynomials have degree at most $c$ in $q$, and
  their coefficients of $q^c$ are $1/p'!$ if $F$ is separating and $0$
  otherwise. Hence the number of the statement is $p'!$ times the
  coefficient of $q^cy^cw^sz^h$ in~$P$.

  For $q,y\in[n+1]$ and $w\in[m+1]$, the instance $\cI_{q,y,w}$ has
  $n_0=2n+m+1$ variables, with domains in $\{0,\dots,n_0^C\}$, at most
  $p'\le n$ comparisons and $r=m+p$ further constraints, whose values are
  polynomials in $z$ of degree at most $n^C$ with integer coefficients of
  at most $m+1$; as $p\le n^2$, it has a binary encoding of length
  $n_0^{O(1)}$. So \cref{lem:polynomial-values} with $m_0\le n$ computes
  $Z(\cI_{q,y,w})$ in polynomial space and time $2^{O(\tau(n+m+p))}$. The
  coefficients of $z^h$ in these $(n+1)^2(m+1)$ polynomials are values of
  $P$, and Lagrange interpolation in $w$, $y$ and $q$ in turn gives the
  coefficients of $P$ in polynomial space and time.
\end{proof}

\begin{corollary}[minimum multicuts]\label{cor:multicuts}
  Let $G$ be a simple graph with $n$ vertices, $m$ edges and edge costs
  $\kappa_e\ge1$, and let $D$ be a set of $p$ pairs of vertices. The
  least cost of a multicut of $D$ and the number of multicuts of $D$ of
  least cost can be computed in polynomial space and time
  $2^{O(\tau(n+m+p))}$.
\end{corollary}

\begin{proof}
  Apply \cref{cor:all-multicuts} with $T=\emptyset$ for all
  $s\in\{0,\dots,m\}$, $h\in\{0,\dots,mn^C\}$ and $c\in\{0,\dots,n\}$. The least
  $h$ with a nonzero count is the least cost of a multicut of $D$, and
  the sum over $s$ and $c$ of the counts for this $h$ counts the
  multicuts of least cost; if all counts are $0$, no multicut exists.
\end{proof}

\begin{corollary}[edge multiway cuts]\label{cor:edge-multiway-cuts}
  Let $G$ be a graph with $n$ vertices, $m$ edges and edge costs, possibly
  with loops and parallel edges, and let $T\subseteq V(G)$ be a set of
  $p\ge2$ vertices. For all integers $s$ and $h$, the number of sets
  $F\subseteq E(G)$ with $|F|=s$ and $\kappa(F)=h$ such that the vertices
  of $T$ lie in $p$ different components of $(V(G),E(G)\setminus F)$ can
  be computed in polynomial space and time $2^{O(\tau(n+m))}$.
\end{corollary}

\begin{proof}
  The number of the statement is the sum over $c\in[n]$ of the numbers of \cref{cor:all-multicuts}
  for $D=\emptyset$ and the set $T$ of $p'=p$ vertices, each computed in
  time $2^{O(\tau(n+m))}$.
\end{proof}

With unit costs, \cref{cor:multicuts} counts the multicuts of least
size. Let $N_h$ be the sum over $j\in[n]$
of the numbers of \cref{cor:partitions}~\ref{it:partitions-connected}
with $\kappa^{\ne}_e=\kappa_e$ and $\kappa^{=}_e=0$. For a partition $P$
counted there, the set $F_P$ of edges between blocks has the cost
of~$P$, and the components of $(V(G),E(G)\setminus F_P)$ have
the blocks of $P$ as vertex sets; so $F_P$ is a multicut, and
$P\mapsto F_P$ is injective. For a multicut $F$, the vertex sets of the
components of $(V(G),E(G)\setminus F)$ form a partition $P_F$ counted
there, and $F_{P_F}$ is the set of edges of $F$ that join two of these
components. Hence $N_h$ is the number of multicuts $F$ of cost $h$ with
$F=F_{P_F}$, that is, in which every edge of $F$ joins two components of
$(V(G),E(G)\setminus F)$. These are not all multicuts, but they include
the inclusion-minimal ones and, for positive costs, all of least cost, as
$\kappa(F_{P_F})<\kappa(F)$ unless $F_{P_F}=F$.

\section{Directed acyclicity through reciprocity}\label{sec:directed}

\paragraph{Reciprocity.}
That a selected induced subgraph has no directed cycle is not a
condition on a bounded number of variables. So no constraint of an
instance of \cref{thm:tandon} expresses it. Instead, for $q=0,\dots,n$, we
count the maps from the selected vertices to $[q]$ that increase along
the selected arcs. These counts are the values of a polynomial in~$q$.
Stanley's reciprocity turns its value at $q=-1$ into a test for
acyclicity. For weakly increasing maps, it gives a test for strong
connectivity.

As for graphs, $H[U]$ and $H-Y=H[V(H)\setminus Y]$ are induced subgraphs
of a directed graph~$H$. A \emph{strong component} of a directed graph
$D$ is a maximal set of vertices any two of which are joined by directed
paths in both directions. We write $c(D)$ for the number of strong
components of~$D$. The components of the undirected graph underlying $D$
are the \emph{weak components} of~$D$, and $k(D)$ is their number. Let
$D$ be a directed graph with vertex set $U$, and let $q\ge0$ be an
integer. Let $\bar\Omega_D(q)$ and $\Omega_D(q)$ be the numbers of maps
$a\colon U\to[q]$ with $a(u)<a(v)$, respectively $a(u)\le a(v)$, for
every arc from $u$ to $v$ of~$D$. Let $e_j(D)$ and $f_j(D)$ be the
numbers of surjections from $U$ to $\{0,\dots,j-1\}$ that increase
strictly, respectively weakly, along every arc of~$D$. Then
\cref{lem:surjections}, applied to these comparisons after subtracting
$1$ from every value, gives
\begin{equation}\label{eq:order-polynomials}
  \bar\Omega_D(q)=\sum_{j=0}^{|U|}\binom qj e_j(D)
  \quad\text{and}\quad
  \Omega_D(q)=\sum_{j=0}^{|U|}\binom qj f_j(D)
\end{equation}
for every integer $q\ge0$; for $U=\emptyset$ both sides are~$1$. We
extend $\bar\Omega_D$ and $\Omega_D$ to all integers $q$ by
\eqref{eq:order-polynomials}, as polynomials of degree at most $|U|$. As $\binom{-1}j=(-1)^j$ and $\binom0j=\one[j=0]$,
$\bar\Omega_D(-1)=\sum_j(-1)^je_j(D)$, $\Omega_D(-1)=\sum_j(-1)^jf_j(D)$
and $\Omega_D(0)=\one[U=\emptyset]$. A loop is a directed cycle.

\begin{lemma}[reciprocity at $-1$]\label{lem:reciprocity}
  Let $D$ be a directed graph with vertex set~$U$.
  \begin{enumerate}[label=(\roman*)]
    \item\label{it:reciprocity-strict} If $D$ has no directed cycle, then
      $\bar\Omega_D(-1)=(-1)^{|U|}$; otherwise $\bar\Omega_D(-1)=0$.
    \item\label{it:reciprocity-weak} If every arc of $D$ lies on a
      directed cycle of $D$, then $c(D)=k(D)$ and
      $\Omega_D(-1)=(-1)^{c(D)}$; otherwise $\Omega_D(-1)=0$.
  \end{enumerate}
\end{lemma}

\begin{proof}
  We use the reciprocity theorem for order polynomials of
  Stanley~\cite[Corollary~3.15.12, with a natural labelling]{StanleyEC1}:
  if $\bar\Omega_P(q)$ and $\Omega_P(q)$ are the numbers of strictly and
  weakly order-preserving maps from a partial order $P$ with $p$ elements
  to $[q]$, then, as polynomials in $q$,
  $\bar\Omega_P(q)=(-1)^p\Omega_P(-q)$. If $D$ has no directed cycle and
  $P$ is the partial order on $U$ that it generates, then
  $\bar\Omega_D=\bar\Omega_P$ and $\Omega_D=\Omega_P$, as both sides agree
  at every integer $q\ge0$. For~\ref{it:reciprocity-strict}, if $D$ has
  no directed cycle, then $\bar\Omega_D(-1)=(-1)^{|U|}\Omega_P(1)=(-1)^{|U|}$,
  as the only map to $[1]$ is constant; if $D$ has a directed cycle, no map increases strictly along it, so every $e_j(D)$ is $0$ and
  $\bar\Omega_D=0$.

  For~\ref{it:reciprocity-weak}, a map that increases weakly along every
  arc is constant on every directed cycle and therefore on every strong
  component. Let $D^*$ be the directed graph whose vertices are the strong
  components of $D$, with an arc from $X$ to $Y\ne X$ whenever $D$ has an
  arc from a vertex of $X$ to a vertex of~$Y$. The graph $D^*$ has $c(D)$ vertices and
  no directed cycle, and $f_j(D)=f_j(D^*)$ for all~$j$, so
  $\Omega_D(-1)=\Omega_{D^*}(-1)=(-1)^{c(D)}\bar\Omega_{D^*}(1)$, and
  $\bar\Omega_{D^*}(1)$ is $1$ if $D^*$ has no arcs and $0$ otherwise. An
  arc from $u$ to $v$ lies on a directed cycle if and only if $u$ and $v$ lie
  in the same strong component, so $D^*$ has no arcs if and only if every arc
  of $D$ lies on a directed cycle. In that case, every weak component of
  $D$ is a union of strong components with no arcs between them, hence a
  single strong component, and $c(D)=k(D)$.
\end{proof}

The maps counted by $\bar\Omega_D$ and $\Omega_D$ can also be counted inside the instances of \cref{thm:components}. A selected
vertex receives an integer and an unselected vertex the pair $(\top,\bot)$,
so that every arc becomes one comparison, which holds if an end of the arc
is unselected; the colour variables of \cref{thm:components} can be
added alongside. For a directed graph $D$, a vertex $v$ is
\emph{reachable} from a vertex $u$ if $D$ has a directed path from $u$ to
$v$, possibly of length~$0$.

\begin{theorem}[selected directed subgraphs]\label{thm:directed}
  Let $B\ge1$ be fixed and $t\ge0$, let a component RCSP instance
  (\cref{def:component-data}) be given, and let
  $\mathbf y^{\mathbf k(\varphi)}=y_1^{k_1(\varphi)}\cdots y_t^{k_t(\varphi)}$.
  Let $H$ be a directed graph with $n_H\ge1$ vertices and $m_H$ arcs,
  possibly with loops but without parallel arcs. Let $x_v$ be a variable
  of $\cI$ for every vertex $v$ of~$H$; the same variable may belong to
  several vertices of $H$ and of the graphs~$G_i$. Let $r$ be a vertex
  of~$H$, and let $W,T\subseteq V(H)$. For an assignment $\varphi$, let
  $D_\varphi$ be the subgraph of $H$ induced by the vertices $v$ with
  $\varphi(x_v)=1$. For a property $\Pi$ of directed graphs, let
  \[
    P_\Pi=\sum_{\varphi\in\Dom(X)}\one[D_\varphi\text{ has }\Pi]\,
    \mathbf y^{\mathbf k(\varphi)}\prod_{c\in\cC}f_c(\varphi|_{S_c})
    \ \in\Q[y_1,\dots,y_t].
  \]
  If $\cI$ has a binary encoding of length $S^{O(1)}$ for
  $S=\lvert X\rvert+L+n+n_H$ (the $S$ of \cref{def:component-data} plus
  $n_H$), then, for each of the following
  properties $\Pi$ of a directed graph $D$, the polynomial $P_\Pi$ can be
  computed in polynomial space, in time $2^{O(\hat\tau(S)+t\ell(S))}$ and in
  time $2^{O(\tau(S+\lvert\cC_\vee\rvert+m+m_H)+t\ell(S))}$:
  \begin{enumerate}[label=(\roman*)]
    \item\label{it:directed-acyclic} $D$ has no directed cycle;
    \item\label{it:directed-cyclic} every arc of $D$ lies on a directed
      cycle of~$D$;
    \item\label{it:directed-strong} $D$ is strongly connected and has a
      vertex;
    \item\label{it:directed-rooted} $r$ is a vertex of $D$, and every
      vertex of $D$ is reachable from $r$ in~$D$;
    \item\label{it:directed-separated} no vertex of $T$ is reachable from
      a vertex of $W$ in~$D$.
  \end{enumerate}
\end{theorem}

\begin{proof}
  Let $\mathrm{wt}(\varphi)=\prod_{c\in\cC}f_c(\varphi|_{S_c})$, and let $U_\varphi$
  be the vertex set of~$D_\varphi$. As at the start of the proof of
  \cref{thm:components}, we delete the constraints with empty scope, which
  multiplies $P_\Pi$ by a constant, the clauses that contain a literal
  and its negation, so that at most $L$ constraints of $\cI$ are not
  clauses, and the graphs $G_i$ without vertices, so that $t\le S$. For $\mathbf q=(q_1,\dots,q_t)$ with $q_i\in[n_i+1]$, let
  $\cI_{\mathbf q}$ be the instance of the proof of
  \cref{thm:components}, with $S$ further variables with domain
  $\{0\}$ for the $S$ of the statement. By that proof, the assignments of
  $\cI_{\mathbf q}$ at which no constraint has value~$0$, except possibly
  constraints of~\ref{it:components-constraints}, correspond to the pairs
  of an assignment $\varphi$ of $\cI$ that satisfies the clauses of
  $\cC_\vee$ and, for every~$i$, one of $q_i^{k_i(\varphi)}$ colourings,
  and the product of the constraints of $\cI_{\mathbf q}$ at such an
  assignment is $\mathrm{wt}(\varphi)$. We extend $\cI_{\mathbf q}$ by variables and
  constraints for $H$, which depend on integers $p$ and~$q$.

  \emph{The common part.} Add a variable $\top_H$ with domain $\{q+1\}$
  and, for every vertex $v$ of $H$, variables $\alpha_v$ with domain
  $\{1,\dots,q+1\}$ and $\beta_v$ with domain $\{0,\dots,q\}$. Every vertex
  $v$ has one constraint with value $0$ unless either $\varphi(x_v)=0$,
  $\alpha_v=\top_H$ and $\beta_v=\bot$, or $\varphi(x_v)=1$ and
  $\alpha_v=\beta_v$; here $\varphi(x_v)=1$ if and only if $\bot<x_v$. At an
  assignment at which these constraints are nonzero, a vertex
  $v\notin U_\varphi$ has $\alpha_v=q+1$ and $\beta_v=0$, and a vertex
  $v\in U_\varphi$ has $\alpha_v=\beta_v\in[q]$; we write $a(v)$ for this
  value. Every arc from $u$ to $v$, loops included, receives the
  comparison $\beta_u<\alpha_v$ in~\ref{it:directed-acyclic} and
  $\beta_u\le\alpha_v$ otherwise. This comparison holds if $u\notin U_\varphi$, as
  $\beta_u=0<\alpha_v$, and if $v\notin U_\varphi$, as
  $\beta_u\le q<\alpha_v$; if $u,v\in U_\varphi$, it says $a(u)<a(v)$,
  respectively $a(u)\le a(v)$. Every constraint of a vertex below depends
  only on which of its variables are equal and on whether $\bot<x_v$, so it
  is order-invariant. Each of the five instances consists of
  $\cI_{\mathbf q}$, these variables and comparisons, at most two further
  variables, the variables $\gamma^\pm_v$ in \ref{it:directed-cyclic}
  and~\ref{it:directed-strong} with their comparisons, and one constraint
  per vertex of $H$ on at most eight variables. We write $Z$ for the
  partition function of the instance at hand.

  \emph{\ref{it:directed-acyclic}.} Let $q\in\{0,\dots,n_H\}$. The
  constraint of $v$ has value $-1$ if $\varphi(x_v)=1$ and
  $\alpha_v=\beta_v$, value $1$ if $\varphi(x_v)=0$, $\alpha_v=\top_H$ and
  $\beta_v=\bot$, and value $0$ otherwise. By the common part,
  $Z=F(\mathbf q,q)$ for
  \[
    F(\mathbf y,q)=\sum_{\varphi\in\Dom(X)}(-1)^{\lvert U_\varphi\rvert}\,
    \bar\Omega_{D_\varphi}(q)\,\mathbf y^{\mathbf k(\varphi)}\mathrm{wt}(\varphi),
  \]
  as the maps $a$ are those counted by $\bar\Omega_{D_\varphi}(q)$; a loop
  at a vertex of $U_\varphi$ admits none. By
  \cref{lem:reciprocity}\ref{it:reciprocity-strict},
  $(-1)^{\lvert U\rvert}\bar\Omega_D(-1)=\one[D\text{ has no directed
  cycle}]$ for every directed graph $D$ with vertex set $U$, so
  $F(\mathbf y,-1)=P_\Pi$.

  \emph{\ref{it:directed-cyclic} and~\ref{it:directed-strong}.} Let
  $p,q\in\{0,\dots,n_H\}$. Add a variable $\top_p$ with domain $\{p+1\}$
  and, for every vertex $v$ of $H$, colour variables $\gamma^-_v$ with
  domain $\{0,\dots,p\}$ and $\gamma^+_v$ with domain $\{1,\dots,p+1\}$.
  The constraint of $v$ has value $1$ if $\varphi(x_v)=1$,
  $\alpha_v=\beta_v$ and $\gamma^-_v=\gamma^+_v$, value $1$ if
  $\varphi(x_v)=0$, $\alpha_v=\top_H$, $\beta_v=\bot$, $\gamma^-_v=\bot$ and
  $\gamma^+_v=\top_p$, and value $0$ otherwise; every arc from $u$ to $v$
  also receives the comparisons $\gamma^-_u\le\gamma^+_v$ and
  $\gamma^-_v\le\gamma^+_u$. As in the proof of \cref{thm:components}, the
  colours $\gamma^-_v=\gamma^+_v\in[p]$ of the vertices $v\in U_\varphi$
  are constant on the weak components of $D_\varphi$ and otherwise free,
  and they are independent of the map~$a$, so $Z=\Phi(\mathbf q,p,q)$ for
  \[
    \Phi(\mathbf y,p,q)=\sum_{\varphi\in\Dom(X)}p^{k(D_\varphi)}\,
    \Omega_{D_\varphi}(q)\,\mathbf y^{\mathbf k(\varphi)}\mathrm{wt}(\varphi).
  \]
  By \cref{lem:reciprocity}\ref{it:reciprocity-weak},
  $\Phi(\mathbf y,p,-1)$ is the sum of
  $(-p)^{k(D_\varphi)}\mathbf y^{\mathbf k(\varphi)}\mathrm{wt}(\varphi)$ over the
  assignments $\varphi$ for which every arc of $D_\varphi$ lies on a
  directed cycle of $D_\varphi$, as then $c(D_\varphi)=k(D_\varphi)$. For
  \ref{it:directed-cyclic}, $P_\Pi=\Phi(\mathbf y,-1,-1)$. For
  \ref{it:directed-strong}, a directed graph is strongly connected and has
  a vertex if and only if every arc lies on a directed cycle and it has one
  weak component, so $P_\Pi$ is $-1$ times the coefficient of $p^1$ in
  $\Phi(\mathbf y,p,-1)$.

  \emph{\ref{it:directed-rooted}.} Let $q\in[n_H]$. Add a variable $\top_r$
  with domain $\{q\}$. The constraint of $r$ has value $1$ if
  $\varphi(x_r)=1$ and $\alpha_r=\beta_r=\top_r$, and value $0$ otherwise;
  the constraint of every other vertex $v$ has value $1$ if
  $\varphi(x_v)=1$ and $\alpha_v=\beta_v$ or if $\varphi(x_v)=0$,
  $\alpha_v=\top_H$ and $\beta_v=\bot$, and value $0$ otherwise. At an
  assignment at which no constraint has value~$0$, therefore,
  $\varphi(x_r)=1$, and $a\colon U_\varphi\to[q]$ increases weakly along
  the arcs of $D_\varphi$ and has $a(r)=q$. Let $R_\varphi$ be the set of
  vertices reachable from $r$ in $D_\varphi$. Along a directed path from
  $r$, the map $a$ does not decrease, so $a=q$ on~$R_\varphi$. No arc of
  $D_\varphi$ leaves $R_\varphi$, and the arcs that enter $R_\varphi$ end
  at the largest value~$q$. So the restrictions of these maps to
  $U_\varphi\setminus R_\varphi$ are exactly the maps counted by
  $\Omega_{D_\varphi-R_\varphi}(q)$, and $Z=\Xi(\mathbf q,q)$ for
  \[
    \Xi(\mathbf y,q)=\sum_{\varphi\in\Dom(X):\ \varphi(x_r)=1}
    \Omega_{D_\varphi-R_\varphi}(q)\,\mathbf y^{\mathbf k(\varphi)}\mathrm{wt}(\varphi).
  \]
  As $\Omega_D(0)=\one[V(D)=\emptyset]$, $P_\Pi=\Xi(\mathbf y,0)$.

  \emph{\ref{it:directed-separated}.} A vertex of $W\cap T$ that is a
  vertex of $D_\varphi$ is reachable from itself, so $\Pi$ holds only if
  $\varphi(x_v)=0$ for every $v\in W\cap T$; we add the clause $\neg
  x_v\vee\neg x_v$ to $\cC_\vee$ for every $v\in W\cap T$ and replace $T$
  by $T\setminus W$, which changes neither $P_\Pi$ nor $S$ and adds at
  most $n_H$ clauses. So let $W\cap T=\emptyset$, and let
  $q\in\{2,\dots,n_H+2\}$. Add variables $\top_W$ and $\iota$ with domains
  $\{q\}$ and $\{1\}$, and let $\pi_v=\top_W$ for $v\in W$ and
  $\pi_v=\iota$ for $v\in T$. The constraint of a vertex $v\in T\cup W$
  has value $1$ if $\varphi(x_v)=1$ and $\alpha_v=\beta_v=\pi_v$ or if
  $\varphi(x_v)=0$, $\alpha_v=\top_H$ and $\beta_v=\bot$, and value $0$
  otherwise; that of every other vertex is as
  in~\ref{it:directed-rooted}. Then $Z$ is the sum of
  $\mathbf q^{\mathbf k(\varphi)}\mathrm{wt}(\varphi)$ times the number
  $N_\varphi(q)$ of maps $a\colon U_\varphi\to[q]$ that increase weakly
  along the arcs of $D_\varphi$, with $a(v)=q$ for $v\in W\cap U_\varphi$
  and $a(v)=1$ for $v\in T\cap U_\varphi$. Let $R_\varphi$ be the set of
  vertices reachable in $D_\varphi$ from a vertex of $W\cap U_\varphi$,
  let $R'_\varphi$ be the set of vertices of $D_\varphi$ from which a
  vertex of $T$ is reachable in $D_\varphi$, and let
  $M_\varphi=U_\varphi\setminus(R_\varphi\cup R'_\varphi)$. We show that
  $N_\varphi(q)=\one[R_\varphi\cap T=\emptyset]\,
  \Omega_{D_\varphi[M_\varphi]}(q)$.
  Along a directed path, such a map does not decrease. If a vertex $v\in
  T$ is reachable from $w\in W\cap U_\varphi$, then
  $a(v)\ge a(w)=q\ge2>a(v)$, so there is no map. Otherwise
  $R_\varphi\cap R'_\varphi=\emptyset$, as a vertex of
  $R_\varphi\cap R'_\varphi$ would make a vertex of $T$ reachable from a
  vertex of~$W$.
  Every map is $q$ on $R_\varphi$, as $q$ is the largest value, and $1$ on
  $R'_\varphi$, as $1$ is the smallest. No arc of $D_\varphi$ leaves
  $R_\varphi$ or enters $R'_\varphi$, so an arc with an end in
  $R_\varphi\cup R'_\varphi$ ends in $R_\varphi$ or starts in $R'_\varphi$,
  and its comparison $a(u)\le a(v)$ holds. The restrictions to $M_\varphi$
  are therefore the maps counted by $\Omega_{D_\varphi[M_\varphi]}(q)$,
  which proves the formula. Hence $Z=\Upsilon(\mathbf q,q)$ for $q\ge2$,
  where
  \[
    \Upsilon(\mathbf y,q)=\sum_{\varphi\in\Dom(X)}
    \one[R_\varphi\cap T=\emptyset]\,
    \Omega_{D_\varphi[M_\varphi]}(q)\,\mathbf y^{\mathbf k(\varphi)}\mathrm{wt}(\varphi).
  \]
  For every directed graph $D$, $\Omega_D(1)=1$, as the only map to $[1]$
  is constant. Hence $P_\Pi=\Upsilon(\mathbf y,1)$.

  \emph{Running time.} In each case, $Z$ is the value of $F$, $\Phi$,
  $\Xi$ or $\Upsilon$ on a grid with $n_i+1$ values of $y_i$ and $n_H+1$
  values of $p$ and of $q$, and the polynomial has degree at most $n_i$
  in $y_i$ and $n_H$ in $p$ and in $q$, except that $\Xi$ has degree at
  most $n_H-1$ in $q$, as $r\in R_\varphi$, and is evaluated at $n_H$
  values of~$q$. The polynomial $P_\Pi$ is the value of this polynomial
  at $q\in\{-1,0,1\}$ and, in \ref{it:directed-cyclic}, at $p=-1$, or,
  in \ref{it:directed-strong}, its coefficient of~$p^1$. By interpolation
  as in the proof of \cref{thm:components}, every coefficient of $P_\Pi$
  is a sum over the at most $(S+1)^{t+2}=2^{O(t\ell(S)+\ell(S))}$ grid
  points. Each term is $Z$ times one rational number per coordinate,
  computed in time $S^{O(1)}$. As $\ell(S)=O(\tau(S))$, computing the
  coefficients one at a time gives the space and the running times from
  those of one value of~$Z$. Each instance has the following size.
  \begin{itemize}
    \item It has between $S$ and $9S+t+3$ variables ($\cI_{\mathbf q}$
      has at most $5S+t$).
    \item It has at most $\lvert\cC_\vee\rvert+n_H+2(m_1+\dots+m_t)+3m_H$
      comparisons, and at most $S$ further constraints, each on at most
      $\max\{B+1,8\}$ variables.
    \item Its domains are intervals of integers between $0$ and
      $\max\{n_1,\dots,n_t,n_H+1\}+2$, which is at most its number of
      variables.
    \item Its encoding has length $S^{O(1)}$, as $m_i\le n_i^2$ and
      $m_H\le n_H^2$.
  \end{itemize}
  By \cref{thm:tandon}, $Z$ is computed in polynomial space, in time
  $2^{O(\hat\tau(S))}$ and in time
  \[
    2^{O(\tau(S+\lvert\cC_\vee\rvert+m_1+\dots+m_t+m_H))}.
  \]
\end{proof}

Parallel arcs change none of the properties \ref{it:directed-acyclic}
to~\ref{it:directed-separated}, so they can be deleted first. The values
at $q=-1$, $0$ and $1$ can also be obtained, for every grid point of
$\mathbf y$ and~$p$, from the values at $q=x_0,\dots,x_0+d$. Here $x_0=0$,
$1$ and $2$, respectively, and $d$ is the degree in~$q$. Indeed, let $F$
be a polynomial of degree at most $d$ over a commutative ring that
contains~$\Q$, and let $x_0$ be an integer. Let $(\Delta F)(x)=F(x+1)-F(x)$
be the difference operator. Expanding $(\Delta^{d+1}F)(x_0-1)=0$
gives
\begin{equation}\label{lem:differences}
  F(x_0-1)=\sum_{i=0}^{d}(-1)^i\binom{d+1}{i+1}F(x_0+i).
\end{equation}

As for \cref{thm:components} (\cref{sec:clauses}), constraints with
values in $\bits$ on at most $d$ variables each need not be counted
in~$S$ (\cref{def:component-data-indicators}).

\begin{corollary}[bounded constraints with values $0$ and $1$ for
  directed subgraphs]\label{cor:directed-clauses}
  Let $d\ge3$ and $B\ge1$ be fixed, and let $t\ge0$. Let $H$, the
  variables $x_v$, $r$, $W$, $T$ and $P_\Pi$ be as in \cref{thm:directed},
  but for a component RCSP instance with $d$-bounded indicators
  (\cref{def:component-data-indicators}) in place of a component RCSP instance, and
  let $S=\lvert X\rvert+L+n_1+\dots+n_t+n_H$ with the $L$ of
  \cref{def:component-data-indicators}. If $\cI$ has a binary encoding of length
  $S^{O(1)}$, then, for each property $\Pi$ of
  \cref{thm:directed}\ref{it:directed-acyclic} to
  \ref{it:directed-separated}, the polynomial $P_\Pi$ can be computed
  in polynomial space, in time $2^{O(\psi_d(S)+t\ell(S))}$ and in time
  $2^{O(\hat\tau(S+\lvert\cC_d\rvert)+t\ell(S))}$.
\end{corollary}

\begin{proof}
  Follow the proof of \cref{thm:components-clauses} with $P_\Pi$ for
  $P_\cI$, \cref{thm:directed} for \cref{thm:components} and
  \cref{cor:directed-width} for \cref{cor:components-width}. The weight
  $\omega(\varphi)$ there gets the factor $\one[D_\varphi\text{ has }\Pi]$,
  which depends only on~$\varphi$, so $P_\Pi=\sum_lP_l$ over the listed formulas,
  and $P_l$ is the polynomial $P_\Pi$ of the instance $\cI'_l$ with
  the same graphs and variables.
  The number $S_l$ of \cref{thm:directed} for $\cI_l$ satisfies $S\le
  S_l\le(1+B_\sigma)S\le S^2$, and the parameter of
  \cref{cor:directed-width} for $\cI'_l$ is $n_1+\dots+n_t+n_H+\lvert
  X\rvert\le S$; the rest of that proof, with $(S+1)^t$ coefficients
  also for $t=0$, gives the bound $2^{O(\psi_d(S)+t\ell(S))}$ in
  polynomial space. With the constraints of $\cC_d$ among the further
  constraints, $\cI$ satisfies the hypotheses of \cref{thm:directed} with
  $\max\{B,d\}$ for $B$ and $L+d\lvert\cC_d\rvert$ for $L$, and the first
  bound there gives the time $2^{O(\hat\tau(S+\lvert\cC_d\rvert)+t\ell(S))}$
  as in the last paragraph of that proof.
\end{proof}

\begin{corollary}[directed feedback vertex sets]\label{cor:dfvs}
  Let $H$ be a directed graph with $n$ vertices and vertex costs,
  possibly with loops but without parallel arcs. The feedback vertex set
  counts of $H$ (\cref{def:cost-counts}\ref{it:cost-counts-sets}) can be
  computed in polynomial space and time $2^{O(\hat\tau(n))}$.
\end{corollary}

\begin{proof}
  Take a variable $x_v$ for every vertex $v$ and no constraints, and apply
  \cref{thm:directed}\ref{it:directed-acyclic} with $t=0$ and
  \cref{lem:size-cost} with $W=\{x_v:v\in V(H)\}$ and
  $\theta_{x_v}=0$.\label{it:dfvs-vertices}\label{it:dfvs-arcs} Then
  $D_\varphi=H-Y$ for the set $Y$ of vertices $v$ with $\varphi(x_v)=0$,
  and $S\le3n$.
\end{proof}

The least $h$ with a nonzero count is the optimum of \textsc{Directed
Feedback Vertex Set} with vertex costs, its count is the number of
optimal solutions, and the sets $V(H)\setminus Y$ are the vertex sets of
the acyclic induced subgraphs. A loop at a vertex forces the vertex
into~$Y$. The concurrent algorithm of
Mundhra~\cite[Cor.~82.10]{Mundhra2026} for the least size, in time
$2^{o(n)}$ (\cref{tab:orders-prior}), counts no solutions and states no
bound on the space.

\begin{theorem}[strongly connected induced subgraphs]\label{thm:strong-sets}
  Let $H$ be a directed graph with $n$ vertices and vertex costs,
  possibly with loops but without parallel arcs, and let $T\subseteq
  V(H)$. Each of the following can be computed in polynomial space and
  time $2^{O(\hat\tau(n))}$: the strong-set counts of $H$ and $T$
  (\cref{def:cost-counts}\ref{it:cost-counts-sets}); for all integers $s$
  and $h$, the number of sets $U\supseteq T$ of vertices with $|U|=s$ and
  $\kappa(U)=h$ such that every arc of $H[U]$ lies on a directed cycle
  of~$H[U]$.
\end{theorem}

\begin{proof}
  Take a variable $x_v$ for every vertex $v$ and the clause $x_v\vee x_v$
  for every $v\in T$, and apply
  \cref{thm:directed}\ref{it:directed-strong}
  and~\ref{it:directed-cyclic} with $t=0$ and \cref{lem:size-cost} with
  $W=\{x_v:v\in V(H)\}$ and $\theta_{x_v}=1$.\label{it:strong-vertices}\label{it:strong-arcs}
  Then $D_\varphi=H[U]$ for the set
  $U\supseteq T$ of vertices $v$ with $\varphi(x_v)=1$, and $S\le3n$.
\end{proof}

With $T$ as the set of terminals, the least $h$ with a nonzero count of
strongly connected sets is the optimum of the node-weighted version of
\textsc{Strongly Connected Steiner Subgraph}, and its count is the number
of optimal vertex sets.

\begin{corollary}[sets reachable from a root]\label{cor:rooted-sets}
  Let $H$, $\kappa$ and $T$ be as in \cref{thm:strong-sets}, and let
  $r$ be a vertex. For all integers $s$ and $h$, the number of sets
  $U\supseteq T\cup\{r\}$ of vertices with $|U|=s$ and $\kappa(U)=h$ such
  that every vertex of $U$ is reachable from $r$ in $H[U]$ can be computed
  in polynomial space and time $2^{O(\hat\tau(n))}$.
\end{corollary}

\begin{proof}
  As for \cref{thm:strong-sets}, with
  \cref{thm:directed}\ref{it:directed-rooted}, which requires $r\in U$.
\end{proof}

With nonnegative vertex costs and $T$ as the set of terminals, the least
$h$ with a nonzero count is the optimum of node-weighted
\textsc{Directed Steiner Tree} with root $r$, since deleting from a
solution the vertices that $r$ does not reach in it leaves a solution of
at most the same cost. Part \ref{it:directed-separated} of
\cref{thm:directed} and graphs $G_i$ give further counts.

\begin{corollary}[cuts, connected feedback sets and acyclic colourings]\label{cor:directed-counts}
  Let $H$ be a directed graph with $n\ge1$ vertices and vertex costs,
  possibly with loops but without parallel arcs, and let $G$ be the simple graph
  underlying $H$ without its loops. Each of the following can be computed
  in polynomial space and time $2^{O(\hat\tau(n))}$.
  \begin{enumerate}[label=(\roman*)]
    \item\label{it:directed-counts-cuts} For disjoint sets $W$ and $T$
      of vertices and all integers $s$ and $h$, the number of sets
      $Y\subseteq V(H)\setminus(W\cup T)$ with $|Y|=s$ and $\kappa(Y)=h$
      such that $H-Y$ has no directed path from a vertex of $W$ to a
      vertex of~$T$.
    \item\label{it:directed-counts-dfvs} For all integers $s$ and $h$, the
      number of sets $Y\subseteq V(H)$ with $|Y|=s$ and $\kappa(Y)=h$
      such that $H-Y$ has no directed cycle and $G[Y]$ is connected and
      nonempty; the number of sets $Y\subseteq V(H)$ with $|Y|=s$ and
      $\kappa(Y)=h$ such that $H-Y$ has no directed cycle and $Y$ is an
      independent set of~$G$.
    \item\label{it:directed-counts-colourings} For every fixed $k\ge1$, the
      number of maps $\chi\colon V(H)\to[k]$ such that
      $H[\chi^{-1}(i)]$ has no directed cycle for every $i\in[k]$.
  \end{enumerate}
\end{corollary}

\begin{proof}
  In \ref{it:directed-counts-cuts} and~\ref{it:directed-counts-dfvs}, take
  variables $x_v$ and $x'_v$ for every vertex $v$, with the clauses
  $x_v\vee x'_v$ and $\neg x_v\vee\neg x'_v$, so that $x'_v=1$ if and only if
  $x_v=0$, and let $Y$ be the set of vertices $v$ with $x'_v=1$; the
  vertices $v$ of $H$ have the variables $x_v$, so that
  $D_\varphi=H-Y$. \Cref{lem:size-cost}, with the set $\{x'_v:v\in V(H)\}$
  in the role of its set $W$ and $\theta_{x'_v}=1$, gives the numbers below for every value of
  $(|Y|,\kappa(Y))$. These instances have $2n$ variables, no constraints
  besides their clauses, and $S\le5n$ in \cref{thm:directed} with the
  constraints of \cref{lem:size-cost}.

  For~\ref{it:directed-counts-cuts}, add the clause $x_v\vee x_v$ for
  every $v\in W\cup T$, so that $Y\cap(W\cup T)=\emptyset$, and apply
  \cref{thm:directed}\ref{it:directed-separated} with $t=0$ and the sets
  $W$ and $T$: as the vertices of $W$ are vertices of $H-Y$, the property
  says that $H-Y$ has no directed path from a vertex of $W$ to a vertex
  of~$T$. For~\ref{it:directed-counts-dfvs},
  apply \cref{thm:directed}\ref{it:directed-acyclic} with $t=1$, $G_1=G$
  and the variables $x^1_v=x'_v$, and take the coefficient of $y_1^1$,
  which collects the sets $Y$ for which $G[Y]$ has exactly one component;
  for the independent sets, take $t=0$ instead and add the clause
  $\neg x'_u\vee\neg x'_v$ for every edge $uv$ of~$G$.

  For~\ref{it:directed-counts-colourings}, let $H'$ be the disjoint union
  of $k$ copies of $H$, with a variable $x_{v,i}$ for the copy of $v$ in
  the $i$th copy, and add for every vertex $v$ a constraint on
  $x_{v,1},\dots,x_{v,k}$ with value $1$ if exactly one of them is $1$ and
  value $0$ otherwise. As $k$ is fixed, \cref{thm:directed} applies to
  $H'$ with $B=k$ and $L=kn$. The assignments with nonzero product
  correspond to the maps $\chi$, with $\chi(v)=i$ for $x_{v,i}=1$, and
  $D_\varphi$ is the disjoint union of copies of the subgraphs
  $H[\chi^{-1}(i)]$, which has no directed cycle if and only if none of them
  has one. \Cref{thm:directed}\ref{it:directed-acyclic} with $t=0$
  applies, with $S=3kn=O(n)$.
\end{proof}

If every vertex other than $u$ and $w$ fails independently with
probability $\rho$, the probability that $H$ has a directed path from $u$
to $w$ through working vertices is
$1-\sum_sN_s\rho^s(1-\rho)^{n-2-s}$, with $N_s$ the sum over $h$ of the
numbers of~\ref{it:directed-counts-cuts} for $W=\{u\}$ and $T=\{w\}$. If
$H$ has a directed cycle, the least $h$ with a nonzero number
in~\ref{it:directed-counts-dfvs} is the optimum of directed
\textsc{Connected Feedback Vertex Set}, respectively
\textsc{Independent Feedback Vertex Set}, if there is a solution, and the
sum over $s$ of the numbers for this $h$ counts the optimal
solutions. If $H$ has no loops, the number
of~\ref{it:directed-counts-colourings} is nonzero if and only if the
dichromatic number of $H$ is at most~$k$.

\paragraph{Acyclic colourings for every number of colours.}
For a directed graph $H$ and an integer $k\ge1$, an \emph{acyclic
$k$-colouring} of $H$ is a map $\chi\colon V(H)\to[k]$ such that
$H[\chi^{-1}(i)]$ has no directed cycle for every $i\in[k]$. Grouping
these maps by their partitions of $V(H)$ into nonempty colour classes
shows that their number is
$A_H(k)=\sum_\pi k(k-1)\cdots(k-|\pi|+1)$, over the partitions $\pi$ of
$V(H)$ into sets that induce subgraphs without directed cycles, a
polynomial in $k$ of degree at most $|V(H)|$; Hochst\"attler and
Wiehe~\cite{HochstaettlerWiehe2020} call it the chromatic polynomial of the
directed graph. With integer colours instead of the copies of $H$ in the
proof of \cref{cor:directed-counts}, the number of colours need not be
fixed, and partitions into sets that induce strongly connected subgraphs,
the directed counterpart of
\cref{cor:partitions}\ref{it:partitions-connected}, can be counted.

\begin{corollary}[acyclic colourings and strongly connected partitions]\label{cor:directed-colourings}
  Let $H$ be a directed graph with $n\ge1$ vertices and $m$ arcs, possibly
  with loops and parallel arcs. Each of the following can be computed in
  polynomial space and time $2^{O(\tau(n+m))}$:
  \begin{enumerate}[label=(\roman*)]
    \item\label{it:directed-colourings-polynomial} the coefficients of
      $A_H$, and $A_H(k)$ for every integer $k\ge1$, the latter with a
      further factor $(\log(k+1))^{O(1)}$ in the time;
    \item\label{it:directed-colourings-dichromatic} if $H$ has no loops,
      the dichromatic number of~$H$;
    \item\label{it:directed-colourings-partitions} for every $i\in[n]$,
      the number of partitions of $V(H)$ into $i$ sets each inducing a
      strongly connected subgraph of~$H$.
  \end{enumerate}
\end{corollary}

\begin{proof}
  We compute values of partition functions of instances of
  \cref{thm:tandon} in which a vertex $v$ has an integer colour $\chi_v$
  and an integer $a_v$ that increases along the arcs between vertices of
  the same colour, and read them at $q=-1$ with \cref{lem:reciprocity}.
  Merging parallel arcs gives a directed graph $H^\circ$ with at most
  $\min\{m,n^2\}$ arcs whose induced subgraphs have the same directed
  cycles, as vertex sequences, and the same strong components as those
  of~$H$, so $H$ may be replaced by~$H^\circ$. For
  $\chi\colon V(H)\to\{0,\dots,k-1\}$, let $D_\chi$ be the directed graph
  on $V(H)$ with the arcs of $H^\circ$, loops included, whose ends have
  the same colour. The graph $D_\chi$ is the disjoint union of the graphs $H^\circ[B]$
  over the colour classes $B$, so it depends only on the partition $\pi$
  of $V(H)$ into the nonempty colour classes, and we also write $D_\pi$; a
  partition with $j$ sets arises from $k(k-1)\cdots(k-j+1)$ maps~$\chi$.

  For integers $k,q\in[n+1]$, let $\cI_{k,q}$ have the variables $\chi_v$
  with domain $\{0,\dots,k-1\}$ and $a_v$ with domain $\{1,\dots,q\}$ for
  every vertex~$v$. For every arc of $H^\circ$ from $u$ to $v$, it has a
  constraint on $\chi_u,\chi_v,a_u,a_v$ with value $0$ if $\chi_u=\chi_v$
  and $a_u\ge a_v$, and value $1$ otherwise. For a loop at $v$, this is a
  constraint on $\chi_v$ and $a_v$ with value~$0$. These
  constraints are order-invariant. At an assignment, the product of the
  values is $1$ if $a$ increases strictly along every arc of $D_\chi$, and
  $0$ otherwise, so
  $Z(\cI_{k,q})=\sum_\chi\bar\Omega_{D_\chi}(q)$, over the maps
  $\chi\colon V(H)\to\{0,\dots,k-1\}$. For fixed $k$, the right-hand side
  is a polynomial in $q$ of degree at most $n$ by
  \eqref{eq:order-polynomials}, so its values for $q\in[n+1]$ determine it
  and its value at $q=-1$. By
  \cref{lem:reciprocity}\ref{it:reciprocity-strict}, this value is
  $(-1)^n$ times the number of maps $\chi$ for which $D_\chi$ has no
  directed cycle. These are the maps for which $\chi+1$ is an acyclic
  $k$-colouring, so the value is $(-1)^nA_H(k)$. Interpolation on $k\in[n+1]$
  gives the coefficients of $A_H$, as its degree is at most~$n$. They have
  $n^{O(1)}$ bits, as the values $A_H(k)\le k^n$ for $k\in[n+1]$ do. So
  evaluating $A_H$ at an integer $k\ge1$ takes time
  $(n\log(k+1))^{O(1)}$. This proves~\ref{it:directed-colourings-polynomial}.
  For~\ref{it:directed-colourings-dichromatic}, if $H$ has no loops, the
  dichromatic number of $H$ is the least $k\in[n]$ with $A_H(k)\ne0$,
  since the partition into single vertices has no directed cycle in its
  sets.

  For~\ref{it:directed-colourings-partitions}, let $k,q,p\in[n+1]$. The
  instance $\cI_{k,q,p}$ has, in addition, a variable $\gamma_v$ with
  domain $\{1,\dots,p\}$ for every vertex~$v$. The constraint of an arc
  from $u$ to $v$ now has value $0$ if $\chi_u=\chi_v$ and either
  $a_u>a_v$ or $\gamma_u\ne\gamma_v$, and value $1$ otherwise. This
  constraint is order-invariant, and has value $1$ for a loop. The
  product is $1$ if and only if $a$ increases weakly along the arcs of
  $D_\chi$ and $\gamma$ is constant on its weak components, so
  $Z(\cI_{k,q,p})=\sum_\chi p^{k(D_\chi)}\Omega_{D_\chi}(q)$, a
  polynomial of degree at most $n$ in $q$ and in $p$ for fixed~$k$. By
  \cref{lem:reciprocity}\ref{it:reciprocity-weak}, its value at $q=-1$ is
  the sum of $(-p)^{k(D_\chi)}$ over the maps $\chi$ for which every arc
  of $D_\chi$ lies on a directed cycle of~$D_\chi$. So $(-1)^i$ times its
  coefficient of $p^i$ is $N_i(k)=\sum_\pi k(k-1)\cdots(k-|\pi|+1)$. The
  sum is over the partitions $\pi$ with $k(D_\pi)=i$ for which every arc
  of $D_\pi$ lies on a directed cycle of~$D_\pi$. Every set of $\pi$ contains a weak component of $D_\pi$,
  so $|\pi|\le i$, and interpolation on $k\in[n+1]$ gives $N_i$. The
  coefficient of $k^i$ in $N_i$ counts these partitions with one weak component of
  $D_\pi$ in each set. As in the proof of
  \cref{thm:directed}\ref{it:directed-strong}, these are the partitions
  into $i$ sets that each induce a strongly connected subgraph of
  $H^\circ$, and of~$H$.

  The instances have $n_0\le3n$ variables, with domains in
  $\{0,\dots,n+1\}\subseteq\{0,\dots,n_0^2\}$, and $r\le\min\{m,n^2\}$ further constraints, each on at most $6$ variables
  and given by a table of at most $(n+1)^6$ bits, so their encodings
  have length $n^{O(1)}$. By \cref{thm:tandon} with
  $B=6$, $C=2$ and $m_0=0$, each of the at most $(n+1)^3$ partition
  functions is computed in polynomial space and time
  $2^{O(\tau(n_0+r))}=2^{O(\tau(n+m))}$, and interpolation takes
  polynomial time.
\end{proof}

For fixed $k$, \cref{cor:directed-counts}\ref{it:directed-counts-colourings}
gives $A_H(k)$ in time $2^{O(\hat\tau(n))}$, independent of~$m$; the
exponent $\tau(n+m)$ of \cref{cor:directed-colourings} is of smaller order
than $\hat\tau(n)$ if $m=o(n\log\log\log n)$, and its time is $2^{o(n)}$ if $m=O(n)$. With
arcs $uv$ and $vu$ for each edge $uv$ of a simple graph $G$,
\cref{cor:directed-colourings} gives the chromatic polynomial of $G$ (also \cref{cor:tutte})
and the counts of \cref{cor:partitions}\ref{it:partitions-connected} for
$D=\emptyset$ and zero costs.

Copies of $H$ with shared variables separate every ordered pair of
terminals.

\begin{corollary}[directed multiway cuts]\label{cor:directed-multiway-cuts}
  Let $H$ be a directed graph with $n$ vertices and vertex costs, possibly
  with loops but without parallel arcs, and let $T$ be a set of $p\ge2$
  vertices. For all integers $s$ and $h$, the number of sets
  $Y\subseteq V(H)\setminus T$ with $|Y|=s$ and $\kappa(Y)=h$ such that
  $H-Y$ has no directed path from a vertex of $T$ to another vertex of $T$
  can be computed in polynomial space and time
  $2^{O(\hat\tau(n\lceil\log p\rceil))}$. This time is
  $2^{O(\hat\tau(n))}$ for fixed $p$, and $2^{o(n)}$ if $\log
  p=o(\sqrt{\log n}/(\log\log n)^2)$.
\end{corollary}

\begin{proof}
  Write $T=\{t_0,\dots,t_{p-1}\}$ and $d=\lceil\log p\rceil$, so that
  every $i<p$ has binary digits $i_0,\dots,i_{d-1}$. Let $H'$ be the
  disjoint union of $2d$ copies $H^{b,c}$ of $H$, for $b\in\{0,\dots,d-1\}$
  and $c\in\bits$, and let $W'$ and $T'$ be the sets of the copies in
  $H^{b,c}$ of the vertices $t_i$ with $i_b=c$ and with $i_b=1-c$,
  respectively, over all $b$ and~$c$. Take the variables $x_v$ and
  $x'_v$, their clauses and \cref{lem:size-cost} as in the proof of
  \cref{cor:directed-counts}\ref{it:directed-counts-cuts}, with $T$ in
  place of $W\cup T$, let the copies of $v$ in $H'$ all have the
  variable $x_v$, and apply \cref{thm:directed}\ref{it:directed-separated}
  with $t=0$ to $H'$, $W'$ and $T'$. Then $D_\varphi$ is the disjoint union of $2d$ copies
  of $H-Y$ for the set $Y\subseteq V(H)\setminus T$ of vertices $v$ with
  $x'_v=1$, and a directed path in $D_\varphi$ stays in one copy. So
  $D_\varphi$ has the property of
  \cref{thm:directed}\ref{it:directed-separated} if and only if, for all $b$
  and $c$, no $t_j$ with $j_b=1-c$ is reachable in $H-Y$ from a $t_i$
  with $i_b=c$. For $i\ne j$, some digit $b$ has $i_b\ne j_b$, and the pair
  $(b,i_b)$ shows that the property excludes a directed path from $t_i$ to
  $t_j$; conversely, every pair of vertices in $W'\times T'$ that lie in
  one copy comes from two distinct terminals. Here
  $S\le(3+2d)n=O(n\lceil\log p\rceil)$, and the first bound of
  \cref{thm:directed} applies. For fixed $p$ this is
  $2^{O(\hat\tau(n))}$. As $2\le p\le n$, we have $d\le2\log p$ and
  $n\le S\le(5+2\log n)n$, so $\ell(S)\ge\log n$,
  $\lambda(S)=O(\log\log n)$ and
  $\hat\tau(S)=O(nd(\log\log n)^2/\sqrt{\log n})$, which is $o(n)$ if
  $\log p=o(\sqrt{\log n}/(\log\log n)^2)$.
\end{proof}

The least $h$ with a nonzero
count is the optimum of \textsc{Directed Multiway Cut} with vertex
costs, and its count is the number of optimal solutions.

Reciprocity also counts the linear orders that a selection admits. Let
$E$ be a set of $n$ \emph{events}, each event $e$ with a nonempty finite
set $M_e$ of \emph{modes}, and let $N=\sum_{e\in E}\lvert M_e\rvert$. A
\emph{selection} $\sigma$ chooses a mode $\sigma(e)\in M_e$ for every event
$e$ and a value in $\bits$ for each of $b$ further Boolean variables, the
\emph{bits}. A \emph{precedence} is a pair $((e,\mu),(e',\mu'))$ with
$\mu\in M_e$ and $\mu'\in M_{e'}$; it is \emph{active} at $\sigma$ if
$\sigma(e)=\mu$ and $\sigma(e')=\mu'$, and a linear order of $E$ is
\emph{compatible} with $\sigma$ if $e$ comes strictly before $e'$ for every
active precedence, so no linear order is compatible with $\sigma$ if an
active precedence has $e=e'$.

\begin{corollary}[mode selections with conditional precedences]\label{cor:modes}
  Let $B\ge1$ and $C\ge1$ be fixed. Let $E$, the sets $M_e$, $N$ and $b$
  bits be as above, and let $A$ be a set of precedences. Let $\mathcal R$
  be a set of $r$ \emph{restrictions}, each a rational-valued function of
  at most $B$ of the indicators $\one[\sigma(e)=\mu]$ and the bits. Let
  $\mathcal K$ be a set of clauses on these indicators and bits. Let
  $\mathrm{wt}(\sigma)=\prod_{R\in\mathcal R}R(\sigma)$ if $\sigma$
  satisfies every clause of $\mathcal K$, and $\mathrm{wt}(\sigma)=0$
  otherwise. Let every pair $(e,\mu)$ with
  $\mu\in M_e$ have a cost $\kappa_{e,\mu}\in\{0,\dots,N^C\}$, and let
  $\kappa(\sigma)=\sum_{e\in E}\kappa_{e,\sigma(e)}$. If $\mathcal R$ and
  $\mathcal K$ together have a binary encoding of length
  $(N+b+r)^{O(1)}$, then, for every integer
  $h$, the following can be computed in polynomial space and time
  $2^{O(\hat\tau(N+b+r))}$:
  \begin{enumerate}[label=(\alph*)]
    \item\label{it:modes-selections} the sum of $\mathrm{wt}(\sigma)$
      over the selections $\sigma$ with $\kappa(\sigma)=h$ that have a
      compatible linear order;
    \item\label{it:modes-orders} the sum of $\mathrm{wt}(\sigma)$ times
      the number of linear orders of $E$ compatible with $\sigma$, over
      the selections $\sigma$ with $\kappa(\sigma)=h$.
  \end{enumerate}
\end{corollary}

\begin{proof}
  Take a variable $x_{e,\mu}$ for every $e\in E$ and $\mu\in M_e$, which
  stands for the indicator $\one[\sigma(e)=\mu]$, the bits, and, for every
  event $e$ with $M_e=\{\mu_1,\dots,\mu_k\}$, variables $y_{e,1},\dots,y_{e,k}$.
  Add the clauses $\neg x_{e,\mu}\vee\neg x_{e,\mu'}$ for $\mu\ne\mu'$,
  $\neg x_{e,\mu_j}\vee y_{e,j}$ for $j\in[k]$, $\neg y_{e,j-1}\vee
  y_{e,j}$ for $2\le j\le k$, $\neg y_{e,1}\vee x_{e,\mu_1}$ and
  $y_{e,k}\vee y_{e,k}$, and, for $2\le j\le k$, a constraint on
  $y_{e,j-1}$, $y_{e,j}$ and $x_{e,\mu_j}$ with value $0$ if $y_{e,j}=1$
  and $y_{e,j-1}=x_{e,\mu_j}=0$ and value $1$ otherwise. Fix the values
  of the variables $x_{e,\mu}$ of $e$, at most one of them~$1$. If
  $x_{e,\mu_i}=1$, then $y_{e,j}=\one[j\ge i]$ satisfies these
  constraints, and it is the only solution: the clauses force $y_{e,j}=1$
  for $j\ge i$, and if $j_0$ is the least $j$ with $y_{e,j}=1$, then
  $x_{e,\mu_{j_0}}=1$, by the clause $\neg y_{e,1}\vee x_{e,\mu_1}$ if
  $j_0=1$ and by the constraint of $j_0$ otherwise, so $j_0=i$. If all
  $x_{e,\mu}$ are $0$, the same argument shows that no $y_{e,j}$ is $1$,
  which the clause $y_{e,k}\vee y_{e,k}$ forbids. So the assignments with
  nonzero product correspond to the selections. Every restriction becomes
  a constraint on at most $B$ of the variables $x_{e,\mu}$ and the bits,
  and every clause of $\mathcal K$ a clause. For every restriction $R$, add
  a variable $z_R$ with the clause $z_R\vee z_R$; it forces $z_R=1$ and
  changes no product, and it makes the number of variables at least $r$
  even if restrictions have empty scope. The instance has $2N+b+r$
  variables, and its constraints other than clauses have at most
  $\max\{B,3\}$ variables each and total width at most $3N+Br$.

  Let $H$ be the directed graph on the pairs $(e,\mu)$, in which the
  vertex $(e,\mu)$ has the variable $x_{e,\mu}$, with an arc from
  $(e,\mu)$ to $(e',\mu')$ for every precedence of $A$; the graph $H$ has $N$
  vertices and possibly loops, and parallel arcs do not arise. At the
  assignment $\varphi$ of a selection $\sigma$, $D_\varphi$ has the
  vertices $(e,\sigma(e))$, one for every event, and its arcs are the
  active precedences. So the linear orders of $E$ compatible with $\sigma$
  correspond to the bijections $U_\varphi\to\{0,\dots,n-1\}$ that increase
  strictly along every arc of $D_\varphi$, whose number is
  $e_n(D_\varphi)$ in the notation of \eqref{eq:order-polynomials}, and
  one exists if and only if $D_\varphi$ has no directed cycle. Thus
  \ref{it:modes-selections} is $P_\Pi$ of
  \cref{thm:directed}\ref{it:directed-acyclic} with $t=0$, refined by
  cost by \cref{lem:size-cost} with $\{x_{e,\mu}\}$ in the role of its
  set $W$, $\theta_{x_{e,\mu}}=1$, the costs $\kappa_{e,\mu}$ and $N$.
  Here $S\le7N+b+(B+1)r=O(N+b+r)$, and $S\ge N+b+r$, so the
  instance has a binary encoding of length $S^{O(1)}$.

  For~\ref{it:modes-orders}, the proof of
  \cref{thm:directed}\ref{it:directed-acyclic}, applied to the instances
  $\cI[j,j']$ of \cref{lem:size-cost}, computes for every
  $q\in\{0,\dots,N\}$ the value at $q$ of
  $F_h(q)=\sum_\varphi(-1)^{\lvert U_\varphi\rvert}\bar\Omega_{D_\varphi}(q)\,\mathrm{wt}(\varphi)$,
  over the assignments $\varphi$ of the selections of cost~$h$, within
  the same bounds. By \eqref{eq:order-polynomials},
  $F_h(q)=\sum_{j=0}^{N}\binom qjE_{h,j}$ for
  $E_{h,j}=\sum_\varphi(-1)^{\lvert U_\varphi\rvert}e_j(D_\varphi)\,\mathrm{wt}(\varphi)$,
  and the computation at the end of the proof of \cref{lem:surjections}
  gives $E_{h,n}=\sum_{i=0}^{n}(-1)^{n-i}\binom niF_h(i)$. As
  $\lvert U_\varphi\rvert=n$ for every such $\varphi$, the sum
  of~\ref{it:modes-orders} is $(-1)^nE_{h,n}$.
\end{proof}

For a fixed bound on the numbers of modes, $N=O(n)$ and the bound is
$2^{O(\hat\tau(n+b+r))}$. This is $2^{o(n)}$ if
$b+r=o(n\sqrt{\log n}/(\log\log n)^2)$, for any number of precedences and
clauses.

The contribution of $r$ to the exponent can be reduced to
$r/\sqrt{\log(2+r)}$. That is, (a) and (b) can be computed in polynomial
space and time $2^{O(\hat\tau(N+b)+r/\sqrt{\log(2+r)})}$. This is
$2^{o(n)}$ if $N=O(n)$, $b=o(n\sqrt{\log n}/(\log\log n)^2)$ and
$r=o(n\sqrt{\log n})$. To see this, add the clause $z\vee\neg z$ for
every bit~$z$. Make each variable $z_R$ of the proof an auxiliary
variable with domain $\{1\}$ in the scope of $R$, instead of a variable
of a clause. Then every other variable lies in a clause or belongs to a
vertex of~$H$. So the set $X_\vee$ of \cref{cor:directed-width} contains
these $2N+b$ variables, and $S=3N+b$ there. The variables $z_R$ are
determined, as each lies in one wide constraint. The wide constraints are
the restrictions and the constraints on $y_{e,j-1}$, $y_{e,j}$ and
$x_{e,\mu_j}$. Their total width is $L\le3N+(B+1)r$, so $\mathcal R$ and
$\mathcal K$ have an encoding of length $(S+L)^{O(1)}$. Each wide
constraint has at most $\max\{B+1,3\}$ variables, which is at most
$(S+L)^{1/2}$ if $S+L\ge\max\{B+1,3\}^2$. Otherwise $N$, $b$ and $r$ are
bounded, and enumeration takes polynomial time. So
\cref{cor:directed-width} with $\varepsilon=1/2$ and $t=0$, refined by
cost by \cref{lem:size-cost} with the variables $x_{e,\mu}$ as its
set~$W$, gives~(a), and its proof, applied to the instances
$\cI[j,j']$, gives the values $F_h(q)$ and hence~(b), in time
$2^{O(\hat\tau(3N+b)+L/\sqrt{\log(2+L)})}$; here
$L/\sqrt{\log(2+L)}\le3N/\sqrt{\log(2+N)}+(B+1)r/\sqrt{\log(2+r)}$, as
$u/\sqrt{\log(2+u)}$ is nondecreasing and subadditive for $u\ge0$, and
$N/\sqrt{\log(2+N)}=O(\hat\tau(N))$.
Concurrently, Mundhra~\cite[Thm.~82.5]{Mundhra2026} finds a selection
with a compatible order, if one exists, deterministically in time
$2^{o(n)}N_0^{O(1)}$ for input length $N_0$, for bounded mode sets,
$b=O(n)$ and polynomially many restrictions; the preprint counts nothing and
states no space bound.

Reciprocity also counts arc sets; $(V(H),A)$ is the spanning subgraph
with arc set~$A$.

\begin{theorem}[acyclic, strongly connected, rooted and separating arc sets]\label{thm:arc-sets}
  Let $C$ be the constant of the arc costs, and let $H$ be a directed
  graph with $n\ge1$ vertices, arc costs and a list $E$ of $m\le n^C$
  arcs, loops and parallel arcs allowed. Let $r$ be
  a vertex, and let $W,T\subseteq V(H)$. For all integers $s$ and $h$ and each of the following
  properties, the number of sets $A\subseteq E$ with $|A|=s$ and
  $\kappa(A)=h$ that have the property can be computed in polynomial space and time
  $2^{O(\tau(n+m))}$:
  \begin{enumerate}[label=(\roman*)]
    \item\label{it:arc-sets-acyclic} $(V(H),A)$ has no directed cycle;
    \item\label{it:arc-sets-strong} $(V(H),A)$ is strongly connected;
    \item\label{it:arc-sets-rooted} every vertex is reachable from $r$ in
      $(V(H),A)$;
    \item\label{it:arc-sets-separated} no vertex of $T$ is reachable from
      a vertex of $W$ in $(V(H),A)$.
  \end{enumerate}
\end{theorem}

\begin{proof}
  Let $H'$ be the directed graph with vertex set $V(H)\cup E$ in which
  every arc $e\in E$ from $u$ to $v$ gives an arc from $u$ to $e$ and an
  arc from $e$ to $v$; it has $n+m$ vertices, $2m$ arcs, no loops and no
  parallel arcs. Take a variable $x_v$ for every vertex $v$ of $H'$ and
  the clause $x_v\vee x_v$ for every $v\in V(H)$, and apply
  \cref{thm:directed} with $t=0$ to $H'$, with \cref{lem:size-cost} for
  the set $\{x_e:e\in E\}$ in the role of its set $W$, $\theta_{x_e}=1$,
  the costs $\kappa_e$ and $N=n+m$. At an
  assignment $\varphi$ that satisfies the clauses, let $A$ be the set of
  arcs $e$ with $\varphi(x_e)=1$; then $D_\varphi$ arises from $(V(H),A)$
  by replacing every arc $e\in A$ by a directed path of length two through
  the vertex~$e$, and a loop by a directed cycle of length two. The
  directed cycles of the two graphs correspond, a vertex of $V(H)$ reaches
  another in $D_\varphi$ if and only if it does in $(V(H),A)$, and the vertex
  $e$ of an arc from $u$ to $v$ is reached from $u$ and reaches~$v$. So
  $(V(H),A)$ has no directed cycle, is strongly connected (and has a
  vertex, as $n\ge1$), has every
  vertex reachable from $r$, or has no vertex of $T$ reachable from a
  vertex of $W$ if and only if $D_\varphi$ has property
  \ref{it:directed-acyclic}, \ref{it:directed-strong},
  \ref{it:directed-rooted} or~\ref{it:directed-separated} of
  \cref{thm:directed}, with the same $W$ and $T$ in~\ref{it:directed-separated}. Here
  $\lvert X\rvert=n_{H'}=n+m$, $\lvert\cC_\vee\rvert=n$ and $m_{H'}=2m$, so
  the second bound of \cref{thm:directed} is $2^{O(\tau(n+m))}$, and the
  input has length $n^{O(1)}$ as $m\le n^C$.
\end{proof}

The complements of the sets of~\ref{it:arc-sets-acyclic} are the feedback
arc sets, and those of~\ref{it:arc-sets-separated} for $W=\{u\}$ and
$T=\{w\}$ are the directed $u$--$w$ arc cuts. So \cref{thm:arc-sets}
counts both by size and cost, also with parallel arcs.
Part~\ref{it:arc-sets-strong} counts the feasible solutions of
\textsc{Minimum Strongly Connected Spanning Subgraph}.

Reliability can be computed in the same way. Suppose that every arc $e$
works independently with a rational probability $\rho_e$ of binary length
$n^{O(1)}$. Use a constraint on $x_e$ with value $\rho_e$ at $x_e=1$ and
$1-\rho_e$ at $x_e=0$, in place of \cref{lem:size-cost}. In the same
time, this gives the probability that the working arcs form a spanning
subgraph with one of the following properties: it is strongly connected;
$r$ reaches every vertex in it; or no vertex of $T$ is reachable from a
vertex of $W$ in it. For $W=\{u\}$ and $T=\{w\}$, one minus the last
probability is the directed two-terminal reliability.

\paragraph{Hamiltonian cycles.}
Let $n\ge2$, and let $A$ be a set of $n$ arcs for which $(V(H),A)$ is
strongly connected. Every vertex is the tail and the head of arcs of $A$
that are not loops. As $|A|=n$, the set $A$ contains no loop, and every
vertex is the tail of exactly one arc and the head of exactly one arc
of~$A$. Hence $A$ is the arc set of vertex-disjoint directed cycles that
cover $V(H)$, and strong connectivity leaves only one cycle. Conversely,
the arc set of a directed Hamiltonian cycle has $n$ arcs and is strongly
connected. Hence \cref{thm:arc-sets}\ref{it:arc-sets-strong} with $s=n$
counts the directed Hamiltonian cycles of $H$ by cost, in polynomial
space and time $2^{O(\tau(n+m))}$. Here cycles that differ in a parallel
arc are distinct. The least $h$ with a nonzero count is the optimum of the
\textsc{Asymmetric Travelling Salesman Problem} with arc costs. Adding a
vertex with arcs of cost $0$ to and from every vertex turns the
Hamiltonian paths of $H$ into the Hamiltonian cycles of the new graph,
with the same costs. So they are counted in the same time (with $C+1$ in
place of~$C$).

This is a second proof, with a smaller exponent for sparse graphs. Let
$W$ be the largest arc cost; for our costs, $W\le n^C$, so the factor
$W^{O(1)}$ below is polynomial. Gaspers~\cite[Thm.~65]{Gaspers2026RingCSP}
computes the optimum for our costs on every directed graph,
deterministically in polynomial space and time
$2^{O(\hat\tau(n))}W^{O(1)}$. With $O(n\log^2n)$ arcs, he also computes
the number of Hamiltonian cycles of each cost in this time. Koana, Kumabe
and Nederlof~\cite[Thm.~1.2]{KoanaKumabeNederlof2026} decide existence
within the same bounds. Our bound is $2^{o(\hat\tau(n))}$ exactly when
$m=o(n\log\log\log n)$, and $2^{o(n)}$ only for
$m=o(n\sqrt{\log n}\,\log\log\log n/(\log\log n)^2)$, where Gaspers's
counts apply.

\section{Comparison with earlier algorithms}\label{sec:comparison}

\Cref{tab:connected-prior,tab:orders-prior} list, for the problems of
\cref{sec:connected-applications,sec:orders,sec:directed}, the fastest
earlier algorithms that we know of, with bounds in $n$, $m$, the number of
terminals or the size of the motif, including those that
PEAR~\cite{PEAR2026}, the author's database, listed when accessed on
26--28 December 2026. A bound without a citation and not marked ``by
enumeration'' is taken from PEAR, and all bounds listed for
\textsc{Feedback Arc Set}, \textsc{Directed Feedback Vertex Set} and
\textsc{Multicut} are for unit costs; PEAR has no entry for the directed
versions of connected and independent feedback vertex sets, for
reliability or for the dichromatic number. Our bounds are deterministic,
in polynomial space and for costs of $O(\log n)$ bits, and our algorithms
count the solutions, for \textsc{Multicut} by size and cost
(\cref{cor:all-multicuts}); \cref{cor:fas} counts linear orders and
\cref{thm:arc-sets} feedback arc sets. Most earlier algorithms find an
optimum and count no solutions. Those of Hajiaghayi and
Mittal~\cite{HajiaghayiMittal2026} allow longer costs: vertex costs of up
to $n/(\log n)^{O(1)}$ bits in polynomial space and edge costs of
$n^{1-\delta}$ bits; their deterministic algorithm with exponent
$O(n\log\log n/\sqrt{\log n})$ calls an algorithm of the Anthropic ETH
preprint~\cite{Claude2026ETH} that stores tables. They and Wu and Wang
count the subtrees of $G$ that contain given terminals; a connected set
$U$ is the vertex set of as many subtrees as $G[U]$ has spanning trees, so
these are not the counts of \cref{cor:connected-sets}. For dense graphs,
Hajiaghayi and Mittal reduce finding a connected vertex set to
$2^{O(n\log\log n/\sqrt{\log n})}$ spanning subgraphs with
$O(n(\log n)^{3/2})$ edges each, in at least one of which the set sought
is connected; this does not transfer counts.

Hajiaghayi and Mittal~\cite[Cor.~6.7]{HajiaghayiMittal2026} solve
\textsc{Connected Dominating Set}, \textsc{Connected Vertex Cover} and
\textsc{Node-Weighted Steiner Tree} in polynomial space with the exponent
$O(n(\log\log n)^3/\sqrt{\log n})$, for vertex costs of $O(\log n)$
bits. This covers \textsc{Steiner Tree} with unit edge costs. Their
exponent is larger than that of
\cref{cor:connected-sets}~\ref{it:connected-sets-n} by a factor
$\log\log n$. Their polynomial-space exponent for \textsc{Colorful Graph
Motif} is larger by the same factor than the exponent of the first bound
of \cref{cor:class-counts}. For $g\le n^{O(1)}$ terminal sets, their
polynomial-space exponent for \textsc{Group Steiner Tree} is
$\omega(\hat\tau(n+g))$. For
\textsc{Steiner Forest} with vertex costs, \cref{thm:steiner-forest}
allows any number of pairs and has a smaller bound than theirs for pairs
inside $p$ nets. For the problems of \cref{tab:orders-prior}, the fastest
algorithms that PEAR lists or that we found take time exponential in $n$
or in~$m$. There are two exceptions. Mundhra's algorithms~\cite{Mundhra2026}
are for unit costs, with no explicit bound and no counts. The randomised
algorithms of Kundu et al.\ work under their counting assumption. Their
exponents for \textsc{Strongly Connected Steiner Subgraph} and
\textsc{Directed Steiner Tree} exceed the exponent $\hat\tau(n)$ of
\cref{thm:strong-sets,cor:rooted-sets} by a factor of at least order
$(\log n)^{1/6}$.

Earlier algorithms are faster in the following cases. In more than
polynomial space, the exponent $O(n\log\log n/\sqrt{\log n})$ of
Hajiaghayi and Mittal for \textsc{Node-Weighted Steiner
Tree}~\cite[Cor.~6.8]{HajiaghayiMittal2026} and for \textsc{Steiner
Tree} with any edge and vertex costs of $n^{1-\delta}$
bits~\cite[Thm.~1.1]{HajiaghayiMittal2026} is smaller by a factor
$\log\log n$ than that of
\cref{cor:connected-sets}~\ref{it:connected-sets-n}, and, for fixed $r$,
by a factor of order $\log\log n$ than the exponent $\hat\tau(rn)$ of
\cref{cor:steiner-cost-values} for $r$ edge-cost values. The bound for the
least size of an odd cycle transversal that PEAR derives from the
reduction of Takazawa and Mizuno~\cite{TakazawaMizuno2018} has an exponent
smaller than that of \cref{cor:oct} by a factor $\log\log n$. For a
connected $u$--$w$ vertex separator with at most $k$ vertices, the
algorithm of Marx, O'Sullivan and Razgon~\cite{MarxOSullivanRazgon2013} in
time $f(k)(n+m)$ is faster than \cref{cor:connected-separators} for
fixed~$k$, and that of Moura, Ota and
Wakabayashi~\cite{MouraOtaWakabayashi2021} for $\mathrm{BCP}_2$ with unit
weights is faster than our count after \cref{cor:connected-partitions} if
a vertex cover with $\nu=o(\log n)$ vertices is given. The Steiner tree
bound of Wu and Wang is smaller than ours for $m/n=2^{o((\log\log n)^2)}$.
On graphs with at least $n\sqrt{\log n}$ edges, the bounds of Wu and Wang
for induced trees and paths, of Hajiaghayi and Mittal for an induced cycle
of largest weight and for connected feedback vertex sets, and of
Bj\"orklund et al.\ for the Tutte polynomial are smaller than ours, which
grow with~$m$. On a tournament, \cref{cor:fas} has the exponent
$O(n^2(\log\log n)^2/\sqrt{\log n})$, whereas PEAR lists \textsc{Kemeny
Rank Aggregation} (\textsc{Feedback Arc Set} with arc costs on a complete
directed graph) with the bound $2^nn^{O(1)}$. For edge costs on dense
graphs with boundedly many nets, the \textsc{Steiner Forest} algorithm of
Hajiaghayi and Mittal is faster than \cref{cor:steiner-forest-edges}. For
\textsc{Graph Motif} with motif size $s$, the algorithm of Bj\"orklund,
Kaski and Kowalik is faster for $s=o(n(\log\log n)^2/\sqrt{\log n})$;
counting is \#W[1]-hard with the motif size as parameter, even for
sets~\cite{JerrumMeeks2015}. Our statements cover neither costs that
depend on positions or distances, as in \textsc{Linear Arrangement},
\textsc{Bandwidth} and \textsc{Cutwidth}, nor costs of more than
$O(\log n)$ bits.

\begin{table}[tp]
  \centering
  \footnotesize
  \setlength{\tabcolsep}{3pt}
  \begin{tabular}{@{}>{\raggedright\arraybackslash}p{0.25\textwidth}>{\raggedright\arraybackslash}p{0.515\textwidth}>{\raggedright\arraybackslash}p{0.205\textwidth}@{}}
    \toprule
    Problem & Earlier algorithms & Here, statement\\
    \midrule
    CDS, CVC, NWST, vertex costs $n^{O(1)}$
    & $2^{O(n\log\log n/\sqrt{\log n})}$, and $2^{O(n/\sqrt{\log n})}$
    for $O(n)$ edges, rand., poly.~\cite{Gaspers2026RingCSP};
    CDS, unit costs: $2^{O(n(\log\log n)^2/\sqrt{\log n})}$, rand.,
    poly.~\cite{PrincipalIdeal2026CDS};
    $2^{O(n(\log\log n)^3/\sqrt{\log n})}$,
    poly.~\cite{HajiaghayiMittal2026}; without costs, also
    \textsc{Steiner Tree}: $2^{O(n(\log\log n)^3/\sqrt{\log n})}$,
    rand., hyp.~\cite{KunduEtAl2026}
    & $2^{O(\hat\tau(n))}$, \labelcref{cor:connected-sets}\\[2pt]
    \textsc{Steiner Tree}, edge and vertex costs of $n^{1-\delta}$ bits
    & $2^{O(n\log\log n/\sqrt{\log n})}$, large space, also for
    NWST~\cite[Cor.~6.8]{HajiaghayiMittal2026};
    $2^{O(n(\log\log n)^{3/2}/(\log n)^{1/8})}$,
    poly.~\cite{HajiaghayiMittal2026}; without costs:
    $2^{O(n\log(2+m/n)/\sqrt{\log n})}$, poly.,
    hyp.~\cite{WuWang2026FVS}
    & $2^{O(\hat\tau(n))}$, unit edge costs,
    \labelcref{cor:connected-sets}\\[2pt]
    \textsc{Steiner Tree}, vertex costs, $r$ edge-cost values
    & any edge and vertex costs of $n^{1-\delta}$ bits:
    $2^{O(n\log\log n/\sqrt{\log n})}$, large space, and
    $2^{O(n(\log\log n)^{3/2}/(\log n)^{1/8})}$,
    poly.~\cite[Thm.~1.1]{HajiaghayiMittal2026}
    & $2^{O(\hat\tau(rn))}$,
    \labelcref{cor:steiner-cost-values}\\[2pt]
    \textsc{Group Steiner Tree}, $g$ terminal sets
    & $2^{O(n(\log\log n)^{3/2}/(\log n)^{1/8}+g(\log\log
    n)^3/\sqrt{\log n})}$, edge costs, poly.~\cite{HajiaghayiMittal2026}
    & $2^{O(\hat\tau(n+g))}$, vertex costs,
    \labelcref{cor:connected-sets}\\[2pt]
    Induced trees, induced paths, counted by size
    & $2^{O(\hat\tau(n))}$, poly., hyp.~\cite{WuWang2026FVS}
    & $2^{O(\hat\tau(n)+m/\sqrt{\log(2+m)})}$, $2^{O(\tau(n+m))}$,
    \labelcref{cor:connected-sets,cor:sigma-rho}\\[2pt]
    Induced cycle of largest weight
    & $2^{O(n(\log\log n)^{3/2}/(\log n)^{1/8})}$, weights of
    $n^{1-\delta}$ bits, poly.~\cite{HajiaghayiMittal2026}; longest:
    $O(1.7347^n)$~\cite{FominTodincaVillanger2015}
    & as above, \labelcref{cor:sigma-rho}\\[2pt]
    \textsc{Colorful Graph Motif}
    & $2^{O(n(\log\log n)^3/\sqrt{\log n})}$,
    poly.~\cite{HajiaghayiMittal2026}; size-$s$ motifs:
    $2^sn^{O(1)}$, rand., poly.~\cite{BjorklundKaskiKowalik2016}
    & $2^{O(\hat\tau(n))}$, \labelcref{cor:class-counts}\\[2pt]
    \textsc{Odd Cycle Transversal}, least size
    & $2^{O(n\log\log n/\sqrt{\log n})}$~\cite{PEAR2026}, through
    \cite{TakazawaMizuno2018,Claude2026ETH}; by solution size $k$:
    $2^{O(k(\log\log k)^4/\sqrt{\log k})}$~\cite[Thm.~6.7]{Mundhra2026}
    & $2^{O(\hat\tau(n))}$, costs, \labelcref{cor:oct}\\[2pt]
    Connected FVS
    & $2^{O(n(\log\log n)^{5/3}/(\log n)^{1/6})}$, weights of
    $n^{1-\delta}$ bits, poly.~\cite{HajiaghayiMittal2026}
    & $2^{O(\hat\tau(n)+m/\sqrt{\log(2+m)})}$, $2^{O(\tau(n+m))}$,
    \labelcref{rem:connected-fvs}\\[2pt]
    \textsc{Steiner Forest}, vertex costs, any number of pairs
    & $2^{n-t}$ for $t$ terminals, poly., by enumeration; pairs inside $p$ nets, edge and
    vertex costs of $n^{1-\delta}$ bits:
    $2^{O(pn(\log\log n)^{3/2}/(\log n)^{1/8})}$,
    poly.~\cite{HajiaghayiMittal2026}
    & $2^{O(\hat\tau(n))}$, $2^{O(\tau(n+m))}$,
    \labelcref{thm:steiner-forest}\\[2pt]
    \textsc{Steiner Forest}, edge costs, any number of pairs
    & $3^n$, exp.~\cite{HajiaghayiMittal2026}; $2^m$, poly.;
    $2^{O(t)}$ for $t$ terminals, exp.~\cite{FeldmannLampis2025}
    & $2^{O(\tau(n+m))}$,
    \labelcref{cor:steiner-forest-edges}\\[2pt]
    \textsc{Node Multiway Cut}, $p$ terminals
    & unit costs, by cut size $k$: $2^{o(k)}$~\cite[Thm.~8.2]{Mundhra2026};
    $p=2$, signed weighted count of the least separators:
    $2^{o(k)}$~\cite[Thm.~73.1]{Mundhra2026}; no PEAR entry
    & $2^{O(\hat\tau(n))}$, \labelcref{cor:connected-separators}\\[2pt]
    Tutte polynomial
    & $3^n$, poly., and the number of connected vertex sets, at most
    $2^n$, in time and space~\cite{BjorklundEtAl2008Tutte}; on
    $(x-1)(y-1)=q$, $q\ge1$ an integer, $y\ne1$, bounded degree:
    $2^{O(\hat\tau(n))}$~\cite[Thm.~7.10]{Bhattacharjee2026Potts}
    & $2^{O(\tau(n+m))}$, \labelcref{cor:tutte}\\[2pt]
    \bottomrule
  \end{tabular}

  \smallskip
  \begin{minipage}{\textwidth}
    \footnotesize\raggedright
    \emph{Marks:} rand., randomised with one-sided error (the others are
    deterministic); poly., polynomial space; exp., exponential space; large
    space, space bounded only by the running time; no mark, no space bound
    in the source; hyp., under a hypothesis that the authors attribute to
    the OpenAI ETH preprint~\cite{OpenAI2026ETH}: a tensor-contraction bound
    for Wu and Wang, and a bound $2^{O(N(\log\log N)^2/\sqrt{\log N})}$ on
    counting the satisfying assignments of a CNF formula of fixed width
    with $N$ variables for Kundu et al. CDS, CVC, NWST and FVS stand for \textsc{Connected
    Dominating Set}, \textsc{Connected Vertex Cover}, \textsc{Node-Weighted
    Steiner Tree} and \textsc{Feedback Vertex Set}, and $\delta>0$ is any
    constant.
  \end{minipage}
  \caption{Earlier algorithms and ours for the problems of
    \cref{sec:component-polynomial,sec:connected-applications}, for $n$
    vertices and $m$ edges, up to factors polynomial in the input length;
  sources and provenance are given in \cref{sec:comparison}.}
  \label{tab:connected-prior}
\end{table}

\begin{table}[tp]
  \centering
  \footnotesize
  \setlength{\tabcolsep}{3pt}
  \begin{tabular}{@{}>{\raggedright\arraybackslash}p{0.25\textwidth}>{\raggedright\arraybackslash}p{0.515\textwidth}>{\raggedright\arraybackslash}p{0.205\textwidth}@{}}
    \toprule
    Problem & Earlier algorithms & Here, statement\\
    \midrule
    \textsc{Permutation CSP}, arity $B$, $r$ constraints
    & $2^n$ for $B\le3$; nothing significantly below $2^{O(n\log n)}$
    known for $B=4$~\cite{KimGoncalves2013}; with modes, decision:
    $2^{o(n)}$~\cite[Thm.~82.5]{Mundhra2026}
    & $2^{O(\hat\tau(n+r))}$, \labelcref{thm:order-csp}; modes,
    \labelcref{cor:modes}\\[2pt]
    \textsc{Feedback Arc Set}
    & $2^n$, exp.~\cite{BodlaenderEtAl2012Ordering};
    $1.9977^m$, poly., through directed FVS~\cite{Razgon2007DFVS};
    $2^{o(m)}$, through~\cite[Cor.~82.8]{Mundhra2026}
    & $2^{O(\tau(n+m))}$, orders, \labelcref{cor:fas};
    arc sets, \labelcref{thm:arc-sets}\\[2pt]
    Directed FVS
    & $1.9977^n$, poly.~\cite{Razgon2007DFVS}; least size:
    $2^{o(n)}$~\cite[Cor.~82.10]{Mundhra2026}
    & $2^{O(\hat\tau(n))}$, \labelcref{cor:dfvs}\\[2pt]
    \textsc{Minimum $k$-Cut}, $k$ part of the input
    & $(2-\varepsilon)^n$ for a constant $\varepsilon>0$, unit costs, and
    $2^{n+o(n)}$~\cite{LokshtanovEtAl2023kCut}; $2^m$, poly.
    & $2^{O(\tau(n+m))}$, \labelcref{cor:partitions}\\[2pt]
    \textsc{Multiway Cut}, $p$ terminals
    & $3^n$, unit costs, exp., through \textsc{Correlation Clustering};
    $p^n$ and $2^m$, poly., by enumeration; unit costs, by cut size $k$:
    $2^{o(k)}$~\cite[Thm.~8.2]{Mundhra2026}
    & $2^{O(\tau(n+m))}$, \labelcref{cor:edge-multiway-cuts}\\[2pt]
    \textsc{Directed Multiway Cut}, vertex costs, $p$ terminals
    & $1.9967^{n-p}$, unit costs, poly.~\cite[Thm.~10]{Xiao2026DMC};
    $1.9985^{n-p}$, poly.~\cite[Thm.~12]{Xiao2026DMC}
    & $2^{O(\hat\tau(n\lceil\log p\rceil))}$,
    \labelcref{cor:directed-multiway-cuts}\\[2pt]
    \textsc{Multicut}, $p$ pairs
    & $3^n$, exp., through \textsc{Correlation Clustering}; $2^m$, poly.
    & $2^{O(\tau(n+m+p))}$, all solutions, \labelcref{cor:all-multicuts}\\[2pt]
    \textsc{Correlation Clustering}, $m$ labelled pairs
    & $2^n$, unit costs, and $3^n$, exp.; $2^m$, unit costs, poly.
    & $2^{O(\tau(n+m))}$, \labelcref{cor:partitions}\\[2pt]
    Successive vertex orderings, counted
    & $O(n2^n)$ arithmetic operations~\cite{AgrawalErturkLouis2026}
    & $2^{O(\hat\tau(n))}$, \labelcref{cor:successive-orderings}\\[2pt]
    Directed connected and independent FVS; acyclic $k$-colourings
    & $2^n$, resp.\ $k^n$, poly., by enumeration; colourings: $2^n$
    \cite{BjorklundEtAl2007Subset}
    & $2^{O(\hat\tau(n))}$, \labelcref{cor:directed-counts}\\[2pt]
    Acyclic $k$-colourings, every $k$; partitions into $i$ strongly
    connected sets, $m$ arcs
    & $k^n$, resp.\ $i^n$, poly., by enumeration; $2^n$, exp., by subset
    convolution~\cite{BjorklundEtAl2007Subset}
    & $2^{O(\tau(n+m))}$, \labelcref{cor:directed-colourings}\\[2pt]
    Node-weighted \textsc{Strongly Connected Steiner Subgraph}
    & least number of arcs: $2^n$, exp.~\cite{JabalAmeliEtAl2026SCSS};
    $2^{O(n(\log\log n)^2/(\log n)^{1/3})}$, unit costs, rand.,
    hyp.~\cite{KunduEtAl2026}; $2^{n-t}$ for $t$ terminals, poly., by enumeration
    & $2^{O(\hat\tau(n))}$, \labelcref{thm:strong-sets}\\[2pt]
    Node-weighted \textsc{Directed Steiner Tree}
    & $2^{0.457n}$, rand., poly.~\cite{Gaspers2026MLS};
    $2^{O(n/(\log n)^{1/4})}$, unit costs, rand.,
    hyp.~\cite{KunduEtAl2026}; $2^t$ for $t$ terminals, unit costs, poly.
    & $2^{O(\hat\tau(n))}$, \labelcref{cor:rooted-sets}\\[2pt]
    \textsc{Minimum Strongly Connected Spanning Subgraph}
    & $2^n$, unit costs, exp.~\cite{JabalAmeliEtAl2026SCSS}; $2^m$,
    poly.
    & $2^{O(\tau(n+m))}$, \labelcref{thm:arc-sets}\\
    \bottomrule
  \end{tabular}
  \caption{Earlier algorithms and ours for the problems of
    \cref{sec:orders,sec:directed}, for $n$ vertices and $m$ edges or
    arcs, up to factors polynomial in the input length; marks and
  abbreviations as in \cref{tab:connected-prior}.}
  \label{tab:orders-prior}
\end{table}

\section{Wide constraints in Tandon's construction}\label{sec:wide}

\Cref{thm:tandon-width} adds to the order-invariant constraints of
\cref{thm:tandon} \emph{wide} constraints on Boolean and auxiliary
variables, counted by total width as in \cref{thm:engine}. Its proof
works inside the construction of \cref{sec:own-encoding}, which follows
Tandon~\cite{Tandon2026}, so it does not follow from the statement of
\cref{thm:tandon}. Only \cref{cor:components-width,cor:directed-width}
and the bounds that use them need this section. These are the first
bounds of
\cref{cor:connected-sets}~\ref{it:connected-sets-nm}, of the second count
of \cref{cor:connected-partitions} and of \cref{rem:connected-fvs}; the
bounds of \cref{cor:sigma-rho} and of the text after it up to
\cref{cor:class-counts}; the bounds
$2^{O(\psi_d(S)+t\ell(S))}$ of \cref{thm:components-clauses,cor:directed-clauses}, hence those
for $d\ge3$ of \cref{lem:vertex-encoding}\ref{it:vertex-encoding-clauses}
and of \cref{sec:connected-clauses}; those of
\cref{lem:vertex-encoding}\ref{it:vertex-encoding-wide}; and the bound
after \cref{cor:modes} in~$r$. \Cref{rem:comparison-circuits,rem:implied-comparisons,prop:max-items-bounds}
also state variants of \cref{thm:tandon-width}. All other results use only
the statement of \cref{thm:tandon}.

\begin{definition}[order constraints and wide constraints]\label{def:wide}
  Let $\cI$ be an instance of Ring CSP over $\Q$ whose variables are
  \emph{integer variables}, with intervals of integers as domains, and
  \emph{auxiliary variables}, with arbitrary finite domains. Let every
  constraint of $\cI$ be an \emph{order constraint}, that is, an
  order-invariant constraint on integer variables, or a \emph{wide
  constraint}, a constraint on auxiliary variables and on integer variables
  with domain $\bits$. The auxiliary variables are \emph{determined} if,
  for every assignment $a$ of the integer variables, all extensions of $a$
  at which every wide constraint is nonzero agree on every auxiliary
  variable that lies in at least two wide constraints.
\end{definition}

Auxiliary variables that lie in one wide constraint each are determined,
and so are counters whose values are functions of the Boolean variables,
such as the prefix sums in the proofs of
\cref{sec:connected-applications}.

For integers $S\ge1$, $L\ge0$ and $B_{\rm w}\ge0$ let
\[
  \ell_{\rm w}(S,L,B_{\rm w})=\log\Bigl(2+\frac{S+L}{\max\{B_{\rm w},(S+L)^{4/5}\}}\Bigr)
  =\log\bigl(2+\min\{(S+L)/B_{\rm w},(S+L)^{1/5}\}\bigr),
\]
with $(S+L)/0=\infty$. The function $\ell_{\rm w}$ is nondecreasing in $S$ and in $L$ and
nonincreasing in~$B_{\rm w}$, and at most $\log(2+S+L)$. If $B_{\rm w}\le(S+L)^{1-\varepsilon}$
for some $\varepsilon\in(0,1]$, then, with $\kappa=\min\{\varepsilon,1/5\}$,
$\ell_{\rm w}(S,L,B_{\rm w})\ge\log(2+(S+L)^\kappa)\ge\kappa\log(2+S+L)$, as
$(2+y)^\kappa\le2^\kappa+y^\kappa\le2+y^\kappa$ for $y\ge0$.
With $\lambda=\lambda(S)$ and $\ell_{\rm w}=\ell_{\rm w}(S,L,B_{\rm w})$, let
\[
  E_{\rm w}(S,L,B_{\rm w})=\frac{S\lambda^2+L}{\sqrt{\ell_{\rm w}}}
  \quad\text{and}\quad
  E'_{\rm w}(S',S,L,B_{\rm w})=\frac{S'\lambda^2/\log(2\lambda)+L}{\sqrt{\ell_{\rm w}}}
  \quad\text{for integers $S'\ge S$;}
\]
in a statement that fixes $S$, $L$ and $B_{\rm w}$ we write $E_{\rm w}$
and $E'_{\rm w}(S')$.

\begin{lemma}[exponents with wide constraints]\label{lem:wide-exponents}
  Let $\varepsilon>0$ and $c\ge1$ be fixed, and let $S\ge1$, $L\ge0$,
  $B_{\rm w}\ge0$ and $S'$ be integers with
  $B_{\rm w}\le(S+L)^{1-\varepsilon}$ and $S\le S'\le c(S+L)^c$. Then
  $E_{\rm w}=O(\hat\tau(S)+L/\sqrt{\log(2+L)})$ and
  $E'_{\rm w}(S')=O(\tau(S')+L/\sqrt{\log(2+L)})$.
\end{lemma}

\begin{proof}
  The lower bound on $\ell_{\rm w}$ above, with $\min\{\varepsilon,1\}$ in
  place of $\varepsilon$, gives $\ell_{\rm w}\ge\kappa\log(2+S+L)$ for
  $\kappa=\min\{\varepsilon,1/5\}$. Hence
  $L/\sqrt{\ell_{\rm w}}\le L/\sqrt{\kappa\log(2+L)}$, and, as
  $\ell(S)\le\log(S+2)+1\le2\log(2+S+L)$, also
  $S\lambda^2/\sqrt{\ell_{\rm w}}\le\sqrt{2/\kappa}\,\hat\tau(S)$. For
  $E'_{\rm w}(S')$, we have
  $\ell(S')\le\log(c(S+L)^c+2)+1\le c''\log(2+S+L)$ with
  $c''=c+2+\log(c+2)$, as $\log(2+S+L)\ge1$. The function
  $y\mapsto y^2/\log(2y)$ is nondecreasing for $y\ge1$, and
  $2\le\lambda(S)\le\lambda(S')$, so
  $S'\lambda(S)^2/\log(2\lambda(S))\le
  S'\lambda(S')^2/\log(2\lambda(S'))=\tau(S')\sqrt{\ell(S')}\le
  \tau(S')\sqrt{c''\ell_{\rm w}/\kappa}$.
\end{proof}

The next definition collects the hypotheses of \cref{thm:tandon-width}
on the instance and on the way in which it is given.

\begin{definition}[encoded instance with wide constraints]\label{def:wide-encoded}
  Let $B\ge1$ and $C\ge1$ be fixed. An \emph{encoded instance with wide
  constraints} is an instance $\cI$ as in \cref{def:wide} with determined
  auxiliary variables and $n_0$ integer variables, each with an interval
  of integers between $0$ and $n_0^{C}$ as its domain, with the following
  data. Its order constraints are $m_0$ comparisons and $r$ further
  constraints on at most $B$ variables each, with a binary encoding of
  length $n_0^{O(1)}$; we write $S=n_0+r$. Its wide constraints have total
  width $L$ and largest width~$B_{\rm w}$. They are given by a
  description of length $(n_0+L)^{O(1)}$. For every wide constraint~$c$,
  the description lists its scope, the domain size of each auxiliary
  variable $x$ in it (with domain $\{0,\dots,\lvert\Dom_x\rvert-1\}$), and
  an integer $q_c\ge1$ of $(n_0+L)^{O(1)}$ bits such that $q_cf_c$ takes
  integer values. Every value $q_cf_c(a)$ is computed from the
  description in time $(n_0+L)^{O(1)}$.
\end{definition}

\begin{theorem}[order constraints and wide constraints]\label{thm:tandon-width}
  Let $B\ge1$ and $C\ge1$ be fixed, and let $\cI$ be an encoded instance
  with wide constraints, with $n_0$, $m_0$, $S$, $L$ and $B_{\rm w}$ as in
  \cref{def:wide-encoded}. Then $Z(\cI)$ can be computed in space
  $(n_0+L)^{O(1)}$, in time $2^{O(E_{\rm w})}$ and in time
  $2^{O(E'_{\rm w}(S+m_0))}$. If $B_{\rm w}\le(S+L)^{1-\varepsilon}$ for a
  fixed $\varepsilon>0$, these times are
  $2^{O(\hat\tau(S)+L/\sqrt{\log(2+L)})}$ and
  $2^{O(\tau(S+m_0)+L/\sqrt{\log(2+L)})}$.
\end{theorem}

\Cref{sec:wide-proof} proves \cref{thm:tandon-width}; the proof uses
\cref{lem:network,lem:truncation} there and the reductions of
\cref{enc:reduction-fixed,enc:reduction}, which are stated in
\cref{enc:uses} and proved in \cref{sec:own-encoding}.

The last sentence of \cref{thm:tandon-width} follows from the first by
\cref{lem:wide-exponents}, which applies as
$m_0\le n_0^{O(1)}$ by the encoding, so $S+m_0\le c(S+L)^c$ for a
constant~$c$. The exponent $E_{\rm w}$ has the form
of the exponent $L/\sqrt{\log(2+L/B_{\rm w})}$ of \cref{thm:engine}, with $S+L$ in
place of $L$ under the logarithm and $\max\{B_{\rm w},(S+L)^{4/5}\}$ in place
of~$B_{\rm w}$. The term $S\lambda^2/\sqrt{\ell_{\rm w}}$ of $E_{\rm w}$ is $o(S)$ only if
$\ell_{\rm w}/\lambda^4\to\infty$, that is, only if
$(S+L)/B_{\rm w}\ge2^{\omega(\lambda^4)}$. If $B_{\rm w}\le(S+L)^{1-\varepsilon}$, the term
$L/\sqrt{\log(2+L)}$ is at most the exponent of \cref{thm:engine} for the
wide constraints alone, at least a constant fraction of it if $L\ge S$,
and $O(\hat\tau(S))$ if $L<S$. For wide constraints of bounded width,
\cref{thm:tandon} applies to $\cI$ directly, with the auxiliary variables
as integer variables and, in every wide constraint, a variable with domain
$\{j\}$ for every value $j$ of its variables, but the exponent
$\hat\tau(S+L)$ of \cref{thm:tandon} then has the further factor $\lambda(S+L)^2$ in the term in~$L$.

\Cref{thm:tandon-width} extends to auxiliary variables that the integer
variables do not determine, at a cost that grows with the number of their
possible values.

\begin{proposition}[auxiliary variables that are not determined]\label{rem:not-determined}
  Let $B\ge1$ and $C\ge1$ be fixed, and let $\cI$ be as in
  \cref{def:wide-encoded} except that its auxiliary variables need not be
  determined. Let $\mu\ge0$ be the least number such that, for every
  assignment $a$ of the integer variables, the extensions of $a$ at which
  every wide constraint is nonzero have at most $2^\mu$ distinct
  restrictions to the auxiliary variables that lie in at least two wide
  constraints. Then the bounds of \cref{thm:tandon-width} hold with
  $L+\lambda(S)\mu$ in place of $L$ in the numerators of $E_{\rm w}$ and
  $E'_{\rm w}(S+m_0)$, so with times
  $2^{O(\hat\tau(S)+(L+\lambda(S)\mu)/\sqrt{\log(2+L)})}$ and
  $2^{O(\tau(S+m_0)+(L+\lambda(S)\mu)/\sqrt{\log(2+L)})}$ if
  $B_{\rm w}\le(S+L)^{1-\varepsilon}$ for a fixed $\varepsilon>0$.
\end{proposition}

\begin{proof}
  The proof of \cref{thm:tandon-width} in \cref{sec:wide-proof}, with
  $\mu'\le\lvert U\rvert+\mu+J\lceil\log\pi\rceil+1$ there and
  \ref{enc:R-instances} and \ref{enc:F-instances}, gives these bounds; that
  proof is written for this case.
\end{proof}

Here $\mu=0$ if and only if the auxiliary variables are determined, and then
\cref{rem:not-determined} is \cref{thm:tandon-width}.

With Boolean variables as integer ones, \cref{thm:tandon-width} adds
wide constraints to \cref{thm:components}.

\begin{corollary}[component polynomial with wide constraints]\label{cor:components-width}
  Let $t\ge1$. Let $\cI$ be an instance of
  Ring CSP over $\Q$ with a set $X$ of variables, in which the constraints
  of a set $\cC_\vee\subseteq\cC$ are clauses on Boolean variables. Let
  the graphs $G_i$, the numbers $n$ and $m$ and the variables $x^i_v$,
  now Boolean variables in $X$, be as in \cref{thm:components}. Let
  $X_\vee$ consist of the variables $x^i_v$ and the variables of the
  clauses, and let $S=n+\lvert X_\vee\rvert$. Let the variables outside
  $X_\vee$ be determined as in \cref{def:wide}, with the variables of
  $X_\vee$ as integer variables and the constraints outside $\cC_\vee$ as
  wide constraints, and let these constraints have total width $L$ and
  largest width $B_{\rm w}$ and be given as in \cref{def:wide-encoded}, with
  $(S+L)^{O(1)}$ in place of $(n_0+L)^{O(1)}$. Then the component
  polynomial of \cref{thm:components} can be computed in space
  $(S+L)^{O(1)}$, in time $2^{O(E_{\rm w}+t\ell(S))}$ and in time
  $2^{O(E'_{\rm w}(S+\lvert\cC_\vee\rvert+m)+t\ell(S))}$.
  If $B_{\rm w}\le(S+L)^{1-\varepsilon}$ for a fixed $\varepsilon>0$, these times are
  $2^{O(\hat\tau(S)+L/\sqrt{\log(2+L)}+t\ell(S))}$ and
  $2^{O(\tau(S+\lvert\cC_\vee\rvert+m)+L/\sqrt{\log(2+L)}+t\ell(S))}$.\label{rem:several-graphs-width}
\end{corollary}

\begin{proof}
  A clause takes only the values $0$ and $1$, so repeated clauses can be
  removed; then $\lvert\cC_\vee\rvert\le4\lvert X_\vee\rvert^2$. Follow
  the proof of \cref{thm:components}, which deletes the graphs without
  vertices, so that $t\le n$, with these changes. The
  constraints outside $\cC_\vee$ become wide constraints: they keep their
  scopes and values and need no variable~$\bot$. The variables of
  $X_\vee$, their negations, $\bot$, $\top_1,\dots,\top_t$ and the colour
  variables are the integer variables, the other variables of $X$ are
  auxiliary, and the further variables with domain $\{0\}$ are left out;
  the negations and their constraints are needed only for the variables of
  the clauses. Then there are $n_0\le2(n+\lvert X_\vee\rvert)+t+1$ integer
  variables, with domains in $\{0,\dots,\max_in_i+2\}$ and
  $\max_in_i+2\le n_0$, and the order constraints are
  $\lvert\cC_\vee\rvert+2m$ comparisons and at most $\lvert X_\vee\rvert+n$
  further constraints on at most $5$ variables each. So the parameter
  $n_0+r$ of \cref{thm:tandon-width} lies between $S$ and $O(S)$,
  and the order constraints have a binary encoding of length
  $n_0^{O(1)}$. The added integer variables lie in no wide constraint, so
  the auxiliary variables are determined. The wide constraints keep total
  width $L$ and largest width $B_{\rm w}$, so, as $\ell_{\rm w}$ is nondecreasing in
  its first argument, the bounds of \cref{thm:tandon-width} for
  $\cI_{\mathbf q}$ are those of the statement without $t\ell(S)$; if
  $B_{\rm w}\le(S+L)^{1-\varepsilon}$, then $B_{\rm w}\le(n_0+r+L)^{1-\varepsilon}$, and
  the last sentence of \cref{thm:tandon-width} gives those of the last
  sentence. Apply \cref{thm:tandon-width} to
  $\cI_{\mathbf q}$ for every $\mathbf q$, and interpolate as in the proof
  of \cref{thm:components}, one coefficient at a time, from the
  $2^{O(t\ell(S))}$ values $Z(\cI_{\mathbf q})$, each with $(S+L)^{O(1)}$
  bits by~\eqref{enc:integer}.
\end{proof}

For an instance of \cref{thm:components}, the clause $x\vee\neg x$ for
every $x\in X$ has value~$1$ and makes $X_\vee=X$, with no variable
outside~$X_\vee$. If $\lvert X\rvert+n\ge B^2$, \cref{cor:components-width}
with $\varepsilon=1/2$ therefore computes $P_\cI$ in polynomial space and
in time
$2^{O(\hat\tau(\lvert X\rvert+n)+L/\sqrt{\log(2+L)}+t\ell(\lvert X\rvert+n))}$,
in which the total width $L$ no longer enters~$\hat\tau$; if
$\lvert X\rvert+n<B^2$, enumeration of the at most $2^{B^2}$ assignments
takes polynomial time.

The same changes apply to the instances of \cref{thm:directed}.

\begin{corollary}[selected directed subgraphs with wide constraints]\label{cor:directed-width}
  Let $t\ge0$. Let $\cI$, $X$,
  $\cC_\vee$, the graphs $G_1,\dots,G_t$, the variables $x^i_v$, now
  Boolean variables in $X$, and the numbers $n=n_1+\dots+n_t$ and
  $m=m_1+\dots+m_t$ be as in \cref{cor:components-width}, and let $H$,
  $n_H$, $m_H$, $r$, $W$, $T$, the variables $x_v$, now Boolean variables in
  $X$, and the polynomials $P_\Pi$ be as in \cref{thm:directed}. Let
  $X_\vee$ consist of the variables $x^i_v$, the variables $x_v$ and the
  variables of the clauses, and let $S=n+n_H+\lvert X_\vee\rvert$. Let the
  variables outside $X_\vee$ be determined, and let the constraints
  outside $\cC_\vee$ have total width $L$ and largest width $B_{\rm w}$ and be
  given, as in \cref{cor:components-width}. Then, for each property $\Pi$ of
  \cref{thm:directed}\ref{it:directed-acyclic} to
  \ref{it:directed-separated}, the polynomial $P_\Pi$ can be computed in
  space $(S+L)^{O(1)}$, in time $2^{O(E_{\rm w}+t\ell(S))}$ and in time
  $2^{O(E'_{\rm w}(S+\lvert\cC_\vee\rvert+m+m_H)+t\ell(S))}$.
  If $B_{\rm w}\le(S+L)^{1-\varepsilon}$ for a fixed $\varepsilon>0$, these times are
  $2^{O(\hat\tau(S)+L/\sqrt{\log(2+L)}+t\ell(S))}$ and
  $2^{O(\tau(S+\lvert\cC_\vee\rvert+m+m_H)+L/\sqrt{\log(2+L)}+t\ell(S))}$.
\end{corollary}

\begin{proof}
  Follow the proof of \cref{thm:directed}, which deletes the graphs $G_i$
  without vertices, so that $t\le n$. Make the changes of the proof of
  \cref{cor:components-width}, including the removal of repeated clauses,
  so that $\lvert\cC_\vee\rvert\le4\lvert X_\vee\rvert^2$. The at most
  $n_H$ clauses added in~\ref{it:directed-separated} are on variables
  $x_v$, which lie in~$X_\vee$. The integer variables now also include
  $\top_H$, the variables $\alpha_v$ and $\beta_v$, the variables
  $\gamma^\pm_v$ in \ref{it:directed-cyclic} and~\ref{it:directed-strong},
  and the at most two further variables of each part. The variables with
  domain $\{0\}$ that lie in no constraint are left out. So there are
  $n_0\le2\lvert X_\vee\rvert+2n+4n_H+t+4$ integer variables, with
  domains in $\{0,\dots,d\}$ for $d=\max\{n_1,\dots,n_t,n_H+1\}+2$.
  Moreover $d\le n_0$, as there are at least $2n_i$ colour variables
  besides $\bot$, and at least $2n_H+2$ variables $\alpha_v$, $\beta_v$,
  $\bot$ and~$\top_H$. The order constraints are at most
  $\lvert\cC_\vee\rvert+n_H+2m+3m_H$ comparisons and at most
  $\lvert X_\vee\rvert+n+n_H$ further constraints, on at most $8$
  variables each. There is one further constraint for each negation and
  each vertex of the graphs $G_i$ and of~$H$. These constraints are
  order-invariant by the proofs of \cref{thm:components,thm:directed}.
  The constraints of the vertices of $H$ in~\ref{it:directed-acyclic} take
  the value $-1$. This is allowed, as an order constraint of
  \cref{def:wide} may take any rational values. As in the proof of \cref{cor:components-width}, the
  parameter $n_0+r$ of \cref{thm:tandon-width} lies between $S$ and
  $O(S)$, the order constraints have a binary encoding of length
  $n_0^{O(1)}$, as $m_i\le n_i^2$ and $m_H\le n_H^2$, the auxiliary
  variables are determined, the wide constraints keep total width $L$
  and largest width~$B_{\rm w}$, and so every value $Z$ is computed within
  the bounds of the statement without the term $t\ell(S)$ and has
  $(S+L)^{O(1)}$ bits by~\eqref{enc:integer}. The
  interpolation at the end of the proof of \cref{thm:directed}, one
  coefficient at a time from the values at the at most $(S+1)^{t+2}$ grid
  points, gives the space and the term $t\ell(S)$.
\end{proof}

\begin{proposition}[values modulo an integer]\label{rem:residues}
  Let $M\ge2$ be an integer. \Cref{thm:tandon,thm:tandon-width,thm:components}
  and \cref{cor:components-width,cor:directed-width} hold, with the same
  bounds, for instances of Ring CSP over $\Z/M\Z$ whose constraint values
  are given as residues, if $\log M$ is at most a polynomial in $n_0$ for
  \cref{thm:tandon,thm:tandon-width}, in $S$ for \cref{thm:components} and
  in $S+L$ for \cref{cor:components-width,cor:directed-width}, the polynomials then having coefficients in $\Z/M\Z$.
\end{proposition}

\begin{proof}
  Replace every value by its representative in
  $\{0,\dots,M-1\}$; the resulting instance over $\Q$ has integer values,
  so $1$ as common denominator, and satisfies the hypotheses of the same
  statement, whose algorithm computes $Z$, respectively every coefficient,
  as an integer. Reduce the result modulo~$M$: $Z(\cI)$ and every coefficient of
  $P_\cI$ and of $P_\Pi$ is a sum, with integer coefficients, of products
  of constraint values, and reduction modulo $M$ is a ring homomorphism
  $\Z\to\Z/M\Z$.
\end{proof}

\newcommand{\encstatements}{%
  \paragraph{Data.}
  Throughout this subsection, $B,C\ge1$ are fixed, and $\cI_0$ is an
  instance of Ring CSP over $\Q$ with $n_0$ variables. Each variable has an
  interval of integers between $0$ and $n_0^C$ as its domain. The
  constraints are $m_0$ comparisons and $r$ further order-invariant
  constraints on at most $B$ variables each, all taking only the values
  $0$ and~$1$. The instance is given by a binary encoding of length at
  most $n_0^{C}$, so $r,m_0\le n_0^C$. Further, $U$ is a
  set of variables of $\cI_0$ with domain~$\bits$ and $\mu'\ge0$ is an
  integer. For $A\colon\bits^U\to\{0,\dots,2^{\mu'}-1\}$ let
  \[
    Z_A(\cI_0)=\sum_{\varphi}A(\varphi|_U)\prod_{c\in\cC}f_c(\varphi|_{S_c})
  \]
  over the assignments $\varphi$ of $\cI_0$. These are the
  \emph{hypotheses} of \cref{enc:reduction-fixed,enc:reduction}.

  \paragraph{Reduction algorithms.}
  For an instance $\mathcal Q$ of
  Ring CSP with variables $y_u$, each with domain $\bits$, for $u\in U$, let $\mathcal Q^A$ be
  $\mathcal Q$ with one more constraint, on $\{y_u:u\in U\}$, with
  function~$A$. For a rational $x$ let
  $\lfloor x\rceil=\lfloor x+1/2\rfloor$, and for an integer $y$ and $H\ge0$
  let $y\bmod2^{H+1}$ be the residue of $y$ in $\{0,\dots,2^{H+1}-1\}$. An instance is \emph{integral}
  if its constraint values are integers; then $Z(\mathcal Q^A)$ is computed
  over~$\Z$. A \emph{reduction algorithm} is a deterministic algorithm
  that is given $\cI_0$, $U$ and $\mu'$, but has no access to~$A$. It
  computes an integer $K\ge1$ and enumerates \emph{classes}, one at a
  time. For each class, it enumerates a list of pairs
  $(\mathcal Q_j,\mathrm{cf}_j)$. Here $\mathcal Q_j$ is an integral
  instance of Ring CSP with variables $y_u$ for $u\in U$, and
  $\mathrm{cf}_j$ is a dyadic rational. It is required that
  $0\le Z(\mathcal Q_j^A)<2^K$ for every
  $A\colon\bits^U\to\{0,\dots,2^{\mu'}-1\}$. In the two theorems below, the
  parameters of \cref{lem:network} have their meaning there. That is, $s$
  bounds the number of variables, $d$ the size of a scope, and
  $2^\beta\poly(p)$ the time to compute a value of a constraint. The
  parameter $p$, which is at least $s$ and the exponent $K$, bounds the
  number of constraints and the length of a description. In
  \cref{enc:reduction-fixed,enc:reduction}, $O$ and $o(1)$ refer to
  $N\to\infty$ with $B$ and $C$ fixed; the constants and the function hidden
  in them depend on neither $U$ nor~$\mu'$.

  \begin{theorem}[Ring CSP reduction, fixed graph, following Tandon~\cite{Tandon2026}]\label{enc:reduction-fixed}
    Let $\cI_0$, $U$ and $\mu'$ be as in the hypotheses above, let
    $N=n_0+m_0+r$ and $\lambda=\lambda(n_0+r)$. There is a reduction
    algorithm whose classes are integers $F\ge0$, with lists $(\mathcal
    Q_{F,j},\mathrm{cf}_{F,j})$, $j\in[M_F]$, such that for every
    $A\colon\bits^U\to\{0,\dots,2^{\mu'}-1\}$
    \begin{equation}\label{enc:eq-fixed}
      Z_A(\cI_0)=\sum_F2^{F}\Bigl\lfloor\sum_{j\in[M_F]}\mathrm{cf}_{F,j}\,
      Z(\mathcal Q_{F,j}^A)\Bigr\rceil,
    \end{equation}
    and the following hold.
    \begin{enumerate}[label=(F\arabic*)]
      \item\label{enc:F-count} There are
        $2^{O(N/\log N+N^{1/2}\lambda\log(N+\mu'))}$ pairs in all.
      \item\label{enc:F-instances} Every $\mathcal Q_{F,j}$, read over
        $\Z/2^K\Z$, is an instance as in \cref{lem:network} with
        $K=O(N\lambda+\mu')$, $s=O((N\lambda^2+\lambda\mu')/\log(2\lambda))$
        variables, $d$ and $\beta$ at most $N^{3/4+o(1)}$ and
        $p=(n_0+\mu')^{O(1)}$. Every variable has domain $\bits$; every
        variable other than the $y_u$ lies in exactly two scopes, and every
        $y_u$ lies in exactly one.
      \item\label{enc:F-time} The algorithm runs in space
        $(n_0+\mu')^{O(1)}$ and in time $(n_0+\mu')^{O(1)}$ per pair.
    \end{enumerate}
  \end{theorem}

  \begin{theorem}[Ring CSP reduction, general route, following Tandon~\cite{Tandon2026}]\label{enc:reduction}
    Let $\cI_0$, $U$ and $\mu'$ be as in the hypotheses above, let $N=n_0+r$
    and $\lambda=\lambda(N)$. There is a reduction algorithm whose classes are
    pairs $(\mathfrak b,F)$ of an \emph{exterior branch} $\mathfrak b$
    (\cref{enc:def-strip}) and an integer $F\ge0$, with lists $(\mathcal
    Q_{\mathfrak b,F,j},\mathrm{cf}_{\mathfrak b,F,j})$, $j\in[M_{\mathfrak
    b,F}]$, and which also computes an integer $H^{\rm out}_{\mathfrak b}\ge0$
    for each $\mathfrak b$, such that for every
    $A\colon\bits^U\to\{0,\dots,2^{\mu'}-1\}$
    \begin{equation}\label{enc:eq-reduction}
      Z_A(\cI_0)=\sum_{(\mathfrak b,F)}2^{F}\Bigl(\Bigl\lfloor\sum_{j\in[M_{\mathfrak b,F}]}
        \mathrm{cf}_{\mathfrak b,F,j}\,Z(\mathcal Q_{\mathfrak b,F,j}^A)\Bigr\rceil
      \bmod2^{H^{\rm out}_{\mathfrak b}+1}\Bigr),
    \end{equation}
    and the following hold.
    \begin{enumerate}[label=(R\arabic*)]
      \item\label{enc:R-count} There are
        $2^{O(N/\log N+N^{1/2}\lambda\log(N+\mu'))}$ pairs in all.
      \item\label{enc:R-instances} Every $\mathcal Q_{\mathfrak b,F,j}$, read
        over $\Z/2^K\Z$, is an instance as in \cref{lem:network} with
        $K=O(N\lambda^2+\lambda\mu')$, $s=O(N\lambda^2+\lambda\mu')$
        variables, $d$ and $\beta$ at most $N^{3/4+o(1)}$ and
        $p=(n_0+\mu')^{O(1)}$. Every variable has domain $\bits$; every
        variable other than the $y_u$ lies in exactly two scopes, and every
        $y_u$ lies in exactly one.
      \item\label{enc:R-time} The algorithm runs in space $(n_0+\mu')^{O(1)}$
        and in time $(n_0+\mu')^{O(1)}$ per pair plus $2^{O(\hat\tau(N))}$ in
        all.
    \end{enumerate}
    The exterior branches $\mathfrak b$ serve only as indices:
    \eqref{enc:eq-reduction} and \ref{enc:R-count}--\ref{enc:R-time} do
    not depend on what they are.
  \end{theorem}

  \paragraph{Small $N$.} There is a constant $N_*$, depending only on $B$
  and $C$, such that the constructions of Part~F (\cref{enc:sec-F}) and Part~G (\cref{enc:sec-G}) are used only for
  $N\ge N_*$. For $N<N_*$, both algorithms output one class with $F=0$ (in Part~G,
    with one exterior branch $\mathfrak b$,  the empty strip branch with
    $V_h^{\mathfrak b}=\emptyset$,  and $H^{\rm out}_{\mathfrak b}=\mu'+\lceil
  N_*\log(N_*^C+2)\rceil$), one pair with coefficient $\mathrm{cf}=1$, and the
  instance with the variables $y_u$ and one constraint on all of them whose
  value at $a\in\bits^U$ is the number of assignments $\varphi$ of $\cI_0$
  with $\varphi|_U=a$ and all constraints equal to~$1$, computed by
  enumerating the at most $(n_0^C+1)^{n_0}$ assignments, a constant number.
  Then $Z(\mathcal Q^A)=Z_A(\cI_0)<2^{\mu'+\lceil N_*\log(N_*^C+2)\rceil}$, so
  \eqref{enc:eq-fixed} and \eqref{enc:eq-reduction} hold, and
  (F1)--(F3) and (R1)--(R3) hold with $s=\max\{\lvert U\rvert,1\}<N_*$ and
  $K=\mu'+\lceil N_*\log(N_*^C+2)\rceil$.

  \paragraph{No circularity.}
  \Cref{lem:network} rests on \cref{thm:engine}
  alone, \cref{enc:reduction-fixed,enc:reduction} rest on
  \cref{lem:truncation} and \cref{lem:network}, and the proof of
  \cref{thm:tandon-width} uses neither \cref{thm:tandon} nor Tandon's
  theorem.
}

\subsection{Proof of the theorem on wide constraints}\label{sec:wide-proof}

\paragraph{Boolean variables in two scopes.}
Tandon~\cite{Tandon2026} uses a lemma of this kind for instances whose
variables are Boolean and lie in at most two scopes each; we use only the
following form, whose proof below derives it from \cref{thm:engine}.

\begin{lemma}[Boolean variables in two scopes]\label{lem:network}
  Let $s,d\ge1$, $K,\beta\ge0$ and $p\ge\max\{s,K\}$. Let $\cI$ be an
  instance of Ring CSP over $\Z/2^K\Z$ with at most $s$ variables, each
  with domain $\bits$ and in at most two scopes, and at most $p$
  constraints, each on at most $d$ variables, given by a description of
  length at most $p$ from which every constraint value is computed in time
  $2^\beta\poly(p)$ and space $\poly(p)$. Then $Z(\cI)$ can be computed in
  time $2^{\beta+O(s/\sqrt{\log(2+s/d)})}\poly(p)$ and space $\poly(p)$.
\end{lemma}

\begin{proof}
  The variables in no scope and the constraints with empty scope give the
  factors $2$ and their values, in time $2^\beta\poly(p)$. The rest has
  total width at most $2s$ and largest constraint width at most $d$, so
  \cref{thm:engine}, whose exponent is nondecreasing in both, takes
  $2^{O(s/\sqrt{\log(2+s/d)})}$ operations and space $s^{O(1)}$ in bits and
  elements of $\Z/2^K\Z$, that is $\poly(p)$ bits. An evaluation takes time
  $2^\beta\poly(p)$ and space $\poly(p)$, and every other operation time
  $\poly(p)$.
\end{proof}

\paragraph{Equality tests.}
The construction of Tandon~\cite{Tandon2026} tests whether two words
$x,x'\in\bits^b$, $b\ge1$, are equal by sums of products of a function of
$x$ and a function of~$x'$. With $f_x(\xi)=\sum_{j=1}^bx_j\xi^{j-1}$, let
$\eta_0(x,x')=0$, $\eta_b(x,x')=\one[x=x']$ and, for $0<\rho<b$,
$\eta_\rho(x,x')=\lvert\mathbb F_\rho\rvert^{-1}\sum_{\xi,\zeta\in\mathbb
F_\rho}\one[f_x(\xi)=\zeta]\,\one[f_{x'}(\xi)=\zeta]$ for a field $\mathbb
F_\rho$ with $2^{\rho+\lceil\log(2b)\rceil}$ elements. The terms
$\Delta_\rho(x,x')=\eta_\rho(x,x')-\eta_{\rho-1}(x,x')$ of \emph{grade}
$\rho\in[b]$ sum to $\one[x=x']$. Consider a finite sum
$\mathcal S=\sum_tc_t\prod_{i=1}^{M_t}\one[x_{t,i}=x'_{t,i}]$ with
rational coefficients $c_t$ and words $x_{t,i}$ and $x'_{t,i}$ of a
common length $b_{t,i}\ge1$; it may contain unexpanded indicators. The
\emph{$\ell_1$-norm} of its coefficients is
$\lVert \mathcal S\rVert_1=\sum_t\lvert c_t\rvert$, whatever the outcomes
of the tests. The \emph{truncation} $\mathcal S_R$ at grade $R$ replaces
every test by the sum of its terms and keeps the products
$\prod_i\Delta_{\rho_i}(x_{t,i},x'_{t,i})$ of total grade
$\rho_1+\dots+\rho_{M_t}\le R$.

\begin{lemma}[truncated equality tests, Tandon~\cite{Tandon2026}]\label{lem:truncation}
  Let $H_1,M\ge0$ be integers, and let $\mathcal S$ be a sum as above with $\lVert \mathcal S\rVert_1\le2^{H_1}$ and at most $M$ tests in every term. Then
  $\lvert \mathcal S-\mathcal S_R\rvert\le1/16$ for $R=2(H_1+4M+4)$ and
  all values of the words $x_{t,i}$ and $x'_{t,i}$.
\end{lemma}

\begin{proof}
  If $x=x'$, then $\eta_\rho(x,x')=1$ for $\rho\in[b]$, so
  $\Delta_1(x,x')=1$ and $\Delta_\rho(x,x')=0$ for $\rho\ge2$. If $x\ne x'$ and $0<\rho<b$, then,
  summing over $\zeta$ first, $\eta_\rho(x,x')$ is the fraction of the
  elements of $\mathbb F_\rho$ at which $f_x-f_{x'}$, a nonzero polynomial
  of degree less than $b$, vanishes, so $\eta_\rho(x,x')<b/\lvert\mathbb F_\rho\rvert\le2^{-\rho-1}$,
  and $\eta_0(x,x')=\eta_b(x,x')=0$. In both cases
  $\lvert\Delta_\rho(x,x')\rvert\le2^{1-\rho}$. The expansions are exact, so $\mathcal S-\mathcal S_R$ consists of the
  products of total grade above $R$, with their coefficients $c_t$, and
  such a product has absolute value at most
  $\prod_i2^{1-\rho_i}\le2^{-R/2}\prod_i2^{1-\rho_i/2}$. Summing over all
  tuples of positive integers gives $\lvert \mathcal S-\mathcal S_R\rvert\le\sum_t\lvert
  c_t\rvert\,2^{-R/2}(\sum_{\rho\ge1}2^{1-\rho/2})^{M_t}\le
  2^{H_1-R/2}16^M=1/16$, as $\sum_{\rho\ge1}2^{1-\rho/2}=2/(\sqrt2-1)<16$.
\end{proof}

\begin{proof}[Proof of \cref{thm:tandon-width}]
  We cut the list of wide constraints into at most $J$ consecutive
  pieces. Each piece is replaced by one constraint. Its value is, modulo a
  prime $\pi$, the sum over the auxiliary variables that occur in this
  piece only. A variable that occurs in several pieces is passed from one
  piece to the next by new Boolean variables that hold its binary code.
  These constraints define a function $A$ on the Boolean integer variables
  in wide constraints. This function is fed to \cref{enc:reduction} or
  \cref{enc:reduction-fixed}, and Chinese remaindering over several primes
  gives $q_\cI Z(\cI)$. We prove the bounds of \cref{rem:not-determined}; for $\mu=0$ they are
  the theorem's.

  \emph{Normal form.} The encoding gives $r\le n_0^{O(1)}$, and repeated
  comparisons are dropped, so $m_0\le2n_0^2$; hence $\lambda(S+m_0)$ and
  $\lambda=\lambda(S)$ differ by a constant factor. As in \cref{sec:prelim},
  substitute the auxiliary variables with one value, then remove those in
  no scope and the constraints with empty scope, multiplying by
  their domain sizes and values; if a domain is empty or a value is~$0$,
  then $Z(\cI)=0$. Otherwise the auxiliary variables stay determined, and every
  wide constraint has positive width, so there are at most $L$ of them.

  \emph{Values $0$ and $1$.} Add an integer variable $\bot$ with domain
  $\{0\}$. For every order constraint $c$ that is not a comparison and every
  order type $o$ of the assignments in $\Dom(S_c)$, add the following:
  an integer variable $b_{c,o}$ with domain $\bits$; an order constraint
  on $S_c\cup\{b_{c,o},\bot\}$ with value $1$ if $\bot<b_{c,o}$ exactly
  when $S_c$ has type~$o$, and $0$ otherwise; and a wide constraint on
  $b_{c,o}$ with value $1$ at $0$ and, at $1$, the value $f_c(o)$ of $f_c$
  on type~$o$. Then delete~$c$. Where the new order constraints are~$1$,
  $b_{c,o}=1$ exactly for the type $o$ of $S_c$, so $Z(\cI)$ is unchanged,
  and every order constraint takes only the values $0$ and~$1$. With
  $t_B\le3^{B^2}$ order types of $B$ variables, $S$ grows at most by the
  factor $2t_B+1$, and $L$ by $t_BS$. The new order constraints have at
  most $B+2$ variables. The new wide constraints have width~$1$, values
  computed from the encoding and no auxiliary variable. So the largest
  width becomes $\max\{B_{\rm w},1\}$, and $\mu$ does not grow. As
  $\ell_{\rm w}$ is nondecreasing in $S$ and $L$, and
  $\ell_{\rm w}(S,L,\max\{B_{\rm w},1\})=\ell_{\rm w}(S,L,B_{\rm w})$ since
  $(S+L)^{4/5}\ge1$, the value of $\ell_{\rm w}$ does not decrease; $\lambda$
  changes by at most a constant factor, and the numerators of the bounds
  grow by at most a constant factor and the term $t_BS\le t_BS\lambda^2$. So
  the bounds for the new instance give those for~$\cI$; from now on $n_0$, $r$, $S$ and $L$ are
  those of the new instance. Replace every wide constraint
  $f_c$ by the integer-valued $q_cf_c$, with $q_c$ its common denominator,
  and divide by $q_\cI=\prod_cq_c$ at the end. Let $U$ be the set of integer
  variables in wide constraints; their domain is $\bits$. If now $L=0$,
  then $r=0$ and $U=\emptyset$; we skip the next step and the prime in the
  count, take $A$ the constant $1$ on the one assignment of $U$, $\mu'=1$
  and $q_\cI=1$, and the count below gives $Z(\cI)$ itself, as $Z(\mathcal
  Q^A)=Z(\mathcal Q)$.

  \emph{The wide constraints in blocks.} Let
  $J=\lceil\min\{L^{1/4},L/B_{\rm w}\}\rceil$, and cut the wide constraints, in a
  fixed order, into at most $J$ intervals of total width at most
  $L/J+B_{\rm w}$ each. Every interval is a longest one within this bound,
  so every interval but the last has total width more than $L/J$. Each
  interval is a \emph{wide block}. Fix one of the primes $\pi\le(n_0+L)^{O(1)}$ used at
  the end of the count. Encode
  the values of a variable $x$ that lies in a wide constraint by
  $\lceil\log\lvert\Dom_x\rvert\rceil\le2w(x)$ bits. Let
  $\mathcal W_1,\dots,\mathcal W_{h_x}$ be the wide blocks, in their order,
  that contain a constraint with $x$ in its scope. Each of them holds a
  copy of~$x$. For $i<h_x$, a set of $\lceil\log\lvert\Dom_x\rvert\rceil$
  new variables with domain $\bits$ carries the code of a value of $x$
  from $\mathcal W_i$ to $\mathcal W_{i+1}$. These are the \emph{copy
  variables} of $x$ between $\mathcal W_i$ and $\mathcal W_{i+1}$. If
  $x\in U$, a new variable $y_x$ with domain $\bits$ carries the value of
  $x$ into $\mathcal W_1$; it is shared with the instances $\mathcal Q$ of
  \cref{enc:uses}. An auxiliary variable
  with $h_x=1$ is \emph{internal} to $\mathcal W_1$ and has no copy
  variables; one with $h_x\ge2$ lies in at least two wide constraints.
  Every wide block $\mathcal W$ becomes one constraint $c_{\mathcal W}$,
  whose scope consists of the copy variables between $\mathcal W$ and
  another wide block and of the variables $y_u$ that it reads. At an
  assignment $\omega$ of these variables, $c_{\mathcal W}$ has the value
  $T_{\mathcal W}(\omega)\in\{0,\dots,\pi-1\}$ that is congruent modulo
  $\pi$ to the sum of $\prod_{c\in\mathcal W}q_cf_c$ over the assignments
  of its internal variables, with every other variable equal to the value
  that its copy variables, or $y_u$, carry; and $T_{\mathcal W}(\omega)=0$
  if the copy variables of a variable between two wide blocks carry a code
  that is not a value of that variable, or if two sets of copy variables of
  the same variable, or $y_u$ and a set of copy variables of $u$, carry
  different values. Assign every set of copy variables to the wide block
  $\mathcal W_{i+1}$ that it enters, and every $y_u$ to $\mathcal W_1$;
  then every variable $x$ of a wide block is assigned at most one set of at
  most $2w(x)$ variables, so there are at most $2L$ of these variables. The
  scope of $c_{\mathcal W}$ contains at most two sets of copy variables per
  variable of $\mathcal W$, so it has at most $4(L/J+B_{\rm w})$ variables, and a
  value of $c_{\mathcal W}$ is computed in time
  $2^{O(L/J+B_{\rm w})}(n_0+L)^{O(1)}$.

  For an assignment $a$ of $U$, let
  $A(a)=\sum_\omega\prod_{\mathcal W}T_{\mathcal W}(\omega)$, over the
  assignments $\omega$ of the copy variables and the $y_u$ in which the
  $y_u$ carry~$a$. The copy variables force all copies of a variable to
  agree, and every internal variable lies in one wide block, so
  $A(a)\equiv\sum_{\varphi}\prod_{c\text{ wide}}q_cf_c(\varphi|_{S_c})\pmod\pi$,
  where $\varphi$ ranges over the extensions of $a$ to the auxiliary
  variables. Suppose that every $T_{\mathcal W}(\omega)$ is nonzero. Then
  every wide block has an assignment of its internal variables at which
  all its constraints are nonzero. Together these form an extension of $a$
  at which every wide constraint is nonzero. The assignment $\omega$
  encodes $a$ and the restriction of this extension to the auxiliary
  variables in at least two wide constraints. So at most $2^\mu$ assignments $\omega$ contribute, and
  $0\le A(a)\le2^\mu(\pi-1)^{J}$.

  \emph{The count.} The algorithm is not given $\mu$. For every prime
  $\pi$, it first computes the partition function of the instance with
  the constraints $c_{\mathcal W}$ alone, with the $y_u$ summed over
  $\bits$, by \cref{lem:network} modulo
  $2^{2L+J\lceil\log\pi\rceil+1}$; this is exact, since there are at most
  $2^{2L}$ assignments of its variables and each product is below $\pi^J$. The
  result is $\Sigma=\sum_{a}A(a)$, over all $a\in\bits^U$. Let
  $\mu'=\lceil\log(1+\Sigma)\rceil$. Then
  $A(a)\le\Sigma<2^{\mu'}$ for every $a$ and
  $1+\Sigma\le2^{\lvert U\rvert+\mu}\pi^J$, so
  $\mu'\le\lvert U\rvert+\mu+J\lceil\log\pi\rceil+1$, where $\mu\le L$.
  Let $\cI_0$ consist of the integer variables and the order constraints,
  which take only the values $0$ and~$1$; it satisfies the hypotheses of
  \cref{enc:uses} with $B+2$ in place of~$B$ and a larger~$C$. For the
  first bound, run the algorithm of \cref{enc:reduction}, with $N=n_0+r$,
  and for the second that of \cref{enc:reduction-fixed}, with
  $N=n_0+m_0+r$, for $\cI_0$, the set $U$ and~$\mu'$, and output the
  right side of \eqref{enc:eq-reduction}, respectively
  \eqref{enc:eq-fixed}, which is $Z_A(\cI_0)$. In both, answer an instance $\mathcal Q$ by the partition function of the
  union of $\mathcal Q$ and the constraints $c_{\mathcal W}$, in which the
  variables $y_u$ are shared, computed modulo $2^K$ by \cref{lem:network};
  summing over the copy variables first shows that this partition function
  is $Z(\mathcal Q^A)$. By \ref{enc:R-instances} and \ref{enc:F-instances}, every $y_u$
  lies in exactly one scope of $\mathcal Q$, and otherwise only in the
  scope of $c_{\mathcal W_1}$ for the first wide block $\mathcal W_1$
  that contains $u$, so the union is as in
  \cref{lem:network}; and $0\le Z(\mathcal Q^A)<2^K$, so the residue
  modulo $2^K$ is $Z(\mathcal Q^A)$. By the congruence for $A(a)$,
  $Z_A(\cI_0)\equiv q_\cI Z(\cI)\pmod\pi$, so the output is $q_\cI Z(\cI)$
  modulo~$\pi$. As the order constraints take the values $0$ and $1$,
  $q_\cI Z(\cI)$ is a sum, over the assignments of all variables, of
  products of the integers $q_cf_c$, at most $L$ of them. The integer
  variables have at most $n_0^C+1$ values each, the auxiliary variables at
  most $2^L$ assignments in all, as each lies in a wide constraint, and a
  value $q_cf_c(a)$, an integer at most $q_c$ times the numerator of
  $f_c(a)$, has $(n_0+L)^{O(1)}$ bits, so
  \begin{equation}\label{enc:integer}
    \lvert q_\cI Z(\cI)\rvert\le(n_0^C+1)^{n_0}\,2^L\,
    \bigl(2^{(n_0+L)^{O(1)}}\bigr)^L=2^{(n_0+L)^{O(1)}}.
  \end{equation}
  As $P$ distinct primes have product at least $2^P$, and the $P$th prime
  is less than $P(\ln P+\ln\ln P)$ for $P\ge6$, the first
  $(n_0+L)^{O(1)}$ primes are $(n_0+L)^{O(1)}$ and have product above
  $2\lvert q_\cI Z(\cI)\rvert$; Chinese remaindering over them gives
  $q_\cI Z(\cI)$ as the residue of least absolute value.

  \emph{Running time.} Let $\lambda=\lambda(n_0+r)$, so that
  $\lambda=\Theta(\lambda(N))$ for both values of $N$, let
  $s_\star=N\lambda^2$ for the first bound and
  $s_\star=N\lambda^2/\log(2\lambda)$ for the second, so that $s_\star\ge N$,
  and let $\ell_{\rm w}=\ell_{\rm w}(S,L,B')$ with $B'=\max\{B_{\rm w},1\}$ the
  largest width; then $s_\star=O(S\lambda^2)$, respectively
  $s_\star=O((S+m_0)\lambda^2/\log(2\lambda))$, and it suffices to bound every
  time by $2^{O(E)}$ times a polynomial in $n_0+L$, where
  $E=(s_\star+L+\lambda\mu)/\sqrt{\ell_{\rm w}}$; such a polynomial is
  $2^{O(E)}$, as $s_\star\ge N\ge n_0$ and $\ell_{\rm w}\le\log(2+S+L)$
  give $E\ge(n_0+L)/\sqrt{\log(2+S+L)}$. As
  $\lambda\lvert U\rvert\le N\lambda$ and
  $\lambda J\lceil\log\pi\rceil=O(\lambda L^{1/4}\log(n_0+L))=O(N\lambda+L)$,
  we have $\lambda\mu'=O(N\lambda+L+\lambda\mu)$, so by
  \ref{enc:R-instances} and \ref{enc:F-instances} a union has at most
  $s=c_1(s_\star+L+\lambda\mu)$ variables for a constant $c_1\ge2$, and
  $s\ge N+L$. Its largest scope size $d$ and the exponent $\beta$ of
  \cref{lem:network} are at most $D=c\max\{N^{4/5},L^{3/4},B'\}$ for a
  constant $c\ge1$, as the instances $\mathcal Q$ have $N^{3/4+o(1)}$ for both
  and $L/J+B_{\rm w}\le2\max\{L^{3/4},B_{\rm w}\}$ by the choice of~$J$. Let $x=(N+L)/D$.
  As $B'\le\max\{L,1\}\le N+L$, we have $x\ge1/c$. As $N\ge S$,
  $(N+L)/N^{4/5}\ge(N+L)^{1/5}$ and $(N+L)/L^{3/4}\ge(N+L)^{1/4}$, we have
  $cx\ge\min\{(S+L)^{1/5},(S+L)/B'\}$, so
  $\log(2+x)\ge\ell_{\rm w}/(1+\log c)$, as
  $(2+y/c)^{1+\log c}\ge2^{\log c}(2+y/c)\ge2+y$ for $y\ge0$. By
  \cref{lem:network}, a union takes time
  $2^{\beta+O(s/\sqrt{\log(2+s/d)})}$ times a polynomial. Here $s/d\ge x$,
  and $\beta\le D=(N+L)/x\le s/x=O(s/\sqrt{\log(2+x)})$, as
  $\sqrt{\log(2+x)}=O(x)$ for $x\ge1/c$; so a union takes time $2^{O(E)}$
  times a polynomial. The other terms below are $O(E)$ by the following
  fact: \emph{if $T\le s_\star$, then $T/\sqrt{\ell(N)}+L/\sqrt{\log(2+L)}=O(E)$.} Indeed,
  $\ell_{\rm w}\le\log(2+N+L)$. If $L\le N$, then $\log(2+N+L)\le2\ell(N)$ and
  $L/\sqrt{\log(2+L)}\le N/\sqrt{\log(2+N)}$, as $y/\sqrt{\log(2+y)}$ is
  nondecreasing, so both terms are $O(s_\star/\sqrt{\ell_{\rm w}})$. If
  $L>N$, then $\log(2+N+L)\le2\log(2+L)$, so the second term is
  $O(L/\sqrt{\ell_{\rm w}})$; for the first, either
  $\ell_{\rm w}\le\ell(N)$, or $(S+L)^{1/5}>N$, so that $L\ge N^4$ for
  $N\ge2$ and $T\le s_\star=O(N\lambda(N)^2)=O(N^2)=O(L/\sqrt{\log(2+L)})$.
  For $N<N_*$, the one instance of \emph{Small $N$}
  (\cref{enc:uses}) has $\lvert U\rvert<N_*$ variables and one scope,
  so its union with the constraints $c_{\mathcal W}$ fits the same bounds.
  As $\mu'=O(N+L)$, there are
  $2^{O(N/\log N+N^{1/2}\lambda\log(N+L))}$ instances $\mathcal Q$ by
  \ref{enc:R-count} and \ref{enc:F-count}, which is
  $2^{O(\tau(N)+L/\sqrt{\log(2+L)})}$: the second term is $O(N/\log N)$
  if $\log L\le N^{1/4}$, and $(\log L)^{O(1)}=O(L/\sqrt{\log(2+L)})$
  otherwise; and $\tau(N)=O(s_\star/\sqrt{\ell(N)})$, so this is $2^{O(E)}$ by the
  fact. The time per instance is polynomial by \ref{enc:R-time} and
  \ref{enc:F-time}, plus $2^{O(\hat\tau(N))}$ in all for the first bound,
  where $\hat\tau(N)=O(s_\star/\sqrt{\ell(N)})$.
  The sums \eqref{enc:eq-reduction} and \eqref{enc:eq-fixed} are formed
  one class at a time with $(n_0+\mu')^{O(1)}$ bits. The instance with the
  constraints $c_{\mathcal W}$ alone has at most $2L\le s$ variables and
  scopes of at most $D$ variables, so it fits the same bounds. The input length
  enters only through $p$ in \cref{lem:network}, which we take to be
  $(n_0+L)^{O(1)}$, at least the value in \ref{enc:R-instances} and
  \ref{enc:F-instances} and large enough to describe and evaluate the
  constraints $c_{\mathcal W}$, and through the primes, whose number and
  size are $(n_0+L)^{O(1)}$. The space is polynomial:
  instances and primes are enumerated one at a time, \cref{lem:network}
  takes polynomial space, and a value of $c_{\mathcal W}$
  enumerates its internal variables.
\end{proof}

\section{Earlier lower bounds and dense graphs}\label{sec:lower}

Under \#ETH, refuted by the Anthropic and OpenAI ETH
preprints~\cite{Claude2026ETH,OpenAI2026ETH}, Dell, Husfeldt, Marx,
Taslaman and Wahl\'en~\cite{DellEtAl2014} excluded for $T(G;x,y)$ on
simple graphs the running time $2^{o(m/\log^3m)}$ at the rational points
with $(x-1)(y-1)\notin\{0,1\}$ other than $(-1,-1)$, $(-1,0)$ and
$(0,-1)$, and $2^{o(m/\log^2m)}$ at those with $x=1\ne y$. On the line
$y=1$, which they left open, Brand, Dell and Roth~\cite{BrandDellRoth2019}
excluded, under the same hypothesis, the running time $2^{o(n)}$ for the
number of forests, and for $T(G;x,1)$ at every real $x\ne1$, on simple
graphs with $O(n)$ edges. \Cref{cor:tutte} computes the whole polynomial in
time $2^{o(m)}$ on graphs without isolated vertices, so in the time
$2^{o(n)}$ that Brand, Dell and Roth excluded on graphs with $O(n)$ edges,
but its bound $2^{O(\tau(n+m))}$ is not $2^{o(m/\log^2m)}$ and so reaches
neither time that Dell et al.\ excluded.

\paragraph{Dense graphs.}
The bound of \cref{cor:tutte} grows with the number of edges. For a graph $G$, an integer $q\ge1$ and $b\in\Ring$,
the partition function of the instance of Ring CSP with a variable $\sigma_v$
with domain $[q]$ for every vertex $v$ and, for every edge $uv$, a
constraint of value $1+b$ if $\sigma_u=\sigma_v$ and $1$ otherwise is
\begin{equation}\label{eq:potts}
  \sum_{\sigma\colon V(G)\to[q]}\ \prod_{uv\in E(G)}
  \bigl(1+b\,\one[\sigma_u=\sigma_v]\bigr)=Z_G(q,b),
\end{equation}
where $Z_G(q,b)$ is the multivariate Tutte polynomial with all edge weights
equal to~$b$~\cite{FortuinKasteleyn1972}: expanding the product over the
sets $A$ of edges that contribute $b$ leaves $q^{k(A)}$ colourings; in
statistical physics the left side is the partition function of the Potts
model.

\begin{proposition}[dense graphs]\label{prop:dense}
  Let $(x,y)\in\Q^2$ with $(x-1)(y-1)=2$ and $y\notin\{-1,0\}$. Suppose
  that an algorithm computes $T(G;x,y)$ in time $2^{o(n)}m^{O(1)}$ for
  every graph $G$, parallel edges allowed, with $n$ vertices and $m$
  edges. Then an algorithm computes the number of maximum cuts of every
  simple graph with $n$ vertices in time $2^{o(n)}$.
\end{proposition}

\begin{proof}
  Let $G$ be a simple graph with $n$ vertices and $m$ edges, and for a set
  $U$ of vertices let $\partial(U)$ be the number of edges of $G$ with
  exactly one end in $U$. For $j\ge1$ let $G_j$ be the graph obtained from
  $G$ by replacing every edge by $j$ parallel edges.
  By~\eqref{eq:potts} with two colours,
  where $U$ is the set of vertices of the first colour,
  $Z_{G_j}(2,y-1)=\sum_{U\subseteq V(G)}y^{\,j(m-\partial(U))}$, and
  $Z_{G_j}(2,y-1)=(x-1)^{k(E(G))}(y-1)^n\,T(G_j;x,y)$. The values of the
  polynomial $\sum_Uz^{m-\partial(U)}$ at the $m+1$ points $z=y^j$,
  $j\in[m+1]$, which are distinct because $y\notin\{-1,0\}$ and $y\ne1$ on
  the hyperbola, determine its coefficients, and twice the number of
  maximum cuts is its nonzero coefficient of least degree. The graphs
  $G_j$ have $n$ vertices and at most $(m+1)m\le n^4$ edges, so the $m+1$
  values $T(G_j;x,y)$ take time $2^{o(n)}$ in all, and the interpolation
  over $\Q$ takes time polynomial in~$n$.
\end{proof}

We know of no algorithm that counts the maximum cuts of an $n$-vertex
graph in time $2^{o(n)}$. The bound of \cref{thm:engine} for this problem
is $2^{O(m/\sqrt{\log m})}$, which exceeds $2^n$ on dense graphs. The
following statements have bounds that grow with the number of edges or
arcs. Suppose that one of them had a bound $2^{o(n)}$ on all simple
graphs, or on all oriented graphs without parallel arcs, with $n$
vertices. Then the maximum cuts of every simple graph with $n$ vertices
could be counted, or the size of a maximum cut found, in time
$2^{o(n)}$. Let $G$ and $\partial(U)$ be as in
the proof of \cref{prop:dense}.
\begin{enumerate}[label=(\alph*)]
  \item \Cref{cor:tutte}, and hence \cref{cor:components-csp}, on simple
    graphs: the coefficients of $T(G;x,y)$ in powers of $x-1$ and $y-1$
    are the numbers of sets $A\subseteq E(G)$ by $k(A)$ and $|A|$, and by
    \eqref{eq:potts} with $q=2$, as polynomials in $b$,
    $\sum_A2^{k(A)}b^{|A|}=Z_G(2,b)=\sum_{U\subseteq V(G)}(1+b)^{m-\partial(U)}$,
    which determines the number of sets $U$ with each value of
    $\partial(U)$. Unlike \cref{prop:dense}, this needs no parallel edges,
    but it uses the whole polynomial.
  \item \Cref{cor:sigma-rho}: for $G'$ obtained by adding a vertex $u_0$
    adjacent to every vertex of $G$, take $\rho_{u_0}=\emptyset$, all
    other sets $\sigma_v$ and $\rho_v$ equal to $\{0,\dots,k+1\}$, and the
    costs $\kappa_v=d_{G'}(v)\le n$. The counted sets are the sets
    $U\ni u_0$, which induce connected subgraphs, and
    $\kappa(U)-2e(U)=\partial_{G'}(U)=\partial(U\setminus\{u_0\})+n-|U|+1$,
    so the counts by $|U|$, $e(U)$ and $\kappa(U)$ determine the number of
    sets $U\subseteq V(G)$ with each value of $\partial(U)$. So do the
    counts of \cref{cor:connected-sets}~\ref{it:connected-sets-nm} for
    $G'$ and $K=\{u_0\}$ by $|U|$ and~$\partial_{G'}(U)$.
  \item \Cref{cor:partitions}~\ref{it:partitions-count} with $j=2$,
    $\kappa^{\ne}=1$ and $\kappa^{=}=0$: for $m\ge1$, the largest $h$ with
    a nonzero count is the size of a maximum cut, and its count is the
    number of maximum cuts; the largest number of edges of a bipartite
    spanning subgraph, counted after \cref{cor:oct}, is also the size of
    a maximum cut.
  \item \Cref{cor:fas} with unit costs and $P=\emptyset$, and
    \cref{thm:arc-sets}~\ref{it:arc-sets-acyclic}, on an oriented graph
    without parallel arcs with $N_0$ vertices and $m$ arcs. The least $h$
    with a nonzero count, respectively $m$ minus the largest $s$ with a
    nonzero count, is the least size of a feedback arc set.
    Mundhra~\cite[Thm.~82.9]{Mundhra2026} shows the following. A
    deterministic algorithm that computes this size in time $2^{o(N_0)}$
    gives a deterministic algorithm that computes the size of a maximum
    cut of every simple graph with $n$ vertices in time $2^{o(n)}$.
\end{enumerate}

\section{Open problems}\label{sec:discussion}

\paragraph{Connectivity with the exponent of \cref{thm:engine}.}
Let $S=\lvert X\rvert+L+n$. The exponents of \cref{thm:components} are
$\hat\tau(S)$ and $\tau(S+\lvert\cC_\vee\rvert+m)$. For bounded
constraint width, \cref{thm:engine} gives the exponent $u/\sqrt{\log u}$
for total width $u=S$, respectively $u=S+\lvert\cC_\vee\rvert+m$. Our
exponents are larger by factors of order $(\log\log u)^2$, respectively
$(\log\log u)^2/\log\log\log u$. Also, \cref{thm:components} is
restricted to rational weights and, by \cref{rem:residues}, weights in
$\Z/M\Z$ for $\log M$ polynomial in~$S$. Is the component polynomial of
\cref{thm:components} computable with $2^{O(S/\sqrt{\log S})}$ operations
over every commutative ring? \Cref{cor:components-width,cor:directed-width}
remove the factor from the part of the exponent that comes from the
constraints outside~$\cC_\vee$. If the largest width of these constraints
is at most $(S+L)^{1-\varepsilon}$, the exponent is
$\hat\tau(S)+L/\sqrt{\log(2+L)}$, for the $S$ there. They do not remove
the factor from the part that comes from the vertices of the graphs and
the variables of the clauses.

\paragraph{Dense graphs without a reduction from maximum cuts.}
For several counts whose bounds grow with the number of edges, we know of
no reduction from maximum cuts as in \cref{sec:lower}. These are
\begin{itemize}
  \item the induced trees by size
    (\cref{cor:connected-sets}~\ref{it:connected-sets-nm} with
    $e(U)=|U|-1$);
  \item the connected feedback vertex sets of \cref{rem:connected-fvs},
    whose test for a forest uses the number of edges;
  \item the edge multiway cuts and multicuts of
    \cref{cor:edge-multiway-cuts,cor:all-multicuts}; and
  \item the arc sets of \cref{thm:arc-sets}~\ref{it:arc-sets-rooted}
    and~\ref{it:arc-sets-separated}.
\end{itemize} Can they be counted in time $2^{o(n)}$ on
all graphs with $n$ vertices? With $r$ edge-cost values, the exponent
$\hat\tau(rn+\lvert\mathcal F\rvert)$ of \cref{cor:steiner-cost-values} is
$o(n)$ only for $r=o(\sqrt{\log n}/(\log\log n)^2)$. Can the vertex sets
of the optimal Steiner trees be counted in time $2^{o(n)}$ for all edge
costs in $\{0,\dots,n^C\}$?

\paragraph{Single evaluations by pathwidth.}
The \emph{pathwidth ETH} of Lampis and
Vasilakis~\cite{LampisVasilakis2026} states that 3-SAT cannot be decided
in time $2^{o(p)}n^{O(1)}$ given a path decomposition of width $p$ of the
primal graph. Here $o(p)=p/f(p)$ for some nondecreasing, unbounded and
computable~$f$. Lampis and Vasilakis show that, under this hypothesis,
the chromatic number cannot be computed from a path decomposition of
width~$p$ in time $p^{o(p)}n^{O(1)}$. The coefficients of $T(G;x,y)$ give
the chromatic number, so the same holds for them. Mannens and
Nederlof~\cite{MannensNederlof2023Full} computed these coefficients in
time $p^{O(p)}n^{O(1)}$ from a tree decomposition of width~$p$. Under
ETH, which the Anthropic and OpenAI ETH
preprints~\cite{Claude2026ETH,OpenAI2026ETH} refuted, they also excluded
the time $c^{o(c)}n^{O(1)}$ for $T(G;x,y)$ given a cut decomposition of
width~$c$. This holds at every integer point $(x,y)\ne(1,1)$ with
$(x-1)(y-1)<0$ or $x=1$, and the cut width is at least the
pathwidth. Does the pathwidth ETH exclude the time
$p^{o(p)}n^{O(1)}$ for one evaluation at such a point, such as the number
$T(G;2,0)$ of acyclic orientations?

\section*{Formalisation in Lean}\label{sec:lean}

The statements of this paper and of \cref{sec:own-encoding} are formalised in Lean~4 with
the Mathlib library, in a formalisation that accompanies the manuscript.
The Lean files and the test scripts described in the AI statement below
are available at
\url{https://github.com/serggasp/ring-csp/components/}. Before
any proof was attempted, two independent reviews checked each formal
statement against the paper. All mathematical statements, all statements
that a reduction is correct and all operation counts are proved there from
the standard axioms of Lean, with two kinds of exception. First, the
sparsification lemma (\cref{lem:sparsification}) is imported
from~\cite{Gaspers2026RingCSP} and not proved. Second, running times and
space bounds are not
formalised, as this would need a formal model of computation. In particular, \cref{thm:tandon}, whose content is a running
time, enters as a hypothesis, while the correctness of the reductions
that prove it in that appendix is formalised. The formalisation also led to two
corrections in that appendix: a sharper bound on the prefix codes in
\cref{enc:eq-bpf}, and the condition $m(\mathrm{out}_x)<2^k$ on pointers
in Part~G.

\section*{AI statement}

Anthropic's Claude (in the versions Opus 5.5, Fable 5.2, Sonnet 5.5, and Haiku 5.5) was used as a research collaborator.
The author posed the questions, directed, and supervised the work; the statements,
proofs and initial text were developed in extensive collaboration with Claude. Claude also wrote scripts that test by exhaustive
enumeration on small instances the constructions, identities and reductions
in the proofs of most counting results of
\cref{sec:component-polynomial,sec:connected-applications,sec:orders,sec:directed},
the identity of \cref{lem:surjections}, and the constructions and identities of
\cref{sec:own-encoding}; their documentation lists what
each of them tests. The scripts are available at the address given in
the paragraph \hyperref[sec:lean]{Formalisation in Lean}. They test no bound on the running time or the space,
and of the rest of the proof of \cref{thm:tandon-width} only the step to
values $0$ and~$1$, the residue tables, the bound of \cref{lem:truncation}
and the parity discards of \cref{enc:final-sum}.

\appendix
\makeatletter
\let\appendixseccntformat\@seccntformat
\renewcommand{\@seccntformat}[1]{%
  \ifstrequal{#1}{section}{\appendixname~\thesection\quad}{\appendixseccntformat{#1}}}
\makeatother

\section{A Ring CSP proof of Tandon's theorem}\label{sec:own-encoding}\label{enc:sec}

\Cref{thm:tandon} and the construction behind it are due to
Tandon~\cite{Tandon2026}. This appendix gives a self-contained proof of
\cref{thm:tandon} in the language of Ring CSPs used in the rest of this
report; it follows Tandon's approach and writes out in full several steps
that Tandon's text states briefly, which are listed at the end of the
paragraph \emph{What is reused and what is new} (\cref{enc:sec-G}). The
statements, the simplifications below and the proofs are ours. The
appendix serves two purposes: the results of this report do not depend
on the statement of Tandon's weighted grid theorem, which is in a
preprint, nor on the two readings of it in \cref{sec:tandon-statement}; and
\cref{thm:tandon-width}, which adds wide constraints to this
construction, does not follow from the statement of \cref{thm:tandon}.
Tandon's statement does not say so, but his algorithm makes no random
choice: it enumerates its guesses, its primes and the irreducible
polynomials that define its finite fields, and it chooses its parity
tests, the counterparts of the rows of \cref{enc:def-rows}, by minimising
a potential over all candidates, as \cref{enc:rows} does here.
We anticipate that this appendix will be replaced by citing future versions of Tandon's paper
directly: for \cref{thm:tandon} by its
statement, and for \cref{enc:uses} by its construction.

The appendix proves \cref{enc:reduction-fixed,enc:reduction}, which reduce
a sum over the assignments of an instance as in \cref{thm:tandon},
weighted by a function of some of its Boolean variables, to partition
functions of instances as in \cref{lem:network}; with \cref{lem:network}
they give \cref{thm:tandon-width} (\cref{sec:wide-proof}), and through it
\cref{thm:tandon}. Of Tandon's lemma for instances whose variables are Boolean
and lie in at most two scopes each, we use only the form \cref{lem:network}, which we derive from \cref{thm:engine};
\cref{lem:truncation} gives the truncation bound.
Part~F (\cref{enc:sec-F}) proves \cref{enc:reduction-fixed}, the source of
the bounds $2^{O(\tau(n_0+m_0+r))}$, and Part~G (\cref{enc:sec-G}) proves
\cref{enc:reduction}, the source of the bounds $2^{O(\hat\tau(n_0+r))}$.

\paragraph{Idea of the proof.}
The proof replaces the sum over assignments by a sum over short records of
how the values compare, and counts exactly the assignments that have a
given record. First, every variable receives a copy, a new variable that
must take the same value and carries its strict comparisons, and an integer \emph{key}: its value followed by a few
binary digits that differ for distinct variables and are chosen so that a
comparison holds if and only if the key of its first variable is less than
that of its second (\cref{enc:def-normal,enc:keys}). For two keys, the
proof records the first binary digit in which they differ and the bit of
the first key there. Recorded for the two variables of every comparison,
for every two variables of a further constraint, for a fixed variable with
value $0$ and every variable of $U$, and for every key and the least and
the greatest key that the domain of its variable allows, these records
decide whether every comparison holds, give the value of every further
constraint and the argument of $A$, and describe the assignments that
have them (\cref{enc:def-copy-fixed}). Given the records, all that is left
to choose is the digits of the keys, and at every digit $j$, two keys
whose first difference comes after $j$, or that are joined by a chain of
such pairs, must have the same bit. So the number of assignments with
given records is $2^F$, where $F$ counts the pairs of a digit $j$ and a
set of keys that must share their bit at $j$ on which no record fixes
this bit (\cref{enc:count}). These sets are the connected parts of a graph
built from the records. The spanning tree that takes the edges of this
graph in decreasing order of their digit, and keeps those that join two
parts kept so far, has the same parts (\cref{enc:kruskal}); the sum
guesses this tree and checks the guess by testing whether two words that
name parts are equal. \Cref{lem:truncation} replaces every such test, up
to a small error, by a signed sum of products of a function of one word
and a function of the other (\cref{enc:trunc-codes}). Then $Z_A(\cI_0)$ is
a sum, over $F$, of $2^F$ times the nearest integer to a signed sum of
counts of guesses that pass checks, each of which reads the data placed
at one vertex of the graph, at one constraint or at one variable of $U$,
and copies of a few data placed elsewhere
(\cref{enc:record-fixed,enc:rounding-fixed}). These data are split into
about $N^{1/4}$ blocks, each block becomes one constraint, and what two
blocks must agree on is written in Boolean variables that lie only in
these two constraints, so that the counts are partition functions of
instances as in \cref{lem:network} (\cref{enc:counting,enc:messages}). This
is Part~F, with $N=n_0+m_0+r$. Part~G, with $N=n_0+r$, keeps the number of
records at $O(N)$ even if there are about $n_0^2$ comparisons: it first
branches over the keys of the few variables that lie in many comparisons
(\cref{enc:def-strip}), and then keeps only $O(N)$ of the remaining
comparisons, chosen by a pass over the variables in decreasing order of
key that the sum guesses and checks
(\cref{enc:def-scan,enc:scan-exact}).

\paragraph{Simplifications.}
The proof of \cref{thm:tandon} needs less than Tandon's theorem provides,
which allows four simplifications. (i) Every task has one interval of integers as its domain, of polynomial
size, with weight~$1$; so there are no weights on domain values, and
Tandon's treatment of large domains is not needed. (ii) There is no circuit on the outcomes of
comparisons: a constraint that is not a comparison takes the values $0$
and $1$ and reads the order type of its scope from the first differences
of the keys of the pairs of variables in its scope; all weights enter through one function $A$ on Boolean
variables (\cref{enc:uses}), so no products of weights modulo a prime are
guessed. (iii) As the keys of distinct variables differ,
equal values need no separate treatment (\cref{enc:keys}). (iv) What one block passes to another is written in
binary as the index of an element of the set of its allowed contents, so
only the size of this set has to be bounded (\cref{enc:messages}).

\subsection{The statements and their uses}\label{enc:uses}

\encstatements

\subsection{Notation and the normal form}\label{enc:notation}

Throughout, $\cI_0$, $U$ and $\mu'$ are as in the hypotheses of
\cref{enc:uses}, $N$ is $n_0+m_0+r$ in Part~F and $n_0+r$ in Part~G, and
$N\ge N_*$. Let $\ell=\ell(n_0+r)$ and $\lambda=\lambda(n_0+r)$. As
$m_0\le2n_0^2$ after repeated comparisons are dropped (a repeated
comparison is the same $0/1$ factor) and $r\le n_0^C$, $\ell(N)$ and
$\lambda(N)$ differ from $\ell$ and $\lambda$ by constant factors. All
constants in $O(\cdot)$ depend only on $B$ and~$C$. If a domain is empty,
then $Z_A(\cI_0)=0$ and the algorithms enumerate nothing. Let $\mathcal
Q_\emptyset$ be the instance with the variables $y_u$ and, for every $u\in U$,
a constraint on $\{y_u\}$ with value $0$ (one constraint with empty scope
and value $0$ if $U=\emptyset$); so $Z(\mathcal Q_\emptyset^A)=0$, and
$\mathcal Q_\emptyset$ is as in \ref{enc:F-instances} and
\ref{enc:R-instances}, with $s=\max\{\lvert U\rvert,1\}$, $d=1$ and constant~$\beta$.

\begin{definition}[normal form, keys]\label{enc:def-normal}
  Let $X_0$ be the set of variables of $\cI_0$. The \emph{normal form}
  $\cI_1$ of $\cI_0$ is obtained as follows.
  \begin{enumerate}[label=(\roman*)]
    \item Add a variable $\bot$ with domain $\{0\}$.
    \item Let $G_{\rm cmp}$ be the digraph on $X_0$ with an arc $x\to x'$
      for every comparison $x<x'$ or $x\le x'$. If a strongly connected
      component of $G_{\rm cmp}$ contains both ends of a strict comparison,
      the normal form is not defined. Otherwise,
      for every strongly connected component $X$, with its elements
      $x_1,\dots,x_k$ in a fixed order, delete the comparisons with both ends
      in $X$ and add the constraints $\one[x_i=x_{i+1}]$ for $i<k$.
    \item For every $v\in X_0$, add a \emph{twin} $v^{\rm s}$ with the
      domain of $v$ and the constraint $\one[v=v^{\rm s}]$. The weak
      comparisons that remain stay on the variables of $X_0$; every strict
      comparison $x<x'$ that remains is replaced by $x^{\rm s}<(x')^{\rm s}$.
    \item Fix an injective \emph{tie rank} $\iota$ from the variables to
      $\{0,\dots,2^{D_\iota}-1\}$, $D_\iota=\lceil\log(2n_0+2)\rceil$, such
      that $\iota(x)<\iota(x')$ for every weak comparison $x\le x'$ and
      $\iota(x^{\rm s})>\iota((x')^{\rm s})$ for every strict comparison
      $x^{\rm s}<(x')^{\rm s}$ of $\cI_1$.
  \end{enumerate}
  The variables of $\cI_1$ are its \emph{tasks}; $V$ is their set and
  $n=\lvert V\rvert=2n_0+1$. Let $D_{\rm val}=\lceil\log(n_0^C+1)\rceil$ and
  $D=D_{\rm val}+D_\iota=O(\ell)$. The \emph{key} of a task $v$ at an
  assignment $a$ is $\kappa_v(a)=a(v)2^{D_\iota}+\iota(v)<2^D$, written with
  $D$ binary \emph{digits} numbered $1,\dots,D$ from the most significant;
  the last $D_\iota$ are the \emph{tie digits}, and the first $D_{\rm val}$
  write $a(v)$. Every comparison of $\cI_1$ is read as the \emph{arc}
  $x\to x'$ meaning $\kappa_x<\kappa_{x'}$. The \emph{test pairs} are, for
  every constraint $c$ of $\cI_1$ that is not a comparison, the pairs
  $(x,x')$ of distinct tasks of $S_c$ with $\iota(x)<\iota(x')$ (a pair in
  several such constraints is a separate test pair of each), and the pairs
  $(\bot,u)$ for $u\in U$ (in this order, whatever $\iota$); there are $O(n_0+r)$ of them.
\end{definition}

Keys of distinct tasks differ in a tie digit, as $\iota$ is injective, so
they are distinct. Let $j$ be the first digit in which $\kappa_x(a)$ and
$\kappa_{x'}(a)$ differ, and $b$ the bit of $\kappa_x(a)$ there; then
$\kappa_x(a)<\kappa_{x'}(a)$ if and only if $b=0$. If $j\le D_{\rm val}$, then
$a(x)\ne a(x')$, and $a(x)<a(x')$ if and only if $b=0$; if $j>D_{\rm val}$, then
$a(x)=a(x')$. So $(j,b)$ determines which of $a(x)<a(x')$, $a(x)=a(x')$ and
$a(x)>a(x')$ holds. Hence the order type of the scope of every constraint
that is not a comparison, and the value $a(u)=\one[a(\bot)<a(u)]$ of every
$u\in U$, are functions of the first differences of the test pairs.

As the tie rank puts $x$ before $x'$ for a weak comparison and after it
for a strict one, $\kappa_x<\kappa_{x'}$ holds if and only if $a(x)\le a(x')$
for a weak comparison $x\le x'$ and if and only if $a(x)<a(x')$ for a strict
one (\cref{enc:keys}); the twins let a variable of $\cI_0$ lie in
comparisons of both kinds.

\begin{lemma}[keys]\label{enc:keys}
  If some strongly connected component of $G_{\rm cmp}$ contains both ends
  of a strict comparison, then $Z_A(\cI_0)=0$. Otherwise, a tie rank exists; an assignment $a$ of $\cI_1$
  satisfies the comparisons of $\cI_1$ if and only if
  $\kappa_x(a)<\kappa_{x'}(a)$ for every arc $x\to x'$; $Z_A(\cI_1)=Z_A(\cI_0)$;
  and $\cI_1$ has $n=2n_0+1$ tasks, at most $m_0$ comparisons, at most
  $r+2n_0$ further constraints, all with values $0$ and $1$ and on at most
  $\max\{B,2\}$ tasks, and $O(n_0+r)$ test pairs.
\end{lemma}

\begin{proof}
  \emph{Strict comparisons in a component.} Let a strongly connected
  component of $G_{\rm cmp}$ contain both ends of a strict comparison
  $x<x'$. It contains a directed path from $x'$ to $x$, a sequence of
  comparisons $x'=z_0\trianglelefteq z_1\trianglelefteq\dots\trianglelefteq
  z_k=x$, each $\le$ or~$<$. An assignment $\varphi$ of $\cI_0$ at which all
  of them and $x<x'$ hold has $\varphi(x)<\varphi(x')\le\varphi(x)$, which is
  impossible; so every term of $Z_A(\cI_0)$ has a factor~$0$.

  \emph{The tie rank.} Let $G_{\rm w}$ be the digraph on $X_0$ of the weak
  comparisons of $\cI_1$, and $G_{\rm s}$ the digraph on the twins with an
  arc $x^{\rm s}\to(x')^{\rm s}$ for every strict comparison
  $x^{\rm s}<(x')^{\rm s}$ of $\cI_1$. Both are acyclic: their arcs come
  from arcs of $G_{\rm cmp}$ between distinct strongly connected
  components, and a directed cycle of $G_{\rm cmp}$ lies inside one
  component. Give the elements of $X_0$ the ranks $0,\dots,n_0-1$ in a
  topological order of $G_{\rm w}$, the task $\bot$ the rank $n_0$, and the
  twins the ranks $n_0+1,\dots,2n_0$ in the reverse of a topological order
  of $G_{\rm s}$. This $\iota$ is injective, below $2n_0+1\le2^{D_\iota}$,
  and has the monotonicity of \cref{enc:def-normal}~(iv).

  \emph{Arcs.} For a weak comparison $x\le x'$ we have
  $\iota(x)<\iota(x')$, so $a(x)\le a(x')$ implies
  $\kappa_x(a)<\kappa_{x'}(a)$, and $a(x)>a(x')$ implies
  $\kappa_x(a)\ge(a(x')+1)2^{D_\iota}>\kappa_{x'}(a)$, as $\iota<2^{D_\iota}$.
  For a strict comparison $x^{\rm s}<(x')^{\rm s}$, write $y=x^{\rm s}$ and
  $y'=(x')^{\rm s}$; then $\iota(y)>\iota(y')$, so $a(y)<a(y')$ implies
  $\kappa_y(a)<(a(y)+1)2^{D_\iota}\le\kappa_{y'}(a)$, and $a(y)\ge a(y')$
  implies $\kappa_y(a)\ge a(y')2^{D_\iota}+\iota(y)>\kappa_{y'}(a)$.

  \emph{The sum.} Map every assignment $\varphi$ of $\cI_0$ to the
  assignment $\varphi^+$ of $\cI_1$ that extends it by $\bot=0$ and
  $v^{\rm s}=\varphi(v)$ for $v\in X_0$. An assignment of $\cI_1$ that is not
  of this form has $a(v^{\rm s})\ne a(v)$ for some $v$, so its product of
  constraints is $0$. We show that the product of the constraints of
  $\cI_1$ at $\varphi^+$ equals that of $\cI_0$ at $\varphi$. The
  constraints of $\cI_0$ that are not comparisons are constraints of
  $\cI_1$, with the same scopes and functions. The twin constraints are $1$
  at $\varphi^+$. For a strongly connected component $X$, the product of
  the comparisons of $\cI_0$ inside $X$, all weak, is $1$ at $\varphi$
  if and only if $\varphi$ is constant on $X$: if it is constant, every
  $x\le x'$ holds, and if they all hold, then directed paths in both
  directions give $\varphi(x)\le\varphi(x')\le\varphi(x)$ for $x,x'\in X$.
  The product of the equalities $\one[x_i=x_{i+1}]$ has the same value. The
  remaining weak comparisons are unchanged, and the strict comparison
  $x^{\rm s}<(x')^{\rm s}$ has the value $\one[\varphi(x)<\varphi(x')]$ at
  $\varphi^+$. As $U\subseteq X_0$ and $\varphi^+|_U=\varphi|_U$, we
  get $Z_A(\cI_1)=Z_A(\cI_0)$.

  \emph{Sizes.} There are $n_0$ twins and $\bot$, so $n=2n_0+1$. Every
  comparison of $\cI_1$ comes from one of $\cI_0$. The further constraints
  are the $r$ of $\cI_0$, at most $k-1$ equalities for a component of $k$
  elements, so at most $n_0$ in all, and $n_0$ twin constraints; they take
  the values $0$ and $1$, and the new ones have two tasks. A further
  constraint has at most $\binom{\max\{B,2\}}2$ test pairs, and there are
  $\lvert U\rvert\le n_0$ pairs $(\bot,u)$, so there are at most
  $\binom{\max\{B,2\}}2(r+2n_0)+n_0=O(n_0+r)$ test pairs.
\end{proof}

\subsection{Tools: codes, exposure, assembly, local systems}\label{enc:tools}

This subsection provides four tools. The first (\emph{Codes}) writes
each factor of the truncated expansion of an equality test
(\cref{lem:truncation}) as a sum of terms whose checks each read one of
the two words compared. The second (\emph{Exposure}) cuts a tree whose
vertices carry positive integer weights into subtrees of small total
weight and single vertices, by repeatedly removing a vertex that splits a
subtree into parts of at most half its weight, so that the way in which
these subtrees are joined is described by few bits. The third
(\emph{Assembly}) lets every vertex point to the vertex at which its part
of such a subtree is attached, and shows that local conditions on these
pointers hold if and only if the guessed edges form a spanning tree whose
subtrees of this kind, and the edges between them, are the guessed ones. The fourth (\emph{Local systems}) turns a sum over data
placed at the vertices and constraints, whose validity is a conjunction of
checks that each read the data at one place and copies of a few data from
elsewhere, into instances as in \cref{lem:network}. Nothing here depends on Part~F or Part~G, which fix
$w$, the vertex weights, $B_e$ and $\ell_0$ where they are used.

\paragraph{Codes.}
An equality test of two words is a product of factors $\Delta_\rho$
(\cref{lem:truncation}); a code splits one factor into terms whose checks
each read only one of the two words.

\begin{definition}[codes]\label{enc:def-codes}
  Let $w\ge1$ and let $\lambda_w=\lceil\log(2w)\rceil$. For $0<\rho'<w$ let
  $\mathbb F_{\rho'}$ be $\mathbb F_2[X]$ modulo the first irreducible
  polynomial of degree $\rho'+\lambda_w$ in a fixed order, whose elements
  are the polynomials of degree less than $\rho'+\lambda_w$; it depends only
  on $\rho'$ and $w$, so it is the same at both operands of a test. For a test of two words $x,x'\in\bits^w$, a \emph{code} is a
  grade $\rho\in[w]$, a branch $+\eta_\rho$ or $-\eta_{\rho-1}$ (there is no
  code with the branch $-\eta_0$), and a \emph{summand} for the branch
  $\pm\eta_{\rho'}$: for $0<\rho'<w$ a pair
  $(\xi,\zeta)\in\mathbb F_{\rho'}^2$, with coefficient
  $\pm\lvert\mathbb F_{\rho'}\rvert^{-1}=\pm2^{-\rho'-\lambda_w}$ and the two
  \emph{evaluation checks} $f_x(\xi)=\zeta$ and $f_{x'}(\xi)=\zeta$; for
  $\rho'=w$ a word $y\in\bits^w$, with coefficient $\pm1$ and the evaluation
  checks $x=y$ and $x'=y$. Here $f_x$ is as before \cref{lem:truncation}. A
  code is written as $\rho$ in $\lceil\log(w+1)\rceil$ bits, the branch in
  one bit, and the summand in $2(\rho'+\lambda_w)$ or $w$ bits. Each
  evaluation check reads one operand and the code only.
\end{definition}

\begin{lemma}[codes]\label{enc:codes}
  For a test of two words $x,x'\in\bits^w$ and $\rho\in[w]$, the sum over
  the codes of grade $\rho$ of their coefficients times the product of
  their two evaluation checks is $\Delta_\rho(x,x')$ of
  \cref{lem:truncation}. A code of grade $\rho$ has at most
  $2\rho+3\lambda_w+1\le6w$ bits, the binary exponent of its denominator is
  at most $\rho+\lambda_w$, and there are at most $2^{2\rho+2\lambda_w+1}$
  codes of grade~$\rho$. The polynomials that define the $\mathbb F_{\rho'}$ are found, and an
  evaluation check is decided, in time $2^{O(w)}$. In particular, tests of
  widths $w_1,\dots,w_k$ have codes of total length at most
  $6(w_1+\dots+w_k)$.
\end{lemma}

\begin{proof}
  The finite fields $\mathbb F_{\rho'}$ exist, as $\mathbb F_2[X]$ has an
  irreducible polynomial of every degree $t\ge1$: the minimal polynomial
  of a generator of the multiplicative group of the field with $2^t$
  elements. So
  $\lvert\mathbb F_{\rho'}\rvert=2^{\rho'+\lambda_w}\ge2^{\rho'+1}w$, as
  required before \cref{lem:truncation}, and the sums
  \begin{gather*}
    \sum_{\xi,\zeta\in\mathbb F_{\rho'}}\lvert\mathbb F_{\rho'}\rvert^{-1}
    \one[f_x(\xi)=\zeta]\,\one[f_{x'}(\xi)=\zeta]=\eta_{\rho'}(x,x')
    \quad(0<\rho'<w),\\
    \sum_{y\in\bits^w}\one[x=y]\,\one[x'=y]=\one[x=x']=\eta_w(x,x')
  \end{gather*}
  are the definitions of $\eta_{\rho'}$ there. The codes of grade $\rho$
  with the branch $+\eta_\rho$ thus sum to $\eta_\rho(x,x')$, those with the
  branch $-\eta_{\rho-1}$ to $-\eta_{\rho-1}(x,x')$ if $\rho\ge2$, and there
  are none with this branch if $\rho=1$, where $\eta_0=0$. The sum is
  $\eta_\rho-\eta_{\rho-1}=\Delta_\rho$.

  A code of grade $\rho$ has $\rho'\in\{\rho,\rho-1\}$. Its length is at
  most $\lceil\log(w+1)\rceil+1+2(\rho+\lambda_w)\le2\rho+3\lambda_w+1$ if
  $\rho'<w$, and $\lceil\log(w+1)\rceil+1+w$ with $w=\rho$ otherwise; as
  $\lambda_w\le w$ and $\rho\le w$, this is at most $6w$. The coefficient
  is $\pm2^{-\rho'-\lambda_w}$ or $\pm1$. For a fixed grade there are two
  branches and at most $\lvert\mathbb F_{\rho'}\rvert^2\le2^{2\rho+2\lambda_w}$
  or $2^w$ summands. The irreducible polynomials of degree at most
  $w+\lambda_w\le2w$ are found by trial division of each candidate by all
  polynomials of smaller degree, and $f_x(\xi)$ is evaluated by Horner's
  rule, both in time $2^{O(w)}$. The last claim is the sum of the bounds
  $6w_i$.
\end{proof}

\begin{lemma}[truncation and codes]\label{enc:trunc-codes}
  Let $S=\sum_tc_t\prod_{e\in E_t}\one[x_e=x'_e]$ be a sum as before
  \cref{lem:truncation}, with $\lVert S\rVert_1\le2^{H_1}$ and at most $M$
  tests in every term, the test $e$ of two words of width $w_e\ge1$, and let
  $\lambda_e=\lceil\log(2w_e)\rceil$ and $R=2(H_1+4M+4)$.
  \begin{enumerate}[label=(\alph*)]
    \item $\lvert S-S_R\rvert\le1/16$, and every product
      $\prod_{e\in E_t}\Delta_{\rho_e}(x_e,x'_e)$ kept in $S_R$ has absolute
      value at most $1$ and a denominator dividing
      $2^{\sum_e(\rho_e+\lambda_e)}$, which divides
      $2^{R+\sum_{e\in E_t}\lambda_e}$.
    \item For a finite set $E$ of tests and $R'\ge0$, replacing every factor
      $\Delta_{\rho_e}$ of $\prod_{e\in E}\Delta_{\rho_e}$ by the sum over the
      codes of grade $\rho_e$ (\cref{enc:codes}) and multiplying out is exact.
      There are at most $2^{3R'+\sum_{e\in E}(2\lambda_e+1)}$ tuples of
      grades $\rho_e\in[w_e]$ with $\sum_e\rho_e\le R'$ and a code of grade
      $\rho_e$ for every $e$; for each, the product of the code coefficients
      is $\pm2^{-\epsilon}$ with $0\le\epsilon\le R'+\sum_e\lambda_e$, and the
      codes have at most $2R'+\sum_e(3\lambda_e+1)$ bits in all.
  \end{enumerate}
\end{lemma}

\begin{proof}
  (a) The first claim is \cref{lem:truncation}. By its proof,
  $\lvert\Delta_\rho\rvert\le2^{1-\rho}\le1$ for $\rho\ge1$, and by
  \cref{enc:codes} the denominator of $\Delta_{\rho_e}$ divides
  $2^{\rho_e+\lambda_e}$; sum over $e$ with $\sum_e\rho_e\le R$. (b)
  Exactness is \cref{enc:codes}. For $k=\lvert E\rvert$ there are
  $\binom{R'}k\le2^{R'}$ tuples of positive grades with sum at most $R'$,
  and given the grades at most $\prod_e2^{2\rho_e+2\lambda_e+1}\le
  2^{2R'+\sum_e(2\lambda_e+1)}$ tuples of codes; a code of grade $\rho_e$
  has denominator exponent at most $\rho_e+\lambda_e$ and at most
  $2\rho_e+3\lambda_e+1$ bits, by \cref{enc:codes}.
\end{proof}

\paragraph{Exposure.}
In this paragraph, $T$ is a tree of maximum degree $3$ with totally
ordered vertices, positive integer \emph{vertex weights} $m(x)$, with
$m(X)=\sum_{x\in X}m(x)$, and edges with distinct \emph{priorities}, which
are ordered first by an \emph{edge weight} in $\{0,\dots,D+1\}$. A
\emph{cutoff} is a priority or a symbol $(j,\infty)$, $j\in[D]$, which
lies above the priorities of edge weight at most $j$ and below the others. For a
cutoff $\theta$ and a forest $T'$, $T'^{>\theta}$ is the forest on the
same vertices with the edges of $T'$ of priority above~$\theta$; we write
$T'_{>j}$ for $T'^{>(j,\infty)}$. Every vertex carries a set of
\emph{pins} in $[D]\times\bits$. The \emph{status} of a vertex set at digit
$j$ is \emph{none} if it has no pin at digit $j$, the bit $b$ if all its
pins at digit $j$ have bit $b$, and \emph{conflict} otherwise; the status
of a union is the \emph{combination} of the statuses. A \emph{subtree} is a
vertex set $S$ with $T[S]$ connected; a \emph{centroid} of $S$ is a vertex
$c\in S$ such that every component of $T[S]-c$ has weight at most $m(S)/2$,
and $c(S)$ is the least centroid of~$S$.

\begin{lemma}[centroids]\label{enc:centroids}
  Every subtree $S$ has a centroid. If $c$ is one, then the centroids of
  $S$ are $c$ and, if a component $Y$ of $T[S]-c$ has weight $m(S)/2$, the
  neighbour of $c$ in~$Y$; there is at most one such~$Y$.
\end{lemma}

\begin{proof}
  Start at a vertex $x\in S$; while a component $Y$ of $T[S]-x$ has weight
  above $m(S)/2$, move to the neighbour $y$ of $x$ in~$Y$. Then the
  component of $T[S]-y$ containing $x$ is $S\setminus Y$, of weight below
  $m(S)/2$, and the others lie in $Y\setminus\{y\}$, so the largest weight of
  a component decreases while it exceeds $m(S)/2$, and the walk ends at a
  centroid. Let $c$ be a centroid. Two components of weight $m(S)/2$ would
  leave no weight for $c$, as $m(c)>0$. If $Y$ has weight $m(S)/2$, its vertex
  $c'$ adjacent to $c$ is a centroid: the component of $T[S]-c'$ containing
  $c$ is $S\setminus Y$, of weight $m(S)/2$, and the others lie in
  $Y\setminus\{c'\}$. Conversely, let $c'\ne c$ be a centroid, $A$ the
  component of $T[S]-c$ containing $c'$ and $B$ that of $T[S]-c'$
  containing~$c$. A vertex outside $A$ is joined to $c'$ through $c$, so
  it lies in $B$; hence $m(A)+m(B)\ge m(S)$, both are at most $m(S)/2$, and
  $m(A\cap B)=0$, so $A\cap B=\emptyset$. An inner vertex of the path from
  $c$ to $c'$ would lie in $A\cap B$; so $c'$ is the neighbour of $c$
  in~$A$, and $m(A)=m(S)/2$.
\end{proof}

\begin{definition}[exposure, exterior data]\label{enc:def-exposure}
  Let $B_e\ge1$. The \emph{exposure} of $T$ is defined by a recursion on
  subtrees $S$, the \emph{recursion sets}, starting with $S=V(T)$: if
  $m(S)\le B_e$, then $S$ is a \emph{small piece}; otherwise $\{c(S)\}$ is
  an \emph{exposed piece}, and the recursion continues with the vertex sets
  of the components of $T[S]-c(S)$. The pieces partition $V(T)$ into
  subtrees. The \emph{host} of a piece is its least centroid; the
  \emph{cut edges} are the edges of $T$ between distinct pieces, and the
  \emph{terminals} of a piece are its vertices incident with cut edges. The
  \emph{compressed tree} of a piece $\Pi$ is empty if $\Pi$ has no terminal;
  otherwise it arises from the least subtree of $T[\Pi]$ containing the
  terminals of $\Pi$ by suppressing every vertex of degree $2$ that is not a
  terminal: its vertices are the terminals and the other vertices of degree
  $3$ of that subtree, and each of its edges stands for a path of the
  subtree whose inner vertices are suppressed, and is \emph{labelled} with
  the least priority on that path. The \emph{exterior graph} $\mathrm{Ext}(T)$ is the
  union of the compressed trees and the cut edges, a cut edge labelled with
  its priority; $\mathrm{Ext}(T)^{>\theta}$ keeps its edges of label above $\theta$.
  The \emph{exterior data} $\mathfrak X(T)$ are: for every piece its host,
  its weight and a flag \emph{exposed} or \emph{small}; for every cut edge
  its priority, its endpoints and the hosts of their pieces; the compressed
  trees, with their labels; and for every terminal $t$ of a piece $\Pi$ and
  every $j\in[D]$ the \emph{status of $t$ at digit $j$}, that of the
  component of $t$ in $T[\Pi]_{>j}$.
\end{definition}

A \emph{candidate} is a list $\mathfrak X$ of the format of exterior
data: hosts with vertex weights and flags, cut edges with priorities, endpoints and
endpoint hosts, a labelled graph per host (its compressed tree), and a
status in $\{\text{none},0,1,\text{conflict}\}$ per terminal and digit,
where the \emph{terminals} of $\mathfrak X$ are the endpoints of its cut
edges, and the terminals \emph{at} a host are the endpoints whose
endpoint host it is. The \emph{quotient} of $\mathfrak X$ is the multigraph on its hosts with an edge
between the endpoint hosts of every cut edge, and $\mathrm{Ext}(\mathfrak X)$ is formed from the
compressed trees and the cut edges as $\mathrm{Ext}(T)$. The weight of a set of hosts is
the sum of their vertex weights. The \emph{exterior check} (E) is the conjunction
of (E1)--(E3):
\begin{enumerate}[label=(E\arabic*)]
  \item the quotient is a tree;
  \item the set of all hosts \emph{passes}, where a set $\mathcal H$ of
    hosts that induces a subtree of the quotient passes if either
    $m(\mathcal H)\le B_e$ and $\mathcal H$ is one small piece, or
    $m(\mathcal H)>B_e$, some exposed host in $\mathcal H$ has the
    \emph{centroid property} below, and for the least such host $c$ every
    component of the quotient on $\mathcal H\setminus\{c\}$ passes. An
    exposed host $c\in\mathcal H$ has the centroid property if every
    component $\mathcal Y$ of the quotient on $\mathcal H\setminus\{c\}$
    has weight at most $m(\mathcal H)/2$, and if $m(\mathcal Y)=m(\mathcal
    H)/2$, then $c$ is less than the endpoint in $\mathcal Y$ of the cut
    edge between $c$ and $\mathcal Y$;
  \item for every $j\in[D]$ and every component of $\mathrm{Ext}(\mathfrak
    X)^{>(j,\infty)}$, the combination of the statuses at digit $j$ of its
    terminals is not conflict.
\end{enumerate}
The combination of no statuses is none; so a component of $\mathrm{Ext}(\mathfrak
X)^{>(j,\infty)}$ without terminal, which consists of vertices of degree
$3$ of compressed trees, has status none and passes (E3).
The \emph{exterior free count} $F_{\rm ext}(\mathfrak X)$ is the number of
pairs $(j,\mathcal Y)$ of $j\in[D]$ and a component $\mathcal Y$ of
$\mathrm{Ext}(\mathfrak X)^{>(j,\infty)}$ containing a terminal, all of whose
terminals have status none at digit~$j$. For a cutoff $\theta$ and a
vertex $x$, let $\mathrm{comp}_\theta(x)$ be the component of $x$ in $T^{>\theta}$ and
let $\nu_\theta(x)$ be the least terminal in $\mathrm{comp}_\theta(x)$ if there is one,
and the least vertex of $\mathrm{comp}_\theta(x)$ otherwise. For a piece $\Pi$, let
$F_{\rm loc}(\Pi)$ be the number of pairs $(j,Y)$ of $j\in[D]$ and a
component $Y$ of $T[\Pi]_{>j}$ without terminal, of status none at
digit~$j$.

\begin{lemma}[exposure of the tree, names]\label{enc:exposure}
  Let $T$, its vertex weights, of total $M$, its priorities and pins be as above,
  and let $B_e\ge1$.
  \begin{enumerate}[label=(\roman*)]
    \item There are at most $2M/B_e$ exposed and at most $6M/B_e+1$ small
      pieces, every small piece has weight at most $B_e$, there is one cut
      edge fewer than there are pieces and at most two terminals per cut
      edge, and a compressed tree has fewer than twice as many vertices as
      its piece has terminals. So $\mathfrak X(T)$ has
      $O((M/B_e+1)(\ell'+D))$ bits if a vertex, a weight and a priority take
      at most $\ell'$ bits.
    \item $\mathfrak X(T)$ passes (E1) and (E2), and it passes (E3) if no
      component of any $T_{>j}$, $j\in[D]$, has status conflict at
      digit~$j$.
    \item \emph{(Realisation.)} Let a candidate $\mathfrak X$ pass (E1) and
      (E2), and let a set $\Pi_h$ be given for every host $h$ of $\mathfrak
      X$, such that these sets partition $V(T)$, each $\Pi_h$ is a subtree of
      weight the weight of $h$ and with least centroid $h$, $\lvert
      \Pi_h\rvert=1$ if $h$ is exposed, and the edges of $T$ between distinct
      sets $\Pi_h$ are the cut edges of $\mathfrak X$, with their priorities,
      endpoints and endpoint hosts. Then the sets $\Pi_h$ are the pieces of
      the exposure of $T$, with the flags of $\mathfrak X$, and $\mathfrak
      X$ agrees with $\mathfrak X(T)$ except possibly in compressed trees
      and statuses.
    \item \emph{(Terminals.)} For every cutoff $\theta$, two terminals
      are joined in $T^{>\theta}$ if and only if they are joined in
      $\mathrm{Ext}(T)^{>\theta}$.
    \item \emph{(Names.)} $\nu_\theta(x)$ depends only on $\mathrm{comp}_\theta(x)$ and
      is injective on the components of $T^{>\theta}$. If $x$ lies in a
      piece $\Pi$ and $Y$ is its component in $T[\Pi]^{>\theta}$, then
      $\mathrm{comp}_\theta(x)=Y$ if $Y$ has no terminal, and otherwise the terminals
      of $\mathrm{comp}_\theta(x)$ are those of the component of $\mathrm{Ext}(T)^{>\theta}$
      containing any terminal of~$Y$. So $\nu_\theta(x)$ is computed from
      $T[\Pi]$, the terminals of $\Pi$ and~$\mathrm{Ext}(T)$.
    \item \emph{(Pins.)} For $j\in[D]$, the components of $T_{>j}$ are the
      components without terminal of the forests $T[\Pi]_{>j}$ and, for every
      component $\mathcal Y$ of $\mathrm{Ext}(T)^{>(j,\infty)}$ containing a terminal,
      the union of the components of the $T[\Pi]_{>j}$ that contain terminals
      of $\mathcal Y$, whose status at digit $j$ is the combination of the
      statuses of these terminals. Hence no component of any $T_{>j}$ has
      status conflict at digit $j$ if and only if no component without terminal
      of any $T[\Pi]_{>j}$ has this status, and $\mathfrak X(T)$ passes (E3); and then the
      number of pairs $(j,\hat Y)$ of $j\in[D]$ and a component $\hat Y$ of $T_{>j}$
      of status none at digit $j$ is $\sum_\Pi F_{\rm loc}(\Pi)+F_{\rm
      ext}(\mathfrak X(T))$.
  \end{enumerate}
\end{lemma}

\begin{proof}
  (i) Two recursion sets are disjoint or nested, and a recursion set
  strictly inside a recursion set $S$ lies in a component of
  $T[S]-c(S)$, so it has at most half the weight of $S$. Hence the recursion
  sets of weight in $(2^kB_e,2^{k+1}B_e]$ are pairwise disjoint, and there
  are at most $M/(2^kB_e)$ of them. Exposed pieces correspond to recursion
  sets of weight above $B_e$, so there are at most $\sum_{k\ge0}M/(2^kB_e)=
  2M/B_e$. A small piece is $V(T)$ or one of the at most $3$ components
  left by an exposed piece, and has weight at most~$B_e$. As $T$ is a tree
  and the pieces are subtrees, contracting the pieces leaves a tree, which
  has one edge fewer than vertices. A least subtree containing the
  terminals has only terminals as leaves, and a tree of maximum degree $3$
  with at least two vertices has fewer vertices of degree $3$ than leaves
  (a compressed tree with one vertex has one terminal). A piece takes $O(\ell')$
  bits, a cut edge $O(\ell')$, a compressed tree $O(\ell')$ per terminal,
  and the statuses $2D$ per terminal.

  For (ii) and (iii) we use the following claim. Let sets $\Pi_h$ be as in
  (iii), with $\mathfrak X$ passing (E1), or let them be the pieces of $T$
  with $\mathfrak X=\mathfrak X(T)$. Let $S$ be a subtree that is a union
  of sets $\Pi_h$, let $\mathcal H$ be the set of their hosts, and let $c\in
  \mathcal H$ with $\Pi_c=\{c\}$. Then $\mathcal H$ induces a subtree of the
  quotient, and $c$ has the centroid property in $\mathcal H$ if and only if
  $c=c(S)$. Indeed, a partition of $\mathcal H$ without a quotient edge
  between its parts would give a partition of $S$ without an edge of $T$
  between its parts. For a component $\mathcal Y$ of the quotient on
  $\mathcal H\setminus\{c\}$, the union $W_{\mathcal Y}$ of its sets is
  connected in $T$, as its sets are subtrees joined by cut edges; distinct
  components have no edge of $T$ between their unions, as it would be a cut
  edge; and the unions partition $S\setminus\{c\}$. So the $W_{\mathcal
  Y}$ are the vertex sets of the components of $T[S]-c$, with the same
  vertex weights, and the cut edge between $c$ and $\mathcal Y$ is the edge of $T$
  from $c$ to the neighbour of $c$ in $W_{\mathcal Y}$. By
  \cref{enc:centroids}, the centroid property says that $c$ is a centroid
  of $S$ less than every other centroid, that is, $c=c(S)$.

  (ii) The quotient of $\mathfrak X(T)$ is the tree obtained by
  contracting the pieces. Every recursion set $S$ is a union of pieces,
  and their hosts pass: if $m(S)\le B_e$, $S$ is one small piece; otherwise
  $\{c(S)\}$ is an exposed piece in $S$, by the claim it is the only
  exposed host in $S$ with the centroid property, and the components of
  the quotient on the other hosts correspond to the recursion sets of the
  components of $T[S]-c(S)$. (E3) follows from~(vi).

  (iii) We show by induction along the recursion of the exposure of $T$
  that every recursion set $S$ is the union of the sets $\Pi_h$ for the
  hosts $h$ of a set $\mathcal H_S$ that (E2) requires to pass; for
  $S=V(T)$, $\mathcal H_S$ is the set of all hosts. If $m(S)\le B_e$, then
  (E2) makes $\mathcal H_S$ a single small piece, so $S$ is one of the
  sets $\Pi_h$, flagged small. If $m(S)>B_e$, (E2) gives an exposed host $c\in
  \mathcal H_S$ with the centroid property; $\Pi_c=\{c\}$, so $c=c(S)$ by the
  claim, and the components of the quotient on $\mathcal H_S\setminus\{c\}$,
  which (E2) requires to pass, have as unions the recursion sets below $S$.
  Every host is reached once, so the sets $\Pi_h$ are the pieces, with their
  flags. Hosts, vertex weights and cut edges then agree by the hypotheses.

  (iv) Let $t,t'$ be terminals and $tTt'$ the path of $T$ between them. Its
  cut edges split it into paths inside pieces, each between two terminals
  of its piece $\Pi$, hence inside the least subtree of $T[\Pi]$ containing
  the terminals of $\Pi$, where it runs through whole paths of edges of the
  compressed tree, as suppressed vertices have degree~$2$. So all edges of
  $tTt'$ have priority above $\theta$ if and only if all cut edges on $tTt'$ and
  all compressed edges on the corresponding walk of $\mathrm{Ext}(T)$ have labels
  above~$\theta$. Conversely, every edge of $\mathrm{Ext}(T)^{>\theta}$ joins its ends
  by a path of $T^{>\theta}$.

  (v) Components with a terminal are named by a terminal in them, the
  others by a vertex that is not a terminal, and distinct components are
  disjoint; so names of distinct components differ. If $Y$ has no terminal,
  an edge of $T^{>\theta}$ from $Y$ to a vertex outside $Y$ is not in
  $T[\Pi]$, so it is a cut edge, and its end in $Y$ would be a terminal; so
  $\mathrm{comp}_\theta(x)=Y$. If $Y$ contains a terminal $t$, the terminals of
  $\mathrm{comp}_\theta(x)$ are those joined to $t$ in $T^{>\theta}$, which (iv)
  describes.

  (vi) Let $\hat Y$ be a component of $T_{>j}$; then $\hat Y\cap V(\Pi)$ is a union of
  components of $T[\Pi]_{>j}$ for every piece $\Pi$. If one of them, $Y$, has no
  terminal, then $\hat Y=Y$, as in (v). Otherwise each of them contains a
  terminal of $\hat Y$, and by (iv) the terminals of $\hat Y$ are those of one
  component $\mathcal Y$ of $\mathrm{Ext}(T)^{>(j,\infty)}$. This gives the bijection.
  The status of $\hat Y$ combines those of its components in the forests
  $T[\Pi]_{>j}$, each of which is the status of each of its terminals. The
  rest follows by counting the components of status none.
\end{proof}

\paragraph{Assembly.}
In this paragraph and in \cref{enc:assembly-fixed}, $\Gamma$ is a connected
graph of maximum degree $3$ with positive integer vertex weights $m(v)$ on its
vertices, of total $m(\Gamma)$, $B_e\ge1$ and $\ell_0\ge1$ are integers,
edges have distinct priorities, and centroids, the exposure and its
pieces are taken for these vertex weights (paragraph \emph{Exposure}); Part~F
uses unit vertex weights, and Part~G uses vertex weights that are not all $1$, with $\ell_0=1$. Let $T$
be a spanning tree of $\Gamma$. For a subtree $S$ with $\lvert S\rvert\ge2$,
the \emph{split} of $S$ consists of $\{c(S)\}$ and the vertex sets of the
components of $T[S]-c(S)$; the \emph{decomposition tree} of $S$ has root
$S$, every node $S'$ with $\lvert S'\rvert\ge2$ (\emph{internal}) has the
sets of its split as children, and singletons are \emph{leaves}. The
\emph{frontier} $\mathrm{Fr}(S)$ is the set of nodes of the decomposition
tree of $S$ at depth $\ell_0$ and of leaves at depth less than $\ell_0$.
In the decomposition tree of a piece $\Pi$ of the exposure, the \emph{kept
nodes} are the internal nodes at depths divisible by $\ell_0$ and the
leaves; the \emph{kept parent} of a kept node other than the root is its
nearest proper ancestor at a depth divisible by $\ell_0$, and the
\emph{host} of a kept node is its least centroid.

\emph{Assembly data} for an edge set $T$ of $\Gamma$ (here not assumed to
be a tree) and a candidate $\mathfrak X$ consist, for every vertex $v$ of
$\Gamma$, of a bit $a_v$ (\emph{active}), a set $S_v\ni v$ with $\lvert
S_v\rvert\ge2$ if $a_v=1$, and a \emph{pointer} $\mathrm{ptr}_v$, either
the value none or a pair $(p,k)$ of a vertex $p\ne v$ and an integer $1\le
k\le\log_2B_e$. Let $\mathrm{out}_v=S_v$ if $a_v=1$ and $\{v\}$ otherwise,
and let $R_v$ be the set of $w$ with $\mathrm{ptr}_w=(v,k)$ for some $k$.
The \emph{assembly conditions} are:
\begin{enumerate}[label=(A\arabic*)]
  \item if $v$ is a host of $\mathfrak X$, then $\mathrm{ptr}_v=\text{none}$, and
    $a_v=0$ if $v$ is exposed or of weight~$1$; otherwise $\mathrm{ptr}_v\ne\text{none}$;
  \item if $a_v=0$, then $S_v=\{v\}$ and $R_v=\emptyset$;
  \item if $a_v=1$, then the sets $\mathrm{out}_w$, $w\in R_v$, are
    pairwise disjoint and do not contain $v$; $S_v=\{v\}\cup\bigcup_{w\in
    R_v}\mathrm{out}_w$; $T[S_v]$ is a tree with least centroid $v$;
    $\mathrm{Fr}(S_v)$, computed in $T[S_v]$, consists of $\{v\}$ and the
    sets $\mathrm{out}_w$, $w\in R_v$; and $2^k\le m(S_v)<2^{k+1}$
    whenever $\mathrm{ptr}_w=(v,k)$;
  \item if $v$ is a host of $\mathfrak X$ of weight $m'$, then
    $m(\mathrm{out}_v)=m'$, $\mathrm{out}_v=\{v\}$ if $v$ is exposed,
    $T[\mathrm{out}_v]$ is connected, and the edges of $T$ between
    $\mathrm{out}_v$ and its complement are the cut edges of $\mathfrak X$
    with an endpoint host $v$, with their priorities, their endpoint at $v$
    in $\mathrm{out}_v$ and the other endpoint outside.
\end{enumerate}

\begin{lemma}[assembly]\label{enc:assembly-fixed}
  Let $T$ be an edge set of $\Gamma$ and $\mathfrak X$ a candidate passing
  (E1) and (E2). There are assembly data satisfying (A1)--(A4) if and only if $T$
  is a spanning tree of $\Gamma$ and $\mathfrak X$ agrees with the exterior
  data $\mathfrak X(T)$ in pieces, hosts, vertex weights, flags and cut edges; and
  then they are unique: $a_v=1$ if and only if $v$ hosts a kept internal node,
  which is then $S_v$, and $S_v=\{v\}$ if $a_v=0$; so $S_v=\mathrm{out}_v$
  for every $v$; $\mathrm{out}_v$ is the piece of $v$ if $v$ is a host and
  has the kept parent $S_p$ otherwise, and then
  $\mathrm{ptr}_v=(p,\lfloor\log_2m(S_p)\rfloor)$. Moreover:
  \begin{enumerate}[label=(\alph*)]
    \item every kept internal node $S$ has the kept nodes $\mathrm{Fr}(S)$
      as kept children, at most $4^{\ell_0}$ of them; internal nodes have
      depth less than $\log_2B_e$, so the kept internal nodes lie on at
      most $\mathfrak d=\lfloor\log_2B_e/\ell_0\rfloor+1$ depths;
    \item with $\mathrm{cnt}_k$ the number of $v$ with
      $\mathrm{ptr}_v=(\cdot,k)$: $\sum_k\mathrm{cnt}_k\le\lvert
      V(\Gamma)\rvert$ and $\sum_k2^k\mathrm{cnt}_k\le4^{\ell_0}\mathfrak
      d\,m(\Gamma)$;
    \item every vertex lies in $\mathrm{out}_w$ for at most $\mathfrak d+1$
      vertices $w$ with $\mathrm{ptr}_w\ne\text{none}$;
    \item if $\mathrm{ptr}_v=(p,k)$, then $m(\mathrm{out}_v)\le
      m(S_p)/2<2^k$ and $p$ is joined to $v$ by a path of $T[S_p]$ of total
      weight less than $2^{k+1}$. For unit vertex weights, $p$ is then at distance
      less than $2^{k+1}$ from $v$ in $\Gamma$, and for every $k$ there are
      at most $3\cdot2^{2^{k+1}}\lvert V(\Gamma)\rvert=\lvert
      V(\Gamma)\rvert2^{O(2^k)}$ pairs of vertices at such a distance.
  \end{enumerate}
\end{lemma}

\begin{proof}
  We first record facts on a decomposition tree, of a subtree $S$ of a
  tree $T$. The rule that splits a node depends only on that node and the
  vertex weights, so the decomposition tree of a node is the subtree below it. A
  child of a node $S'$ is the leaf $\{c(S')\}$ or a component of
  $T[S']-c(S')$, of weight at most $m(S')/2$; an internal node other than the
  root is of the second kind, so an internal node at depth $d$ has weight at
  most $m(S)/2^d$, and, as it has at least two vertices and hence weight at least
  $2$, its depth is less than $\log_2m(S)$. The nodes containing a vertex
  $v$ form a path from the root that ends with the leaf $\{v\}$; $v$ is the
  least centroid of the last internal node $S'$ on it if $\{v\}=\{c(S')\}$,
  and of no other node. So every vertex is a leaf once and hosts at most
  one internal node, and the nodes at one depth are disjoint. The frontier
  $\mathrm{Fr}(S)$ is the set of leaves of the decomposition tree cut at
  depth $\ell_0$; it partitions $S$, contains the leaf $\{c(S)\}$ at depth
  $1\le\ell_0$, and has at most $4^{\ell_0}$ elements, as a node has at
  most $4$ children. The kept nodes with kept parent $S$ are those of
  $\mathrm{Fr}(S)$: a leaf at relative depth at most $\ell_0$, or an
  internal node at relative depth exactly $\ell_0$, has no ancestor
  between it and $S$ at a depth divisible by~$\ell_0$, and every other
  descendant has one. This proves~(a), as exposed pieces are singletons and
  small pieces have weight at most $B_e$.

  Let assembly data satisfy (A1)--(A4). If $\mathrm{ptr}_v=(p,k)$, then
  $v\in R_p$, so $a_p=1$ by (A2), and $\mathrm{out}_v\subsetneq
  S_p=\mathrm{out}_p$ by (A3). So the pointers form a forest in which
  $\lvert\mathrm{out}\rvert$ increases strictly towards the roots, which
  are the vertices without pointer, that is, the hosts of $\mathfrak X$
  by~(A1). By induction on $\lvert\mathrm{out}_v\rvert$, using (A2) and
  (A3), $\mathrm{out}_v$ is the set of vertices of the subtree of $v$ in
  this forest. So the sets $\Pi_h=\mathrm{out}_h$ for the hosts $h$ partition
  $V(\Gamma)$. By (A3) and (A4), each $\Pi_h$ is a subtree of $T$ of weight the
  weight of $h$, with least centroid $h$ (trivially if $\lvert \Pi_h\rvert=1$),
  equal to $\{h\}$ if $h$ is exposed, and the edges of $T$ between distinct
  sets $\Pi_h$ are the cut edges of $\mathfrak X$ with their priorities,
  endpoints and endpoint hosts. As the quotient is a tree by (E1), $T$ is
  connected and has $\sum_h(\lvert \Pi_h\rvert-1)+(\text{number of
  hosts}-1)=\lvert V(\Gamma)\rvert-1$ edges, so it is a spanning tree, and
  by \cref{enc:exposure}~(iii) the sets $\Pi_h$ are its pieces, with the data
  of $\mathfrak X$.

  We show by induction on the depth that for every host $h$ with
  $\lvert \Pi_h\rvert\ge2$, the active vertices in the subtree of $h$ in the
  pointer forest are the hosts of the kept internal nodes of $\Pi_h$, with
  these nodes as their sets. The root $S_h=\Pi_h$ has host $h=c(\Pi_h)$. If
  $S_v$ is a kept internal node with host $v$, then by (A3) the sets
  $\mathrm{out}_w$, $w\in R_v$, are the elements of
  $\mathrm{Fr}(S_v)\setminus\{\{v\}\}$, the kept children of $S_v$, and
  $w\in\mathrm{out}_w$. If $\lvert\mathrm{out}_w\rvert\ge2$, then
  $a_w=1$, and by (A3) at $w$, $w=c(S_w)$, so $w$ hosts the kept internal
  node $S_w$; otherwise $\mathrm{out}_w=\{w\}$ and $a_w=0$, and then
  $S_w=\{w\}$ by (A2). The value of $k$ is fixed by (A3). Every vertex lies
  in the subtree of a host, and a host $h$ has $\mathrm{out}_h=\Pi_h$, so
  $a_h=1$ if and only if $\lvert \Pi_h\rvert\ge2$, and $S_h=\{h\}$ if $a_h=0$
  by (A2); so all data, the sets $S_v$ of the inactive vertices included,
  are as stated, hence unique. Conversely, if $T$ is a spanning tree and
  $\mathfrak X$ agrees as stated, the data so defined satisfy (A1)--(A4):
  an exposed piece and a piece of weight $1$ are singletons, as vertex weights are
  positive integers, so their hosts are inactive; every vertex hosts at
  most one kept internal node; the outgoing set of a vertex that is not a
  host is not a root, so it has a kept parent; (A2) holds as pointers go
  only to the hosts of kept internal nodes; and (A3) and (A4) are the facts
  above.

  (b) Pointers of type $k$ point to kept internal nodes of weight in
  $[2^k,2^{k+1})$, each receiving at most $4^{\ell_0}$ of them, so $2^k$
  times the number of pointers to a node $S$ is at most $4^{\ell_0}m(S)$.
  Summing over the kept internal nodes, which are disjoint at each of the
  $\mathfrak d$ depths, gives the second bound; every vertex has at most
  one pointer. (c) The sets $\mathrm{out}_w$ containing $v$ with a pointer
  are the leaf $\{v\}$ and kept internal nodes other than roots, at most
  one per depth. (d) $\mathrm{out}_v$ is a kept child of $S_p$ other than $\{p\}$,
  so contained in a component of $T[S_p]-p$, of at most half its weight; $v\in\mathrm{out}_v
  \subseteq S_p$ and $T[S_p]$ is connected, so the path of $T[S_p]$ from
  $v$ to $p$ has total weight at most $m(S_p)<2^{k+1}$. For unit vertex weights it
  has fewer than $2^{k+1}$ vertices, and a graph of maximum degree $3$ has
  at most $1+3\sum_{i<d}2^i<3\cdot2^d$ vertices at distance less than $d$
  from a vertex.
\end{proof}

\paragraph{Local systems.}
The instances count \emph{terms}, tuples of fields placed at cells, whose
validity is a conjunction of checks each of which reads the fields of one
cell and copies of named fields of other cells. The next three lemmas turn
such a description into instances and bound their variables; they, and
the bijections built on them, apply to every term, not only to those whose
fields have an extension, whose tree is the Kruskal tree, whose error word
is $0$ or whose prefix tests hold (notions of Parts~F and~G). Each use
fills in tables of fields and checks and proves the hypotheses of
\cref{enc:determined} for the fields it adds.

\begin{definition}[local system]\label{enc:def-local}
  A \emph{local system} $\mathcal L$ consists of: a finite set $\Xi$ of
  \emph{cells}, partitioned into \emph{blocks} $\Xi_1,\dots,\Xi_J$;
  for every cell $\delta$ a finite set $X_\delta$ of \emph{local values}
  (the fields placed at $\delta$); a finite set $\Psi$ of \emph{potential
  links}, each $\psi\in\Psi$ with a sender $\mathrm{snd}(\psi)$, a receiver
  $\mathrm{rcv}(\psi)\ne\mathrm{snd}(\psi)$, a \emph{type} $\vartheta_\psi$ from a
  finite set $\mathcal T$ (which may grow with the instance; the bounds below
  are per type), and a \emph{payload map}
  $\mathrm{pay}_\psi\colon X_{\mathrm{snd}(\psi)}\to\{\text{none}\}\cup\bits^*$ (none: the
  link is not used; the empty word is a payload of length~$0$); for every
  cell $\delta$ a \emph{check}
  $\mathrm{chk}_\delta(x_\delta,(p_\psi)_{\mathrm{rcv}(\psi)=\delta})\in\bits$ of its local
  value and the payloads of the links it receives; \emph{additive
  quantities} $\mathrm{add}_\delta\colon X_\delta\to\Z^k$ for a fixed $k\ge0$; and,
  for every $u\in U$, a cell $\delta_u$ and a map
  $\upsilon_u\colon X_{\delta_u}\to\bits$. A
  \emph{term} is a tuple $x=(x_\delta)_{\delta\in\Xi}$ with
  $x_\delta\in X_\delta$; it is \emph{locally valid} if
  $\mathrm{chk}_\delta(x_\delta,(\mathrm{pay}_\psi(x_{\mathrm{snd}(\psi)}))_{\mathrm{rcv}(\psi)=\delta})=1$
  for every $\delta$, and $y(x)=(\upsilon_u(x_{\delta_u}))_{u\in U}$ is its
  \emph{output}. A \emph{channel} is a triple $\gamma=(g,g',\vartheta)$ of
  blocks $g\ne g'$ and a type $\vartheta\in\mathcal T$; its potential links are
  the links of type $\vartheta$ with sender in $\Xi_g$ and receiver in
  $\Xi_{g'}$. The \emph{message} of a term $x$ on $\gamma$ is the set
  \[
    M_\gamma(x)=M_{g,g',\vartheta}(x)=\{(\psi,\mathrm{pay}_\psi(x_{\mathrm{snd}(\psi)})):
    \psi\text{ a potential link of }\gamma,\ \mathrm{pay}_\psi(x_{\mathrm{snd}(\psi)})\ne\text{none}\}.
  \]
  The \emph{outer data} $o(x)$ of $x$ are the subtotals
  $\mathrm{sub}_g(x)=\sum_{\delta\in\Xi_g}\mathrm{add}_\delta(x_\delta)$, $g\in[J]$, and, for
  every channel $\gamma$, the number $\mathrm{cnt}_\gamma(x)$ of elements of
  $M_\gamma(x)$ and the total length $\mathrm{len}_\gamma(x)$ of their payloads.
\end{definition}

In the instances of \cref{enc:def-instances}, every block $g$ becomes one
constraint $c_g$, which sums over the local values of the cells of $\Xi_g$
and so holds the fields placed at them. Links with sender and receiver in one block carry no
message; their payloads are computed inside the constraint of that block.
A local system may depend on constants enumerated outside the instances
(the class, the case and the exterior data of \cref{enc:exposure}); these
are part of the outer index, and the checks may read them.

\begin{definition}[instances of a local system]\label{enc:def-instances}
  Let $\mathcal L$ be a local system and $o$ a possible value of the outer
  data, which prescribes subtotals $\mathrm{sub}_g^o$ and, for every channel $\gamma$,
  numbers $\mathrm{cnt}^o_\gamma$ and $\mathrm{len}^o_\gamma$. For every channel
  $\gamma=(g,g',\vartheta)$, the \emph{domain} $\mathfrak D_\gamma(o)$ is the
  set of sets of $\mathrm{cnt}^o_\gamma$ pairs $(\psi,p)$ of a potential link
  $\psi$ of $\gamma$ and a word $p\in\bits^*$, with distinct links and with
  words of total length $\mathrm{len}^o_\gamma$; it is finite. Write its elements in binary by a fixed injective code
  $\mathrm{cd}_\gamma\colon\mathfrak D_\gamma(o)\to\bits^{V_\gamma}$ on a
  set $V_\gamma$ of
  $\lceil\log_2\max\{1,\lvert\mathfrak D_\gamma(o)\rvert\}\rceil$
  variables with domain $\bits$, the \emph{message variables} of $\gamma$
  (none if the domain has at most one element). The integral
  instance $\mathcal Q_o=\mathcal Q_o(\mathcal L)$ has these variables, the
  variables $y_u$ ($u\in U$), each with domain $\bits$, and one constraint $c_g$ per block $g$, whose scope
  is the message variables of the channels from and to $g$ and the $y_u$
  with $\delta_u\in\Xi_g$. For an assignment $(m,y)$ of these variables,
  $m=(m_\gamma)_\gamma$ with $m_\gamma\in\bits^{V_\gamma}$, the value of
  the constraint of $g$ is the number of tuples
  $x_g=(x_\delta)_{\delta\in\Xi_g}$ of local values for which the
  following five conditions hold:
  \begin{enumerate}[label=(\roman*)]
    \item\label{enc:I-dom} for every channel $\gamma$ from or to $g$, $m_\gamma$
      is the code $\mathrm{cd}_\gamma(\hat M_\gamma)$ of an element $\hat M_\gamma$
      of $\mathfrak D_\gamma(o)$ (so no tuple counts if a domain is empty);
    \item\label{enc:I-send} $\hat M_\gamma=M_\gamma(x)$ for every channel
      $\gamma$ from $g$ (the right side depends only on~$x_g$);
    \item\label{enc:I-check} $\mathrm{chk}_\delta=1$ for every $\delta\in\Xi_g$,
      where the payload of a received link $\psi$ is
      $\mathrm{pay}_\psi(x_{\mathrm{snd}(\psi)})$ if $\mathrm{snd}(\psi)\in\Xi_g$, and
      otherwise, with $\gamma=(g'',g,\vartheta_\psi)$ for the block $g''$ of
      $\mathrm{snd}(\psi)$, the word $p$ with $(\psi,p)\in \hat M_\gamma$ if there is
      one, and none if there is no such pair;
    \item\label{enc:I-sub} $\sum_{\delta\in\Xi_g}\mathrm{add}_\delta(x_\delta)=\mathrm{sub}_g^o$;
    \item\label{enc:I-out} $y_u=\upsilon_u(x_{\delta_u})$ for every $u$ with
      $\delta_u\in\Xi_g$.
  \end{enumerate}
\end{definition}

\begin{lemma}[counting lemma]\label{enc:counting}
  For every local system $\mathcal L$, outer data $o$ and
  $A\colon\bits^U\to\Z$,
  \[
    Z(\mathcal Q_o^A)=\sum_{x}A(y(x))
  \]
  over the locally valid terms $x$ with $o(x)=o$. More precisely, the map
  \[
    x\mapsto\bigl(((\mathrm{cd}_\gamma(M_\gamma(x)))_\gamma,y(x)),x\bigr)
  \]
  is a bijection from these terms onto the pairs of an assignment of the
  variables of $\mathcal Q_o$ and a term $x=(x_g)_{g\in[J]}$ such that,
  for every block $g$, the constraint of $g$ counts $x_g$ at that
  assignment. Every message variable lies in exactly two
  scopes of $\mathcal Q_o$ and every $y_u$ in exactly one. Consequently, if
  $\mathcal O$ is a finite set of outer data containing $o(x)$ for every
  locally valid term~$x$, then $\sum_{o\in\mathcal O}Z(\mathcal Q_o^A)$ is
  the sum of $A(y(x))$ over all locally valid terms~$x$.
\end{lemma}

\begin{proof}
  For a block $g$, an assignment $(m,y)$ of $\mathcal Q_o$ and a tuple $x_g$
  of local values of the cells of $\Xi_g$, let $E_g(m,y,x_g)\in\bits$ be
  the indicator of conditions \ref{enc:I-dom}--\ref{enc:I-out} of
  \cref{enc:def-instances}. As the blocks partition $\Xi$, a term is a tuple
  $(x_g)_{g\in[J]}$, and expanding the product of the constraints gives
  \begin{equation}\label{enc:eq-expand}
    Z(\mathcal Q_o^A)=\sum_{(m,y)}A(y)\prod_{g\in[J]}\sum_{x_g}E_g(m,y,x_g)
    =\sum_{(m,y)}\sum_{x}A(y)\prod_{g\in[J]}E_g(m,y,x_g).
  \end{equation}
  It remains to show that $\prod_gE_g(m,y,x_g)=1$ if and only if $x$ is locally
  valid, $o(x)=o$, $m_\gamma=\mathrm{cd}_\gamma(M_\gamma(x))$ for every
  channel $\gamma$ and $y=y(x)$; the last two conditions determine $(m,y)$
  from~$x$.

  Let the product be $1$. For a channel $\gamma=(g,g',\vartheta)$,
  conditions \ref{enc:I-dom} and \ref{enc:I-send} for $g$ give
  $m_\gamma=\mathrm{cd}_\gamma(M_\gamma(x))$ with
  $M_\gamma(x)\in\mathfrak D_\gamma(o)$, so $\mathrm{cnt}_\gamma(x)$ and
  $\mathrm{len}_\gamma(x)$ are those of $o$, and, as $\mathrm{cd}_\gamma$ is
  injective, $\hat M_\gamma=M_\gamma(x)$ in the conditions for $g'$ as well.
  A pair of $M_\gamma(x)$ with first entry $\psi$ exists if and only if
  $\mathrm{pay}_\psi(x_{\mathrm{snd}(\psi)})\ne\text{none}$, and is then
  unique and equal to $(\psi,\mathrm{pay}_\psi(x_{\mathrm{snd}(\psi)}))$. So in
  condition \ref{enc:I-check} every received link has the payload
  $\mathrm{pay}_\psi(x_{\mathrm{snd}(\psi)})$ (by definition if sender and
  receiver lie in one block), and this condition for all blocks
  says that $x$ is locally valid. Condition \ref{enc:I-sub} gives $o(x)=o$,
  and condition \ref{enc:I-out} for the block of $\delta_u$ gives
  $y=y(x)$. Conversely, if $x$ is locally valid with $o(x)=o$,
  $m_\gamma=\mathrm{cd}_\gamma(M_\gamma(x))$ and $y=y(x)$, then
  $M_\gamma(x)\in\mathfrak D_\gamma(o)$, as its count and length are those
  of $o$, so conditions \ref{enc:I-dom} and \ref{enc:I-send} hold with
  $\hat M_\gamma=M_\gamma(x)$, condition \ref{enc:I-check} holds by the same
  reading of the payloads, and conditions \ref{enc:I-sub} and
  \ref{enc:I-out} hold by $o(x)=o$ and $y=y(x)$.

  The message variables of a channel $(g,g',\vartheta)$ lie exactly in the
  scopes of the constraints of $g$ and of $g'\ne g$, and $y_u$ only in that
  of the block of $\delta_u$. Every locally valid term has exactly one value of the
  outer data, which gives the last claim.
\end{proof}

\begin{lemma}[determined fields]\label{enc:determined}
  Let $\mathcal L$ be a local system and $\mathcal V$ a set of terms of
  $\mathcal L$, the locally valid terms that satisfy a further \emph{global
  condition}~$P$. Let $\mathcal L^+$ be a local system \emph{obtained from
  $\mathcal L$ by adding fields}: it has the cells, blocks and cells
  $\delta_u$ of $\mathcal L$, local values $X_\delta\times Z_\delta$ for
  finite sets $Z_\delta$ of values of the \emph{added fields}
  ($\lvert Z_\delta\rvert=1$ where nothing is added), and outputs
  $\upsilon^+_u(x_{\delta_u},z_{\delta_u})=\upsilon_u(x_{\delta_u})$; its
  links and checks are arbitrary (in a use, the links of $\mathcal L$ with
    unchanged payloads, links carrying added fields, and checks $\mathrm{chk}^+_\delta$
  that contain $\mathrm{chk}_\delta$). Write its terms as pairs $(x,z)$ and let $n(x)$
  be the number of $z$ with $(x,z)$ locally valid in $\mathcal L^+$.
  Suppose: (soundness) every locally valid term $(x,z)$ of $\mathcal L^+$
  has $x\in\mathcal V$; and (uniqueness) $n(x)=1$ for every
  $x\in\mathcal V$. Then $(x,z)\mapsto x$ is a bijection from the locally
  valid terms of $\mathcal L^+$ onto $\mathcal V$ that keeps the output.
  Under soundness alone, the sum of $A(y(x,z))$ over the locally valid
  terms of $\mathcal L^+$ is $\sum_{x\in\mathcal V}n(x)A(y(x))$ for every
  $A\colon\bits^U\to\Z$. In particular:
  \begin{enumerate}[label=(\alph*)]
    \item\label{enc:D-computed} a \emph{computed field} may be added
      freely: if $\mathcal L^+$ adds a field at one cell $\delta_0$ only,
      with $\mathrm{chk}^+_{\delta_0}=\mathrm{chk}_{\delta_0}\wedge[z_{\delta_0}=h(x_{\delta_0},
      (p_\psi)_{\psi\in\Psi,\mathrm{rcv}(\psi)=\delta_0})]$ for a function~$h$,
      keeps the links of $\mathcal L$ with payloads
      $\mathrm{pay}^+_\psi(x_{\mathrm{snd}(\psi)},z_{\mathrm{snd}(\psi)})=\mathrm{pay}_\psi(x_{\mathrm{snd}(\psi)})$,
      adds links from $\delta_0$ with arbitrary payload maps, and keeps every
      other check $\mathrm{chk}_\delta$ (not reading the added links), then soundness
      and uniqueness hold with $\mathcal V$ the locally valid terms of
      $\mathcal L$; applied repeatedly, it allows any finite sequence of
      computed fields, each of which may read the links added before it
      (in each step, the links of $\mathcal L$ are those of the system
      before the step, including the links added in earlier steps);
    \item\label{enc:D-unused} a field that is not used must be set to a
      fixed value by a check: if, for some $\delta$, neither $\mathrm{chk}^+_\delta$
      nor any payload map of a link from $\delta$ depends on $z_\delta$,
      then $\lvert Z_\delta\rvert$ divides every $n(x)$, so uniqueness fails
      if $\lvert Z_\delta\rvert\ge2$ and $\mathcal V\ne\emptyset$.
  \end{enumerate}
\end{lemma}

\begin{proof}
  By soundness, every locally valid term $(x,z)$ of $\mathcal L^+$ has
  $x\in\mathcal V$, and every $x\in\mathcal V$ is the first component of
  exactly $n(x)$ of them. Collecting the locally valid terms $(x,z)$ by $x$,
  and using $y(x,z)=y(x)$, which holds as $\upsilon^+_u$ does not read
  $z_{\delta_u}$, gives the weighted sum. Under uniqueness, every
  $x\in\mathcal V$ is the first component of exactly one locally valid
  $(x,z)$, which is the claimed bijection.

  \ref{enc:D-computed}: Let $(x,z)$ be a term of $\mathcal L^+$. The payloads
  received by a cell from links of $\mathcal L$ are those of $x$ in
  $\mathcal L$, and no check other than $\mathrm{chk}^+_{\delta_0}$ depends on $z$ or
  on an added link. So $(x,z)$ is locally valid in $\mathcal L^+$ if and only if
  $x$ is locally valid in $\mathcal L$ and $z_{\delta_0}=h(x_{\delta_0},
  (\mathrm{pay}_\psi(x_{\mathrm{snd}(\psi)}))_{\psi\in\Psi,\mathrm{rcv}(\psi)=\delta_0})$, a
  value determined by $x$; the components $z_\delta$ for $\delta\ne\delta_0$
  range over sets with one element. This is soundness and uniqueness with
  $P$ always true. For a sequence of computed fields, apply this to each
  step, with $\mathcal V$ the locally valid terms of the system before the
  step, and compose the bijections, each of which keeps the output.

  \ref{enc:D-unused}: Changing $z_\delta$ alone changes neither the value of
  any check nor any payload, so the locally valid completions $z$ of $x$ fall
  into sets of $\lvert Z_\delta\rvert$ completions that differ only
  at~$\delta$.
\end{proof}

In a use, $\mathcal V$ is a set of terms described by the tables, and the
additive quantities of $\mathcal L^+$ are those of $\mathcal L$ read on the
first component, so $(x,z)$ and $x$ have the same subtotals; the message
counts and lengths of $(x,z)$ in its outer data may differ from those of
$x$, as links are added. Together with the last statement of
\cref{enc:counting}, the bijection gives $\sum_oZ(\mathcal Q_o(\mathcal
L^+)^A)=\sum_{x\in\mathcal V}A(y(x))$, the sum over all outer data of
$\mathcal L^+$ that occur.

\begin{lemma}[message variables]\label{enc:messages}
  Logarithms are to base~$2$. Let $\gamma$ be a channel of a local system
  with ${\mathrm{pot}_\gamma}$ potential links, and let a message domain of $\gamma$ prescribe
  ${\mathrm{cnt}_\gamma}$ elements and total payload length ${\mathrm{len}_\gamma}$. If ${\mathrm{cnt}_\gamma}=0$, the domain has one
  element if ${\mathrm{len}_\gamma}=0$ and none otherwise; if ${\mathrm{cnt}_\gamma}>{\mathrm{pot}_\gamma}$, it is empty; in these
  cases $\gamma$ has no message variables. If $1\le {\mathrm{cnt}_\gamma}\le {\mathrm{pot}_\gamma}$, the domain has
  exactly $\binom{{\mathrm{pot}_\gamma}}{{\mathrm{cnt}_\gamma}}2^{\mathrm{len}_\gamma}\binom{{\mathrm{len}_\gamma}+{\mathrm{cnt}_\gamma}-1}{{\mathrm{cnt}_\gamma}-1}\le\binom{{\mathrm{pot}_\gamma}}{{\mathrm{cnt}_\gamma}}2^{\mathrm{len}_\gamma}\binom{{\mathrm{len}_\gamma}+{\mathrm{cnt}_\gamma}}{{\mathrm{cnt}_\gamma}}$
  elements, hence $\gamma$ has at most
  ${\mathrm{cnt}_\gamma}\log(e{\mathrm{pot}_\gamma}/{\mathrm{cnt}_\gamma})+{\mathrm{len}_\gamma}+{\mathrm{cnt}_\gamma}\log(e({\mathrm{len}_\gamma}+{\mathrm{cnt}_\gamma})/{\mathrm{cnt}_\gamma})+1$ message variables. Let $\vartheta$ be a
  type, let $\mathrm{pot}_\vartheta$ be at least the number of links of type $\vartheta$
  whose sender and receiver lie in different blocks, and let outer data $o$
  with nonempty domains for all channels of type~$\vartheta$ prescribe
  $\mathrm{cnt}_\vartheta$ elements in all and payloads of total length $\mathrm{len}_\vartheta$ on
  these channels. If $\mathrm{cnt}_\vartheta=0$, the channels of type $\vartheta$ have no
  message variables; otherwise they have at most
  \[
    \mathrm{cnt}_\vartheta\log(e\mathrm{pot}_\vartheta/\mathrm{cnt}_\vartheta)+\mathrm{len}_\vartheta+\mathrm{cnt}_\vartheta\log(e(\mathrm{len}_\vartheta+\mathrm{cnt}_\vartheta)
    /\mathrm{cnt}_\vartheta)+J(J-1)
  \]
  message variables in all, and $J(J-1)\le J^2$.
\end{lemma}

\begin{proof}
  An element of the domain is a set $I$ of ${\mathrm{cnt}_\gamma}$ potential
  links of $\gamma$ with a word $p_\psi$ for every $\psi\in I$, the words of
  total length~${\mathrm{len}_\gamma}$; the cases ${\mathrm{cnt}_\gamma}=0$ and
  ${\mathrm{cnt}_\gamma}>{\mathrm{pot}_\gamma}$ follow. Let
  $1\le{\mathrm{cnt}_\gamma}\le{\mathrm{pot}_\gamma}$. For a given $I$, listed
  in a fixed order, the elements correspond to the
  $\binom{{\mathrm{len}_\gamma}+{\mathrm{cnt}_\gamma}-1}{{\mathrm{cnt}_\gamma}-1}
  =\frac{{\mathrm{cnt}_\gamma}}{{\mathrm{len}_\gamma}+{\mathrm{cnt}_\gamma}}
  \binom{{\mathrm{len}_\gamma}+{\mathrm{cnt}_\gamma}}{{\mathrm{cnt}_\gamma}}$
  sequences of nonnegative lengths with sum ${\mathrm{len}_\gamma}$, each with
  $2^{\mathrm{len}_\gamma}$ choices of bits. This gives the exact number and
  the first bound; the second follows from $\binom nk\le(en/k)^k$ for
  $1\le k\le n$, as $k!\ge(k/e)^k$ by $e^k\ge k^k/k!$, and
  $\lceil\log\lvert\mathfrak D\rvert\rceil<\log\lvert\mathfrak D\rvert+1$.

  For a type $\vartheta$, the channels $\gamma$ of type $\vartheta$ with
  $\mathrm{cnt}^o_\gamma\ge1$ have $\mathrm{cnt}^o_\gamma\le\mathrm{pot}_\gamma$,
  as their domains are nonempty. Their counts have sum $\mathrm{cnt}_\vartheta$,
  their lengths have sum $\mathrm{len}_\vartheta$, and their numbers $\mathrm{pot}_\gamma$ of
  potential links have sum at most $\mathrm{pot}_\vartheta$, as different
  channels have different links; the other channels of type $\vartheta$ have
  no message variables. Vandermonde's inequality
  $\prod_i\binom{a_i}{b_i}\le\binom{\sum_ia_i}{\sum_ib_i}$ (choosing $b_i$
    elements in disjoint sets of sizes $a_i$ chooses $\sum_ib_i$ elements of
  their union) and the monotonicity of $\binom ab$ in $a$ bound the product
  of the domain sizes by
  $\binom{\mathrm{pot}_\vartheta}{\mathrm{cnt}_\vartheta}2^{\mathrm{len}_\vartheta}
  \binom{\mathrm{len}_\vartheta+\mathrm{cnt}_\vartheta}{\mathrm{cnt}_\vartheta}$, and
  $\binom nk\le(en/k)^k$ applies to both factors as
  $\mathrm{cnt}_\vartheta\le\mathrm{pot}_\vartheta$. There are at most $J(J-1)$
  channels of type $\vartheta$, each with fewer than
  $\log\lvert\mathfrak D_\gamma(o)\rvert+1$ message variables, which gives
  the claimed bound.
\end{proof}

\subsection{Part F: the fixed-graph route}\label{enc:sec-F}

Throughout Part~F, $N=n_0+m_0+r\ge N_*$, and $\cI_1$, $V$, $n$, $D$,
$\iota$ and the keys are as in \cref{enc:def-normal}. For a task $v$ with
domain $\{\mathrm{lo}_v,\dots,\mathrm{hi}_v\}$ let
$\alpha_v=\mathrm{lo}_v2^{D_\iota}+\iota(v)$ and
$\omega_v=\mathrm{hi}_v2^{D_\iota}+\iota(v)$; a key with tie digits
$\iota(v)$ lies in $[\alpha_v,\omega_v]$ if and only if it is the key of a
value in the domain of~$v$.

\paragraph{F.1: fields, trees and the record identity.}
We begin with the graph that carries the fields of Part~F.

\begin{definition}[copy graph of the fixed graph, fields, pins]\label{enc:def-copy-fixed}
  The \emph{items} are the arcs of $\cI_1$ (one per comparison), each
  written $(x,x')$ for the arc $x\to x'$, and the test pairs $(x,x')$ of
  \cref{enc:def-normal}; let $m_1\le m_0$ be the number of comparisons of
  $\cI_1$ and $r'$ the number of test pairs. The \emph{copy graph} $\Gamma$
  has, for every task $v$, an \emph{anchor} $v^\circ$ and one \emph{port}
  per item at $v$, joined, in a fixed order starting at the anchor, into a
  path by \emph{copy edges}; for every item $(x,x')$ an \emph{item edge}
  between its port at $x$ and its port at $x'$; and \emph{dummy edges}
  joining the anchors along a path through $V$ in a fixed order. So
  $\Gamma$ is connected, has maximum degree $3$,
  $\lvert V(\Gamma)\rvert=n+2(m_1+r')$ vertices and
  $M_1=\lvert E(\Gamma)\rvert=3(m_1+r')+n-1$ edges, both $O(N)$. The
  \emph{first-difference fields} $\mathfrak f$ give every item
  $\varepsilon=(x,x')$ a digit $j_\varepsilon\in[D]$ and a bit
  $b_\varepsilon$, and every task $v$ two \emph{bound records}
  $\mathrm{bd}_v^-,\mathrm{bd}_v^+\in[D]\cup\{\mathrm{eq}\}$, where $\mathrm{bd}_v^-=j\in[D]$
  is allowed only if $\alpha_v$ has bit $0$ at $j$, and $\mathrm{bd}_v^+=j$ only
  if $\omega_v$ has bit $1$ at $j$. Their number is at most
  $\Phi=(2D)^{m_1+r'}(D+1)^{2n}$. The fields pass the \emph{direction
  checks} if $b_\varepsilon=0$ for every arc~$\varepsilon$. The weights are $D+1$ on copy
  edges, $j_\varepsilon$ on the item edge of $\varepsilon$ and $0$ on dummy
  edges. The \emph{pins} are pairs (digit, bit) at vertices of
  $\Gamma$: $(j_\varepsilon,b_\varepsilon)$ at the port of $x$ and
  $(j_\varepsilon,1-b_\varepsilon)$ at the port of $x'$ for every item
  $\varepsilon=(x,x')$; and at $v^\circ$, the pairs $(i,\text{bit of
  }\alpha_v\text{ at }i)$ for the digits $i<\mathrm{bd}_v^-$ (all $i\in[D]$ if
  $\mathrm{bd}_v^-=\mathrm{eq}$) and $(\mathrm{bd}_v^-,1)$ if $\mathrm{bd}_v^-\ne\mathrm{eq}$,
  likewise the pairs $(i,\text{bit of }\omega_v\text{ at }i)$ for $i<\mathrm{bd}_v^+$
  and $(\mathrm{bd}_v^+,0)$, and the pairs $(i,\text{bit of }\kappa_v\text{ at
  }i)$ for the tie digits~$i$, which do not depend on the assignment. An
  assignment $a$ of $\cI_1$ \emph{extends} $\mathfrak f$ if, for every item
  $\varepsilon=(x,x')$, $j_\varepsilon$ is the first digit in which
  $\kappa_x(a)$ and $\kappa_{x'}(a)$ differ and $\kappa_x(a)$ has bit
  $b_\varepsilon$ there, and, for every task $v$,
  $\alpha_v\le\kappa_v(a)\le\omega_v$, with $\mathrm{bd}_v^-$ the first digit in
  which $\alpha_v$ and $\kappa_v(a)$ differ ($\mathrm{eq}$ if they are equal)
  and $\mathrm{bd}_v^+$ likewise for $\omega_v$.

  The \emph{relation} $\mathrm{oc}_\varepsilon$ of an item $\varepsilon$ is $=$ if
  $j_\varepsilon>D_{\rm val}$, and otherwise $<$ if $b_\varepsilon=0$ and
  $>$ if $b_\varepsilon=1$. Let $a_U(\mathfrak f)\in\bits^U$ be $1$ at $u$
  if and only if the test pair $(\bot,u)$ has the relation~$<$. For a
  constraint $c$ of $\cI_1$ that is not a comparison, let
  $\varpi_c(\mathfrak f)=f_c(b)$ for any $b\in\Dom(S_c)$ such that $b(x)$
  and $b(x')$ stand in the relation of $(x,x')$ for every test pair
  $(x,x')$ of $c$, and $\varpi_c(\mathfrak f)=0$ if there is no such $b$;
  and let $\varpi(\mathfrak f)=\prod_c\varpi_c(\mathfrak f)\in\bits$.
\end{definition}

The value $\varpi_c(\mathfrak f)$ is well defined: every two distinct tasks
of $S_c$ form a test pair of $c$, in one of the two orders, so all such $b$
have the same order type, and $f_c$ is order-invariant. This value depends only on
the relations of the test pairs of $c$, and $a_U(\mathfrak f)(u)$ only on the
fields of $(\bot,u)$; both are defined for all fields, also for those that
no assignment extends. Dummy edges carry no pin and no field; as their
weight $0$ is below every digit, they lie in no forest $T_{>j}$ of
\cref{enc:def-kruskal}, so they change neither pin-consistency nor $F$ and
enter only through their memberships and tree codes.

\begin{remark}\label{enc:rem-reuse}
  The following definitions and proofs use only a few properties of
  comparisons, of the domains and of~$\Gamma$, so they apply more widely.
  Precisely, the definitions and proofs from here to \cref{enc:record-fixed} hold
  verbatim, with ``comparison'' read as ``arc item'' and a naming of any width
  $w\ge\lceil\log_2(\lvert V(\Gamma)\rvert+1)\rceil$, for any list of
  \emph{arc items} (pairs $(x,x')$ of distinct tasks, read as
  $\kappa_x<\kappa_{x'}$) and test pairs, any intervals $[\alpha_v,\omega_v]$
  containing a key with the tie digits $\iota(v)$ if and only if it is the key of
  a value in the domain of $v$, and any connected $\Gamma$ whose copy edges
  form one path per task, of the largest weight, as they use nothing else.
\end{remark}

\begin{definition}[Kruskal tree, free components, naming]\label{enc:def-kruskal}
  Edges of $\Gamma$ have distinct \emph{priorities}: weight, then a fixed
  identifier, compared lexicographically. Weights and priorities depend on
  the fields $\mathfrak f$, and so do the objects defined from them below;
  we do not write this dependence. For a spanning tree $T$ of $\Gamma$
  containing every copy edge and a digit $j$, let $T_{>j}$ consist of the
  edges of $T$ of weight greater than~$j$, and $\Gamma_{>j}$ of the edges
  of $\Gamma$ of weight greater than $j$; components of an edge set are
  those of the spanning subgraph of $\Gamma$ that it forms, so a vertex
  on none of its edges is a component. The pair $(\mathfrak f,T)$ is
  \emph{pin-consistent} if no component of any $T_{>j}$ contains two pins
  at digit $j$ with different bits, and $F(\mathfrak f,T)$ is the number of
  pairs $(j,X)$, $j\in[D]$, $X$ a component of $T_{>j}$ that contains no
  pin at digit~$j$. The \emph{Kruskal tree} $T^*$ is the spanning tree
  obtained by taking the edges of $\Gamma$ in decreasing priority and
  keeping each one that joins two components of the edges kept before it.
  A \emph{naming} of width $w$ assigns to every such $T$, every edge $e$ of
  $\Gamma$ and every vertex $x$ a word $\nu_{T,e}(x)\in\bits^w$ that depends
  only on the component of $x$ in the forest $T^{>e}$ of edges of $T$ of
  priority above that of $e$, and is injective on these components. For a
  non-tree edge $e=xx'$, the \emph{tree test} of $e$ is the equality
  $\nu_{T,e}(x)=\nu_{T,e}(x')$. (The opening of F.3 fixes the naming by \cref{enc:exposure}~(v), of
    width $w_\nu=\lceil\log_2(\lvert V(\Gamma)\rvert+1)\rceil=O(\ell)$;
    \cref{enc:kruskal,enc:record-fixed,enc:rounding-fixed} hold for every
  naming of width $w_\nu$.)
\end{definition}

\begin{lemma}[Kruskal tree]\label{enc:kruskal}
  Let $T$ be a spanning tree of $\Gamma$ containing the copy edges. All tree
  tests hold if and only if $T=T^*$; for every $j$, the components of
  $T^*_{>j}$ are those of $\Gamma_{>j}$; and $T^*$ contains the copy
  edges.
\end{lemma}

\begin{proof}
  As $\Gamma$ is connected, $T^*$ is a spanning tree. For a non-tree edge
  $e=xx'$ of a spanning tree $T$, the forest $T^{>e}$ is contained in $T$,
  so $x$ and $x'$ lie in one component of $T^{>e}$ if and only if the path of
  $T$ between them consists of edges of priority above that of $e$; as the
  naming is injective on the components of $T^{>e}$, this is the tree test
  of~$e$.

  \emph{$T^*$ passes its tree tests.} A non-tree edge $e$ of $T^*$ was not
  kept, so when it was taken, its ends were joined by kept edges, all of
  priority above that of $e$ and in $T^*$.

  \emph{Only $T^*$ passes them.} Let $T\ne T^*$ pass all its tree tests,
  and let $e$ be the edge of highest priority in the symmetric difference
  of $T$ and $T^*$. If $e\in T^*\setminus T$, the tree test of $e$ in $T$
  gives a path of $T$ between the ends of $e$ whose edges have priority
  above that of $e$, so they are not in the symmetric difference and lie in
  $T^*$; with $e$ they form a cycle in $T^*$. If $e\in T\setminus T^*$, then
  by the previous paragraph $T^*$ has a path between the ends of $e$ whose
  edges have priority above that of $e$; they lie in $T$, and with $e$
  they form a cycle in $T$. Both are impossible.

  \emph{Components.} As priorities compare weights first, the edges of
  $\Gamma_{>j}$ are taken before all others, and the edges kept among them
  are those of $T^*_{>j}$. Every edge of $\Gamma_{>j}$ is kept or has its
  ends joined by edges kept before it, so its ends lie in one component of
  $T^*_{>j}\subseteq\Gamma_{>j}$. Hence the two have the same components.

  \emph{Copy edges.} They have weight $D+1$, larger than every other
  weight, so they are taken first, and they form a forest (one path per
  task), so each of them joins two components when it is taken.
\end{proof}

\begin{lemma}[count of extensions]\label{enc:count}
  For all fields $\mathfrak f$, the number of assignments of $\cI_1$ that
  extend $\mathfrak f$ is $2^{F(\mathfrak f,T^*)}$ if $(\mathfrak f,T^*)$
  is pin-consistent and $0$ otherwise. Every assignment $a$ that extends
  $\mathfrak f$ has the product $\varpi(\mathfrak f)$ of the constraints of
  $\cI_1$ that are not comparisons and has $a|_U=a_U(\mathfrak f)$; if
  $\mathfrak f$ passes the direction checks, $a$ satisfies every comparison
  of $\cI_1$. (The direction checks serve only this last statement, which
  \cref{enc:record-fixed} uses.)
\end{lemma}

\begin{proof}
  For a vertex $y$ of $\Gamma$ let $v(y)$ be its task. Call a map
  $\chi\colon V(\Gamma)\times[D]\to\bits$ a \emph{consistent bit map} if, for every
  digit $j$, $\chi(\cdot,j)$ is constant on every component of
  $\Gamma_{>j}$, and $\chi(y,j)=b$ for every pin $(j,b)$ at a vertex~$y$.
  For an assignment $a$ let $\chi_a(y,j)$ be the bit of $\kappa_{v(y)}(a)$
  at digit~$j$. We show that $a\mapsto\chi_a$ is a bijection from the
  assignments extending $\mathfrak f$ to the consistent bit maps.

  Let $a$ extend $\mathfrak f$. An edge of $\Gamma_{>j}$ is a copy edge,
  whose ends have the same task, or the item edge of an item
  $\varepsilon=(x,x')$ with $j_\varepsilon>j$, and then $\kappa_x(a)$ and
  $\kappa_{x'}(a)$ agree at digit $j$, which precedes their first
  difference; dummy edges have weight $0<j$. So $\chi_a(\cdot,j)$ is
  constant on the components of $\Gamma_{>j}$. At digit $j_\varepsilon$,
  $\kappa_x(a)$ has bit $b_\varepsilon$ and $\kappa_{x'}(a)$ the other bit,
  so the item pins hold. If $\mathrm{bd}_v^-=\mathrm{eq}$, then
  $\kappa_v(a)=\alpha_v$; otherwise $\kappa_v(a)$ agrees with $\alpha_v$
  before digit $\mathrm{bd}_v^-$ and, as $\kappa_v(a)>\alpha_v$, has bit $1$
  there. Likewise for $\mathrm{bd}_v^+$ with bit $0$, and the tie digits of
  $\kappa_v(a)$ are those of $\iota(v)$. So $\chi_a$ is a consistent bit map. It
  determines $\kappa_v(a)$ at $v^\circ$, hence $a(v)$, for every task $v$,
  so the map is injective.

  Let $\chi$ be a consistent bit map. The anchor and the ports of a task $v$ are
  joined by copy edges, which lie in every $\Gamma_{>j}$, so $\chi$ gives
  them the digits of one integer $k_v<2^D$. By the tie pins, $k_v$ has the
  tie digits of $\iota(v)$. If $\mathrm{bd}_v^-=\mathrm{eq}$, the pins give
  $k_v=\alpha_v$; otherwise $k_v$ agrees with $\alpha_v$ before $\mathrm{bd}_v^-$
  and has bit $1$ at $\mathrm{bd}_v^-$, where $\alpha_v$ has bit $0$ (the
  condition for $\mathrm{bd}_v^-$ to be allowed), so $k_v>\alpha_v$ with first
  difference $\mathrm{bd}_v^-$. Likewise $k_v<\omega_v$ with first difference
  $\mathrm{bd}_v^+$, or $k_v=\omega_v$. By the remark before
  \cref{enc:def-copy-fixed}, $k_v=\kappa_v(a)$ for a unique value $a(v)$ in
  the domain of $v$. For an item $\varepsilon=(x,x')$ and a digit
  $j<j_\varepsilon$, its item edge lies in $\Gamma_{>j}$, so $\kappa_x(a)$
  and $\kappa_{x'}(a)$ agree at $j$, and at $j_\varepsilon$ the item pins
  give them the bits $b_\varepsilon$ and $1-b_\varepsilon$. So $a$ extends
  $\mathfrak f$ and $\chi_a=\chi$.

  The conditions on a consistent bit map concern one digit and one component
  of $\Gamma_{>j}$ at a time. A component with two pins at digit $j$ with
  different bits admits no value, one with pins at digit $j$ that agree
  admits one, and one without a pin at digit $j$ admits two. By
  \cref{enc:kruskal}, the components of $\Gamma_{>j}$ are those of
  $T^*_{>j}$, so there are $2^{F(\mathfrak f,T^*)}$ consistent bit maps if
  $(\mathfrak f,T^*)$ is pin-consistent and none otherwise.

  Let $a$ extend $\mathfrak f$. For every item $\varepsilon=(x,x')$, the
  first difference of the keys is $(j_\varepsilon,b_\varepsilon)$, so by the
  remark after \cref{enc:def-normal}, $a(x)$ and $a(x')$ stand in the
  relation of $\varepsilon$. For an arc, the direction check $b_\varepsilon=0$ gives
  $\kappa_x(a)<\kappa_{x'}(a)$, so $a$ satisfies the comparison by
  \cref{enc:keys}. For a constraint $c$ that is not a comparison,
  $a|_{S_c}\in\Dom(S_c)$ realises the relations of the test pairs of $c$,
  so $f_c(a|_{S_c})=\varpi_c(\mathfrak f)$. As $a(\bot)=0$ and $a(u)\in\bits$,
  $a(u)=1$ if and only if $a(\bot)<a(u)$, that is, $a(u)=a_U(\mathfrak f)(u)$.
\end{proof}

\begin{lemma}[record identity of a copy graph]\label{enc:record-fixed}
  For every $A\colon\bits^U\to\Z$, let
  $\mathrm{wt}_A(a)=A(a|_U)\prod_cf_c(a|_{S_c})$, with the product over the
  constraints $c$ of $\cI_1$ that are not comparisons. The sum of
  $\mathrm{wt}_A(a)$ over the assignments $a$ of $\cI_1$ with
  $\alpha_v\le\kappa_v(a)\le\omega_v$ for every task $v$ that satisfy
  every arc item is
  \[
    \sum_{\mathfrak f}\ \sum_T\ \one[T=T^*]\,
    \one[(\mathfrak f,T)\text{ pin-consistent}]\,2^{F(\mathfrak f,T)}\,
    \varpi(\mathfrak f)\,A(a_U(\mathfrak f)),
  \]
  over the fields $\mathfrak f$ passing the direction checks and the
  spanning trees $T$ of $\Gamma$ containing the copy edges. For the items
  and intervals of Part~F, this sum is $Z_A(\cI_0)$.
\end{lemma}

\begin{proof}
  Let $a$ be an assignment in the sum. Its keys are distinct, so every item
  has a first difference; let $\mathfrak f(a)$ consist of these first
  differences with the bits of the first operand, and of the first digits
  in which $\kappa_v(a)$ differs from $\alpha_v$ and from $\omega_v$
  ($\mathrm{eq}$ if it does not). As $\alpha_v\le\kappa_v(a)\le\omega_v$,
  at these digits $\alpha_v$ has bit $0$ and $\omega_v$ bit $1$, so the
  bound records are allowed, and as $a$ satisfies every arc item,
  $\mathfrak f(a)$ passes the direction checks. Then $a$ extends $\mathfrak
  f(a)$ and no other fields, as first differences are unique. Conversely,
  by \cref{enc:count}, every assignment extending fields that pass the
  direction checks is in the sum. Hence, by \cref{enc:count}, the sum is
  \[
    \sum_{\mathfrak f}\ \sum_{a\text{ extends }\mathfrak f}\mathrm{wt}_A(a)
    =\sum_{\mathfrak f}\one[(\mathfrak f,T^*)\text{ pin-consistent}]\,
    2^{F(\mathfrak f,T^*)}\,\varpi(\mathfrak f)\,A(a_U(\mathfrak f)).
  \]
  By \cref{enc:kruskal}, $T^*$ is a spanning tree of $\Gamma$ containing
  the copy edges, so the sum over $T$ with the factor $\one[T=T^*]$ has
  exactly the term $T=T^*$. In Part~F, by \cref{enc:keys},
  $Z_A(\cI_0)=Z_A(\cI_1)$, an assignment that violates a comparison
  contributes $0$, the others satisfy every arc item, and every assignment
  has its keys in the intervals $[\alpha_v,\omega_v]$; so the sum is
  $Z_A(\cI_0)$.
\end{proof}

\paragraph{F.2: signed sums.}
The tree tests of \cref{enc:kruskal} are expanded into codes by
\cref{enc:trunc-codes}.
Let $w_\nu$ be the naming width of \cref{enc:def-kruskal} and $\lambda_\nu=\lceil\log(2w_\nu)\rceil$, let
$M_1=\lvert E(\Gamma)\rvert$ and $\Phi$ be as in \cref{enc:def-copy-fixed},
and let
\begin{gather*}
  H_0=\lceil\log\Phi\rceil+\lceil\lvert V(\Gamma)\rvert\log3\rceil,\quad
  H'=H_0+\mu',\quad R_1=2(H'+4M_1+4),\\
  E_1=R_1+M_1\lambda_\nu,\quad K=H'+3R_1+M_1(2\lambda_\nu+1).
\end{gather*}
As $D=O(\ell)$, we have $\log(2D)=O(\lambda)$; with $m_1+r'+n=O(N)$ and
$M_1=O(N)$, this gives $H_0=O(N\lambda)$. As $w_\nu=O(\ell)$, we have
$\lambda_\nu=O(\lambda)$. So
$R_1$, $E_1$ and $K$ are $O(N\lambda+\mu')$. For $F\ge0$ let
\[
  S_F(A)=\sum_{\mathfrak f,\,T}\one[T=T^*]\,\one[(\mathfrak f,T)\text{
  pin-consistent}]\,\one[F(\mathfrak f,T)=F]\,\varpi(\mathfrak f)
  A(a_U(\mathfrak f)),
\]
as in \cref{enc:record-fixed}, so that $Z_A(\cI_0)=\sum_F2^FS_F(A)$.

\begin{definition}[fixed terms, cases]\label{enc:def-terms-fixed}
  For $F\ge0$, a \emph{fixed term} is a tuple $(\mathfrak f,T,(c_e)_{e})$ of
  fields $\mathfrak f$ passing the direction checks, a spanning tree $T$ of
  $\Gamma$ containing the copy edges with $(\mathfrak f,T)$ pin-consistent
  and $F(\mathfrak f,T)=F$, and a code $c_e$ (\cref{enc:def-codes}, width
  $w_\nu$) for the tree test of every non-tree edge $e$ of $T$, of total
  grade at most $R_1$ (the \emph{cap} (K1), named as in Part~G). It is \emph{valid} if $\varpi(\mathfrak
  f)=1$ and every evaluation check holds. Its \emph{coefficient} is the
  product of the code coefficients, $\sigma2^{-E}$ with $\sigma=\pm1$ and an
  integer $E\ge0$ (the total denominator exponent of the codes), and $(\sigma,E)$ is its \emph{case}. The \emph{unsigned
  count} of a case is $N_{\sigma,E}(A)=\sum A(a_U(\mathfrak f))$ over the
  valid fixed terms of that case.
\end{definition}

\begin{lemma}[rounding identity, fixed graph]\label{enc:rounding-fixed}
  For every $F\ge0$ and $A\colon\bits^U\to\{0,\dots,2^{\mu'}-1\}$,
  \[
    \Bigl\lvert S_F(A)-\sum_{(\sigma,E)}\sigma2^{-E}N_{\sigma,E}(A)
    \Bigr\rvert\le\frac1{16},\qquad\text{so}\qquad
    S_F(A)=\Bigl\lfloor\sum_{(\sigma,E)}\sigma2^{-E}N_{\sigma,E}(A)\Bigr\rceil.
  \]
  Every case has $0\le E\le E_1$, with $E_1=O(N\lambda+\mu')$; the codes of a fixed
  term total at most $2R_1+M_1(3\lambda_\nu+1)=O(N\lambda+\mu')$ bits, and a
  single code at most $6w_\nu=O(\ell)$ bits; and $0\le N_{\sigma,E}(A)<2^{K}$
  with $K=O(N\lambda+\mu')$ as above.
\end{lemma}

\begin{proof}
  Let $\mathcal P$ be the set of pairs $(\mathfrak f,T)$ of fields passing the
  direction checks and spanning trees of $\Gamma$ containing the copy
  edges. A spanning tree is determined by the edge to the parent of every
  vertex other than a fixed root, and $\Gamma$ has maximum degree $3$, so
  $\lvert\mathcal P\rvert\le\Phi\,3^{\lvert V(\Gamma)\rvert-1}<2^{H_0}$. For
  $(\mathfrak f,T)\in\mathcal P$ let $t_{\mathfrak f,T}=\one[(\mathfrak f,T)\text{
  pin-consistent}]\,\one[F(\mathfrak f,T)=F]\,\varpi(\mathfrak f)
  A(a_U(\mathfrak f))$, an integer with $0\le t_{\mathfrak f,T}<2^{\mu'}$.
  By \cref{enc:kruskal}, $\one[T=T^*]$ is the product of the tree tests of
  the non-tree edges of $T$, so
  \[
    S_F(A)=\sum_{(\mathfrak f,T)\in\mathcal P}t_{\mathfrak f,T}
    \prod_{e=xx'\notin T}\one[\nu_{T,e}(x)=\nu_{T,e}(x')],
  \]
  a sum as before \cref{lem:truncation} with words of length $w_\nu\ge1$,
  at most $M_1$ tests in every term and $\ell_1$-norm
  $\sum_{\mathcal P}\lvert t_{\mathfrak f,T}\rvert<2^{H_0}2^{\mu'}=2^{H'}$ whatever the
  outcomes of the tests. By \cref{enc:trunc-codes} with $H_1=H'$, $M=M_1$
  and $R'=R_1$, its truncation at grade $R_1$ differs from $S_F(A)$ by at
  most $1/16$, and expanding every factor $\Delta_{\rho_e}$ into codes is
  exact. The result is the sum, over the tuples $(\mathfrak f,T,(c_e)_e)$
  with $(\mathfrak f,T)\in\mathcal P$ and codes of total grade at most
  $R_1$, of $t_{\mathfrak f,T}$ times the coefficient times the product of
  the evaluation checks. The tuples with $t_{\mathfrak f,T}\ne0$ are fixed
  terms, and for a fixed term $t_{\mathfrak f,T}$ times the product of the
  checks is $A(a_U(\mathfrak f))$ if it is valid and $0$ otherwise, as
  $\varpi(\mathfrak f)\in\bits$. Collecting the valid fixed terms by case
  gives the sum in the statement; as $S_F(A)$ is an integer and the error
  is at most $1/16<1/2$, rounding recovers it. The bounds follow from
  \cref{enc:trunc-codes}~(b), with $\lambda_e=\lambda_\nu$ for at most $M_1$
  tests, and from $\lvert\mathcal P\rvert<2^{H_0}$ and $0\le A<2^{\mu'}$.
\end{proof}

\paragraph{F.3: the instances.}
The tools of \cref{enc:tools} are applied to the copy graph as follows.
For \cref{enc:exposure}, $T$ is a spanning tree of $\Gamma$ containing the
copy edges, all vertex weights are $1$, $B_e=\ell^2$, and edge weights, priorities and
pins are those of \cref{enc:def-copy-fixed,enc:def-kruskal} for fields
$\mathfrak f$; we write $\mathfrak X(\mathfrak f,T)$ for the exterior data
and set $\nu_{T,e}=\nu_{\theta}$ with $\theta$ the priority of~$e$. By
\cref{enc:exposure}~(v), $\nu$ is a naming of width $w_\nu$ in the sense
of \cref{enc:def-kruskal}, as $w_\nu$ bits suffice for a vertex. By (vi),
$(\mathfrak f,T)$ is pin-consistent if and only if no component without
terminal of any $T[\Pi]_{>j}$ has status conflict at digit $j$ and
$\mathfrak X(\mathfrak f,T)$ passes (E3), and then $F(\mathfrak
f,T)=\sum_\Pi F_{\rm loc}(\Pi)+F_{\rm ext}(\mathfrak X(\mathfrak f,T))$.
By (i), $\mathfrak X(\mathfrak f,T)$ has $O(N/\ell+\ell)$ bits, as
with unit vertex weights $M=\lvert V(\Gamma)\rvert=O(N)$, names, vertex weights and
priorities take $O(\ell)$ bits, and $D=O(\ell)$. For
\cref{enc:assembly-fixed}, $\Gamma$ is the copy graph, with the same
vertex weights, priorities and $B_e$, and $\ell_0=\max\{1,\lfloor\log_4\lambda\rfloor\}$; then
$\mathfrak X(T)=\mathfrak X(\mathfrak f,T)$,
$4^{\ell_0}\le\max\{4,\lambda\}=O(\lambda)$ and $\mathfrak
d=O(\lambda/\ell_0)$.

\begin{definition}[cells of the fixed graph, blocks]\label{enc:def-blocks-fixed}
  The \emph{cells} are the vertices of $\Gamma$, one \emph{constraint cell}
  $\delta_c$ per constraint $c$ of $\cI_1$ that is not a comparison, and one
  \emph{test cell} $\delta_u$ per $u\in U$; there are $O(N)$ of them. The
  \emph{destination} of a test pair is $\delta_c$ for a test pair of $c$ and
  $\delta_u$ for $(\bot,u)$, which is ordered with $\bot$ first. Every field of
  a fixed term and every computed field of the local system $\mathcal
  L_{F,\mathfrak X}$ of the next paragraph is placed at a cell by \cref{tab:enc-fields-F}. Each of the three
  \emph{cell sorts} (vertices, constraint cells, test cells) is split, in a fixed order, into $J=\lceil
  N^{1/4}\rceil$ parts whose sizes differ by at most one, and the
  \emph{block} $\Xi_g$, $g\in[J]$, is the union of the $g$-th parts; so
  every block has $O(N^{3/4})$ cells.
\end{definition}

\paragraph{The local system of the fixed graph.}
Fix a class $F$, a case $(\sigma,E)$ and a candidate $\mathfrak X$ for
$B_e=\ell^2$. The
\emph{record} $\mathrm{rec}_v$ of a vertex $v$ of $\Gamma$ lists, for the
edges of $\Gamma$ at $v$ in their fixed order, the membership in $T$ (none
for copy edges), for an item edge the digit $j_\varepsilon$ and the bit of
the pin at $v$, and for a non-tree edge a flag and its code; and for an
anchor its bound records. Fields have fixed widths and a code determines
its length from its grade and branch, so records are self-delimiting, of
$r_0=O(\lambda)$ bits without codes and $r_{\max}=O(\ell)$ bits in all
(\cref{enc:codes}). For a vertex $v$, a set $S\ni v$ that is connected in
$\Gamma$ and words $r_x$, $x\in S$, the \emph{node word}
$E_v(S,(r_x)_x)$ is written by a depth-first search of $\Gamma[S]$ from
$v$: at a visited vertex $x$ write $r_x$, then for every edge $xy$ of
$\Gamma$ at $x$, in the fixed order, write $1$ and continue at $y$ if $y\in
S$ is not yet visited, and $0$ otherwise. Given $v$, $E_v$ is injective
and has at most $\sum_{x\in S}(\lvert r_x\rvert+3)$ bits.

The local system $\mathcal L_{F,\mathfrak X}$ has the cells and blocks of
\cref{enc:def-blocks-fixed} and the fields of \cref{tab:enc-fields-F}; the
local value of a cell is the tuple of its fields, where $S_v$ ranges over
the sets of at most $B_e$ vertices containing $v$, connected in $\Gamma$,
with a word of at most $r_{\max}$ bits per vertex, and with $\lvert
S_v\rvert\ge2$ if $a_v=1$, and $\mathrm{ptr}_v$ over none and the pairs
$(p,k)$ with $p\ne v$, $1\le k\le\lfloor\log_2B_e\rfloor$, $p$ at distance
less than $2^{k+1}$ from $v$ and $\lvert\mathrm{out}_v\rvert<2^k$. Its links have types of three kinds.
Type \emph{edge}: one link from the designated end of every item edge
and every dummy edge to its other end, with payload
$(j_\varepsilon,b_\varepsilon,\mathrm{mb}_\varepsilon,c_\varepsilon)$, respectively
$(\mathrm{mb}_e,c_e)$. Type \emph{outcome}: one link from the designated port of every
test pair to its destination, with payload $\mathrm{oc}_\varepsilon$.
Types \emph{assembly}$_k$, $1\le k\le\lfloor\log_2B_e\rfloor$: a potential link
$(v,p)$ for every two vertices at distance less than $2^{k+1}$ in $\Gamma$,
with payload $E_v(\mathrm{out}_v,r)$ if $\mathrm{ptr}_v=(p,k)$ and none
otherwise, where $r$ is $\mathrm{rec}_v$ if $a_v=0$ and the stored records
if $a_v=1$. The checks are those of \cref{tab:enc-checks-F}; assembly data
are read as in \cref{enc:assembly-fixed}, with $R_v$ the set of senders of
the assembly links that $v$ receives, $\mathrm{out}_w$ decoded from their
payloads, and the memberships and priorities of edges inside a set read
from the records of its vertices. The additive quantities are, at the
designated end of a non-tree edge, the grade, the binary exponent of the
denominator and the indicator of a negative sign of its code, and, at a
host, the local free count $F_v$. The output is
$y_u=\one[\mathrm{oc}_u={<}]$ at~$\delta_u$. In \cref{tab:enc-fields-F}, \emph{primary}
fields are the components of a fixed term (\cref{enc:def-terms-fixed}) and
\emph{computed} ones are added under \cref{enc:determined}; the designated
end of an item edge is the port of its first end, that of a dummy edge
its end that comes first on the dummy path.

Let $\mathrm{cnt}_\vartheta^{\max}$ and $\mathrm{len}_\vartheta^{\max}$ be: for \emph{edge}, the
number of item and dummy edges, and that number times
$\lceil\log_2(D+1)\rceil+2$ plus $b_{\max}$, the largest total length of
codes of width $w_\nu$ for at most $M_1$ tests of total grade at most
$R_1$ (which is $O(N\lambda+\mu')$ by \cref{enc:rounding-fixed}); for
\emph{outcome}, the number of test pairs and twice that; for all
\emph{assembly}$_k$ together, $\lvert V(\Gamma)\rvert$ and
$(\mathfrak d+1)(\lvert V(\Gamma)\rvert(r_0+3)+2b_{\max})$, with $\mathfrak d$ of
\cref{enc:assembly-fixed}. With
$\Delta_F=3+\max\{B,2\}^2+4^{\ell_0}=O(\lambda)$, outer data $o'$ of
$\mathcal L_{F,\mathfrak X}$ are \emph{admissible} if four conditions hold:
for every channel $(g,g',\vartheta)$, the count is at most the number of cells of $\Xi_g$
with an outgoing potential link of type $\vartheta$ into $\Xi_{g'}$, and
the length is at most the count times the largest payload of type
$\vartheta$ (for \emph{assembly}$_k$ at most $2^k(r_{\max}+3)$); for every
block $g$, the counts on the channels from $g$, summed over the receiving
blocks and the types, are at most $\Delta_F\lvert\Xi_g\rvert$, and so are
those on the channels into $g$ (the \emph{caps per block});
the counts and lengths of each kind sum to at most
$\mathrm{cnt}_\vartheta^{\max}$ and $\mathrm{len}_\vartheta^{\max}$; and the counts $\mathrm{cnt}_k$ of the
\emph{assembly}$_k$ links satisfy $\sum_k2^k\mathrm{cnt}_k\le4^{\ell_0}\mathfrak d\lvert
V(\Gamma)\rvert$. An \emph{outer index} of class $F$ and case $(\sigma,E)$
is a pair $o=(\mathfrak X,o')$ of a candidate $\mathfrak X$ \emph{of
bounded format} and admissible outer data $o'$ of $\mathcal
L_{F,\mathfrak X}$. Here a candidate is of bounded format if it has at
most $8\lvert V(\Gamma)\rvert/B_e+1$ hosts and one cut edge fewer than
hosts, and if, for every host with $t$ distinct terminals at it, its
compressed tree is a tree with at most $2t-1$ vertices if $t\ge1$ and
empty if $t=0$. The outer index is \emph{kept} if $\mathfrak X$ passes
(E) and the subtotals of $o'$ have total grade at most $R_1$ (cap (K1)),
total exponent $E$, a number of negative signs of parity $\one[\sigma=-1]$,
and total local free count $F-F_{\rm ext}(\mathfrak X)$. We write
$\mathcal Q_o$ for $\mathcal Q_{o'}(\mathcal L_{F,\mathfrak X})$
(\cref{enc:def-instances}).

\begin{table}[ht]
  \centering\small
  \begin{tabular}{@{}p{0.33\linewidth}p{0.18\linewidth}p{0.1\linewidth}p{0.31\linewidth}@{}}
    \toprule
    Field & Cell & Bits & Kind; links \\
    \midrule
    digit $j_\varepsilon$, bit $b_\varepsilon$ of item $\varepsilon$;
    membership $\mathrm{mb}_\varepsilon$ of its item edge in $T$ &
    designated port & $O(\lambda)$ & primary; link \emph{edge} \\
    tree code $c_\varepsilon$ (if $\mathrm{mb}_\varepsilon=0$) &
    designated port & $O(\ell)$ & primary; link \emph{edge} \\
    membership $\mathrm{mb}_e$ and code $c_e$ (if $\mathrm{mb}_e=0$) of a dummy edge $e$ &
    designated anchor & $O(\ell)$ & primary; link \emph{edge} \\
    bound records $\mathrm{bd}_v^-,\mathrm{bd}_v^+$ & anchor $v^\circ$ & $O(\lambda)$ &
    primary \\
    (relation $\mathrm{oc}_\varepsilon$ of a test pair) & designated port & $2$ &
    payload of link \emph{outcome}, not a field \\
    copy $\mathrm{oc}_u$ of the relation of $(\bot,u)$ & test cell $\delta_u$ & $2$ &
    computed \\
    copies of incoming \emph{edge} payloads & receiving vertex & $O(\ell)$ &
    computed \\
    record $\mathrm{rec}_v$ & every vertex & $O(\ell)$ & computed \\
    active bit $a_v$; stored node $S_v$ with a record per vertex;
    pointer $\mathrm{ptr}_v$ & every vertex & $O(\ell^3)$ & computed;
    link \emph{assembly}$_k$ to $p$ if $\mathrm{ptr}_v=(p,k)$ \\
    local free count $F_v$ ($0$ if $v$ is not a host) & every vertex &
    $O(\ell)$ & computed; additive \\
    \bottomrule
  \end{tabular}
  \caption{Fields of the local system $\mathcal L_{F,\mathfrak X}$ of the
  fixed graph. Copy edges are always in $T$ and carry no field.}
  \label{tab:enc-fields-F}
\end{table}

\begin{table}[ht]
  \centering\small
  \begin{tabular}{@{}p{0.06\linewidth}p{0.15\linewidth}p{0.47\linewidth}p{0.24\linewidth}@{}}
    \toprule
    & Cell & Check & Enforces \\
    \midrule
    (C1) & designated end & $j_\varepsilon\in[D]$; $b_\varepsilon=0$ if
    $\varepsilon$ is an arc (direction check); code present if and only if
    the edge is not in $T$, and then a code of width $w_\nu$ &
    \cref{enc:def-terms-fixed} \\
    (C2) & anchor & bound records allowed by $\alpha_v,\omega_v$ &
    \cref{enc:def-copy-fixed} \\
    (C3) & $\delta_c$ & $\varpi_c=1$ on the received relations & $\varpi(\mathfrak f)=1$
    \\
    (C4) & $\delta_u$ & $\mathrm{oc}_u$ is the received relation & $y=a_U(\mathfrak f)$ \\
    (C5) & every vertex & copies are the received \emph{edge} payloads;
    $\mathrm{rec}_v$ is the record of the fields and copies at $v$; (A1)
    and (A2) at $v$; if $a_v=0$, the stored node is $\{v\}$ with the
    record $\mathrm{rec}_v$; $F_v=0$ if $v$ is not a host of
    $\mathfrak X$ & \cref{enc:assembly-fixed} \\
    (C6) & $v$ with $a_v=1$ & payloads decode as node words of their
    senders; stored records are $\mathrm{rec}_v$ and the received ones;
    (A3) at $v$ & \cref{enc:assembly-fixed} \\
    (C7a) & host $v$ of $\mathfrak X$ & (A4) at $v$; compressed tree and
    statuses of the terminals of $\mathrm{out}_v$ are those of $\mathfrak
    X$; no component without terminal of any
    $T[\mathrm{out}_v]_{>j}$ has status conflict at digit $j$;
    $F_v=F_{\rm loc}(\mathrm{out}_v)$ & \cref{enc:assembly-fixed,enc:exposure} \\
    (C7b) & host $v$ of $\mathfrak X$ & for every $x\in\mathrm{out}_v$
    and every code $c_e$ in $\mathrm{rec}_x$, the evaluation check of $c_e$
    for the operand $\nu_{T,e}(x)$, computed by \cref{enc:exposure}~(v)
    from $\mathrm{out}_v$ and $\mathrm{Ext}(\mathfrak X)$ & tree tests \\
    (E) & outer index & (E1)--(E3) of \cref{enc:def-exposure}, on
    $\mathfrak X$ alone & \cref{enc:exposure} \\
    \bottomrule
  \end{tabular}
  \caption{Checks of the local system $\mathcal L_{F,\mathfrak X}$. Each
    reads its own cell's fields, incoming payloads and the outer index only;
  (C7) stands for (C7a) and (C7b).}
  \label{tab:enc-checks-F}
\end{table}

\begin{lemma}[tree part]\label{enc:tree-part}
  Let $\Gamma$ be the copy graph of the fixed graph or a copy graph
  $\Gamma(\mathfrak b,\mathfrak r)$ (\cref{enc:def-copy}), with its vertex weights,
  $\ell_0$, records and node words, and $\mathfrak X$ a candidate passing
  (E). Let fields $\mathfrak f$ of $\Gamma$, an edge set $T$ containing the
  copy edges, a code for every edge outside $T$ and values of the computed fields
  of \cref{tab:enc-fields-F} at the vertices of $\Gamma$ be given, such that
  every received assembly link and every pointer joins two vertices of
  $\Gamma$, and the hosts and terminals of $\mathfrak X$ are vertices of
  $\Gamma$.
  \begin{enumerate}[label=(\roman*)]
    \item If (C5)--(C7) hold at every vertex, then $T$ is a spanning tree,
      $\mathfrak X=\mathfrak X(\mathfrak f,T)$, $(\mathfrak f,T)$ is
      pin-consistent, every evaluation check of a tree code holds with the
      names $\nu_{T,e}$, and $F_h=F_{\rm loc}(\Pi_h)$ at every host $h$
      of a piece $\Pi_h$.
    \item If $(\mathfrak f,T)$ and the codes satisfy the conclusions of (i)
      that concern them, then
      exactly one value of the other fields passes (C5)--(C7): the copies
      and records of $(\mathfrak f,T)$; the assembly data of
      \cref{enc:assembly-fixed}, with $S_v=\{v\}$ at every inactive $v$;
      the records of the vertices of $S_v$ as stored records; and
      $F_h=F_{\rm loc}(\Pi_h)$ at every host $h$ and $F_v=0$
      elsewhere.
  \end{enumerate}
\end{lemma}

\begin{proof}
  (i) By (C5), copies and records are those of $(\mathfrak f,T)$. By
  induction on $m(\mathrm{out}_v)$ (which is $\lvert\mathrm{out}_v\rvert$ for the unit vertex weights of Part F), the records in the node word
  that $v$ sends, or would send, are those of the vertices of
  $\mathrm{out}_v$, and so are the names in it: for $a_v=0$ this is
  $\mathrm{rec}_v$, and for $a_v=1$, (C6) makes the stored records
  $\mathrm{rec}_v$ and those received from the $w\in R_v$, whose sets have smaller weight, as $m(\mathrm{out}_w)<2^k\le m(S_v)$ for $\mathrm{ptr}_w=(v,k)$ by the domain of $\mathrm{ptr}_w$ and (A3). So memberships, priorities, vertex weights and pins read from records
  are those of $(\mathfrak f,T)$, and the data $(a_v,S_v,\mathrm{ptr}_v)$,
  which by the hypotheses and the domains of the local values are assembly data on $\Gamma$ for the candidate
  $\mathfrak X$, satisfy (A1)--(A4) by (C5)--(C7). By
  \cref{enc:assembly-fixed}, $T$ is a spanning tree, $\mathfrak X$ agrees
  with $\mathfrak X(\mathfrak f,T)$ in pieces, hosts, vertex weights, flags and cut
  edges, and $\mathrm{out}_h$ is the piece of every host $h$. By (C7),
  compressed trees and statuses agree too, so $\mathfrak X=\mathfrak
  X(\mathfrak f,T)$, and $F_h=F_{\rm loc}(\Pi_h)$. By (E3), (C7) and
  \cref{enc:exposure}~(vi), $(\mathfrak f,T)$ is pin-consistent; by
  \cref{enc:exposure}~(v), (C7) checks the evaluation check of every code at
  each end $x$ of its edge for $\nu_{T,e}(x)$, as every vertex lies in a
  piece.

  (ii) (C5) forces the copies and the records; by \cref{enc:assembly-fixed},
  (A1)--(A4) force $a_v$, $S_v$ and $\mathrm{ptr}_v$ at every vertex, the
  set $S_v=\{v\}$ of an inactive vertex included; the stored records are
  forced, by (C5) to $\mathrm{rec}_v$ if $a_v=0$, and by (C6) if $a_v=1$, to
  $\mathrm{rec}_v$ at $v$ and, at a vertex of $\mathrm{out}_w$ for $w\in
  R_v$, to the record that $w$ sends, as these sets partition
  $S_v\setminus\{v\}$; and $F_v$ is forced by (C7) at hosts and by
  (C5) elsewhere. These values pass (C5)--(C7), by \cref{enc:assembly-fixed}
  and \cref{enc:exposure}~(v), (vi).
\end{proof}

\begin{lemma}[bijection, fixed graph]\label{enc:bijection-fixed}
  For every class $F$, case $(\sigma,E)$ and $A\colon\bits^U\to\Z_{\ge0}$,
  \[
    N_{\sigma,E}(A)=\sum_oZ(\mathcal Q_o^A)
  \]
  over the kept outer indices $o$ of that class and case; each summand is
  a nonnegative integer.
\end{lemma}

\begin{proof}
  Fix a candidate $\mathfrak X$ passing (E). Let $\mathcal L^0$ be the
  local system with the cells, blocks and links of types \emph{edge} and
  \emph{outcome} of $\mathcal L_{F,\mathfrak X}$, the primary fields and
  the fields $\mathrm{oc}_u$, and the checks (C1)--(C4). Its locally valid terms are
  the tuples $x$ of fields $\mathfrak f$ passing the direction checks, with
  allowed bound records and $\varpi(\mathfrak f)=1$, an edge set
  $T$ containing the copy edges, a code of width $w_\nu$ for every edge outside
  $T$, and $\mathrm{oc}_u=\mathrm{oc}_{(\bot,u)}$. Let $\mathcal V_{\mathfrak X}$ be the set of
  those with the global condition: $T$ is a spanning tree, $\mathfrak
  X(\mathfrak f,T)=\mathfrak X$, $(\mathfrak f,T)$ is pin-consistent, and
  every evaluation check holds with the names $\nu_{T,e}$. A locally valid
  term $(x,z)$ of $\mathcal L^+=\mathcal L_{F,\mathfrak X}$ passes
  (C1)--(C4), so $x$ is locally valid in $\mathcal L^0$; hence the
  hypotheses of \cref{enc:determined}, soundness and uniqueness, are parts
  (i) and (ii) of \cref{enc:tree-part}, whose hypotheses on vertices hold
  here, as every vertex named by a link, a pointer or $\mathfrak X$ is a
  vertex of $\Gamma$.

  By \cref{enc:determined}, $(x,z)\mapsto x$ is a bijection from the
  locally valid terms of $\mathcal L_{F,\mathfrak X}$ onto $\mathcal
  V_{\mathfrak X}$, with output $y=a_U(\mathfrak f)$. The additive quantities
  of $(x,z)$ are the grades, exponents and signs of the codes of $x$ and
  $F_h=F_{\rm loc}(\Pi_h)$ at the hosts, so by \cref{enc:exposure}~(vi)
  the subtotal conditions of a kept outer index say that the codes satisfy
  (K1), that the coefficient is $\sigma2^{-E}$ and that $F(\mathfrak
  f,T)=F$. The outer data of $(x,z)$ are admissible if the codes satisfy (K1):
  the counts and lengths of \emph{edge} and \emph{outcome} messages are
  fixed up to the codes, which total at most $b_{\max}$; by
  \cref{enc:payload-fixed}, every cell sends at most one link of each of the
  three kinds and receives at most $\Delta_F$ links, so the counts on a
  channel and the caps per block hold, as a channel or a block of channels counts only links sent
  by, or only links received by, the cells of one block; a link of type
  \emph{assembly}$_k$ carries $\mathrm{out}_v$ with
  $\lvert\mathrm{out}_v\rvert<2^k$, and the totals for \emph{assembly}
  follow from \cref{enc:assembly-fixed}~(b) and~(c). Hence, by
  \cref{enc:counting}, the sum of $Z(\mathcal Q_o^A)$ over the kept outer
  indices $o=(\mathfrak X,o')$ is the sum of $A(a_U(\mathfrak f))$ over the
  valid fixed terms of class $F$ and case $(\sigma,E)$ with $\mathfrak
  X(\mathfrak f,T)=\mathfrak X$. Every valid fixed term has one such
  $\mathfrak X$, which passes (E) by \cref{enc:exposure}~(ii) and is of
  bounded format by \cref{enc:exposure}~(i) (at most
  $8\lvert V(\Gamma)\rvert/B_e+1$ pieces), and
  summing over $\mathfrak X$ gives $N_{\sigma,E}(A)$. Each $Z(\mathcal
  Q_o^A)$ is a sum of values of $A$.
\end{proof}

\begin{lemma}[payload per cell, fixed graph]\label{enc:payload-fixed}
  For every outer index, the local values of every cell of
  \cref{enc:def-blocks-fixed}, computed fields and codes included, and the
  payload of every link have at most $W_F=O(\ell^3)$ bits, and in every
  locally valid term a cell sends at most one link of each of the kinds
  \emph{edge}, \emph{outcome} and assembly (all $k$ together), and
  receives at most $3$ \emph{edge}, $\max\{B,2\}^2$ \emph{outcome} and
  $4^{\ell_0}$ assembly links, at most $\Delta_F=O(\lambda)$ in all.
\end{lemma}

\begin{proof}
  A vertex of $\Gamma$ is the designated end of at most one edge, so its
  primary fields take $O(\lambda)$ bits and at most one code, of $O(\ell)$
  bits by \cref{enc:codes}: a single code is bounded by the width $w_\nu$
  of its test, not by the total of the codes. Its copies, record and
  pointer take $O(\ell)$ bits, $F_v$ takes $O(\log(D\ell^2))$, and
  the stored node at most $B_e(r_{\max}+3)=O(\ell^3)$; the payloads are
  bounded likewise. A vertex sends at most one \emph{edge} link, as it is the designated
  end of at most one edge, at
  most one \emph{outcome} link, as it is the designated port of at most
  one test pair, and at most one assembly link, as it has one pointer;
  other cells send no link. A vertex
  receives at most three \emph{edge} links, one per incident edge. If
  $a_v=0$, it receives no assembly link, by (A2), checked in (C5). If
  $a_v=1$, (A3), checked in (C6), makes the sets $\mathrm{out}_w$ of the
  senders $w$ of the assembly links received by $v$ pairwise disjoint
  elements of $\mathrm{Fr}(S_v)$ other than $\{v\}$, and a frontier has
  at most $4^{\ell_0}$ elements (proof of \cref{enc:assembly-fixed}), as a
  node of a decomposition tree has at most $4$ children; this holds for
  every subtree $S_v$ of a forest of maximum degree $3$, whether or not
  $T$ is a tree. A constraint cell receives at most $\max\{B,2\}^2$
  relations of two bits, and a test cell one.
\end{proof}

\begin{lemma}[parameters, fixed graph]\label{enc:parameters-fixed}
  Every $\mathcal Q_o$ of \cref{enc:bijection-fixed}, read over
  $\Z/2^K\Z$, is an instance as in \cref{lem:network} with
  $s=O((N\lambda^2+\lambda\mu')/\log(2\lambda))$, maximum scope size $d$
  and entry exponent $\beta$ at most $N^{3/4}W_F\ell^{O(1)}=N^{3/4+o(1)}$,
  and $p=(n_0+\mu')^{O(1)}$, with the scopes as in \ref{enc:F-instances}.
  The outer indices of a class and case take
  $O(N/\ell+N^{1/2}\lambda\log(N+\mu'))$ bits.
\end{lemma}

\begin{proof}
  The scopes are as in \ref{enc:F-instances} by \cref{enc:counting}.
  \emph{The number $s$.} Besides the $\lvert U\rvert\le n_0$ variables
  $y_u$, \cref{enc:messages} bounds the variables of the messages of a type
  $\vartheta$ by $\mathrm{cnt}_\vartheta\log(e\mathrm{pot}_\vartheta/\mathrm{cnt}_\vartheta)+\mathrm{len}_\vartheta+\mathrm{cnt}_\vartheta
  \log(e(\mathrm{len}_\vartheta+\mathrm{cnt}_\vartheta)/\mathrm{cnt}_\vartheta)+J^2$, with $\mathrm{cnt}_\vartheta$ links among
  $\mathrm{pot}_\vartheta$ potential ones and payloads of total length $\mathrm{len}_\vartheta$; we use
  $\log(e(\mathrm{len}+\mathrm{cnt})/\mathrm{cnt})\le\log e+(\mathrm{len}/\mathrm{cnt})\log e$ for counts $\mathrm{cnt}\ge1$ and lengths $\mathrm{len}$. \emph{Edge} and \emph{outcome}
  messages: $\mathrm{cnt}_\vartheta=\mathrm{pot}_\vartheta=O(N)$ and $\mathrm{len}_\vartheta=O(N\lambda+b_{\max})=
  O(N\lambda+\mu')$, so $O(N\lambda+\mu')$ variables. \emph{Assembly}: with
  $\mathrm{pot}_k\le3\cdot2^{2^{k+1}}\lvert V(\Gamma)\rvert$ by
  \cref{enc:assembly-fixed}~(d), the rank terms are at most
  $\sum_k\mathrm{cnt}_k\log(3e\lvert V(\Gamma)\rvert/\mathrm{cnt}_k)+2\sum_k2^k\mathrm{cnt}_k$. The first sum
  has at most $\log_2B_e\le2\lambda$ terms with $\sum_k\mathrm{cnt}_k\le\lvert
  V(\Gamma)\rvert$, so by concavity of $x\mapsto x\log(a/x)$ it is at most
  $\lvert V(\Gamma)\rvert\log(6e\lambda)=O(N\log(2\lambda))$; the second is
  at most $2\cdot4^{\ell_0}\mathfrak d\lvert V(\Gamma)\rvert=O(N\lambda^2/\ell_0)$ by
  admissibility, as $4^{\ell_0}=O(\lambda)$ and $\mathfrak d=O(\lambda/\ell_0)$.
  The payloads total at most $(\mathfrak d+1)(\lvert V(\Gamma)\rvert(r_0+3)
  +2b_{\max})=O((N\lambda^2+\lambda\mu')/\ell_0)$. As a link of type
  $k$ carries at most $2^k(r_{\max}+3)$ bits, the framing terms are at most
  $\sum_k\mathrm{cnt}_k(\log e+k+\log(r_{\max}+4))\le\sum_k2^{k+1}\mathrm{cnt}_k+
  O(\lvert V(\Gamma)\rvert\log\ell)=O(N\lambda^2/\ell_0+N\lambda)$. The
  terms $J^2$ add $O(\lambda N^{1/2})$ for the $O(\lambda)$ types. Now
  $\ell_0\ge\log(2\lambda)/8$, $\lambda\ge\log(2\lambda)$ and
  $\log(2\lambda)^2\le\lambda^2$, so every term is
  $O((N\lambda^2+\lambda\mu')/\log(2\lambda))$.

  \emph{Scopes and entries.} The scope of the constraint of a block $g$
  consists of the variables of the at most $2J(2+\log_2B_e)$ messages from
  and to $g$ and of the $y_u$ at $\delta_u\in\Xi_g$. By the caps per block of
  admissibility, the messages from and to $g$ use at most
  $2\Delta_F\lvert\Xi_g\rvert=O(\lambda\lvert\Xi_g\rvert)$ links, and the length of each message is
  at most its count times the largest payload of its type, at most $W_F$
  (\cref{enc:payload-fixed}). Every channel has at most
  $3\cdot2^{2B_e}\lvert V(\Gamma)\rvert=2^{O(\ell^2)}$ potential links by
  \cref{enc:assembly-fixed}~(d), so by \cref{enc:messages}, applied per
  channel $\gamma$ with $\mathrm{cnt}_\gamma\log(e(\mathrm{len}_\gamma+\mathrm{cnt}_\gamma)/\mathrm{cnt}_\gamma)\le\mathrm{cnt}_\gamma\log e+\mathrm{len}_\gamma\log e$, they have at most
  $O(\lvert\Xi_g\rvert\lambda(\ell^2+W_F))+O(J\lambda)=N^{3/4}W_F
  \ell^{O(1)}$ variables. A value of the constraint is computed by
  decoding the messages and counting the tuples of local values of the
  $O(N^{3/4})$ cells of $g$, each with at most $2^{W_F}$ local values
  (\cref{enc:payload-fixed}), at which the conditions of
  \cref{enc:def-instances} hold, in time $2^{O(N^{3/4}W_F)}$ and polynomial
  space; so $\beta=O(N^{3/4}W_F)$. With $K=O(N\lambda+\mu')$
  (\cref{enc:rounding-fixed}), $J$ constraints and a description of
  $\mathcal Q_o$ by $\cI_1$, $F$, $(\sigma,E)$ and $o$, we may take
  $p=(n_0+\mu')^{O(1)}$.

  \emph{Outer indices.} A candidate of bounded format has
  $O(N/\ell+\ell)$ bits, by the count of \cref{enc:exposure}~(i): it has
  $O(N/\ell^2+1)$ hosts and cut edges, hence $O(N/\ell^2+1)$ terminals and
  vertices of compressed trees, each of which, with its label and
  statuses, takes $O(\ell)$ bits. The subtotals per block are at most
  $\lvert V(\Gamma)\rvert(w_\nu+\lceil\log(2w_\nu)\rceil+D\ell^2+1)$ (the
  $1$ for the negative signs), and the
  counts and lengths of the $J^2(2+\log_2B_e)$ messages at most
  $\sum_\vartheta \mathrm{len}_\vartheta^{\max}=(N+\mu')^{O(1)}$, so $o'$ takes
  $O(J^2\lambda\log(N+\mu'))=O(N^{1/2}\lambda\log(N+\mu'))$ bits.
\end{proof}

\begin{proof}[Proof of \cref{enc:reduction-fixed}]
  For $N<N_*$ see the paragraph on small $N$. Otherwise compute $\cI_1$
  (\cref{enc:keys}); if it is not defined, then $Z_A(\cI_0)=0$, and nothing is
  enumerated. The classes are $F=0,\dots,D\lvert V(\Gamma)\rvert$, as every
  $T_{>j}$ has at most $\lvert V(\Gamma)\rvert$ components. For every class
  $F$, every case $(\sigma,E)$ with $\sigma=\pm1$ and $0\le E\le E_1$
  (\cref{enc:rounding-fixed}), and every pair $o=(\mathfrak X,o')$ of the
  format of an outer index (\cref{enc:parameters-fixed} bounds its bits), in
  a fixed order, the algorithm outputs the pair $(\mathcal
  Q_o,\sigma2^{-E})$ if $o$ is kept, and otherwise the pair $(\mathcal
  Q_\emptyset,0)$ (\cref{enc:notation}). By
  \cref{enc:record-fixed,enc:rounding-fixed,enc:bijection-fixed},
  \[
    Z_A(\cI_0)=\sum_F2^FS_F(A)=\sum_F2^F\Bigl\lfloor\sum_{(\sigma,E)}
    \sigma2^{-E}\sum_{o\text{ kept}}Z(\mathcal Q_o^A)\Bigr\rceil,
  \]
  which is \eqref{enc:eq-fixed}, and $0\le Z(\mathcal Q_o^A)\le
  N_{\sigma,E}(A)<2^K$, with $K=O(N\lambda+\mu')$ from
  \cref{enc:rounding-fixed}. \ref{enc:F-count}: there are
  $(D\lvert V(\Gamma)\rvert+1)\cdot2(E_1+1)\cdot2^{O(N/\ell+N^{1/2}\lambda
  \log(N+\mu'))}$ pairs, and $\ell=\Theta(\log N)$ as $N\le n_0^{O(1)}$.
  \ref{enc:F-instances}: \cref{enc:parameters-fixed}, and \cref{enc:notation} for $\mathcal
  Q_\emptyset$. \ref{enc:F-time}: deciding whether $o$ is kept
  ((E), admissibility, subtotals) and writing $\mathcal Q_o$ take
  polynomial time, and only the current class, case and pair are stored.
\end{proof}

\subsection{Part G: the general route}\label{enc:sec-G}

Throughout Part~G, $N=n_0+r\ge N_*$, and $\cI_1$, $V$, $n=2n_0+1$, $D$,
$\iota$, the keys, the arcs and the test pairs are as in
\cref{enc:def-normal}; $[\alpha_v,\omega_v]$ is as at the start of Part~F.
The number $m_1$ of comparisons of $\cI_1$ may be of order $n_0^2$, so
Part~G thins the arcs inside the sum and records first differences for
only $O(N)$ of them.

\paragraph{What is reused and what is new.}
Part~G uses verbatim \cref{enc:def-normal,enc:keys}, the tools of
\cref{enc:tools} (with vertex weights), F.1 for the copy graph of a record
(\cref{enc:rem-reuse,enc:def-copy}), and the fields, checks, records and
node words of \cref{tab:enc-fields-F,tab:enc-checks-F}; the rest is new.
Steps written out in full here: one interval per task in
\cref{enc:def-strip}; the exactness of the record rules in
\cref{enc:scan-exact}; the caps on selected positions in (K2) and
\cref{enc:bijection}; the bound per test in \cref{enc:payload}; the links
of the assembly in \cref{enc:assembly}; the bijection for false guesses in
\cref{enc:bijection}; and the bound for Chinese remaindering \eqref{enc:integer} in the proof of \cref{thm:tandon-width}.

\paragraph{Parameters.}
Let $\Delta_{\rm s}=\ell^2$ (the degree cap of the strip), $t_i=2^{2^i+i+1}$, $P_i=\prod_{j<i}t_j$,
$h=\min\{i:P_i\ge\ell^2\}$, $\bar h=\lfloor h/2\rfloor$, $k_*=\lceil
N/\ell\rceil$, and let the exposure parameter be $B_e=\ell^2$, which equals
$\Delta_{\rm s}$ but plays a separate role. Then $2^h<4\lambda+2$, so $4^h=O(\lambda^2)$
and $h=O(\log(2\lambda))$. The exactness statements
(\cref{enc:strip,enc:scan-exact,enc:record-identity,enc:checkprog,enc:transcript,enc:marks,enc:parity}, the identities of
\cref{enc:rows,enc:final-sum,enc:trial-sum,enc:assembly,enc:paths,enc:bijection})
hold for every $\Delta_{\rm s}\ge1$, every $h\ge0$ and $t_0,\dots,t_{h-1}\ge1$,
every $k_*\ge1$ and every $B_e\ge1$ (for \cref{enc:bijection}, provided that
  $4^{h-1}\le B_e$ and that $W_G$ bounds the links and payload bits per cell as in \cref{enc:payload},
which shows this for the values above); only the bounds use
the values above.
The checks of \cref{enc:checks} use small values.

\paragraph{G.1: records.}
Part~G first branches over the keys of the few tasks that lie in many
comparisons, which leaves every task in few comparisons
(\cref{enc:def-strip,enc:strip}). It then visits the tasks in decreasing
order of key and keeps a comparison only where the visit needs it, which
leaves $O(N)$ comparisons; the outcome of this visit is recorded and
checked inside the sum (\cref{enc:def-scan,enc:def-order-record,enc:scan-exact}).

\begin{definition}[strip, exterior branch]\label{enc:def-strip}
  Every task $v$ carries a \emph{key interval} $I_v$, initially
  $[\alpha_v,\omega_v]$; a key is \emph{allowed} at $v$ if it lies in $I_v$
  and has the tie digits $\iota(v)$. Let $E'$ be the set of ordered pairs
  $(x,x')$ of tasks such that some comparison of $\cI_1$ is read as the arc
  $x\to x'$ (comparisons read as the same arc are the same condition
  $\kappa_x<\kappa_{x'}$, so one arc stands for all of them); out- and
  in-degrees and neighbours are taken in the digraph $(V,E')$. A
  \emph{forward round} takes the set $V_{\rm hi}$ of tasks of out-degree more than
  $\Delta_{\rm s}$ in $E'$; if $V_{\rm hi}\ne\emptyset$, it chooses a task
  $v^*\in V_{\rm hi}$ and a key $\kappa^*$ allowed at $v^*$, sets
  $I_{v^*}\leftarrow\{\kappa^*\}$, $I_u\leftarrow I_u\cap[0,\kappa^*-1]$ for
  $u\in V_{\rm hi}\setminus\{v^*\}$ and $I_t\leftarrow I_t\cap[\kappa^*+1,2^D-1]$ for
  the out-neighbours $t$ of $v^*$ in $E'$, and deletes from $E'$ the arcs
  from $V_{\rm hi}$ to these out-neighbours. A \emph{backward round} is the same
  with in-degrees, in-neighbours, $I_u\leftarrow I_u\cap[\kappa^*+1,2^D-1]$
  for $u\in V_{\rm hi}\setminus\{v^*\}$, $I_t\leftarrow I_t\cap[0,\kappa^*-1]$ for
  the in-neighbours $t$ of $v^*$, and the deletion of the arcs from these
  in-neighbours to $V_{\rm hi}$. Forward rounds run until $V_{\rm hi}=\emptyset$, then
  backward rounds until $V_{\rm hi}=\emptyset$. A \emph{strip branch} is a sequence
  of choices $(v^*,\kappa^*)$, one per round, after each of which every
  task has an allowed key. An \emph{exterior branch} $\mathfrak b$ is a
  strip branch followed by a set $V_h^{\mathfrak b}\subseteq V$ with
  $\lvert V_h^{\mathfrak b}\rvert\le n/P_h$ and a key $\kappa^{\mathfrak
  b}_v$ allowed at $v$ for each $v\in V_h^{\mathfrak b}$, after which
  $I_v\leftarrow\{\kappa^{\mathfrak b}_v\}$. We write $G_0^{\mathfrak b}$
  for the final arc set, $M_0=\lvert G_0^{\mathfrak b}\rvert$, and
  $\alpha^{\mathfrak b}_v$ and $\omega^{\mathfrak b}_v$ for the least and
  the greatest key allowed at $v$ at the end, and
  $I^{\mathfrak b}_v=[\alpha^{\mathfrak b}_v,\omega^{\mathfrak b}_v]$: one
  interval per task. A key with the tie digits $\iota(v)$ lies in
  $I^{\mathfrak b}_v$ if and only if it is allowed at $v$ at the end, and then
  it is the key of a value in the domain of~$v$, as $I^{\mathfrak
  b}_v\subseteq[\alpha_v,\omega_v]$.
\end{definition}

\begin{lemma}[strip]\label{enc:strip}
  (i) For every assignment $a$ of $\cI_1$ that satisfies every arc there is
  exactly one strip branch whose final intervals contain the keys
  $\kappa_v(a)$ of all tasks, and $a$ satisfies every arc of its final
  arc set. (ii) Every assignment whose keys lie in the final intervals of a
  strip branch and that satisfies the arcs of its final arc set satisfies
  every arc of $\cI_1$. (iii) The final arc set has in- and out-degrees at
  most $\Delta_{\rm s}$, so $M_0\le n\Delta_{\rm s}$; there are fewer than $n/\Delta_{\rm s}$
  forward and fewer than $n/\Delta_{\rm s}$ backward rounds. (iv) There are at most
  $2^{H_{\rm ext}}$ exterior branches, with
  $H_{\rm ext}=3\log_2(n+1)+(2n/\Delta_{\rm s}+n/P_h)(\log_2n+D)$; for
  $\Delta_{\rm s}=\ell^2$ and the $h$ above, $H_{\rm ext}=O(n/\ell)$, and an
  exterior branch is written in $O(n/\ell)$ bits.
\end{lemma}

\begin{proof}
  Throughout, a round changes the intervals only by intersections, and
  changes $E'$ only by deletions. So out- and in-degrees never increase,
  and the set $V_{\rm hi}$ of a forward round contains that of every later forward
  round; likewise for backward rounds.

  (i) Let $a$ satisfy every arc; its keys are distinct
  (\cref{enc:def-normal}), and $\kappa_x(a)<\kappa_{x'}(a)$ for every arc
  $x\to x'$ (\cref{enc:keys}). Call a round \emph{faithful} to $a$ if,
  before it, $\kappa_v(a)\in I_v$ for every task $v$. We show that a
  faithful forward round has exactly one choice after which still
  $\kappa_v(a)\in I_v$ for every $v$. Let $V_{\rm hi}\ne\emptyset$ be its set and
  $v_{\max}$ the task of $V_{\rm hi}$ of largest key at $a$. The choice
  $(v_{\max},\kappa_{v_{\max}}(a))$ can be made: $\kappa_{v_{\max}}(a)$
  lies in $I_{v_{\max}}$ and has the tie digits $\iota(v_{\max})$. After
  it, $\kappa_{v_{\max}}(a)\in\{\kappa^*\}$; every
  $u\in V_{\rm hi}\setminus\{v_{\max}\}$ has $\kappa_u(a)<\kappa^*$, as keys are
  distinct; and every out-neighbour $t$ of $v_{\max}$ in $E'$ has
  $\kappa_t(a)>\kappa^*$, as $v_{\max}\to t$ is an arc of $\cI_1$. So all
  keys of $a$ stay in their intervals; in particular every task keeps an
  allowed key, its key at $a$. Any other choice $(v',\kappa')$ loses a key:
  if $v'=v_{\max}$ and $\kappa'\ne\kappa_{v_{\max}}(a)$, the new interval
  $\{\kappa'\}$ of $v_{\max}$ misses its key; if $v'\ne v_{\max}$, then
  keeping the key of $v'$ requires $\kappa'=\kappa_{v'}(a)$, and then the
  new upper bound $\kappa'-1$ on $v_{\max}\in V_{\rm hi}\setminus\{v'\}$ is below
  $\kappa_{v_{\max}}(a)>\kappa_{v'}(a)$. The same holds for backward rounds
  with the task $v_{\min}$ of $V_{\rm hi}$ of least key, the lower bounds on
  $V_{\rm hi}\setminus\{v_{\min}\}$ and the upper bounds on its in-neighbours.
  Rounds terminate: a forward round deletes every arc from $v^*\in V_{\rm hi}$ to
  its out-neighbours, so $v^*$ has out-degree $0\le\Delta_{\rm s}$ afterwards and
  the set $V_{\rm hi}$ loses $v^*$; likewise backward. The first round is faithful,
  and a round after the faithful choice is faithful, so making the
  faithful choice in every round gives a strip branch whose final intervals
  contain all keys of $a$. Conversely, intervals only shrink, so in every
  strip branch whose final intervals contain all keys of $a$, every round
  is faithful and its choice keeps all keys; by the above, that is the
  faithful choice. Hence the branch is unique. Its final arc set is a set
  of arcs of $\cI_1$, all satisfied by $a$.

  (ii) Let $a$ have keys in the final intervals of a strip branch and
  satisfy its final arc set. An arc of $\cI_1$ is in the final arc set or
  was deleted in some round. If it was deleted in a forward round with
  choice $(v^*,\kappa^*)$, it is an arc $u\to t$ with $u\in V_{\rm hi}$ and $t$ an
  out-neighbour of $v^*$; after that round $I_u\subseteq[0,\kappa^*]$
  (either $u=v^*$ and $I_u=\{\kappa^*\}$, or $u\ne v^*$) and
  $I_t\subseteq[\kappa^*+1,2^D-1]$, and the final intervals are contained
  in these. So $\kappa_u(a)\le\kappa^*<\kappa_t(a)$. If it was deleted in
  a backward round, it is an arc $t\to u$ with $t$ an in-neighbour of $v^*$
  and $u\in V_{\rm hi}$, and likewise $\kappa_t(a)<\kappa^*\le\kappa_u(a)$. So
  every arc holds on keys, and $a$ satisfies every comparison by
  \cref{enc:keys}.

  (iii) Forward rounds stop when no task has out-degree more than $\Delta_{\rm s}$;
  backward rounds only delete arcs, so this persists, and they stop when no
  task has in-degree more than $\Delta_{\rm s}$. So both degrees are at most
  $\Delta_{\rm s}$ and $M_0\le n\Delta_{\rm s}$. Let $v_1,v_2,\dots$ be the tasks chosen
  in the forward rounds and $\mathrm{Out}_k$ the set of out-neighbours of $v_k$ in
  $E'$ at round $k$, so $\lvert \mathrm{Out}_k\rvert>\Delta_{\rm s}$. For $k<k'$, $v_{k'}$ lies
  in the set $V_{\rm hi}$ of round $k'$, hence in that of round $k$, so round $k$
  deleted every arc from $v_{k'}$ to $\mathrm{Out}_k$; arcs are never added, so
  $\mathrm{Out}_{k'}\cap \mathrm{Out}_k=\emptyset$. Hence the number of forward rounds is at most
  $n/(\Delta_{\rm s}+1)<n/\Delta_{\rm s}$; likewise for backward rounds with
  in-neighbourhoods.

  (iv) A strip branch with $k$ forward and $k'$ backward rounds is fixed by
  its $k+k'$ choices, each a task and a key below $2^D$, so there are at
  most $(n2^D)^{k+k'}$ of them, and $k,k'\le n/(\Delta_{\rm s}+1)$ by (iii). The set
  $V_h^{\mathfrak b}$ with its keys is one of at most
  $\sum_{s\le n/P_h}\binom ns2^{Ds}\le(n/P_h+1)(n2^D)^{n/P_h}$ choices. As
  $n\ge1$, the product of these bounds summed over $k$ and $k'$ is at most
  $(n+1)^3(n2^D)^{2n/\Delta_{\rm s}+n/P_h}=2^{H_{\rm ext}}$. Writing every choice
  in $\lceil\log_2n\rceil+D$ bits, after the three numbers $k$, $k'$ and
  $\lvert V_h^{\mathfrak b}\rvert$ in $\lceil\log_2(n+1)\rceil$ bits each,
  gives a word of at most $H_{\rm ext}+3+2n/\Delta_{\rm s}+n/P_h$ bits (each
    ceiling adds at most one bit to each of the at most $3+2n/\Delta_{\rm s}+n/P_h$
  numbers and choices) from
  which the exterior branch is read off. For $\Delta_{\rm s}=\ell^2$ we have
  $P_h\ge\ell^2$, $n\le2N+1$, $\log_2n=O(\ell)$ and $D=O(\ell)$, so both
  numbers are $O(n\ell/\ell^2+\ell)=O(n/\ell)$, as $n\ge\ell^2$ once
  $N_*$ is large enough ($N\le n_0+n_0^C$ and $\ell=O(\log n_0)$).
\end{proof}

\begin{definition}[scan, levels, colours]\label{enc:def-scan}
  Fix an exterior branch $\mathfrak b$. Distances are those of the
  undirected graph underlying $G_0^{\mathfrak b}$; $\mathrm{Ball}_{R_{\rm b}}(u)$
  is the set of tasks at distance at most $R_{\rm b}$ from $u$, enumerated in
  the fixed order of $V$, so that a task of $\mathrm{Ball}_{R_{\rm b}}(u)$ is
  written as its \emph{index} in this enumeration. For $i\le h$,
  $\mathrm{col}_i$ is the greedy colouring, in the fixed order of $V$, of
  the graph on $V$ joining distinct tasks at distance at most $32\cdot4^i$
  (every task in turn receives the least integer $\ge0$ not received by a
  neighbour coloured before it), written in the width
  $w_i=\lceil32\cdot4^i\log_2(2\Delta_{\rm s}+1)\rceil+1$. The order $\prec_i$ on
  $V$ compares colours $\mathrm{col}_i$ and then task indices, and the
  order $\prec_i$ on arcs of $G_0^{\mathfrak b}$ compares the colours of
  tails, then those of heads, then the indices of tails, then those of
  heads. An arc of $G_0^{\mathfrak b}$ is also called a \emph{position}.
  For an assignment $a$ (its keys are distinct) and a digraph $G_i$ on a
  set $V_i\subseteq V$, the \emph{scan} of level $i$ visits $V_i$ in
  decreasing key order with a set $\mathrm{Cl}$ of claimed tasks, initially empty. At
  $u$, let $\mathrm{Out}_i(u)$ be the out-neighbours of $u$ in $G_i$ and
  $\mathrm{new}(u)=\mathrm{Out}_i(u)\setminus\mathrm{Cl}$. If $\lvert\mathrm{new}(u)\rvert>t_i$,
  then $u$ is \emph{selected}, becomes the \emph{owner}
  $\mathrm{own}_i(v)=u$ of every $v\in\mathrm{new}(u)$, and $\mathrm{Cl}\leftarrow
  \mathrm{Cl}\cup\mathrm{new}(u)$. Otherwise $u$ \emph{lists}
  $\mathrm{list}_i(u)=\mathrm{new}(u)$; if $\mathrm{skip}(u)=\mathrm{Out}_i(u)\cap\mathrm{Cl}$
  is nonempty, its \emph{threshold} $\mathrm{thr}_i(u)$ is the owner of
  least key among the owners of $\mathrm{skip}(u)$, and its \emph{witness}
  $\mathrm{wit}_i(u)$ is the $\prec_i$-least element of $\mathrm{skip}(u)$
  owned by $\mathrm{thr}_i(u)$. A task never claimed has no owner. The next
  level has $V_{i+1}$ the selected tasks and $G_{i+1}$ the arcs
  $u\to\mathrm{own}_i(v)$ ($u$ selected, $v\in \mathrm{Out}_i(u)$,
  $\mathrm{own}_i(v)\ne u$) and $\mathrm{thr}_i(u)\to\mathrm{own}_i(v)$
  ($u$ not selected, $v\in\mathrm{skip}(u)$,
  $\mathrm{own}_i(v)\ne\mathrm{thr}_i(u)$); these owners exist, as
  $v\in\mathrm{skip}(u)\subseteq\mathrm{Cl}$ in the second case and $v\in
  \mathrm{Cl}\cup\mathrm{new}(u)$ after the visit of $u$ in the first. The scan starts
  from $(V_0,G_0)=(V,G_0^{\mathfrak b})$. The \emph{scan record}
  $\mathrm{sc}(a)$ is the order record (\cref{enc:def-order-record}) whose
  selection bits, owners, lists (in increasing $\prec_i$ order), thresholds
  and witnesses at the tasks of $V_i$, $i<h$, are those of the scan, whose
  copies are as (D4) requires, and whose certificate slots hold, for every
  positive claim, the certificate of its $\prec_i$-least origin, and are
  none otherwise; all fields at tasks outside $V_i$ have their fixed
  values. Origins are defined by the generation paths, which read only
  selection bits, owners, lists and thresholds, so this is well defined
  once these are fixed (that every positive claim of the scan has an
  origin is part of \cref{enc:scan-exact}).
\end{definition}

\begin{definition}[order record, generation, retained arcs]\label{enc:def-order-record}
  Fix $\mathfrak b$. An \emph{order record} $\mathfrak r$ gives every task
  $u$ and every level $i<h$ a value in its domain for each \emph{slot} of
  \cref{tab:enc-record}; each slot has a \emph{fixed value} (the bit $0$,
  the empty list, or \emph{none}). Let $V_0(\mathfrak r)=V$ and let
  $V_{i+1}(\mathfrak r)$ be the set of $u\in V_i(\mathfrak r)$ with
  $\mathrm{sel}_i(u)=1$. The \emph{positive claims} of level $i$ are the
  \emph{owner claims} $(\mathrm{own}_i(v),v)$ for $v$ with
  $\mathrm{own}_i(v)\ne\text{none}$, the \emph{listed claims} $(u,v)$ for
  $v\in\mathrm{list}_i(u)$ and the \emph{witness claims}
  $(u,\mathrm{wit}_i(u))$ for $u$ with $\mathrm{wit}_i(u)\ne\text{none}$;
  the claim is \emph{issued} at $v$, at $u$ and at $u$, respectively. The
  \emph{generation step} of a pair $(u,v)$ of tasks at level $i<h$ is: if
  $\mathrm{sel}_i(u)=1$, the pair $(u,\mathrm{own}_i(v))$ of level $i+1$ if
  $\mathrm{own}_i(v)$ is a task other than $u$, and \emph{stop} otherwise;
  if $\mathrm{sel}_i(u)=0$ and $v\in\mathrm{list}_i(u)$, stop; if
  $\mathrm{sel}_i(u)=0$ and $v\notin\mathrm{list}_i(u)$, the pair
  $(\mathrm{thr}_i(u),\mathrm{own}_i(v))$ if both are tasks and they
  differ, and stop otherwise. The \emph{generation path} of a position
  $\mathfrak p$ is the sequence of pairs $\mathfrak p=(x_0,y_0),
  (x_1,y_1),\dots,(x_k,y_k)$, where $(x_{j+1},y_{j+1})$ is the generation
  step of $(x_j,y_j)$ at level $j$, and $k\le h$ is the level at which the
  step is stop or $k=h$; the path \emph{visits} $(x_j,y_j)$ at level $j$.
  Let $G_i(\mathfrak r)$ be the set of pairs that generation paths visit at
  level $i$, and $\mathrm{Out}_i(u)$ the set of $v$ with $(u,v)\in G_i(\mathfrak r)$.
  An \emph{origin} of a positive claim of level $i$ is a position whose
  generation path visits the claimed pair at level $i$; its
  \emph{certificate} is the sequence of the pairs $(x_j,y_j)$, $j<i$, of
  that path, written backwards from the claimed pair $(x_i,y_i)$: $x_j$ as
  an index in $\mathrm{Ball}_{2\cdot4^j}(x_{j+1})$ and $y_j$ as an index in
  $\mathrm{Ball}_{4^j}(y_{j+1})$, each in a field of
  $\lceil2\cdot4^j\log_2(2\Delta_{\rm s}+1)\rceil$, respectively
  $\lceil4^j\log_2(2\Delta_{\rm s}+1)\rceil$, bits. The certificate slot of a
  claim holds such a sequence, or none; its \emph{named origin} is
  $(x_0,y_0)$, decoded from the claimed pair (for $i=0$, the claimed pair
  itself). The \emph{retained arcs} of level $i$, each with its
  \emph{identifier} (level, rule, issuer, local position), are the
  \emph{owner arcs} $\mathrm{own}_i(v)\to v$ with identifier
  $(i,\mathrm{own},v,1)$; the \emph{listed arcs} $u\to v$ and the
  \emph{guards} $\mathrm{own}_i(v)\to u$ (if $\mathrm{own}_i(v)$ is a task)
  for the $k$-th entry $v$ of $\mathrm{list}_i(u)$, with identifiers
  $(i,\mathrm{list},u,k)$ and $(i,\mathrm{guard},u,k)$; and the
  \emph{threshold arcs} $u\to\mathrm{thr}_i(u)$ (if $\mathrm{thr}_i(u)$ is
  a task) with identifier $(i,\mathrm{thr},u,1)$; distinct retained arcs
  have distinct identifiers, also when they join the same pair. An
  assignment \emph{satisfies} a retained arc $x\to y$ if
  $\kappa_x(a)<\kappa_y(a)$. The \emph{direct checks} (D1)--(D7) are those
  of \cref{tab:enc-record}, and $\mathcal R_{\mathfrak b}$ is the set of
  order records passing them.
\end{definition}

\begin{table}[ht]
  \centering\small
  \begin{tabular}{@{}p{0.36\linewidth}p{0.13\linewidth}p{0.45\linewidth}@{}}
    \toprule
    Slot of level $i$ (domain; fixed value) & Home & Direct checks \\
    \midrule
    selection bit $\mathrm{sel}_i(u)$ ($\bits$; $0$) & $u$ & (D1) if
    $\mathrm{sel}_i(u)=1$, more than $t_i$ tasks $v$ have
    $\mathrm{own}_i(v)=u$ \\
    owner $\mathrm{own}_i(v)$ (none or an index in
    $\mathrm{Ball}_{4^i}(v)$; none) & $v$ & (D1) if
    $\mathrm{own}_i(v)\ne\text{none}$, then
    $\mathrm{sel}_i(\mathrm{own}_i(v))=1$ \\
    list $\mathrm{list}_i(u)$ (sequences of at most $t_i$ indices in
    $\mathrm{Ball}_{4^i}(u)$, strictly increasing in $\prec_i$; empty) &
    $u$ & (D2) empty if $\mathrm{sel}_i(u)=1$ \\
    threshold $\mathrm{thr}_i(u)$ (none or an index in
    $\mathrm{Ball}_{2\cdot4^i}(u)$; none) and witness
    $\mathrm{wit}_i(u)$ (none or an index in $\mathrm{Ball}_{4^i}(u)$;
    none) & $u$ & (D3) both or neither, neither if
    $\mathrm{sel}_i(u)=1$; the witness not in $\mathrm{list}_i(u)$;
    $\mathrm{own}_i(\mathrm{wit}_i(u))=\mathrm{thr}_i(u)$, read from the
    copy $\mathrm{cp}_i(u,\mathrm{w})$ \\
    copies $\mathrm{cp}_i(u,k)$, $k\in[t_i]$, and
    $\mathrm{cp}_i(u,\mathrm{w})$ (none or an index in
    $\mathrm{Ball}_{2\cdot4^i}(u)$; none) & $u$ & (D4)
    $\mathrm{cp}_i(u,k)=\mathrm{own}_i(v)$ for the $k$-th entry $v$ of
    $\mathrm{list}_i(u)$, and none if there is none;
    $\mathrm{cp}_i(u,\mathrm{w})=\mathrm{own}_i(\mathrm{wit}_i(u))$, and
    none if there is no witness \\
    certificate slots $\mathrm{ct}_i(u,\mathrm{o})$ (owner claim issued
    at $u$), $\mathrm{ct}_i(u,k)$, $k\in[t_i]$ (listed claim of the
    $k$-th entry), $\mathrm{ct}_i(u,\mathrm{w})$ (witness claim)
    (certificates as in \cref{enc:def-order-record}, or none; none) &
    $u$ & (D5) a slot is not none if and only if its claim exists; then
    every index is valid, the named origin is in $G_0^{\mathfrak b}$,
    and each pair of the certificate, read with the next pair, is a
    generation step (each step checked at the homes of the two tasks of
    its pair) \\
    (none) & $V_h^{\mathfrak b}$ & (D6) $V_h(\mathfrak r)=V_h^{\mathfrak b}$ \\
    all slots of level $i$ & $u\notin V_i(\mathfrak r)$ & (D7) the fixed
    value \\
    \bottomrule
  \end{tabular}
  \caption{Slots and direct checks of an order record. Each check is read
    at the home of its slot, except the second part of (D1) and (D4), read
    on the record links of \cref{tab:enc-G-links} (G.3). Pointers are
    indices in balls of $G_0^{\mathfrak b}$, so the span bounds hold for
  every record; an index beyond the size of its ball fails (D1)--(D5).}
  \label{tab:enc-record}
\end{table}

\begin{definition}[head and tail paths]\label{enc:def-paths}
  For $\mathfrak r\in\mathcal R_{\mathfrak b}$ and a task $v$, the
  \emph{head path} $\mathrm{hd}_0(v)$, \dots, $\mathrm{hd}_h(v)$ has
  $\mathrm{hd}_0(v)=v$ and $\mathrm{hd}_{j+1}(v)=\mathrm{own}_j(\mathrm{hd}_j(v))$,
  and the \emph{tail path} has $\mathrm{tl}_0(u)=u$ and
  $\mathrm{tl}_{j+1}(u)=\mathrm{tl}_j(u)$ if
  $\mathrm{sel}_j(\mathrm{tl}_j(u))=1$ and
  $\mathrm{thr}_j(\mathrm{tl}_j(u))$ otherwise; the value \emph{null}
  replaces none, a task outside $V_j(\mathfrak r)$ at level $j$ (whose
  selection bit is not read) gives null at level $j+1$, and null persists.
  The generation path of $\mathfrak p=(u_0,v_0)$ is the sequence of pairs
  $(\mathrm{tl}_j(u_0),\mathrm{hd}_j(v_0))$ up to its stop
  (\cref{enc:scan-exact}, fact~(P3)).
\end{definition}

\begin{definition}[error word]\label{enc:def-error}
  For $\mathfrak r\in\mathcal R_{\mathfrak b}$ and a position $\mathfrak p$,
  the \emph{error bit} $z_{\mathfrak p}(\mathfrak r)$ is $1$ if one of the
  following fails at some pair $(u,v)$ that the generation path of
  $\mathfrak p$ visits, at its level $i$, and $0$ otherwise (equivalently,
  the path is followed and the first failure is reported). For $i<h$:
  (Z1) if $\mathrm{sel}_i(u)=1$, then $\mathrm{own}_i(v)\ne\text{none}$;
  (Z2) if $\mathrm{sel}_i(u)=0$ and $v\notin\mathrm{list}_i(u)$, then
  $\mathrm{thr}_i(u)$ and $\mathrm{own}_i(v)$ are not none, and if
  $\mathrm{own}_i(v)=\mathrm{thr}_i(u)$, then $\mathrm{wit}_i(u)\preceq_iv$;
  (Z3) every positive claim of level $i$ equal to the pair $(u,v)$ (the
    owner claim if $\mathrm{own}_i(v)=u$, the listed claim if
  $v\in\mathrm{list}_i(u)$, the witness claim if $\mathrm{wit}_i(u)=v$) has
  its named origin $\preceq_i\mathfrak p$. For $i=h$: (Z4)
  $\kappa^{\mathfrak b}_u<\kappa^{\mathfrak b}_v$. The \emph{error word} is
  $z(\mathfrak r)=(z_{\mathfrak p}(\mathfrak r))_{\mathfrak p}\in\bits^{M_0}$.
\end{definition}

\begin{lemma}[exactness of the scan]\label{enc:scan-exact}
  Fix $\mathfrak b$. (i) Let $a$ be an assignment of $\cI_1$ with
  $\kappa_v(a)\in I^{\mathfrak b}_v$ for every $v$ that satisfies every arc
  of $G_0^{\mathfrak b}$ and whose scan has $V_h=V_h^{\mathfrak b}$. Then
  $\mathrm{sc}(a)\in\mathcal R_{\mathfrak b}$, $z(\mathrm{sc}(a))=0$, and
  $a$ satisfies every retained arc of $\mathrm{sc}(a)$. (ii) Let $\mathfrak
  r\in\mathcal R_{\mathfrak b}$ with $z(\mathfrak r)=0$, and let $a$ have
  $\kappa_v(a)\in I^{\mathfrak b}_v$ for every $v$ and satisfy every
  retained arc of $\mathfrak r$. Then $a$ satisfies every arc of
  $G_0^{\mathfrak b}$, its scan has $V_h=V_h^{\mathfrak b}$, and $\mathfrak
  r=\mathrm{sc}(a)$. (iii) For every $\mathfrak r\in\mathcal R_{\mathfrak
  b}$, $\lvert V_{i+1}(\mathfrak r)\rvert\le\lvert V_i(\mathfrak
  r)\rvert/(t_i+1)$, so $\lvert V_i(\mathfrak r)\rvert\le n/P_i$; there are
  at most $(2t_i+2)\lvert V_i(\mathfrak r)\rvert$ retained arcs of level
  $i$; every pair of $G_i(\mathfrak r)$ and every owner and listed arc of
  level $i$ spans at most $4^i$, and every guard and threshold arc at most
  $2\cdot4^i$; and non-null entries of levels $j\le j'$ of a head path,
  respectively a tail path (\cref{enc:def-paths}), also when started at a
  level $j_0$ instead of $0$, are at distance at most
  $(4^{j'}-4^j)/3$, respectively $2(4^{j'}-4^j)/3$.
\end{lemma}

\begin{proof}
  \emph{Facts on records.} Let $\mathfrak r\in\mathcal R_{\mathfrak b}$.
  (P1) Every pair $(u,v)$ of $G_i(\mathfrak r)$ has $u\ne v$ and $u,v\in
  V_i(\mathfrak r)$. For $i=0$, positions are arcs of
  $G_0^{\mathfrak b}\subseteq E'$, which has no loops, and $V_0=V$ (by
    \cref{enc:def-normal}~(ii)--(iii), a strict comparison inside a strongly
    connected component gives $Z_A(\cI_0)=0$, weak comparisons inside a
    component are deleted, and the remaining weak comparisons and the strict
  comparisons, on copies, join distinct tasks). A step
  from level $i$ gives $(u,\mathrm{own}_i(v))$ with $\mathrm{sel}_i(u)=1$,
  or $(\mathrm{thr}_i(u),\mathrm{own}_i(v))$; in both cases the ends
  differ. An owner is selected by (D1), and a selection bit $1$ occurs only
  in $V_i(\mathfrak r)$ by (D7), so $u$ and $\mathrm{own}_i(v)$ lie in
  $V_{i+1}(\mathfrak r)$ in the first case; in the second, the threshold
  exists, so the witness exists and is owned by the threshold (D3, D4),
  which is therefore selected and in $V_{i+1}(\mathfrak r)$. (P2) Every positive
  claim of level $i$ is a pair of $G_i(\mathfrak r)$: by (D5) its slot holds
  a certificate whose named origin is a position and whose pairs are
  successive generation steps ending at the claimed pair, so that position
  is an origin. (P3) The generation path of $\mathfrak p=(u_0,v_0)$ is
  $(\mathrm{tl}_j(u_0),\mathrm{hd}_j(v_0))$ for $j$ up to its stop: by
  induction on $j$, a visited pair $(u,v)$ of level $j$ has $u,v\in
  V_j(\mathfrak r)$ by (P1); if its step is not stop, it is
  $(u,\mathrm{own}_j(v))$ with $\mathrm{sel}_j(u)=1$, and then
  $\mathrm{tl}_{j+1}(u_0)=u$, or it is
  $(\mathrm{thr}_j(u),\mathrm{own}_j(v))$ with $\mathrm{sel}_j(u)=0$, and
  then $\mathrm{tl}_{j+1}(u_0)=\mathrm{thr}_j(u)$; in both cases
  $\mathrm{hd}_{j+1}(v_0)=\mathrm{own}_j(v)$. (P4) Spans, from the domains
  of owners and thresholds only: from level $j$ to $j+1$ a head path moves
  by at most $4^j$ and a tail path by at most $2\cdot4^j$, as
  $\mathrm{own}_j(v)\in\mathrm{Ball}_{4^j}(v)$ and
  $\mathrm{thr}_j(u)\in\mathrm{Ball}_{2\cdot4^j}(u)$; summing gives the
  distances along paths in (iii), and with (P3) a pair of $G_i(\mathfrak
  r)$, visited by the generation path of a position by definition, spans
  at most $(4^i-1)/3+1+2(4^i-1)/3=4^i$, as a position spans $1$.
  Owner and listed arcs span at most $4^i$ by the domains of the owner and
  the list; a guard $\mathrm{own}_i(v)\to u$ at most $4^i+4^i$ through
  $v$; a threshold arc at most $2\cdot4^i$ by its domain.

  \emph{The scan.} Let $a$ be any assignment and consider its scan at
  level $i$ on $(V_i,G_i)$. When $u$ is visited, $\mathrm{Cl}$ is the set of tasks
  owned by tasks of larger key, as only selected tasks visited before $u$
  have claimed. (S1) So a task $v$ with an owner lies in $\mathrm{Cl}$ at the visit of
  $u$ if and only if $\kappa_{\mathrm{own}_i(v)}(a)>\kappa_u(a)$. (S2) The owner
  of $v$ is an in-neighbour of $v$ in $G_i$ (it claimed $v$ as an
  out-neighbour). (S3) If $u$ is not selected, then every owner of an
  element of $\mathrm{skip}(u)$ has key larger than $\kappa_u(a)$, by (S1),
  and an element $v$ of $\mathrm{list}_i(u)=\mathrm{new}(u)$ that has an
  owner has $\kappa_{\mathrm{own}_i(v)}(a)<\kappa_u(a)$, by (S1) and as
  $u$ is not its owner. (S4) If $u$ is selected and $v\in \mathrm{Out}_i(u)$, then
  $\mathrm{own}_i(v)$ exists and has key at least $\kappa_u(a)$, with
  equality if and only if $\mathrm{own}_i(v)=u$: at the visit of $u$, either
  $v\in\mathrm{Cl}$, and then its owner has larger key by (S1), or
  $v\in\mathrm{new}(u)$, and then $u$ becomes its owner. So every arc of $G_{i+1}$
  holds on keys at $a$: $u\to\mathrm{own}_i(v)$ by (S4), and
  $\mathrm{thr}_i(u)\to\mathrm{own}_i(v)$ as the threshold is the owner of
  least key among those of $\mathrm{skip}(u)$ and the two differ. (S5) The
  scan's $G_i$ is $G_i(\mathrm{sc}(a))$ for every $i\le h$: for $i=0$ both
  are $G_0^{\mathfrak b}$; the scan's $G_{i+1}$ is the set of generation
  steps, at level $i$, of the pairs of its $G_i$ that are not stop, because
  for a pair $(u,v)$ of the scan's $G_i$ with $u$ not selected, $v$ lies
  outside $\mathrm{list}_i(u)$ if and only if $v\in\mathrm{skip}(u)$, and then
  the threshold and the owner exist; and $G_{i+1}(\mathrm{sc}(a))$ is the
  set of these steps of the pairs of $G_i(\mathrm{sc}(a))$ by the definition
  of generation paths. In particular the claims of the scan are pairs of
  its $G_i$, so they have origins, and $\mathrm{sc}(a)$ is well defined.

  (i) Let $a$ be as in (i). Every pair of every $G_i$ of the scan holds on
  keys at $a$: for $i=0$ by hypothesis, and for $i\ge1$ by the sentence
  after (S4).
  \emph{Domains.} By induction on $i$, every pair of the scan's $G_i$
  spans at most $4^i$: the owner of $v$ is an in-neighbour of $v$ in $G_i$
  (S2), so it lies in $\mathrm{Ball}_{4^i}(v)$, and the threshold of $u$,
  the owner of the witness, a member of $\mathrm{Out}_i(u)$, lies in
  $\mathrm{Ball}_{2\cdot4^i}(u)$; so the pairs $(u,\mathrm{own}_i(v))$ and
  $(\mathrm{thr}_i(u),\mathrm{own}_i(v))$ of $G_{i+1}$ span at most
  $2\cdot4^i+4^i+4^i=4^{i+1}$. Hence all slots lie in their domains (the
  copies are owners of tasks of $\mathrm{Ball}_{4^i}(u)$), and every index
  of a certificate is valid by (P4). \emph{Direct checks.} (D1): a selected
  task owns $\mathrm{new}(u)$, of more than $t_i$ elements, and owners are
  selected. (D2): only unselected tasks list. (D3): a threshold exists
  if and only if $\mathrm{skip}(u)\ne\emptyset$, and then so does the witness,
  which lies in $\mathrm{skip}(u)$, disjoint from
  $\mathrm{list}_i(u)=\mathrm{new}(u)$, and is owned by the threshold.
  (D4) holds by the choice of the copies, (D5) by (S5) and the choice of
  least origins, (D6) by hypothesis, (D7) by definition. So
  $\mathrm{sc}(a)\in\mathcal R_{\mathfrak b}$. \emph{Error word.} Let
  $(u,v)$ be visited at level $i$ by the path of a position $\mathfrak p$;
  it is a pair of the scan's $G_i$ by (S5). (Z1): if $u$ is selected, $v$
  has an owner by (S4). (Z2): if $u$ is not selected and $v\notin
  \mathrm{list}_i(u)$, then $v\in\mathrm{skip}(u)$, so the threshold and the
  owner exist, and if they are equal, the witness, the $\prec_i$-least
  element of $\mathrm{skip}(u)$ owned by the threshold, is $\preceq_iv$.
  (Z3): $\mathfrak p$ is an origin of every positive claim equal to
  $(u,v)$, and named origins are least. (Z4): $(u,v)$ holds on keys,
  $u,v\in V_h=V_h^{\mathfrak b}$, and $\kappa_u(a)=\kappa^{\mathfrak b}_u$
  and $\kappa_v(a)=\kappa^{\mathfrak b}_v$, as $I^{\mathfrak b}_x=\{
  \kappa^{\mathfrak b}_x\}$ for $x\in V_h^{\mathfrak b}$. So
  $z(\mathrm{sc}(a))=0$. \emph{Retained arcs.} Owner arcs hold by (S2) and
  as the pairs of $G_i$ hold; listed arcs $u\to v$ as $v\in \mathrm{Out}_i(u)$; guards
  $\mathrm{own}_i(v)\to u$ by (S3); threshold arcs by (S3).

  (ii) Let $\mathfrak r$ and $a$ be as in (ii). Every pair of every
  $G_i(\mathfrak r)$ is visited by the path of some position, at which
  every error bit is $0$, so (Z1)--(Z4) hold at every such pair.

  \emph{Downward induction: every pair $(u,v)$ of $G_i(\mathfrak r)$ holds
  on keys at $a$, that is, $\kappa_u(a)<\kappa_v(a)$.} For $i=h$: by (P1)
  and (D6), $u,v\in V_h^{\mathfrak b}$, so their keys at $a$ are
  $\kappa^{\mathfrak b}_u$ and $\kappa^{\mathfrak b}_v$, and (Z4) gives
  the claim. Let $i<h$ and assume the claim for $G_{i+1}(\mathfrak r)$. If
  $\mathrm{sel}_i(u)=1$, then $w=\mathrm{own}_i(v)$ is a task by (Z1),
  the owner arc $w\to v$ is retained, and either $w=u$, or $(u,w)\in
  G_{i+1}(\mathfrak r)$ is the next step; in both cases
  $\kappa_u(a)\le\kappa_w(a)<\kappa_v(a)$. If $\mathrm{sel}_i(u)=0$ and
  $v\in\mathrm{list}_i(u)$, the listed arc $u\to v$ is retained. If
  $\mathrm{sel}_i(u)=0$ and $v\notin\mathrm{list}_i(u)$, then
  $x=\mathrm{thr}_i(u)$ and $w=\mathrm{own}_i(v)$ are tasks by (Z2); the
  threshold arc $u\to x$ and the owner arc $w\to v$ are retained, and
  either $x=w$, or $(x,w)\in G_{i+1}(\mathfrak r)$; so
  $\kappa_u(a)<\kappa_x(a)\le\kappa_w(a)<\kappa_v(a)$. For $i=0$ this says
  that $a$ satisfies every arc of $G_0^{\mathfrak b}$.

  \emph{Upward induction.} We show by induction on $i\le h$ that
  $V_i(\mathfrak r)$ is the scan's $V_i$, $G_i(\mathfrak r)$ is the scan's
  $G_i$, and, for $i<h$, every slot of level $i$ has the same value in
  $\mathfrak r$ and in $\mathrm{sc}(a)$. For $i=0$ the first two hold. Let
  $i<h$ and assume the first two for $i$; write $V_i$, $G_i$ and $\mathrm{Out}_i(u)$
  for the common sets. Owners, in $\mathfrak r$ and in the scan, are
  selected tasks of $V_i$ (D1, D7). For a task $x$ let $\mathrm{Ow}^{\mathfrak r}(x)$
  and $\mathrm{Ow}^{\rm sc}(x)$ be the sets of tasks owned by $x$ in $\mathfrak r$
  and in the scan. We show, for the tasks $u\in V_i$ in decreasing key
  order, that $\mathrm{sel}_i(u)$ is the same in $\mathfrak r$ and in the
  scan and that $\mathrm{Ow}^{\mathfrak r}(u)=\mathrm{Ow}^{\rm sc}(u)$, assuming both for all
  tasks of $V_i$ of larger key. Then the set $\mathrm{Cl}(u)$ of the tasks owned by tasks of
  key larger than $\kappa_u(a)$ is the same for $\mathfrak r$ and for the
  scan (the union of the sets $\mathrm{Ow}^{\mathfrak r}(x)=\mathrm{Ow}^{\rm sc}(x)$ over these
  tasks $x$ of $V_i$), and it is the scan's $\mathrm{Cl}$ at the visit of $u$ (S1). Let $\mathrm{new}(u)=\mathrm{Out}_i(u)\setminus\mathrm{Cl}(u)$; it is the scan's $\mathrm{new}(u)$.
  Three facts on $\mathfrak r$ are used: (Q1) every task $v$ owned by $x$ in
  $\mathfrak r$ has $v\in \mathrm{Out}_i(x)$, by (P2) for the owner claim $(x,v)$;
  (Q2) every entry $v$ of $\mathrm{list}_i(u)$ and the witness lie in
  $\mathrm{Out}_i(u)$, by (P2); (Q3) $a$ satisfies the retained arcs of
  $\mathfrak r$, and the pairs of $G_{i+1}(\mathfrak r)$ hold on keys.

  \emph{Case $\mathrm{sel}_i(u)=1$ in $\mathfrak r$.} Let $v\in \mathrm{Out}_i(u)$.
  By (Z1) at $(u,v)$, $w=\mathrm{own}_i(v)$ is a task, and either $w=u$ or
  the pair $(u,w)$ of $G_{i+1}(\mathfrak r)$ holds, so
  $\kappa_w(a)\ge\kappa_u(a)$ (Q3). If $v\notin \mathrm{Cl}(u)$, then
  $\kappa_w(a)\le\kappa_u(a)$ by the definition of $\mathrm{Cl}(u)$, so $w=u$. Hence
  $\mathrm{new}(u)\subseteq \mathrm{Ow}^{\mathfrak r}(u)$. Conversely, $v\in \mathrm{Ow}^{\mathfrak r}(u)$
  has $v\in \mathrm{Out}_i(u)$ (Q1) and $v\notin \mathrm{Cl}(u)$, as its owner $u$ does not have
  larger key than $u$. So $\mathrm{Ow}^{\mathfrak r}(u)=\mathrm{new}(u)$, and $\lvert \mathrm{new}(u)\rvert>t_i$
  by (D1). Then the scan selects $u$ and gives it
  $\mathrm{Ow}^{\rm sc}(u)=\mathrm{new}(u)$.

  \emph{Case $\mathrm{sel}_i(u)=0$ in $\mathfrak r$.} Then $u$ owns nothing
  in $\mathfrak r$ (D1). Let $v\in\mathrm{list}_i(u)$; then $v\in \mathrm{Out}_i(u)$
  (Q2). If $v$ has an owner $w$ in $\mathfrak r$, the guard $w\to u$ is
  retained, so $\kappa_w(a)<\kappa_u(a)$ and $v\notin \mathrm{Cl}(u)$. So
  $\mathrm{list}_i(u)\subseteq \mathrm{new}(u)$. Let $v\in \mathrm{Out}_i(u)\setminus
  \mathrm{list}_i(u)$. By (Z2) at $(u,v)$, $x=\mathrm{thr}_i(u)$ and
  $w=\mathrm{own}_i(v)$ are tasks; the threshold arc gives
  $\kappa_x(a)>\kappa_u(a)$ and either $x=w$ or the pair $(x,w)$ of
  $G_{i+1}(\mathfrak r)$ holds, so $\kappa_w(a)\ge\kappa_x(a)>\kappa_u(a)$
  and $v\in \mathrm{Cl}(u)$. So $\mathrm{new}(u)\subseteq\mathrm{list}_i(u)$, and
  $\mathrm{list}_i(u)=\mathrm{new}(u)$. By the domain of lists, $\lvert \mathrm{new}(u)\rvert\le t_i$, so
  the scan does not select $u$, owns nothing at $u$, and lists
  $\mathrm{new}(u)$; both lists are written in increasing $\prec_i$
  order, so they are equal. Now $\mathrm{skip}(u)=\mathrm{Out}_i(u)\cap
  \mathrm{Cl}(u)=\mathrm{Out}_i(u)\setminus \mathrm{new}(u)$. If $\mathrm{skip}(u)=\emptyset$, the scan has
  no threshold and no witness; if $\mathfrak r$ had a witness, it would lie
  in $\mathrm{Out}_i(u)$ (Q2) and not in $\mathrm{list}_i(u)=\mathrm{new}(u)$ (D3), hence in
  $\mathrm{skip}(u)$; so $\mathfrak r$ has no witness and, by (D3), no
  threshold. Let $\mathrm{skip}(u)\ne\emptyset$ and $v\in\mathrm{skip}(u)$.
  By (Z2), $x=\mathrm{thr}_i(u)$ and $\mathrm{own}_i(v)$ are tasks in
  $\mathfrak r$; the owner of $v$ in $\mathfrak r$ has key larger than
  $\kappa_u(a)$, as $v\in \mathrm{Cl}(u)$, so by the induction hypothesis it is the
  owner of $v$ in the scan. As above, $\kappa_x(a)\le\kappa_{\mathrm{own}_i(v)}(a)$.
  By (D3), $\mathfrak r$ has a witness $y=\mathrm{wit}_i(u)$ with
  $\mathrm{own}_i(y)=x$, and $y\in \mathrm{Out}_i(u)\setminus\mathrm{list}_i(u)=
  \mathrm{skip}(u)$. So $x$ is an owner of an element of
  $\mathrm{skip}(u)$ and has the least key among them: $x$ is the scan's
  threshold. For every $v\in\mathrm{skip}(u)$ owned by $x$, (Z2) at $(u,v)$
  gives $y\preceq_iv$; as $y$ itself lies in $\mathrm{skip}(u)$ and is
  owned by $x$, it is the scan's witness.

  This completes the induction in key order. As owners are tasks of $V_i$
  in both, $\mathrm{own}_i(v)$ is the same in $\mathfrak r$ and in the scan
  for every $v\in V_i$; so are the selection bits, the lists, the
  thresholds and the witnesses at the tasks of $V_i$, and hence the copies,
  by (D4). Slots at tasks outside $V_i$ have their fixed values in both
  (D7). The generation steps at level $i$ read only these slots, so
  $V_{i+1}(\mathfrak r)$ is the scan's $V_{i+1}$ and, by (S5),
  $G_{i+1}(\mathfrak r)$ is the scan's $G_{i+1}$. The positive claims of
  level $i$ are the same, and so are their origins, as generation paths
  read, up to level $i$, only slots of levels at most $i$, which agree. Let a claim of level $i$
  equal the pair $(u,v)$, and let $\mathfrak p'$ be any of its origins. The
  path of $\mathfrak p'$ visits $(u,v)$ at level $i$, so (Z3) there gives
  that the named origin of the claim in $\mathfrak r$ is
  $\preceq_i\mathfrak p'$; and the named origin is itself an origin (P2).
  So it is the $\prec_i$-least origin, as in $\mathrm{sc}(a)$, and the
  certificate, which is the path of the named origin written backwards, is
  the same. This completes the induction on $i$. At $i=h$ it gives
  $V_h=V_h(\mathfrak r)=V_h^{\mathfrak b}$ for the scan, by (D6), and
  $\mathfrak r=\mathrm{sc}(a)$.

  (iii) The sets $\mathrm{Ow}^{\mathfrak r}(x)$ of the tasks $x$ of
  $V_{i+1}(\mathfrak r)$ are pairwise disjoint, as $\mathrm{own}_i$ is a
  function, contained in $V_i(\mathfrak r)$ by (D7), and have more than
  $t_i$ elements by (D1). So $(t_i+1)\lvert V_{i+1}(\mathfrak
  r)\rvert\le\lvert V_i(\mathfrak r)\rvert$, and $\lvert V_i(\mathfrak
  r)\rvert\le n/\prod_{j<i}(t_j+1)\le n/P_i$. Level $i$ has at most one owner
  arc per task of $V_i(\mathfrak r)$, at most $t_i$ listed arcs and $t_i$
  guards and one threshold arc per task of $V_i(\mathfrak r)$ (D2, D7), so
  at most $(2t_i+2)\lvert V_i(\mathfrak r)\rvert$ retained arcs. The spans
  are (P4).
\end{proof}

\begin{definition}[copy graph of a record]\label{enc:def-copy}
  Fix $\mathfrak b$ and $\mathfrak r\in\mathcal R_{\mathfrak b}$. The
  \emph{items} are the retained arcs of $\mathfrak r$, each written $(x,y)$
  for the arc $x\to y$ and distinguished by its identifier, and the test
  pairs; the ends of a retained arc differ (for owner and listed arcs by
    facts (P1) and (P2) in the proof of \cref{enc:scan-exact}; a guard
    $\mathrm{own}_i(v)\to u$ and a threshold arc $u\to\mathrm{thr}_i(u)$
  join a selected task to a task that is not selected, by (D1)--(D4)). The
  copy graph $\Gamma=\Gamma(\mathfrak b,\mathfrak r)$, its fields, weights,
  pins, direction checks, $\varpi$ and $a_U$ are as in
  \cref{enc:def-copy-fixed}, with these items in place of those of
  $\cI_1$ (the direction checks ask $b_\varepsilon=0$ for every retained
  arc $\varepsilon$), $\alpha^{\mathfrak b}_v$ and $\omega^{\mathfrak b}_v$
  in place of $\alpha_v$ and $\omega_v$ (also in the definition of
  extension), and the copy path of a task $v$
  ordered as: the anchor $v^\circ$, the ports of the test pairs at $v$
  (\emph{permanent ports}) in a fixed order, and the ports of the retained
  arcs at $v$ (\emph{hosted ports}) in the order of their identifiers. So $\Gamma(\mathfrak b,\mathfrak r)$ is connected, has maximum degree $3$
  (an anchor lies on at most one copy edge and two dummy edges, a port on
  at most two copy edges and one item edge), $n+2(m_{\mathfrak r}+r')$
  vertices and $3(m_{\mathfrak r}+r')+n-1$ edges, where $m_{\mathfrak r}$
  is the number of retained arcs of $\mathfrak r$. A port of a retained arc
  of level $i$ has \emph{weight} $4^i$; anchors and permanent ports have
  weight~$1$. The \emph{potential vertices} $V^{\rm pot}(\mathfrak b)$ are the
  $n$ anchors, the $2r'$ permanent ports, and the \emph{potential hosted
  ports} $(i,\rho,y,k,x)$ with $i<h$, a rule
  $\rho\in\{\mathrm{own},\mathrm{list},\mathrm{guard},\mathrm{thr}\}$, an
  issuer $y\in V$, a local position $k\in[t_i]$ ($k=1$ for the rules
  $\mathrm{own}$ and $\mathrm{thr}$) and a task
  $x\in\mathrm{Ball}_{2\cdot4^i}(y)$; the port at $x$ of the retained arc
  with identifier $(i,\rho,y,k)$ is the potential hosted port
  $(i,\rho,y,k,x)$, which is well defined as both ends of a retained arc of
  level $i$ lie in $\mathrm{Ball}_{2\cdot4^i}$ of its issuer, one of them
  (\cref{enc:scan-exact}~(iii)), and the ends differ. So $V(\Gamma(\mathfrak
  b,\mathfrak r))\subseteq V^{\rm pot}(\mathfrak b)$ for every $\mathfrak
  r\in\mathcal R_{\mathfrak b}$, and
  \[
    \lvert V^{\rm pot}(\mathfrak b)\rvert\le V^{\rm pot}_{\max}
    =n+2r'+4n\sum_{i<h}t_i(2\Delta_{\rm s}+1)^{2\cdot4^i}.
  \]
  A vertex is identified by its index in a fixed order of $V^{\rm
  pot}(\mathfrak b)$, of width $w_\nu^G=\lceil\log_2(V^{\rm pot}_{\max}+1)
  \rceil$, which is $O(\ell)$ by \cref{enc:locality}.
  By \cref{enc:rem-reuse}, \cref{enc:def-kruskal}
  to \cref{enc:record-fixed} hold for $\Gamma(\mathfrak b,\mathfrak r)$, with
  the retained arcs as arc items, the intervals $I^{\mathfrak b}_v$ (for
  which \cref{enc:def-strip} gives the property used) and the naming of
  width $w_\nu^G\ge\lceil\log_2(\lvert V(\Gamma(\mathfrak b,\mathfrak
  r))\rvert+1)\rceil$.
\end{definition}

\begin{lemma}[record identity]\label{enc:record-identity}
  For every $A\colon\bits^U\to\Z$,
  \[
    Z_A(\cI_0)=\sum_{\mathfrak b}\ \sum_{\substack{\mathfrak r\in\mathcal
    R_{\mathfrak b}\\ z(\mathfrak r)=0}}\ \sum_{\mathfrak f}\ \sum_T\
    \one[T=T^*]\,\one[(\mathfrak f,T)\text{ pin-consistent}]\,
    2^{F(\mathfrak f,T)}\,\varpi(\mathfrak f)\,A(a_U(\mathfrak f)),
  \]
  over exterior branches $\mathfrak b$, fields $\mathfrak f$ of
  $\Gamma(\mathfrak b,\mathfrak r)$ passing the direction checks, and
  spanning trees $T$ of $\Gamma(\mathfrak b,\mathfrak r)$ containing the
  copy edges.
\end{lemma}

\begin{proof}
  With $\mathrm{wt}_A$ as in \cref{enc:record-fixed}, by
  \cref{enc:keys}, $Z_A(\cI_0)=Z_A(\cI_1)=\sum_a\mathrm{wt}_A(a)$ over the set
  $\mathcal A$ of assignments of $\cI_1$ that satisfy every comparison, that
  is, every arc. For an exterior branch $\mathfrak b$ let $\mathcal
  A_{\mathfrak b}$ be the set of assignments with $\kappa_v(a)\in
  I^{\mathfrak b}_v$ for every $v$ that satisfy every arc of
  $G_0^{\mathfrak b}$ and whose scan has $V_h=V_h^{\mathfrak b}$.

  \emph{The sets $\mathcal A_{\mathfrak b}$ partition $\mathcal A$.} Let
  $a\in\mathcal A$. By \cref{enc:strip}~(i) there is exactly one strip
  branch whose final intervals contain the keys of $a$, and $a$ satisfies
  its final arc set, which is $G_0^{\mathfrak b}$ for every exterior branch
  $\mathfrak b$ extending it. The scan of $a$ on $G_0^{\mathfrak b}$ has
  $\lvert V_h\rvert\le n/P_h$ (the sets owned by the selected tasks of
  level $i$ are disjoint and have more than $t_i$ elements each), and the
  key $\kappa_v(a)$ of every $v\in V_h$ is allowed at $v$ at the end of the
  strip branch. So $a\in\mathcal A_{\mathfrak b}$ for the exterior branch
  $\mathfrak b$ that extends this strip branch by $V_h^{\mathfrak b}=V_h$
  and $\kappa^{\mathfrak b}_v=\kappa_v(a)$, and for no other: an exterior
  branch $\mathfrak b'$ with $a\in\mathcal A_{\mathfrak b'}$ extends a
  strip branch whose final intervals contain the keys of $a$, so the same
  one, and then $V_h^{\mathfrak b'}$ is the $V_h$ of the scan of $a$ and
  $I^{\mathfrak b'}_v=\{\kappa^{\mathfrak b'}_v\}$ contains $\kappa_v(a)$
  for $v\in V_h^{\mathfrak b'}$. Conversely, every $a\in\mathcal
  A_{\mathfrak b}$ lies in $\mathcal A$ by \cref{enc:strip}~(ii), as
  $I^{\mathfrak b}_v$ is contained in the final interval of the strip
  branch of $\mathfrak b$.

  \emph{Records.} Fix $\mathfrak b$, and for $\mathfrak r\in\mathcal
  R_{\mathfrak b}$ let $\mathcal A(\mathfrak r)$ be the set of
  assignments with keys in the intervals $I^{\mathfrak b}_v$ that satisfy
  every retained arc of $\mathfrak r$. By \cref{enc:scan-exact}~(ii), for
  $z(\mathfrak r)=0$ every $a\in\mathcal A(\mathfrak r)$ lies in
  $\mathcal A_{\mathfrak b}$ and has $\mathrm{sc}(a)=\mathfrak r$; by
  \cref{enc:scan-exact}~(i), every $a\in\mathcal A_{\mathfrak b}$ lies in
  $\mathcal A(\mathrm{sc}(a))$, and $\mathrm{sc}(a)\in\mathcal R_{\mathfrak
  b}$ has $z(\mathrm{sc}(a))=0$. So $\mathcal A_{\mathfrak b}$ is the
  disjoint union of the sets $\mathcal A(\mathfrak r)$ over the
  $\mathfrak r\in\mathcal R_{\mathfrak b}$ with $z(\mathfrak r)=0$.

  \emph{Fields.} For such an $\mathfrak r$, \cref{enc:record-fixed} for
  $\Gamma(\mathfrak b,\mathfrak r)$ (\cref{enc:def-copy}) gives
  $\sum_{a\in\mathcal A(\mathfrak r)}\mathrm{wt}_A(a)$ as the sum over
  $\mathfrak f$ and $T$ in the statement. Summing over the zero-error
  records of $\mathcal R_{\mathfrak b}$ and over $\mathfrak b$ gives the
  identity.
\end{proof}

\begin{lemma}[locality and sizes]\label{enc:locality}
  Fix $\mathfrak b$ and let $\Delta_{\rm s}$, $t_i$, $h$ be as in the parameters.
  (i) $\lvert\mathrm{Ball}_{R_{\rm b}}(u)\rvert\le(2\Delta_{\rm s}+1)^{R_{\rm b}}$, so
  $\mathrm{col}_i$ takes values below $2^{w_i-1}$ and $w_i=O(4^i\lambda)$;
  $\mathrm{col}_i$ is injective on every $\mathrm{Ball}_{16\cdot4^i}(u)$,
  and on such a ball the order of colours is $\prec_i$. Every comparison
  of tasks made by a direct check of level $i$, by its certificate steps
  of level $j\le i$, or by \cref{enc:def-error} at level $i<h$, compares
  two tasks of one ball $\mathrm{Ball}_{3\cdot4^j}(x)$ at their level $j$
  ($j=i$ except for certificate steps), and every comparison of positions
  by (Z3) at a pair $(u,v)$ of level $i$ compares two positions with all
  four ends in $\mathrm{Ball}_{2\cdot4^i}(u)$; so these comparisons are
  comparisons of colours. The positive claims of level $i$ issued at a task
  $x$, with their certificates, involve only tasks of
  $\mathrm{Ball}_{c'4^i}(x)$ with $c'=2$, and there are at most
  $(t_i+2)(2\Delta_{\rm s}+1)^{2\cdot4^i}=2^{O(4^i\lambda)}$ possible values of
  such a claim with its certificate.
  (ii) With $m_{\rm ret}=\sum_{i<h}(2t_i+2)\lfloor n/P_i\rfloor$, every
  $\mathfrak r\in\mathcal R_{\mathfrak b}$ has at most $m_{\rm ret}=O(n)$
  retained arcs and total weight of hosted ports at most
  $m_{\rm host}=\sum_{i<h}2\cdot4^i(2t_i+2)\lfloor n/P_i\rfloor=O(n)$; so
  $\Gamma(\mathfrak b,\mathfrak r)$ has at most $V_{\max}=n+2(m_{\rm
  ret}+r')$ vertices, at most $M_{\rm tr}=3(m_{\rm ret}+r')+n-1$ edges and
  total weight at most $m_{\rm tot}=n+2r'+m_{\rm host}$, all $O(N)$; and
  $\lvert V^{\rm pot}(\mathfrak b)\rvert\le V^{\rm pot}_{\max}\le
  N2^{O(\lambda^3)}$, so $w_\nu^G=O(\ell)$.
  (iii) $\sum_{i<h}(i+1)^24^it_in/P_i=O(n)$. With
  $e_i=1+(4t_i+8)4^i\lceil\log_2(4\Delta_{\rm s}+2)\rceil$, an order record of
  $\mathcal R_{\mathfrak b}$ is written in $\sum_{i<h}e_i\lfloor
  n/P_i\rfloor=O(n\lambda)$ bits, and with
  \[
    H_{\rm rec}=\sum_{i<h}e_i\lfloor n/P_i\rfloor+(m_{\rm
    ret}+r')\lceil\log_2(2D)\rceil+2n\lceil\log_2(D+1)\rceil+\lceil
    V_{\max}\log_23\rceil=O(N\lambda),
  \]
  computed from $\mathfrak b$, we have $\lvert\mathcal R_{\mathfrak
  b}\rvert\cdot(2D)^{m_{\rm ret}+r'}(D+1)^{2n}3^{V_{\max}}\le2^{H_{\rm
  rec}}$, which bounds the number of triples $(\mathfrak r,\mathfrak f,T)$
  of $\mathfrak r\in\mathcal R_{\mathfrak b}$, fields $\mathfrak f$ of
  $\Gamma(\mathfrak b,\mathfrak r)$ and spanning trees $T$ of
  $\Gamma(\mathfrak b,\mathfrak r)$.
\end{lemma}

\begin{proof}
  (i) By \cref{enc:strip}~(iii), the underlying undirected graph of
  $G_0^{\mathfrak b}$ has maximum degree at most $2\Delta_{\rm s}$, so
  $\lvert\mathrm{Ball}_{R_{\rm b}}(u)\rvert\le\sum_{k\le R_{\rm b}}(2\Delta_{\rm s})^k
  \le(2\Delta_{\rm s}+1)^{R_{\rm b}}$. A task has fewer than
  $\lvert\mathrm{Ball}_{32\cdot4^i}\rvert\le(2\Delta_{\rm s}+1)^{32\cdot4^i}$
  neighbours in the graph that $\mathrm{col}_i$ colours, so its greedy
  colour is below $(2\Delta_{\rm s}+1)^{32\cdot4^i}\le2^{w_i-1}$; and
  $\log_2(2\Delta_{\rm s}+1)\le2\log_2\ell+2\le2\lambda+2$, so $w_i=O(4^i\lambda)$.
  Two distinct tasks of $\mathrm{Ball}_{16\cdot4^i}(u)$ are at distance at
  most $32\cdot4^i$, hence adjacent in that graph, so they have distinct
  colours, and $\prec_i$, which compares colours first, is the order of
  colours on the ball.

  The comparisons: we use the spans of \cref{enc:scan-exact}~(iii) and the
  domains of the slots. (D2) compares entries of a list at $u$, all in
  $\mathrm{Ball}_{4^i}(u)$; (D3) compares the witness with the entries
  ($\mathrm{Ball}_{4^i}(u)$) and the copy $\mathrm{cp}_i(u,\mathrm w)$ with
  the threshold ($\mathrm{Ball}_{2\cdot4^i}(u)$); (D4) compares a copy at
  $u$ with $\mathrm{own}_i(v)$ for an entry or witness $v$, both in
  $\mathrm{Ball}_{2\cdot4^i}(u)$. A certificate step of level $j$ at a
  pair $(x,y)$, which spans at most $4^j$, compares
  $\mathrm{own}_j(y)\in\mathrm{Ball}_{4^j}(y)$ with $x$, searches $y$ in
  $\mathrm{list}_j(x)$, compares $\mathrm{thr}_j(x)\in
  \mathrm{Ball}_{2\cdot4^j}(x)$ with $\mathrm{own}_j(y)$, and compares the
  next pair, made of these tasks, with the next pair of the certificate;
  all lie in $\mathrm{Ball}_{2\cdot4^j}(x)$ or are compared with a task
  of it for equality, within $\mathrm{Ball}_{3\cdot4^j}(x)$. At a visited
  pair $(u,v)$ of level $i<h$, (Z2) and (Z3) compare $\mathrm{wit}_i(u)$
  with $v$, $\mathrm{own}_i(v)$ with $\mathrm{thr}_i(u)$ and
  $\mathrm{own}_i(v)$ with $u$, all in $\mathrm{Ball}_{2\cdot4^i}(u)$. An
  origin $(x_0,y_0)$ of a claim equal to $(u,v)$ has $u=\mathrm{tl}_i(x_0)$
  and $v=\mathrm{hd}_i(y_0)$ (\cref{enc:scan-exact}, (P3)), so
  $x_0\in\mathrm{Ball}_{2(4^i-1)/3}(u)$ and
  $y_0\in\mathrm{Ball}_{(4^i-1)/3}(v)\subseteq\mathrm{Ball}_{2\cdot4^i}(u)$
  by \cref{enc:scan-exact}~(iii).
  This holds for the named origin and for $\mathfrak p$, whose path visits
  $(u,v)$; as $\prec_i$ on positions compares the colours of the tails and
  then those of the heads, and the colours of the four ends are injective,
  comparing the two words $\mathrm{col}_i(x_0)\mathrm{col}_i(y_0)$
  decides $\prec_i$.

  Claims at $x$: an owner claim $(\mathrm{own}_i(x),x)$ has
  $\mathrm{own}_i(x)\in\mathrm{Ball}_{4^i}(x)$, and listed and witness
  claims $(x,v)$ have $v\in\mathrm{Ball}_{4^i}(x)$. In a certificate,
  $x_j$ lies within $\tfrac23 4^i$ of the first task of the claimed pair
  and $y_j$ within $\tfrac13 4^i$ of the second, by the domains of its
  indices, so all tasks lie in $\mathrm{Ball}_{2\cdot4^i}(x)$. A claim slot
  takes at most $(2\Delta_{\rm s}+1)^{4^i}$ values of the other task and, written
  backwards, at most $\prod_{j<i}(2\Delta_{\rm s}+1)^{3\cdot4^j}\le
  (2\Delta_{\rm s}+1)^{4^i}$ certificates; there are $t_i+2$ claim slots at $x$.
  As $\log_2t_i=2^i+i+1=O(4^i)$, this is $2^{O(4^i\lambda)}$.

  (ii) By \cref{enc:scan-exact}~(iii), $\lvert V_i(\mathfrak
  r)\rvert\le\lfloor n/P_i\rfloor$ and there are at most
  $(2t_i+2)\lfloor n/P_i\rfloor$ retained arcs of level $i$, each with
  two ports of weight $4^i$. The numbers of vertices and edges are those of
  \cref{enc:def-copy} with $m_{\mathfrak r}\le m_{\rm ret}$, and the weight
  is $n$ for the anchors, $2r'$ for the permanent ports and at most
  $m_{\rm host}$ for the hosted ports. As $t_i/P_i=2^{i+2-i(i+1)/2}$, the
  series $\sum_i(2t_i+2)/P_i$ and $\sum_i4^i(2t_i+2)/P_i$ converge, so
  $m_{\rm ret},m_{\rm host}=O(n)$, and $r'=O(N)$ by \cref{enc:keys}, $n\le2N+1$.
  For $V^{\rm pot}_{\max}$ (\cref{enc:def-copy}): $2^h<4\lambda+2$ gives
  $4^h=O(\lambda^2)$, so $(2\Delta_{\rm s}+1)^{2\cdot4^i}\le2^{2\cdot4^h(2\lambda+2)}
  =2^{O(\lambda^3)}$ and $t_i\le2^{2^h+h+1}=2^{O(\lambda)}$ for $i<h$, and
  $h=O(\log\lambda)$; so $V^{\rm pot}_{\max}\le n+2r'+4nh2^{O(\lambda^3)}
  =N2^{O(\lambda^3)}$ and $w_\nu^G=O(\log N+\lambda^3)=O(\ell)$, as
  $\lambda^3=O((\log\ell)^3)$.

  (iii) The term of the series is $(i+1)^24^i2^{i+2-i(i+1)/2}n$, and
  $\sum_{i\ge0}(i+1)^22^{3i+2-i(i+1)/2}$ converges. \emph{Records.} A
  record of $\mathcal R_{\mathfrak b}$ is fixed by its slots at the tasks
  of the sets $V_i(\mathfrak r)$, which are determined level by level by the
  selection bits, as all other slots have their fixed values (D7). At a
  task of $V_i(\mathfrak r)$, the slots of level $i$ take at most $2^{e_i}$
  values: with $\Lambda=4\Delta_{\rm s}+2$ and as $x^k+1\le(2x)^k$ for $x,k\ge1$, the
  selection bit $2$ values, the owner and the witness at most
  $\Lambda^{4^i}$ each, the list at most $\Lambda^{t_i4^i}$, the threshold at
  most $\Lambda^{2\cdot4^i}$, the $t_i+1$ copies at most
  $\Lambda^{2(t_i+1)4^i}$, and the $t_i+2$ certificate slots at most
  $\Lambda^{(t_i+2)4^i}$ (none, or a certificate with valid indices, by
  (D5) and the count in (i)); the exponents of $\Lambda$ add up to
  $(4t_i+8)4^i$. Writing these values for the at most $\lfloor
  n/P_i\rfloor$ tasks of $V_i(\mathfrak r)$, level by level, gives the bit
  count and $\lvert\mathcal R_{\mathfrak
  b}\rvert\le2^{\sum_ie_i\lfloor n/P_i\rfloor}$. As
  $\log_2(4\Delta_{\rm s}+2)=O(\lambda)$ and $\sum_i(t_i+2)4^i/P_i$ converges, this
  is $O(n\lambda)$. \emph{Fields and trees.} By \cref{enc:def-copy-fixed},
  $\Gamma(\mathfrak b,\mathfrak r)$ has at most $(2D)^{m_{\mathfrak
  r}+r'}(D+1)^{2n}\le(2D)^{m_{\rm ret}+r'}(D+1)^{2n}$ fields and, as it
  has maximum degree $3$, at most $3^{V_{\max}}$ spanning trees (proof of
  \cref{enc:rounding-fixed}). So the number of triples is at most $2^{H_{\rm rec}}$, and $H_{\rm rec}=O(n\lambda+N\log
  D+N)=O(N\lambda)$, as $\log_2D=O(\log\ell)=O(\lambda)$.
\end{proof}

\begin{lemma}[check programs]\label{enc:checkprog}
  A \emph{check program} is a decision procedure whose steps are of three
  kinds: a \emph{scalar read} of a field of $O(\log t_i+i)$ bits; a
  \emph{word comparison} of two words of a common width $w$, with outcome
  \emph{equal} or the first index at which they differ and which is
  larger; and a \emph{list search} of a word in a list of at most $t_i$
  pairwise distinct words of its width that increases in the order that a
  word comparison decides (the numeric order of the words), with outcome a
  hit index or a gap index. The next step, the \emph{home} of each of its
  operands, which is a pair $(\mathrm{tl},j)$ or $(\mathrm{hd},j)$ or
  \emph{none}, and the \emph{descriptor} of each operand are fixed
  functions of the outcomes so far. For a position $\mathfrak p=(u_0,v_0)$
  and $\mathfrak r\in\mathcal R_{\mathfrak b}$, an operand with home
  $(\mathrm{tl},j)$ is a function of $\mathfrak b$, its descriptor, the
  task $\mathrm{tl}_j(u_0)$ of $\mathfrak r$ (\cref{enc:def-paths}) and the
  slots of $\mathfrak r$ at that task; likewise for $(\mathrm{hd},j)$ with
  $\mathrm{hd}_j(v_0)$; and an operand without home is a function of
  $\mathfrak b$, $\mathfrak p$ and its descriptor. For every position
  $\mathfrak p=(u_0,v_0)$ there is a check program $P_{\mathfrak p}$,
  computed from $\mathfrak b$ and $\mathfrak p$, whose output on
  $\mathfrak r$ is $z_{\mathfrak p}(\mathfrak r)$ for every $\mathfrak
  r\in\mathcal R_{\mathfrak b}$, with: at most $c_0(h+1)$ steps, $c_0=10$;
  the operands of a step at level $i<h$ of width at most $w_{i+1}$ (words
  of a list: each), and at level $h$ of width $D$; every home of a step at
  level $j$ equal to $(\mathrm{tl},j)$ or $(\mathrm{hd},j)$, so on the tail
  path of $u_0$ or the head path of $v_0$; a step with an operand of home
  $(\mathsf s,j)$, $j\ge1$, reached only after scalar reads with home
  $(\mathsf s,j-1)$ whose outcomes imply, for every $\mathfrak
  r\in\mathcal R_{\mathfrak b}$ on which these reads have these outcomes,
  that the entry of level $j$ of the path of side $\mathsf s$ is not null; descriptors of at most
  $c_0(1+\lceil\log_2t_i\rceil+\lceil\log_2(h+1)\rceil)$ bits at a step of
  level $i<h$, at most $c_0(1+\lceil\log_2(h+1)\rceil)$ at level $h$, and
  $O(\lambda)$ bits in all over every run; outcomes of $O(\lambda)$ bits in
  all; and $\sum\lceil\log(2w)\rceil=O(\lambda)$ over its word comparisons
  of width $w$, list searches counted as at most two comparisons.
\end{lemma}

\begin{proof}
  \emph{The program.} It keeps a level $i$, starting at $0$, and stands at
  the pair $(u,v)=(\mathrm{tl}_i(u_0),\mathrm{hd}_i(v_0))$, which, while
  the generation path of $\mathfrak p$ has not stopped, is the pair that
  the path visits at level $i$ (\cref{enc:scan-exact}, (P3)); the homes
  $u$ and $v$ are named by their positions $(\mathrm{tl},i)$ and
  $(\mathrm{hd},i)$ on the two paths, not by the tasks, which depend on
  $\mathfrak r$. For a task $x$ and a level $i$ let
  $\mathrm{wd}_i(x)$ be the word $\mathrm{col}_i(x)$ of width $w_i$, and for a
  position $(x,y)$ let $\mathrm{wd}_i(x,y)=\mathrm{wd}_i(x)\mathrm{wd}_i(y)$, of width $2w_i$; an
  absent pointer gives no operand, and the corresponding step is skipped.
  At a level $i<h$ the program performs, in this order:
  \begin{enumerate}[label=(\arabic*)]
    \item read $\mathrm{sel}_i(u)$ (home $u$);
    \item read whether $\mathrm{own}_i(v)$ is none (home $v$);
    \item if it is not: compare $\mathrm{wd}_i(\mathrm{own}_i(v))$ (home $v$) with
      $\mathrm{wd}_i(u)$ (home $u$);
    \item if $\mathrm{sel}_i(u)=0$: search $\mathrm{wd}_i(v)$ (home $v$) in the list
      $(\mathrm{wd}_i(x))_{x\in\mathrm{list}_i(u)}$ (home $u$);
    \item if $\mathrm{sel}_i(u)=0$: read whether $\mathrm{thr}_i(u)$ is none (home $u$);
    \item if $\mathrm{sel}_i(u)=0$ and the threshold is not none: compare $\mathrm{wd}_i(\mathrm{wit}_i(u))$ (home
      $u$) with $\mathrm{wd}_i(v)$ (home $v$);
    \item if $\mathrm{sel}_i(u)=0$, the search gave a gap, and neither the
      threshold nor the owner is none: compare
      $\mathrm{wd}_i(\mathrm{thr}_i(u))$ (home $u$) with $\mathrm{wd}_i(\mathrm{own}_i(v))$
      (home $v$);
    \item for each positive claim equal to $(u,v)$, which are: the owner
      claim if step (3) gave equal, the listed claim of the $k$-th entry if
      step (4) gave the hit index $k$, the witness claim if step (6) gave
      equal: compare $\mathrm{wd}_i$ of its named origin (home $v$ for the owner
      claim, home $u$ otherwise) with $\mathrm{wd}_i(\mathfrak p)$, an
      operand without home.
  \end{enumerate}
  It outputs $1$ if: $\mathrm{sel}_i(u)=1$ and $\mathrm{own}_i(v)$ is none
  (Z1); or $\mathrm{sel}_i(u)=0$, step (4) gave a gap, and the threshold or
  the owner is none, or step (7) gave equal and step (6) gave
  $\mathrm{wit}_i(u)$ larger (Z2); or a comparison of step (8) gave the
  named origin larger (Z3). Otherwise it outputs $0$ and stops if
  $\mathrm{sel}_i(u)=1$ and step (3) gave equal, if $\mathrm{sel}_i(u)=0$
  and step (4) gave a hit, or if $\mathrm{sel}_i(u)=0$ and step (7) gave
  equal; and else it moves to level $i+1$. At level $h$
  it compares $\kappa^{\mathfrak b}_u$ (home $u$) with
  $\kappa^{\mathfrak b}_v$ (home $v$), words of width $D$, and outputs $0$
  if the first is smaller and $1$ otherwise (Z4).

  \emph{Correctness.} Let $\mathfrak r\in\mathcal R_{\mathfrak b}$, and let
  the program stand at a pair $(u,v)$ that the path of $\mathfrak p$ visits
  at level $i<h$; then $u,v\in V_i(\mathfrak r)$ (fact (P1)), so the slots
  read are those of the pair. By \cref{enc:locality}~(i), all tasks
  compared lie in one ball on which $\mathrm{col}_i$ is injective and
  ordered as $\prec_i$, and $\mathrm{wd}_i$ on positions is ordered as $\prec_i$;
  so step (3) decides $\mathrm{own}_i(v)=u$, step (6) decides
  $\mathrm{wit}_i(u)=v$ and the order of $\mathrm{wit}_i(u)$ and $v$, step
  (7) decides $\mathrm{thr}_i(u)=\mathrm{own}_i(v)$, and the words of the
  list, colours of tasks of $\mathrm{Ball}_{4^i}(u)$, are pairwise distinct
  and increase in the numeric order of words because the list is strictly
  increasing in $\prec_i$, so the list search has the format above and
  step (4) hits if and only if
  $v\in\mathrm{list}_i(u)$ and gives its index, and step (8) decides
  whether each named origin is $\preceq_i\mathfrak p$. A list is empty if
  $\mathrm{sel}_i(u)=1$ (D2), and a witness exists if and only if a threshold
  does, and then $\mathrm{sel}_i(u)=0$ (D3), so step (8) finds every positive claim equal to $(u,v)$, and the
  three output conditions are the failures of (Z1), (Z2) and (Z3) at
  $(u,v)$. If none fails, the program stops exactly when the generation
  step is stop: for $\mathrm{sel}_i(u)=1$ the step is stop if and only if
  $\mathrm{own}_i(v)=u$, as $\mathrm{own}_i(v)$ exists; for $\mathrm{sel}_i(u)=0$, if and only
  if $v$ is listed or the threshold equals the owner, as both exist. If it
  continues, the next pair of the path is
  $(\mathrm{tl}_{i+1}(u_0),\mathrm{hd}_{i+1}(v_0))$ by (P3), where the
  program stands next. At level $h$, $u,v\in V_h^{\mathfrak b}$ (P1, D6),
  and the comparison decides (Z4). So the program follows the path, outputs
  $1$ at the first pair at which a condition of \cref{enc:def-error}
  fails, and $0$ if the path ends without failure: its output is
  $z_{\mathfrak p}(\mathfrak r)$.

  \emph{Bounds.} A level $i<h$ has at most three reads, one search, three
  comparisons in steps (3), (6) and (7), and at most three in step (8);
  level $h$ has one comparison. So there are at most $10h+1\le c_0(h+1)$
  steps. \emph{Homes and descriptors.} The program moves from level $j-1$
  to level $j$ only if $\mathrm{own}_{j-1}(v)$ is not none (step (2); if it
  is none, the program has output $1$ or stopped), which makes
  $\mathrm{hd}_j(v_0)=\mathrm{own}_{j-1}(v)$ a task, and only if
  $\mathrm{sel}_{j-1}(u)=1$ (step (1)) or the threshold is not none (step
  (5)), which makes $\mathrm{tl}_j(u_0)$ the task $u$ or
  $\mathrm{thr}_{j-1}(u)$; these are tasks of $V_j(\mathfrak r)$ for every
  $\mathfrak r\in\mathcal R_{\mathfrak b}$, as slots at tasks outside
  $V_{j-1}(\mathfrak r)$ have their fixed values (D7) and an owner is
  selected (D1), so none of the paths is null at level $j$. Every operand
  above is named by its kind (one of fewer than $16$), its level and, for a
  list entry or a listed claim, its index $k\le t_i$, so by a descriptor
  of at most $4+\lceil\log_2(h+1)\rceil+\lceil\log_2t_i\rceil$ bits (no
  index at level $h$); a run has at most $c_0$ steps at each level, each
  with at most two operands, so, as $\log_2t_i=2^i+i+1$, the descriptors
  of a run take at most $2c_0\sum_{i\le h}(5+\lceil\log_2(h+1)\rceil+2^i+i)
  =O(2^h+h\log(h+1))=O(\lambda)$ bits, using $2^h<4\lambda+2$. The reads are of
  single bits. The words of level $i$ have widths
  $w_i$ and $2w_i\le w_{i+1}$, as $2(\lceil x\rceil+1)\le\lceil4x\rceil+1$
  for $x=32\cdot4^i\log_2(2\Delta_{\rm s}+1)\ge32$; at level $h$ the width is $D$.
  All homes are $u=\mathrm{tl}_i(u_0)$ or $v=\mathrm{hd}_i(v_0)$. A
  comparison of width $w$ has at most $2w+1$ outcomes and a search at most
  $2t_i+1$, so the outcomes of level $i<h$ take at most
  $3+\lceil\log_2(2t_i+2)\rceil+6\lceil\log_2(2w_{i+1}+1)\rceil$ bits,
  with $\log_2t_i=2^i+i+1$ and $\log_2w_{i+1}=2i+O(1)+\log_2\log_2(2\Delta_{\rm s}+1)
  =O(i+\log\lambda)$; as $2^h<4\lambda+2$ and $h=O(\log\lambda)$, the sum
  over $i<h$ is $O(2^h+h^2+h\log\lambda)=O(\lambda)$, and level $h$ adds
  $\lceil\log_2(2D+1)\rceil=O(\log\ell)=O(\lambda)$. The same computation,
  with a search counted as two comparisons of width $w_i$, bounds
  $\sum\lceil\log(2w)\rceil$ by $O(\lambda)$.
\end{proof}

\paragraph{G.2: signed sums.}

Fix an exterior branch
$\mathfrak b$ and $F\ge0$. Let $\varpi_A(\mathfrak f)=\varpi(\mathfrak
f)A(a_U(\mathfrak f))$ and
\[
  S_{\mathfrak b,F}(A)=\sum_{\mathfrak r\in\mathcal R_{\mathfrak b},\
  z(\mathfrak r)=0}\ \sum_{\mathfrak f,\ T}\one[T=T^*]\,\one[(\mathfrak
  f,T)\text{ pin-consistent}]\,\one[F(\mathfrak f,T)=F]\,\varpi_A(\mathfrak f),
\]
so that $Z_A(\cI_0)=\sum_{\mathfrak b,F}2^FS_{\mathfrak b,F}(A)$ by
\cref{enc:record-identity}. Let $H_{\mathfrak b}=H_{\rm
rec}+k_*\lceil\log(M_0+1)\rceil$ and $H'_{\mathfrak b}=H_{\mathfrak b}+\mu'$.
Let $A$ have values in $\{0,\dots,2^{\mu'}-1\}$. Every constraint of
$\cI_1$ takes the values $0$ and $1$, so $\varpi(\mathfrak f)\in\bits$ and
every term of $S_{\mathfrak b,F}(A)$ lies in $\{0,\dots,2^{\mu'}-1\}$; by
\cref{enc:locality}~(iii) there are at most $2^{H_{\rm rec}}$ triples
$(\mathfrak r,\mathfrak f,T)$, so
\begin{equation}\label{enc:eq-Sbound}
  0\le S_{\mathfrak b,F}(A)<2^{H_{\rm rec}+\mu'}\le2^{H'_{\mathfrak b}}.
\end{equation}
We also use throughout that $\sum_{j\le k}\binom Mj\le(M+1)^k$ for
integers $M\ge0$ and $k\ge0$: writing the elements of a subset of $[M]$ of
at most $k$ elements in increasing order and padding with zeros is an
injection into $\{0,\dots,M\}^k$.

\begin{definition}[rows, marks, trial counts]\label{enc:def-rows}
  A \emph{row} is a set $\varsigma$ of positions; $\mathfrak r$
  \emph{passes} it if $\sum_{\mathfrak p\in\varsigma}z_{\mathfrak
  p}(\mathfrak r)$ is even. A \emph{set of rows} $\mathcal S$ is a finite
  list of rows, repetitions allowed: $\lvert\mathcal S\rvert$ is its length,
  $\varsigma\in\mathcal S$ ranges over its entries (a repeated row counting
  once per entry), and $\mathcal S\cup\{\varsigma\}$ appends $\varsigma$.
  The \emph{load} $\mathrm{ld}(\mathfrak p)$ of a position is the number of
  entries of $\mathcal S$ containing it. A \emph{candidate row} is the set of
  positions with odd total coefficient in a list of $\lceil M_0/k_*\rceil$
  pairs of a position and a coefficient in $\bits$. The \emph{trial count}
  of $\mathcal S$ is $C(\mathcal S)=\sum\binom{\lvert z(\mathfrak
  r)\rvert}{k_*}$ over the $\mathfrak r\in\mathcal R_{\mathfrak b}$ that
  pass every row of $\mathcal S$; $0\le C(\mathcal S)\le2^{H_{\mathfrak
  b}}$, as $\binom{\lvert z(\mathfrak r)\rvert}{k_*}\le(M_0+1)^{k_*}\le
  2^{k_*\lceil\log(M_0+1)\rceil}$ and $\lvert\mathcal R_{\mathfrak
  b}\rvert\le2^{H_{\rm rec}}$ (\cref{enc:locality}~(iii)). A \emph{mark set} is a set $\mathcal M$ of positions; its sign is
  $(-1)^{\lvert\mathcal M\rvert}$.
\end{definition}

\begin{lemma}[rows]\label{enc:rows}
  Let $n_{\rm rw}=3(H_{\mathfrak b}+2)$ if $M_0\ge k_*$ and $n_{\rm rw}=0$ otherwise.
  Starting from $\mathcal S=\emptyset$, add $n_{\rm rw}$ times the candidate row
  $\varsigma$ minimising
  \[
    \Phi_{\rm rw}(\mathcal S\cup\{\varsigma\})=\Bigl(\frac43\Bigr)^{\lvert\mathcal
    S\rvert+1}\frac{C(\mathcal S\cup\{\varsigma\})}{2^{H_{\mathfrak b}}}
    +\frac{\sum_{\mathfrak p}2^{\mathrm{ld}(\mathfrak p)}}{M_0(1+2/k_*)^{\lvert\mathcal
    S\rvert+1}},
  \]
  loads taken in $\mathcal S\cup\{\varsigma\}$ and ties broken in a fixed
  order. The resulting $n_{\rm rw}$ rows $\mathcal S_{\mathfrak b}$ satisfy: (a)
  every $\mathfrak r\in\mathcal R_{\mathfrak b}$ passing them has $\lvert
  z(\mathfrak r)\rvert<k_*$; (b) every $\mathfrak r$ with $z(\mathfrak
  r)=0$ passes them; (c) every row has at most $\lceil M_0/k_*\rceil$
  positions, and every load, in $\mathcal S_{\mathfrak b}$ and in every set
  $\mathcal S\cup\{\varsigma\}$ evaluated, is at most
  $\mathrm{ld}_{\max}=2+\lceil\log_2M_0\rceil+\lceil3n_{\rm rw}/k_*\rceil=O(\ell\lambda)$.
  The procedure evaluates $C$ on at most $n_{\rm rw}(2M_0)^{\lceil M_0/k_*\rceil}
  =2^{\ell^{O(1)}}$ sets of at most $n_{\rm rw}$ rows.
\end{lemma}

\begin{proof}
  If $M_0<k_*$, then $n_{\rm rw}=0$ and $\mathcal S_{\mathfrak b}=\emptyset$:
  every $\mathfrak r$ has $\lvert z(\mathfrak r)\rvert\le M_0<k_*$, which
  is (a), and (b) and (c) are immediate, with every load $0$ and no set
  evaluated. So let $M_0\ge k_*\ge1$ and let $d_{\rm c}=\lceil M_0/k_*\rceil$, the
  number of pairs in a candidate.

  Claim (b) holds for every set of rows, as every row sum of
  $z(\mathfrak r)=0$ is $0$. A position of odd total coefficient occurs in at
  least one of the $d_{\rm c}$ pairs of a candidate, so a candidate row has at
  most $d_{\rm c}=\lceil M_0/k_*\rceil$ positions, which is the first half of (c).

  \emph{One step.} Let $\mathcal S$ be a set of rows and let $\varsigma$ be
  the row of a uniform candidate, that is of a list $(\mathfrak
  p_1,c_1),\dots,(\mathfrak p_{d_{\rm c}},c_{d_{\rm c}})$ of independent pairs with $\mathfrak
  p_j$ uniform among the $M_0$ positions and $c_j$ uniform in $\bits$. For
  a position $\mathfrak p$ we have $\one[\mathfrak p\in\varsigma]\equiv
  \sum_{j:\,\mathfrak p_j=\mathfrak p}c_j\pmod2$, so for every
  $z\in\bits^{M_0}$ with support $W=\{\mathfrak p:z_{\mathfrak p}=1\}$,
  \[
    \sum_{\mathfrak p\in\varsigma}z_{\mathfrak p}
    =\sum_{\mathfrak p\in W}\one[\mathfrak p\in\varsigma]
    \equiv\sum_{j:\,\mathfrak p_j\in W}c_j\pmod2.
  \]
  Condition on $\mathfrak p_1,\dots,\mathfrak p_{d_{\rm c}}$. If $\mathfrak p_j\in W$
  for some $j$, this sum is the exclusive or of at least one independent
  uniform bit with the others, so it is even with probability $1/2$;
  otherwise it is $0$. Hence, if $\lvert W\rvert\ge k_*$,
  \[
    \Pr\Bigl[\sum_{\mathfrak p\in\varsigma}z_{\mathfrak p}\text{ even}\Bigr]
    =\frac12+\frac12\Bigl(1-\frac{\lvert W\rvert}{M_0}\Bigr)^{d_{\rm c}}
    \le\frac12+\frac12\Bigl(1-\frac{k_*}{M_0}\Bigr)^{M_0/k_*}
    \le\frac12+\frac1{2e}<\frac34,
  \]
  using $0\le1-k_*/M_0<1$, $d_{\rm c}\ge M_0/k_*$ and $1-x\le e^{-x}$. Likewise
  $\Pr[\mathfrak p\in\varsigma]=\frac12(1-(1-1/M_0)^{d_{\rm c}})\le d_{\rm c}/(2M_0)\le1/k_*$
  for every position $\mathfrak p$, as $d_{\rm c}\le M_0/k_*+1\le2M_0/k_*$.

  Only the $\mathfrak r$ with $\lvert z(\mathfrak r)\rvert\ge k_*$
  contribute to a trial count, so the first display gives
  $\mathbb E\,C(\mathcal S\cup\{\varsigma\})\le\frac34C(\mathcal S)$. The
  load of $\mathfrak p$ in $\mathcal S\cup\{\varsigma\}$ is
  $\mathrm{ld}(\mathfrak p)+\one[\mathfrak p\in\varsigma]$, so the second
  gives $\mathbb E\,2^{\mathrm{ld}(\mathfrak p)+\one[\mathfrak
  p\in\varsigma]}=2^{\mathrm{ld}(\mathfrak p)}(1+\Pr[\mathfrak
  p\in\varsigma])\le2^{\mathrm{ld}(\mathfrak p)}(1+2/k_*)$. Adding the two
  parts of $\Phi_{\rm rw}$,
  \[
    \mathbb E\,\Phi_{\rm rw}(\mathcal S\cup\{\varsigma\})\le
    \Bigl(\frac43\Bigr)^{\lvert\mathcal S\rvert+1}\frac{(3/4)C(\mathcal
    S)}{2^{H_{\mathfrak b}}}+\frac{(1+2/k_*)\sum_{\mathfrak
    p}2^{\mathrm{ld}(\mathfrak p)}}{M_0(1+2/k_*)^{\lvert\mathcal
    S\rvert+1}}=\Phi_{\rm rw}(\mathcal S),
  \]
  with the loads on the right taken in $\mathcal S$. The procedure takes a
  candidate minimising $\Phi_{\rm rw}(\mathcal S\cup\{\varsigma\})$, and a minimum
  over the candidates is at most their mean, so $\Phi_{\rm rw}$ does not increase.

  \emph{Conclusions.} Let $\mathcal S_j$ be the set after $j$ steps. Then
  $\Phi_{\rm rw}(\mathcal S_j)\le\Phi_{\rm rw}(\emptyset)=C(\emptyset)2^{-H_{\mathfrak
  b}}+1\le2$, by the bound on trial counts in \cref{enc:def-rows} and
  as every load in $\emptyset$ is $0$. From the first part of $\Phi_{\rm rw}$ at
  $j=n_{\rm rw}$, $C(\mathcal S_{\mathfrak b})\le2^{H_{\mathfrak
  b}+1}(3/4)^{n_{\rm rw}}$, as $\lvert\mathcal S_{\mathfrak b}\rvert=n_{\rm
  rw}$ counts repetitions. As $\log(4/3)>1/3$ and $n_{\rm rw}=3(H_{\mathfrak b}+2)$, we
  get $(3/4)^{n_{\rm rw}}<2^{-n_{\rm rw}/3}=2^{-H_{\mathfrak b}-2}$ and $C(\mathcal
  S_{\mathfrak b})<1/2$. As a trial count is a nonnegative integer,
  $C(\mathcal S_{\mathfrak b})=0$: every $\mathfrak r$ passing $\mathcal
  S_{\mathfrak b}$ has $\binom{\lvert z(\mathfrak r)\rvert}{k_*}=0$, that
  is $\lvert z(\mathfrak r)\rvert<k_*$, which is (a).

  From the second part of $\Phi_{\rm rw}$ at $j\le n_{\rm rw}$, every position has
  $2^{\mathrm{ld}(\mathfrak p)}\le\sum_{\mathfrak
  p'}2^{\mathrm{ld}(\mathfrak p')}\le2M_0(1+2/k_*)^j\le2M_0e^{2n_{\rm rw}/k_*}$,
  so its load in $\mathcal S_j$ is at most
  $1+\log M_0+(2\log e)n_{\rm rw}/k_*\le1+\lceil\log M_0\rceil+\lceil3n_{\rm rw}/k_*\rceil$,
  as $2\log e<3$. Every set evaluated at step $j+1$ is $\mathcal
  S_j\cup\{\varsigma\}$ for a candidate $\varsigma$, in which every load
  exceeds its value in $\mathcal S_j$ by at most $1$. Both bounds are at
  most $\mathrm{ld}_{\max}$, which is the rest of (c).

  \emph{Orders and the count of evaluations.} By \cref{enc:strip}~(iii),
  $M_0\le n\Delta_{\rm s}=O(N\ell^2)$, so $\lceil\log(M_0+1)\rceil=O(\ell)$; with $H_{\rm rec}=O(N\lambda)$
  (\cref{enc:locality}~(iii)) and $k_*=\lceil N/\ell\rceil$ this gives
  $H_{\mathfrak b}=O(N\lambda)+O(N)=O(N\lambda)$ and $n_{\rm rw}=O(N\lambda)$, so
  $n_{\rm rw}/k_*=O(\ell\lambda)$ and $\mathrm{ld}_{\max}=O(\ell)+O(\ell\lambda)
  =O(\ell\lambda)$. The procedure makes $n_{\rm rw}$ steps and evaluates $C$ once
  per candidate in each, on the set $\mathcal S_j\cup\{\varsigma\}$ of at
  most $n_{\rm rw}$ rows; there are $(2M_0)^{d_{\rm c}}$ candidates, and
  $d_{\rm c}\le2M_0/k_*=O(\ell^3)$ with $\log(2M_0)=O(\ell)$, so
  $n_{\rm rw}(2M_0)^{d_{\rm c}}=2^{O(\ell^4)}=2^{\ell^{O(1)}}$.
\end{proof}

The trial counts used by the procedure are exact values, computed by
\cref{enc:trial-sum} for every set that it evaluates, the candidate under
test included.

\begin{lemma}[marks]\label{enc:marks}
  For $z\in\bits^{M_0}$ with $\lvert z\rvert<k_*$,
  $\sum_{\mathcal M}(-1)^{\lvert\mathcal M\rvert}=\one[z=0]$ over the mark
  sets $\mathcal M\subseteq\{\mathfrak p:z_{\mathfrak p}=1\}$ with $\lvert\mathcal
  M\rvert<k_*$; for every $z$, the number of such $\mathcal M$ with
  $\lvert\mathcal M\rvert=k_*$ is $\binom{\lvert z\rvert}{k_*}$.
\end{lemma}

\begin{proof}
  Let $W=\{\mathfrak p:z_{\mathfrak p}=1\}$, so $\lvert W\rvert=\lvert
  z\rvert$. If $\lvert z\rvert<k_*$, the mark sets in the first sum are
  all the subsets of $W$, and
  \[
    \sum_{\mathcal M\subseteq W}(-1)^{\lvert\mathcal M\rvert}
    =\sum_{j=0}^{\lvert W\rvert}(-1)^j\binom{\lvert W\rvert}{j}
    =(1-1)^{\lvert W\rvert}=\one[W=\emptyset]=\one[z=0].
  \]
  The subsets of $W$ with exactly $k_*$ elements number $\binom{\lvert
  W\rvert}{k_*}$, whatever $\lvert z\rvert$.
\end{proof}

\begin{lemma}[parity expansion]\label{enc:parity}
  For a row $\varsigma$ and $z\in\bits^{M_0}$,
  $\one[\sum_{\mathfrak p\in\varsigma}z_{\mathfrak p}\text{ even}]=
  1+\sum_{\emptyset\ne Y\subseteq\varsigma}(-1)^{\lvert Y\rvert}
  2^{\lvert Y\rvert-1}\prod_{\mathfrak p\in Y}z_{\mathfrak p}$. In the
  product over the rows of a set $\mathcal S$, the coefficient of a choice
  $(Y_\varsigma)_{\varsigma\in\mathcal S}$ is $\pm2^{\sum_\varsigma(\lvert
  Y_\varsigma\rvert-1)_+}$, where $(x)_+=\max\{x,0\}$; it is divisible by
  $2^{\sum_\varsigma\lvert Y_\varsigma\rvert-\lvert\mathcal S\rvert}$
  whenever $\sum_\varsigma\lvert Y_\varsigma\rvert\ge\lvert\mathcal
  S\rvert$.
\end{lemma}

\begin{proof}
  As $z_{\mathfrak p}\in\bits$, we have $1-2z_{\mathfrak
  p}=(-1)^{z_{\mathfrak p}}$, so $\prod_{\mathfrak p\in\varsigma}
  (1-2z_{\mathfrak p})=(-1)^{\sum_{\mathfrak p\in\varsigma}z_{\mathfrak
  p}}$ and
  \begin{align*}
    \one\Bigl[\sum_{\mathfrak p\in\varsigma}z_{\mathfrak p}\text{ even}\Bigr]
    &=\frac{1+\prod_{\mathfrak p\in\varsigma}(1-2z_{\mathfrak p})}2
    =\frac{1+\sum_{Y\subseteq\varsigma}(-2)^{\lvert Y\rvert}
    \prod_{\mathfrak p\in Y}z_{\mathfrak p}}2\\
    &=1+\sum_{\emptyset\ne Y\subseteq\varsigma}(-1)^{\lvert Y\rvert}
    2^{\lvert Y\rvert-1}\prod_{\mathfrak p\in Y}z_{\mathfrak p},
  \end{align*}
  where the empty set contributes $1$ to the middle sum and is taken out
  of it. Writing each factor of the product over $\varsigma\in\mathcal S$
  as $\sum_{Y_\varsigma\subseteq\varsigma}c(Y_\varsigma)
  \prod_{\mathfrak p\in Y_\varsigma}z_{\mathfrak p}$ with $c(\emptyset)=1$
  and $c(Y)=(-1)^{\lvert Y\rvert}2^{\lvert Y\rvert-1}$ for $Y\ne\emptyset$
  and multiplying out, the coefficient of a choice
  $(Y_\varsigma)_{\varsigma\in\mathcal S}$ is $\prod_\varsigma
  c(Y_\varsigma)=\pm2^{\sum_\varsigma(\lvert Y_\varsigma\rvert-1)_+}$.
  As $(x-1)_+\ge x-1$, this exponent is at least
  $\sum_\varsigma\lvert Y_\varsigma\rvert-\lvert\mathcal S\rvert$, which
  gives the divisibility.
\end{proof}

\begin{definition}[transcripts]\label{enc:def-transcript}
  A \emph{transcript} of a check program $P$ is a sequence of claimed
  outcomes along which $P$ outputs~$1$, in which a list search of $x$ in
  $y_1,\dots,y_m$ is written as follows: a hit at index $q$ as the claimed
  equality of $x$ with $y_q$; a gap at index $q\in\{0,\dots,m\}$ (that is,
    $y_q<x<y_{q+1}$ in the order of words, where $y_0$ and $y_{m+1}$ do not
  exist) as a claimed scalar read of the length $m$ of the list, with the
  home of the list, followed by the claimed first differences that put
  $x$ above $y_q$ if $q\ge1$ and below $y_{q+1}$ if $q<m$. Every item is
  written in a width fixed by $P$ and the items before it (the outcome of
    a comparison of width $w$ in $\lceil\log(2w+1)\rceil$ bits, that of a
    search of a list of at most $t_i$ words in $\lceil\log(2t_i+2)\rceil$
    bits, a length in $\lceil\log(t_i+1)\rceil$ bits, the claimed bits of a
  first difference in two bits), so the items are read off the transcript
  one after the other. An operand \emph{exists} at $\mathfrak r$ if it has
  no home, or its home is not a null entry of its path at $\mathfrak r$
  and, for an entry of a list, its index is at most the length of the
  list. The transcript is \emph{locally consistent} with $\mathfrak r$ if
  its scalar reads are correct and, at every claimed first difference at
  index $j$, both operands exist and have the claimed bits at $j$; these
  are \emph{halves}, each read at the home of one operand (or from
  $\mathfrak b$ and the position, for an operand without home). The
  \emph{prefix tests} of the transcript are the equalities of the two words
  restricted to the indices before $j$, for every claimed first difference
  at $j\ge2$, and of the two whole words, for every claimed equality. A
  prefix test on an operand that does not exist is false.
\end{definition}

\begin{lemma}[transcripts]\label{enc:transcript}
  For every check program $P$ of \cref{enc:checkprog} and every
  $\mathfrak r$, the number of locally consistent transcripts of $P$ all of
  whose prefix tests hold is the output of $P$ on $\mathfrak r$ (the run of
  $P$ if it outputs $1$, and none otherwise). A transcript of
  $P_{\mathfrak p}$ has at most $c_{\rm tr}\lambda$ bits and at most
  $2c_0(h+1)$ prefix tests, with $\sum\lceil\log(2w)\rceil\le
  c_{\rm tr}\lambda$ over its prefix tests of width $w$; $c_{\rm tr}$ is a
  constant.
\end{lemma}

\begin{proof}
  Fix $\mathfrak r$ and a transcript $t$ of $P$ that is locally consistent
  with $\mathfrak r$ and all of whose prefix tests hold. The next step of
  $P$ is a fixed function of the outcomes so far, so the claimed outcomes
  of $t$ determine a sequence of steps of $P$; we show along it, by
  induction, that every claimed outcome is the true outcome of its step at
  $\mathfrak r$, so that this sequence of steps is the run of $P$ at
  $\mathfrak r$ and $t$ is that run. Each operand of a step is a function
  of $\mathfrak b$, the position, its descriptor and the fields at its
  home, if it has one, so once the step is reached its operands are
  determined by $\mathfrak r$.
  \begin{itemize}
    \item A scalar read: its claimed outcome is correct because $t$ is
      locally consistent.
    \item A word comparison of $x,x'\in\bits^w$ with the claimed outcome
      \emph{equal}: the prefix test of this claim is the equality of the
      two whole words, which holds, so both operands exist and the true
      outcome is equal.
    \item A word comparison with a claimed first difference at index $j$:
      local consistency gives the two claimed bits at $j$, which differ
      (they say which operand is larger), so $x_j\ne x'_j$. If $j\ge2$,
      the prefix test says that $x$ and $x'$ agree at the indices before
      $j$; if $j=1$ there is no such index. So $j$ is the first index at
      which $x$ and $x'$ differ, and the claimed bits give the true order.
    \item A list search of $x$ in $y_1,\dots,y_m$: of the format we use
      only that the entries are distinct and increase in the order that a
      word comparison decides. If the claimed outcome is a hit at index
      $q$, it is written as the claimed equality $x=y_q$, true by the case
      above, so $y_q$ exists ($q\le m$); the entries are distinct, so $q$
      is the only hit index and the outcome is the hit at $q$. If it is a
      gap at index $q$, the claimed length is $m$, as $t$ is locally
      consistent; if $q\ge1$, the claimed first difference with $y_q$ is
      true by the case above, so $y_q$ exists ($q\le m$) and $x>y_q$; if
      $q<m$, likewise $x<y_{q+1}$. As the list increases, $x$ equals no
      entry and lies in the gap $q$, at the two ends included ($q=0$: $x$
      below $y_1$ or the list empty; $q=m$: $x$ above $y_m$), so the
      outcome is the gap at $q$.
  \end{itemize}
  Hence $t$ is the run of $P$ at $\mathfrak r$, and $P$ outputs $1$ along
  $t$, so the output of $P$ at $\mathfrak r$ is $1$ and there is at most
  one such transcript. Conversely, if the output is $1$, the run is such a
  transcript: its claimed outcomes are the true ones, so its scalar reads
  are correct, the operands of a claimed first difference carry the
  claimed bits there, every operand compared exists (the run reaches only
    existing homes by \cref{enc:checkprog}, and its hits and gaps name
  existing entries), and every prefix test holds. The count is therefore
  the output. The argument uses only the format of \cref{enc:checkprog}
  and nothing of what $P$ checks.

  \emph{Bits.} A list search is written as at most two claimed word
  comparisons, so a transcript of $P_{\mathfrak p}$ has at most
  $2c_0(h+1)$ claimed word comparisons (\cref{enc:checkprog}), hence at
  most that many prefix tests. It writes the outcomes of the steps of $P$,
  for every gap the length of the list (no more bits than the outcome of
  the search), the outcomes of the claimed comparisons of the searches, at
  most $\lceil\log(2w)\rceil+1$ bits each, and two claimed bits per claimed
  first difference. By the two bounds $O(\lambda)$ of \cref{enc:checkprog}
  and $h+1=O(\lambda)$ (as $2^h<4\lambda+2$), this is $O(\lambda)$ bits,
  so a constant $c_{\rm tr}$ as stated exists; and the transcript is
  uniquely decodable, as every item has a width fixed by those before it.
  The prefix test of a claimed equality of two words of width $w$ has
  width $w$, and that of a claimed first difference at $j\ge2$ has width
  $j-1<w$; so $\sum\lceil\log(2w')\rceil$ over the prefix tests, of widths
  $w'\ge1$, is at most $\sum\lceil\log(2w)\rceil$ over the claimed word
  comparisons, which is $O(\lambda)$ by \cref{enc:checkprog}.
\end{proof}

By \cref{enc:checkprog}, every prefix test of a transcript of
$P_{\mathfrak p}$ has width at most $\max\{w_h,D\}$. Let $\mathcal
S_{\mathfrak b}$ be the rows of \cref{enc:rows}, and let
$\lambda_\nu^G=\lceil\log(2w_\nu^G)\rceil$,
$L_{\rm rows}=\sum_{\varsigma\in\mathcal S_{\mathfrak b}}\lvert\varsigma\rvert$
and $L_{\max}=n_{\rm rw}\lceil M_0/k_*\rceil$. By \cref{enc:rows}~(c),
$L_{\rm rows}\le L_{\max}$, and $\sum_{\varsigma\in\mathcal
S}\lvert\varsigma\rvert\le L_{\max}$ for every set $\mathcal S$ of rows
evaluated by \cref{enc:rows}. The numbers of
\cref{tab:enc-numbers-G} are computed from $\mathfrak b$ and $\mu'$, before
any row is chosen; a superscript $0$ denotes the value at $\mu'=0$, for
instance $H'^0_{\mathfrak b}=H_{\mathfrak b}$ and $K^0_G$.
The orders in the table hold because $w_\nu^G=O(\ell)$ gives
$\lambda_\nu^G=O(\lambda)$, because $H_{\mathfrak b}$ and $n_{\rm rw}$ are
$O(N\lambda)$ (proof of \cref{enc:rows}), and because $M_{\rm tr}=O(N)$
and $h+1=O(\lambda)$. Moreover, if $n_{\rm rw}\ge1$, then
$L_{\max}/Y_{\max}\le\lceil M_0/k_*\rceil=O(\ell^3)$, as $Y_{\max}\ge
n_{\rm rw}$, and $L_{\max}=0$ otherwise; so the logarithm in $H_{\rm pf}$
is $O(\log\ell)=O(\lambda)$.

\begin{table}[ht]
  \centering\small
  \begin{tabular}{@{}p{0.08\linewidth}p{0.46\linewidth}p{0.14\linewidth}p{0.22\linewidth}@{}}
    \toprule
    Number & Definition & Order & Role \\
    \midrule
    $R_{\rm tr}$ & $2(H'_{\mathfrak b}+4M_{\rm tr}+4)$ & $O(N\lambda+\mu')$ &
    cap (K1) \\
    $Q'$ & $R_{\rm tr}+M_{\rm tr}\lambda_\nu^G$ & $O(N\lambda+\mu')$ &
    denominators of tree products \\
    $Y_{\max}$ & $H'_{\mathfrak b}+n_{\rm rw}+Q'$ & $O(N\lambda+\mu')$ &
    cap (K2) \\
    $q_{\max}$ & $k_*-1+Y_{\max}$ & $O(N\lambda+\mu')$ & requested positions \\
    $H_{\rm pf}$ & $H'_{\mathfrak b}+2R_{\rm tr}+M_{\rm tr}(\lambda_\nu^G+3)
    +2Y_{\max}+\bigl\lceil Y_{\max}\log\frac{e(L_{\max}+Y_{\max})}{Y_{\max}}
    \bigr\rceil+q_{\max}(c_{\rm tr}\lambda+1)$ & $O(N\lambda^2+\lambda\mu')$ &
    $\ell_1$-norm before the second truncation \\
    $M_{\rm pf}$ & $2c_0(h+1)q_{\max}$ & $O(N\lambda^2+\lambda\mu')$ &
    prefix tests of a term \\
    $R_{\rm pf}$ & $2(H_{\rm pf}+4M_{\rm pf}+4)$ & $O(N\lambda^2+\lambda\mu')$ &
    cap (K3) \\
    $E_G$ & $Q'+R_{\rm pf}+q_{\max}c_{\rm tr}\lambda$ &
    $O(N\lambda^2+\lambda\mu')$ & denominators of a case \\
    $K_G$ & $H_{\rm pf}+2R_{\rm tr}+M_{\rm tr}(2\lambda_\nu^G+1)+3R_{\rm pf}
    +2q_{\max}c_{\rm tr}\lambda+M_{\rm pf}$ & $O(N\lambda^2+\lambda\mu')$ &
    unsigned counts \\
    \bottomrule
  \end{tabular}
  \caption{The numbers of G.2. The summands of $H_{\rm pf}$ bound, in the
    order of the formula: $H'_{\mathfrak b}$ the triples $(\mathfrak
    r,\mathfrak f,T)$ with the mark sets and the values of $A$; one $R_{\rm
    tr}$ the grades of the tree tests; one $Y_{\max}$ the coefficients of
    \cref{enc:parity}; the logarithm the choices $(Y_\varsigma)$; and
    $q_{\max}(c_{\rm tr}\lambda+1)$ the transcripts. The rest, $R_{\rm
  tr}+M_{\rm tr}(\lambda_\nu^G+3)+Y_{\max}$, is slack.}
  \label{tab:enc-numbers-G}
\end{table}

\begin{definition}[terms, cases]\label{enc:def-terms}
  A \emph{final term} for $(\mathfrak b,F)$ is a tuple of: $\mathfrak
  r\in\mathcal R_{\mathfrak b}$; fields $\mathfrak f$ of $\Gamma(\mathfrak
  b,\mathfrak r)$ passing the direction checks; a spanning tree $T$ of
  $\Gamma(\mathfrak b,\mathfrak r)$ containing the copy edges, with
  $(\mathfrak f,T)$ pin-consistent and $F(\mathfrak f,T)=F$; a mark set
  $\mathcal M$ with $\lvert\mathcal M\rvert<k_*$; sets
  $Y_\varsigma\subseteq\varsigma$ for $\varsigma\in\mathcal S_{\mathfrak
  b}$; a code (width $w_\nu^G$) for the tree test of every non-tree edge;
  for every \emph{requested position}, an element of
  $\mathrm{Req}=\mathcal M\cup\bigcup_\varsigma Y_\varsigma$, a locally
  consistent transcript of $P_{\mathfrak p}$; and a code for every prefix
  test of these transcripts. It satisfies the \emph{caps}:
  \begin{enumerate}[label=(K\arabic*)]
    \item the tree codes have total grade at most $R_{\rm tr}$;
    \item $\sum_\varsigma\lvert Y_\varsigma\rvert\le Y_{\max}$ (the cap on
      selected positions);
    \item the prefix codes have total grade at most $R_{\rm pf}$.
  \end{enumerate}
  It is \emph{valid} if $\varpi(\mathfrak f)=1$ and every evaluation check
  of every code holds. Its \emph{coefficient} is the product of the sign of
  $\mathcal M$, the coefficients $\pm2^{(\lvert Y_\varsigma\rvert-1)_+}$ of
  \cref{enc:parity} and the code coefficients; it is $\sigma2^{-E}$
  with $\sigma=\pm1$ and an integer $E$, and $(\sigma,E)$ is its \emph{case}. A
  \emph{trial term} for a set $\mathcal S$ of rows is a tuple of:
  $\mathfrak r\in\mathcal R_{\mathfrak b}$; a mark set $\mathcal M$ with
  $\lvert\mathcal M\rvert=k_*$; sets $Y_\varsigma\subseteq\varsigma$ for
  $\varsigma\in\mathcal S$; and transcripts and prefix codes as in a final
  term; with the \emph{trial caps}
  $\sum_\varsigma\lvert Y_\varsigma\rvert\le Y^{\rm tr}(\mathcal
  S)=H_{\mathfrak b}+\lvert\mathcal S\rvert$ (trial (K2)) and total prefix
  grade at most $R^0_{\rm pf}$ (trial (K3)). It is valid if every
  evaluation check of every code holds, and its coefficient and case are
  as above, with sign $+1$ for $\mathcal M$. The \emph{unsigned
  count} of a case is $N_{\sigma,E}(A)=\sum\varpi_A(\mathfrak f)$
  over its valid final terms, and $N^{\rm tr}_{\sigma,E}$ is the
  number of its valid trial terms.
\end{definition}

\begin{lemma}[rounding identity]\label{enc:final-sum}
  For every $\mathfrak b$, $F$ and $A\colon\bits^U\to\{0,\dots,2^{\mu'}-1\}$,
  \[
    S_{\mathfrak b,F}(A)=\Bigl\lfloor\sum_{(\sigma,E)}
    \sigma2^{-E}N_{\sigma,E}(A)\Bigr\rceil
    \bmod2^{H'_{\mathfrak b}+1},
  \]
  and the sum inside differs by at most $1/8$ from an integer congruent to
  $S_{\mathfrak b,F}(A)$ modulo $2^{H'_{\mathfrak b}+1}$. Every case has
  $-Y_{\max}\le E\le E_G$, and
  $0\le N_{\sigma,E}(A)<2^{K_G}$, with $E_G$ and $K_G$
  of \cref{tab:enc-numbers-G}, both $O(N\lambda^2+\lambda\mu')$; a final term has at most
  $q_{\max}=O(N\lambda+\mu')$ requested positions, tree codes of at most
  $2R_{\rm tr}+M_{\rm tr}(3\lambda_\nu^G+1)=O(N\lambda+\mu')$ bits, and
  transcripts and prefix codes of $O(N\lambda^2+\lambda\mu')$ bits in all;
  a single tree code has at most $6w_\nu^G=O(\ell)$ bits and a single
  prefix code at most $6\max\{w_h,D\}=O(\lambda^3+\ell)$.
\end{lemma}

\begin{proof}
  The caps are applied in the order (K1), (K2), (K3). Write $\mathcal
  P(\mathfrak r)$ for the set of pairs $(\mathfrak f,T)$ of
  fields of $\Gamma(\mathfrak b,\mathfrak r)$ passing the direction checks
  and spanning trees of $\Gamma(\mathfrak b,\mathfrak r)$ containing the
  copy edges, and put
  \[
    t_{\mathfrak r,\mathfrak f,T}=\one[(\mathfrak
    f,T)\text{ pin-consistent}]\,\one[F(\mathfrak f,T)=F]\,\varpi_A(\mathfrak
    f),
  \]
  an integer in $\{0,\dots,2^{\mu'}-1\}$.

  \emph{(1) Rows, marks and the tree tests.} By \cref{enc:rows}~(a) and
  \cref{enc:marks}, for every $\mathfrak r\in\mathcal R_{\mathfrak b}$ that
  passes every row of $\mathcal S_{\mathfrak b}$, the sum of
  $(-1)^{\lvert\mathcal M\rvert}\prod_{\mathfrak p\in\mathcal M}z_{\mathfrak
  p}(\mathfrak r)$ over the mark sets with $\lvert\mathcal M\rvert<k_*$ is
  $\one[z(\mathfrak r)=0]$ (the product vanishes unless $\mathcal M$ lies in
  the support of $z(\mathfrak r)$); by \cref{enc:rows}~(b), every
  $\mathfrak r$ with $z(\mathfrak r)=0$ passes every row, and a $\mathfrak
  r$ that fails one makes the product of the row indicators $0$. By
  \cref{enc:kruskal}, $\one[T=T^*]$ is the product of the tree tests of the
  at most $M_{\rm tr}$ non-tree edges of $T$ (\cref{enc:locality}~(ii)),
  equalities of words of width $w_\nu^G\ge1$. Hence
  \begin{equation}\label{enc:eq-step1}
    \begin{split}
      S_{\mathfrak b,F}(A)={}&\sum_{\mathfrak r}\ \sum_{(\mathfrak f,T)\in
      \mathcal P(\mathfrak r)}\ \sum_{\mathcal M}
      (-1)^{\lvert\mathcal M\rvert}
      \prod_{\varsigma\in\mathcal S_{\mathfrak b}}\one\Bigl[\sum_{\mathfrak
      p\in\varsigma}z_{\mathfrak p}(\mathfrak r)\text{ even}\Bigr]\\
      &\cdot\prod_{\mathfrak p\in\mathcal M}z_{\mathfrak p}(\mathfrak r)\,
      t_{\mathfrak r,\mathfrak f,T}
      \prod_{e=xx'\notin T}\one[\nu_{T,e}(x)=\nu_{T,e}(x')],
    \end{split}
  \end{equation}
  over $\mathfrak r\in\mathcal R_{\mathfrak b}$ and mark sets with
  $\lvert\mathcal M\rvert<k_*$, a sum as before \cref{lem:truncation} with
  the tree tests as its tests. With at most $2^{H_{\rm rec}}$ triples
  $(\mathfrak r,\mathfrak f,T)$ (\cref{enc:locality}~(iii)), at most
  $(M_0+1)^{k_*-1}\le2^{k_*\lceil\log(M_0+1)\rceil}$ mark sets and
  $\lvert t_{\mathfrak r,\mathfrak f,T}\rvert<2^{\mu'}$, its $\ell_1$-norm
  is at most $2^{H'_{\mathfrak b}}$, whatever the outcomes of the tree
  tests and with the false records included.

  \emph{(2) The first truncation.} By \cref{enc:trunc-codes}~(a) with
  $H_1=H'_{\mathfrak b}$ and $M=M_{\rm tr}$, the truncation of
  \eqref{enc:eq-step1} at grade $R_{\rm tr}=2(H'_{\mathfrak b}+4M_{\rm
  tr}+4)$ differs from $S_{\mathfrak b,F}(A)$ by at most $1/16$, and every
  product $\prod_e\Delta_{\rho_e}$ of the tree tests that it keeps has
  absolute value at most $1$ and a denominator dividing $2^{R_{\rm
  tr}+M_{\rm tr}\lambda_\nu^G}=2^{Q'}$.

  \emph{(3) The parity expansion and the cap (K2).} Expand every row
  indicator by \cref{enc:parity}; this is exact, and the sum is now over
  the tuples $(\mathfrak r,\mathfrak f,T,\mathcal M,(\rho_e),(Y_\varsigma))$
  with $Y_\varsigma\subseteq\varsigma$, the coefficient of the parity part
  being $\pm2^{\sum_\varsigma(\lvert Y_\varsigma\rvert-1)_+}$ and the
  factors $\prod_{\mathfrak p\in Y_\varsigma}z_{\mathfrak p}(\mathfrak r)$
  joining those of $\mathcal M$. Discard the tuples with
  $\sum_\varsigma\lvert Y_\varsigma\rvert>Y_{\max}$, which is the cap
  (K2). Such a tuple contributes the product of: the parity coefficient,
  which by \cref{enc:parity} is a multiple of
  $2^{\sum_\varsigma\lvert Y_\varsigma\rvert-n_{\rm rw}}$ and hence of
  $2^{Y_{\max}+1-n_{\rm rw}}=2^{H'_{\mathfrak b}+Q'+1}$, the exponent being
  nonnegative; the rational $\prod_e\Delta_{\rho_e}$, whose denominator
  divides $2^{Q'}$ by step~(2); and integers, namely $\pm1$, the values
  $z_{\mathfrak p}(\mathfrak r)$ and $t_{\mathfrak r,\mathfrak f,T}$. So it
  is an integer multiple of $2^{H'_{\mathfrak b}+1}$, and so is the
  discarded part. This is the one place where the term $Q'$ of $Y_{\max}$
  is used, and the one place where the order of (2) and (3) matters.

  \emph{(4) Transcripts.} Fix a tuple that survives (K2) and let
  $\mathrm{Req}=\mathcal M\cup\bigcup_\varsigma Y_\varsigma$ be its set of
  requested positions. Every $z_{\mathfrak p}(\mathfrak r)$ with $\mathfrak
  p\in\mathrm{Req}$ occurs in the tuple at least once, and $z_{\mathfrak
  p}(\mathfrak r)^2=z_{\mathfrak p}(\mathfrak r)$ as $z_{\mathfrak
  p}(\mathfrak r)\in\bits$, so the product of these factors is
  $\prod_{\mathfrak p\in\mathrm{Req}}z_{\mathfrak p}(\mathfrak r)$. By
  \cref{enc:transcript}, $z_{\mathfrak p}(\mathfrak r)$ is the number of
  locally consistent transcripts of $P_{\mathfrak p}$ all of whose prefix
  tests hold, so this product is the number of tuples of one locally
  consistent transcript per requested position all of whose prefix tests
  hold. Replacing it by the sum, over the tuples of locally consistent
  transcripts, of the product of their prefix tests is therefore exact.
  Here $\lvert\mathrm{Req}\rvert\le\lvert\mathcal
  M\rvert+\sum_\varsigma\lvert Y_\varsigma\rvert\le k_*-1+Y_{\max}
  =q_{\max}$, and a term now has at most $q_{\max}\cdot2c_0(h+1)=M_{\rm
  pf}$ prefix tests, each of two words of width at least $1$, by
  \cref{enc:transcript}.

  \emph{(5) The second truncation.} The sum is now over the tuples
  $(\mathfrak r,\mathfrak f,T,\mathcal M,\allowbreak(\rho_e),\allowbreak(Y_\varsigma),\allowbreak
  (\text{transcripts}))$, with the prefix tests as its tests and
  everything else in the coefficients. There are at most $2^{H_{\mathfrak
  b}}$ triples with their mark sets as in step~(1); for a spanning tree
  with $k\le M_{\rm tr}$ non-tree edges, at most $\binom{R_{\rm
  tr}}k\le2^{R_{\rm tr}}$ tuples of positive grades with sum at most
  $R_{\rm tr}$; at most $\binom{L_{\max}+Y_{\max}}{Y_{\max}}\le
  (e(L_{\max}+Y_{\max})/Y_{\max})^{Y_{\max}}$ choices $(Y_\varsigma)$,
  as such a choice is a set of at most $Y_{\max}$ of the $L_{\rm rows}$
  pairs $(\varsigma,\mathfrak p)$ with $\mathfrak p\in\varsigma$,
  $\sum_{j\le Y_{\max}}\binom{L_{\rm rows}}j\le\binom{L_{\rm
  rows}+Y_{\max}}{Y_{\max}}$ by Vandermonde's identity, and $\binom{L+Y}{Y}$
  is nondecreasing in $L$ and in $Y$, with $L_{\rm rows}\le L_{\max}$; and at most
  $2^{q_{\max}(c_{\rm tr}\lambda+1)}$ tuples of transcripts, as a
  transcript of $P_{\mathfrak p}$ has at most $c_{\rm tr}\lambda$ bits and
  there are at most $q_{\max}$ requested positions. A coefficient is at
  most $2^{Y_{\max}}$ (the parity coefficient) times $1$ (step~(2)) times
  $2^{\mu'}$ in absolute value. Multiplying, the $\ell_1$-norm is at most
  \[
    2^{H'_{\mathfrak b}+R_{\rm tr}+\lceil Y_{\max}\log(e(L_{\max}
      +Y_{\max})/Y_{\max})\rceil+Y_{\max}+q_{\max}(c_{\rm
    tr}\lambda+1)}\le2^{H_{\rm pf}},
  \]
  the stated $H_{\rm pf}$ being larger by $R_{\rm tr}+M_{\rm
  tr}(\lambda_\nu^G+3)+Y_{\max}$. By \cref{lem:truncation} with $H_1=H_{\rm
  pf}$ and $M=M_{\rm pf}$, the truncation of the prefix tests at grade
  $R_{\rm pf}=2(H_{\rm pf}+4M_{\rm pf}+4)$, which is the cap (K3), changes
  the value by at most $1/16$. A prefix test on an operand that does not
  exist is false (\cref{enc:def-transcript}) and is not a test of two
  words; its terms $\Delta_\rho$ are all taken to be $0$, which sum to the
  test and satisfy $\lvert\Delta_\rho\rvert\le2^{1-\rho}$, the only
  properties of the terms that the proof of \cref{lem:truncation} uses, so
  that lemma applies unchanged; and its codes fail the check (H) of
  \cref{tab:enc-G}, so in step~(6)
  they contribute $0$, like its terms, and the replacement stays exact.

  \emph{(6) Codes.} Replace every retained $\Delta_{\rho}$, of a tree test
  or of a prefix test, by the sum over the codes of grade $\rho$, which is
  exact by \cref{enc:trunc-codes}~(b), and multiply out. The tuples obtained,
  with their codes, are exactly the final terms of \cref{enc:def-terms}
  together with those whose $t_{\mathfrak r,\mathfrak f,T}$ vanishes
  because $(\mathfrak f,T)$ is not pin-consistent or $F(\mathfrak f,T)\ne
  F$, which contribute $0$. For a final term, $t_{\mathfrak r,\mathfrak
  f,T}=\varpi_A(\mathfrak f)$, and $\varpi_A(\mathfrak f)$ times the
  product of the evaluation checks is $\varpi_A(\mathfrak f)$ if the term
  is valid and $0$ otherwise, as $\varpi(\mathfrak f)\in\bits$. Collecting
  the valid final terms by case gives
  $\sum_{(\sigma,E)}\sigma2^{-E}N_{\sigma,E}(A)$.

  \emph{Rounding.} By (2), (3), (5), this sum differs by at most
  $1/16+1/16=1/8$ from an integer $I$ with $I\equiv S_{\mathfrak
  b,F}(A)\pmod{2^{H'_{\mathfrak b}+1}}$. As $1/8<1/2$, rounding gives $I$,
  and $I\bmod2^{H'_{\mathfrak b}+1}=S_{\mathfrak b,F}(A)$ by
  \eqref{enc:eq-Sbound}.

  \emph{Bounds.} A case has $E\ge-Y_{\max}$, as only the parity
  coefficients exceed $1$ in absolute value, of product at most
  $2^{Y_{\max}}$ by (K2). A final term has at most $q_{\max}$ requested
  positions (step~(4)) and transcripts of at most $q_{\max}c_{\rm
  tr}\lambda$ bits. \Cref{enc:trunc-codes}~(b), for the tree codes with
  $R'=R_{\rm tr}$ and at most $M_{\rm tr}$ tests with
  $\lambda_e=\lambda_\nu^G$, and for the prefix codes with $R'=R_{\rm pf}$
  and at most $M_{\rm pf}$ tests with $\sum_e\lambda_e\le q_{\max}c_{\rm
  tr}\lambda$ (\cref{enc:transcript}), gives: denominator exponents of
  total at most $Q'+R_{\rm pf}+q_{\max}c_{\rm tr}\lambda=E_G$; tree
  codes of at most $2R_{\rm tr}+M_{\rm tr}(3\lambda_\nu^G+1)$ bits and
  prefix codes of at most $2R_{\rm pf}+3q_{\max}c_{\rm tr}\lambda+M_{\rm
  pf}$; and at most $2^{3R_{\rm tr}+M_{\rm tr}(2\lambda_\nu^G+1)}$ and
  $2^{3R_{\rm pf}+2q_{\max}c_{\rm tr}\lambda+M_{\rm pf}}$ choices of grades
  and codes. By \cref{enc:codes}, a single tree code has at most
  $6w_\nu^G$ bits and a single prefix code at most $6\max\{w_h,D\}$, the
  largest width of a prefix test; with $w_\nu^G=O(\ell)$,
  $w_h=O(4^h\lambda)=O(\lambda^3)$ and $D=O(\ell)$, these are the stated
  orders. Multiplying these numbers of choices by $2^{H_{\mathfrak b}}$
  (step~(1)) and by the numbers of choices $(Y_\varsigma)$ and of
  transcripts (step~(5)), and using $0\le\varpi_A(\mathfrak f)<2^{\mu'}$
  and $H_{\rm pf}\ge H'_{\mathfrak b}+R_{\rm tr}+\lceil
  Y_{\max}\log(e(L_{\max}+Y_{\max})/Y_{\max})\rceil+q_{\max}(c_{\rm
  tr}\lambda+1)$, gives $0\le N_{\sigma,E}(A)<2^{K_G}$.
\end{proof}

\begin{lemma}[trial counts]\label{enc:trial-sum}
  For every set $\mathcal S$ of at most $n_{\rm rw}$ rows of at most $\lceil
  M_0/k_*\rceil$ positions each and with loads at most $\mathrm{ld}_{\max}$
  (as in every set evaluated by \cref{enc:rows}), $C(\mathcal S)=\bigl\lfloor\sum_{(\sigma,E)}
  \sigma2^{-E}N^{\rm tr}_{\sigma,E}\bigr\rceil
  \bmod2^{H_{\mathfrak b}+1}$. Every case has $-Y^0_{\max}\le
  E\le E^0_G$, $0\le N^{\rm tr}_{\sigma,E}<
  2^{K^0_G}$, and a trial term has at most $q^0_{\max}$ requested
  positions and transcripts and prefix codes within the bounds of
  \cref{enc:final-sum} at $\mu'=0$.
\end{lemma}

\begin{proof}
  Write $Y^{\rm tr}=Y^{\rm tr}(\mathcal S)=H_{\mathfrak b}+\lvert\mathcal
  S\rvert$ and $q^{\rm tr}=k_*+Y^{\rm tr}$, the largest number of
  requested positions of a trial term, and $L(\mathcal S)=
  \sum_{\varsigma\in\mathcal S}\lvert\varsigma\rvert\le L_{\max}$. As
  $\lvert\mathcal S\rvert\le n_{\rm rw}$ and $Q'^0\ge R^0_{\rm tr}\ge8$, we
  have $Y^{\rm tr}\le Y^0_{\max}-Q'^0$ and $q^{\rm tr}\le
  k_*-1+Y^0_{\max}=q^0_{\max}$. The proof is that of \cref{enc:final-sum}
  with the following changes.

  In step~(1), there is no $(\mathfrak f,T)$ and no tree test, and the
  second identity of \cref{enc:marks} gives, for every $\mathfrak r$,
  \[
    \binom{\lvert z(\mathfrak r)\rvert}{k_*}=\sum_{\lvert\mathcal
    M\rvert=k_*}\ \prod_{\mathfrak p\in\mathcal M}z_{\mathfrak p}(\mathfrak
    r),
  \]
  so $C(\mathcal S)$ is the sum over $\mathfrak r\in\mathcal R_{\mathfrak
  b}$ and the mark sets of size $k_*$, with sign $+1$, of the row
  indicators of $\mathcal S$ times $\prod_{\mathfrak p\in\mathcal
  M}z_{\mathfrak p}(\mathfrak r)$. Its $\ell_1$-norm is at most
  $2^{H_{\rm rec}}\binom{M_0}{k_*}\le2^{H_{\mathfrak b}}$. Step~(2) is void
  and every retained product is empty. In step~(3), discard the tuples
  with $\sum_\varsigma\lvert Y_\varsigma\rvert>Y^{\rm tr}$ (trial (K2));
  the parity coefficient of a discarded tuple is a multiple of
  $2^{\sum_\varsigma\lvert Y_\varsigma\rvert-\lvert\mathcal S\rvert}$ and
  hence of $2^{Y^{\rm tr}+1-\lvert\mathcal S\rvert}=2^{H_{\mathfrak b}+1}$,
  and the other factors are integers, so the discarded part is a multiple
  of $2^{H_{\mathfrak b}+1}$. Step~(4) is unchanged, with at most $q^{\rm
  tr}\le q^0_{\max}$ requested positions and so at most $M^0_{\rm pf}$
  prefix tests per term. In step~(5), the $\ell_1$-norm is at most the
  product of $2^{H_{\mathfrak b}}$, of at most $\binom{L(\mathcal
  S)+Y^{\rm tr}}{Y^{\rm tr}}\le\binom{L_{\max}+Y^0_{\max}}{Y^0_{\max}}$
  choices $(Y_\varsigma)$ (monotonicity in both arguments), of the parity
  coefficients, at most $2^{Y^{\rm tr}}\le2^{Y^0_{\max}}$, and of at most
  $2^{q^{\rm tr}(c_{\rm tr}\lambda+1)}\le2^{q^0_{\max}(c_{\rm
  tr}\lambda+1)}$ tuples of transcripts; this is at most $2^{H^0_{\rm
  pf}}$, the value of $H_{\rm pf}$ at $\mu'=0$ being larger. By
  \cref{lem:truncation} with $H_1=H^0_{\rm pf}$ and $M=M^0_{\rm pf}$, the
  truncation at grade $R^0_{\rm pf}$, the trial (K3), changes the value by
  at most $1/16$. Step~(6) gives the valid trial terms by case. Steps~(3)
  to (6) use only the hypotheses on $\mathcal S$. Only one truncation
  occurs, so the total error is at most $1/16$. Finally $0\le C(\mathcal S)\le2^{H_{\mathfrak b}}<2^{H_{\mathfrak
  b}+1}$ by \cref{enc:def-rows}, so rounding and reducing modulo
  $2^{H_{\mathfrak b}+1}$ recovers $C(\mathcal S)$.

  The bounds are those of the proof of \cref{enc:final-sum} with
  $q^0_{\max}$, $Y^0_{\max}$, $M^0_{\rm pf}$, $R^0_{\rm pf}$ and no tree
  codes: a case has $-E\le Y^{\rm tr}\le Y^0_{\max}$ and
  $E\le R^0_{\rm pf}+q^0_{\max}c_{\rm tr}\lambda\le E^0_G$,
  and the count of the trial terms, made as there, is below
  $2^{K^0_G}$.
\end{proof}

\paragraph{G.3: the instances.}

Two facts on the parameters are used throughout G.3. First,
$4^{\bar h}\le2^h<4\lambda+2$, as $\bar h=\lfloor h/2\rfloor$. Second,
\begin{equation}\label{enc:eq-Pc}
  \lambda=O(P_{\bar h})\quad\text{and}\quad4^h=O(\lambda P_{\bar h})
  \qquad\text{for }\lambda\ge2.
\end{equation}
Indeed, $\log P_{\bar h}=\sum_{j<\bar h}(2^j+j+1)\ge2^{\bar h}-1$. As $h(h+1)/2\le2^h$
for every $h\ge0$ (by induction, using $h+1\le2^h$ for $h\ge1$), $\log
P_h=2^h-1+h(h+1)/2<2^{h+1}$, so $P_h\ge\ell^2$ gives $2^h>\log\ell\ge
\lambda-2$, as $\lambda=\lceil\log(2\ell)\rceil\le\log\ell+2$. With $\bar h\ge
(h-1)/2$ this gives $\log P_{\bar h}\ge2^{(h-1)/2}-1\ge\sqrt{(\lambda-2)/2}-1$,
and $\lambda2^{1-\sqrt{(\lambda-2)/2}}$ is bounded on $\lambda\ge2$, as it
is continuous and tends to $0$. Then $4^h<(4\lambda+2)^2=O(\lambda
P_{\bar h})$. Here $\lambda\ge2$ holds as $\lambda(S)\ge2$ for every
$S\ge1$.

\begin{definition}[cells, blocks]\label{enc:def-blocks}
  Fix $\mathfrak b$. The \emph{cells} are: a \emph{task cell} $\delta_v$
  for every task $v$, which holds the anchor $v^\circ$, the fields of the
  order record at $v$, the hosted ports of $v$ with their fields, the
  array fields of $v$ (\cref{enc:paths}) and the instruction lists of $v$
  (\emph{Routing} below); a \emph{port cell} for every permanent port; a
  constraint cell $\delta_c$ for every constraint $c$ of $\cI_1$ that is
  not a comparison; a test cell $\delta_u$ for every $u\in U$; a \emph{row
  cell} $\delta_\varsigma$ for every $\varsigma\in\mathcal S_{\mathfrak
  b}$; and a \emph{position cell} $\delta_{\mathfrak p}$ for every position
  $\mathfrak p\in G_0^{\mathfrak b}$. As $M_0\le n\Delta_{\rm s}$
  (\cref{enc:strip}~(iii)), $r'=O(N)$ and $n_{\rm rw}=3(H_{\mathfrak
  b}+2)=O(N\lambda)$, there are $O(N\ell^2+N\lambda)$ cells. Every field
  of a final term (\cref{enc:def-terms}) and every computed field of
  \cref{tab:enc-G} is placed at a cell by \cref{tab:enc-G}. Each of the six
  cell sorts above is split, in a fixed order, into $J=\lceil
  N^{1/4}\rceil$ parts whose sizes differ by at most one, and the block
  $\Xi_g$ is the union of the $g$-th parts, of $O(N^{3/4}\ell^2)$ cells.
  \emph{Inactive potential vertices:} the ports hosted at $\delta_v$ are
  the ports at $v$ of the retained arcs issued at $v$ (read from the
  record fields at $v$) and one port for every \emph{edge} link that
  $\delta_v$ receives; every other potential vertex of $V^{\rm
  pot}(\mathfrak b)$ at $v$ carries no field, no record, no assembly data
  and no link (its slot holds the value \emph{absent}). Likewise the fields
  of level $i$ are absent at tasks outside $V_i(\mathfrak r)$ (D7), the
  second segments of the arrays at tasks outside $V_{\bar h}(\mathfrak r)$, the
  transcript and prefix codes at a position that is not requested, every
  instruction list that receives no instruction, and every field of an
  entry of a list or array after its end. A potential link joins two
  distinct cells; pointers, records and instructions between two vertices
  of one task cell are read by the check of that cell directly.
\end{definition}

\paragraph{Routing.}
Let $\mathfrak r\in\mathcal R_{\mathfrak b}$ and let $\mathfrak p=(u_0,v_0)$
be a requested position whose cell holds a transcript $\mathfrak q$ of
$P_{\mathfrak p}$ and codes for its prefix tests. By \cref{enc:checkprog},
every step of $P_{\mathfrak p}$ names its home as a pair $(\mathrm{tl},j)$
or $(\mathrm{hd},j)$, which stands for the task $\mathrm{tl}_j(u_0)$ or
$\mathrm{hd}_j(v_0)$ of $\mathfrak r$, and its operands by descriptors
evaluated there; operands
without home are functions of $\mathfrak b$ and $\mathfrak p$ and are read
at $\delta_{\mathfrak p}$. An \emph{instruction} is a tuple (side, level
$j$, kind, descriptor, content), where the kind is a scalar read, a half or
an evaluation check, and the content is the claimed value, the index and
the claimed bit, or the length of the prefix and its code. Every scalar
read, half and evaluation check of a prefix code of $\mathfrak q$ whose operand has
a home gives one instruction, written in a self-delimiting form. A transcript has at
most $c_0(h+1)$ steps (\cref{enc:checkprog}), and a step gives at most $9$
instructions (a scalar read one; a list search, for a gap, the read of
  the length of the list and at most two comparisons, for a hit one
  comparison; a claimed equality two evaluation checks; a claimed first
difference two halves and at most two evaluation checks), so a
transcript gives at most $9c_0(h+1)$ instructions, of at most $c_I\lambda$
bits besides the codes, for a constant $c_I$, by the bounds $O(\lambda)$ on
outcomes and on descriptors of \cref{enc:checkprog} and
$(h+1)\log(h+2)=O(\lambda)$. Every prefix code occurs in at most two instructions. The
instructions travel as follows.
\begin{itemize}
  \item \emph{Base links.} $\delta_{\mathfrak p}$ sends the instructions of
    side $\mathrm{tl}$ to $\delta_{u_0}$ and those of side $\mathrm{hd}$ to
    $\delta_{v_0}$ ($u_0\ne v_0$, as $G_0^{\mathfrak b}$ has no loops), each
    as the concatenation in the order of $\mathfrak q$.
  \item \emph{At a base task $x$.} Instructions of level $0$ are checked at
    $x$. For $1\le j\le \bar h$, the instructions of side $\mathsf s$ and level $j$
    received on base links form the list $L^\mathsf s_j(x)$, sent with the
    array link of type $(\mathsf s,j)$ to the entry $a^\mathsf s_j(x)$; those of
    level $j>\bar h$ form the list $L^\mathsf s_{\rm jn}(x)$, sent with the
    \emph{junction link} of side $\mathsf s$ to $a^\mathsf s_{\bar h}(x)$ (with
    $a^\mathsf s_0(x)=x$, so for $\bar h=0$ the junction is $x$ itself).
  \item \emph{At a junction $w\in V_{\bar h}(\mathfrak r)$.} For $\bar h<j\le h$, the
    instructions of side $\mathsf s$ and level $j$ received on junction links
    (and, if $\bar h=0$, on base links) form the list $L'^\mathsf s_j(w)$, sent with
    the array link of type $(\mathsf s,j)$ of the second segment to
    $b^\mathsf s_j(w)$.
\end{itemize}
Lists are concatenations in a fixed order of the incoming links. Where a
target is the cell itself, no link is used and the cell keeps the list. A
cell that receives an instruction as its home (on a base link for level
$0$, on an array link of type $(\mathsf s,j)$) checks it on its own fields of
level $j$ and on $\mathfrak b$.

\begin{lemma}[prepared arrays]\label{enc:paths}
  The \emph{array fields} are, at every task $v$, the first segments
  $(a^{\rm hd}_j(v))_{1\le j\le \bar h}$ and $(a^{\rm tl}_j(v))_{1\le j\le \bar h}$
  and, at every $v\in V_{\bar h}(\mathfrak r)$, the second segments
  $(b^{\rm hd}_j(v))_{\bar h<j\le h}$ and $(b^{\rm tl}_j(v))_{\bar h<j\le h}$, each
  entry of level $j$ null or an index in $\mathrm{Ball}_{4^j}(v)$; we set
  $a^\mathsf s_0(v)=v$ and $b^\mathsf s_{\bar h}(v)=v$. The \emph{array checks} are:
  \begin{enumerate}[label=(L\arabic*)]
    \item at $v$: $a^{\rm hd}_1(v)$ is $\mathrm{own}_0(v)$ and $a^{\rm
      tl}_1(v)$ is $v$ if $\mathrm{sel}_0(v)=1$ and $\mathrm{thr}_0(v)$
      otherwise (if $\bar h\ge1$); at $v\in V_{\bar h}(\mathfrak r)$, likewise
      $b^\mathsf s_{\bar h+1}(v)$ from the fields of level $\bar h$ at $v$ (if $\bar h<h$); a
      missing field gives null;
    \item an entry after a null entry is null;
    \item for every non-null entry $x=a^\mathsf s_j(v)$ with $1\le j<\bar h$, the
      array link of type $(\mathsf s,j)$ from $\delta_v$ to $\delta_x$ (no link
      if $x=v$, and then $\delta_v$ makes the check below itself) also carries $a^\mathsf s_{j+1}(v)$, and $\delta_x$ checks that
      it is $\mathrm{own}_j(x)$ if $\mathsf s=\mathrm{hd}$, and $x$ if
      $\mathrm{sel}_j(x)=1$ and $\mathrm{thr}_j(x)$ otherwise if
      $\mathsf s=\mathrm{tl}$, a missing field giving null; likewise for the
      entries $b^\mathsf s_j(v)$, $\bar h<j<h$;
    \item the second segments are present exactly at the tasks of
      $V_{\bar h}(\mathfrak r)$;
  \end{enumerate}
  and the \emph{routing checks} are: (L5) every instruction list is the
  concatenation of the received instructions described in \emph{Routing},
  and a nonempty list has a non-null target.
  \begin{enumerate}[label=(\roman*)]
    \item For every $\mathfrak r\in\mathcal R_{\mathfrak b}$, exactly one
      value of the array fields passes (L1)--(L4), namely
      $a^{\rm hd}_j(v)=\mathrm{hd}_j(v)$, $a^{\rm tl}_j(v)=\mathrm{tl}_j(v)$,
      and $b^{\rm hd}_j(v)$, $b^{\rm tl}_j(v)$ the entries of level $j$ of
      the head and tail paths of \cref{enc:def-paths} started at level $\bar h$
      from $v$; it does not depend on transcripts, codes or requests. For
      every $v$ and $j>\bar h$, $\mathrm{hd}_j(v)=b^{\rm hd}_j(\mathrm{hd}_{\bar h}(v))$
      and $\mathrm{tl}_j(v)=b^{\rm tl}_j(\mathrm{tl}_{\bar h}(v))$ if
      $\mathrm{hd}_{\bar h}(v)$, respectively $\mathrm{tl}_{\bar h}(v)$, is not null, and
      then it lies in $V_{\bar h}(\mathfrak r)$. Every non-null entry of level $j$
      lies at distance less than $4^j$ from the task of its segment start.
    \item The array fields and the ranks of the array and junction links
      take $O(n\lambda4^{\bar h}+(n/P_{\bar h})\lambda4^h+(n+J^2)(h+1))=O(N\lambda^2)$
      bits, and the array and junction links carry at most
      $O(n\lambda4^{\bar h}+(n/P_{\bar h})\lambda4^h)=O(N\lambda^2)$ bits of entries.
    \item Let the array fields be as in (i), and let $\mathfrak q$ be a transcript
      of $P_{\mathfrak p}$, $\mathfrak p=(u_0,v_0)$, whose scalar reads at
      homes are correct. Then every instruction of $\mathfrak q$ of side
      $\mathrm{tl}$ and level $j$ has a non-null home $\mathrm{tl}_j(u_0)$,
      and the routing delivers it there over at most three links: the base
      link, then the array link if $1\le j\le \bar h$, or the junction link and
      an array link of the second segment if $j>\bar h$ (no link where a target
      is the current cell); likewise for side $\mathrm{hd}$ and
      $\mathrm{hd}_j(v_0)$. Given the array fields and the transcripts,
      exactly one value of the instruction lists passes (L5). The
      instructions of a final term have at most
      $q_{\max}c_I\lambda+2b_{\rm pf}=O(N\lambda^2+\lambda\mu')$ bits in all, with $b_{\rm pf}$ the
      bound on the prefix codes of \eqref{enc:eq-bpf}.
  \end{enumerate}
\end{lemma}

Here, by \cref{enc:trunc-codes}~(b), codes of total grade at most $R_{\rm pf}$ for at
most $M_{\rm pf}$ tests whose parameters $\lambda_e$ sum to at most $q_{\max}c_{\rm tr}\lambda$ have at
most
\begin{equation}\label{enc:eq-bpf}
  b_{\rm pf}=2R_{\rm pf}+3q_{\max}c_{\rm tr}\lambda+M_{\rm pf}
  =O(N\lambda^2+\lambda\mu')
\end{equation}
bits (\cref{enc:final-sum}). Bounding each test separately by its width $w_{\max}=\max\{w_h,D\}$ would give $M_{\rm pf}(3\lceil\log(2w_{\max})\rceil+1)$ in place of the middle term, which is larger by a factor of order $h$, as $\log w_{\max}=\Theta(\lambda)$; and likewise the tree codes have at most $b_{\rm tr}=2R_{\rm tr}+M_{\rm
tr}(3\lambda_\nu^G+1)=O(N\lambda+\mu')$ bits (\cref{enc:final-sum}).

\begin{proof}
  (i) By \cref{enc:def-paths}, $\mathrm{hd}_{j+1}(v)=\mathrm{own}_j(
  \mathrm{hd}_j(v))$, and $\mathrm{tl}_{j+1}(u)$ is $\mathrm{tl}_j(u)$ if
  $\mathrm{sel}_j(\mathrm{tl}_j(u))=1$ and $\mathrm{thr}_j(\mathrm{tl}_j(u))$
  otherwise, a missing field or a null argument giving null. The value in
  the statement passes (L1)--(L4): (L1) is the step from level $0$ (or $\bar h$),
  (L2) is the persistence of null, (L3) is the step from level $j$ to
  $j+1$ read at the task of level $j$, and (L4) is the definition. For
  uniqueness, let array fields pass (L1)--(L4); we show by induction on $j$
  that $a^\mathsf s_j(v)$ is the entry of level $j$ of the path of side
  $\mathsf s$ from $v$. For $j=1$ this is (L1). If it holds for $j<\bar h$ and the
  entry $x$ of level $j$ is null, then (L2) makes $a^\mathsf s_{j+1}(v)$ null,
  which is the path's entry; otherwise (L3), read at $x$ on the fields of
  $\mathfrak r$ at $x$, makes $a^\mathsf s_{j+1}(v)$ the path's step from $x$.
  The second segments are present exactly where (L4) says and are fixed in
  the same way from $b^\mathsf s_{\bar h}(v)=v$. The checks read only fields of
  $\mathfrak r$ and the array fields, so the value does not depend on
  transcripts, codes or requests. The recursions are the same at every
  level, so the path of side $\mathsf s$ from $v$ continues after level $\bar h$ as
  the path started at level $\bar h$ from its entry of level $\bar h$. That entry,
  if not null and $\bar h\ge1$, lies in $V_{\bar h}(\mathfrak r)$: for the head it is
  an owner of level $\bar h-1$, and for the tail it is a task of level $\bar h-1$
  with $\mathrm{sel}_{\bar h-1}=1$ or a threshold of level $\bar h-1$, which is an
  owner by (D3); owners are selected by (D1), and the selected tasks of
  level $\bar h-1$ form $V_{\bar h}(\mathfrak r)$. The distances are
  \cref{enc:scan-exact}~(iii).

  (ii) By \cref{enc:locality}~(i), $\lvert\mathrm{Ball}_{4^j}(v)\rvert\le
  (2\Delta_{\rm s}+1)^{4^j}$, so an entry of level $j$ takes at most
  $4^j\log(2\Delta_{\rm s}+1)+1$ bits, and $\log(2\Delta_{\rm s}+1)\le2\log\ell+2\le2\lambda$.
  The first segments take at most $2n\sum_{j\le \bar h}(4^j\log(2\Delta_{\rm s}+1)+1)
  =O(n\lambda4^{\bar h})$ bits and the second segments, at the at most $n/P_{\bar h}$
  tasks of $V_{\bar h}(\mathfrak r)$ (\cref{enc:scan-exact}~(iii)),
  $O((n/P_{\bar h})\lambda4^h)$; the entries carried by array links are among
  these. An array link of type $(\mathsf s,j)$ is used by at most one task
  per segment, so at most $n$ of them for $j\le \bar h$ and at most $n/P_{\bar h}$ for
  $j>\bar h$; at most $2n$ junction links are used; and a type with
  targets at distance less than $4^j$ has at most $n(2\Delta_{\rm s}+1)^{4^j}$
  potential links. By \cref{enc:messages}, the ranks of a type with
  $\mathrm{cnt}$ used links among $\mathrm{pot}$ potential ones take
  $\mathrm{cnt}\log(e\,\mathrm{pot}/\mathrm{cnt})+J(J-1)\le
  \mathrm{cnt}\log(en/\mathrm{cnt})+\mathrm{cnt}\,4^j\log(2\Delta_{\rm s}+1)+J^2$
  bits. As $x\log(en/x)$ is increasing for $0<x\le n$, the first term is at
  most $n\log e$, and at most $(n/P_{\bar h})\log(eP_{\bar h})\le n\log e$ for $j>\bar h$. Summing
  over the $2(h+1)+2$ types gives the bound. Finally, $4^{\bar h}\le2^h=O(\lambda)$
  and $4^h/P_{\bar h}=O(\lambda)$ by \eqref{enc:eq-Pc}, $h=O(\log(2\lambda))$
  and $J^2=O(N^{1/2})$, so the total is $O(N\lambda^2)$.

  (iii) By \cref{enc:checkprog}, a step with an operand of home
  $(\mathrm{tl},j)$, $j\ge1$, is reached only after scalar reads with home
  $(\mathrm{tl},j-1)$ whose outcomes imply that $\mathrm{tl}_j(u_0)$ is not
  null; as these reads are correct, by induction on $j$ every named home
  is a task. The base link takes an instruction of side
  $\mathrm{tl}$ to $\delta_{u_0}$, the home if $j=0$. If $1\le j\le \bar h$,
  the array link of type $(\mathrm{tl},j)$ goes to $a^{\rm tl}_j(u_0)=
  \mathrm{tl}_j(u_0)$ by (i). If $j>\bar h$, the junction link goes to
  $w=\mathrm{tl}_{\bar h}(u_0)$, which is not null as $\mathrm{tl}_j(u_0)$ is not,
  and lies in $V_{\bar h}(\mathfrak r)$, and the array link of type
  $(\mathrm{tl},j)$ of its second segment goes to $b^{\rm tl}_j(w)=
  \mathrm{tl}_j(u_0)$ by (i). The head side is the same. So every list
  of (L5) is nonempty only if its target is not null, and (L5) fixes every
  list as a function of the transcripts and the array fields. By the count
  before the lemma, a transcript gives at most
  $c_I\lambda$ bits of instructions
  besides codes, and every prefix code occurs in at most two instructions;
  a final term has at most $q_{\max}$ requested positions and prefix codes
  of at most $b_{\rm pf}$ bits in all. As $q_{\max}=O(N\lambda+\mu')$
  (\cref{enc:final-sum}), the total is $O(N\lambda^2+\lambda\mu')$.
\end{proof}

\begin{lemma}[weighted assembly]\label{enc:assembly}
  Let $\mathfrak r\in\mathcal R_{\mathfrak b}$ and $\Gamma=\Gamma(\mathfrak
  b,\mathfrak r)$ with the vertex weights of \cref{enc:def-copy}, of total
  $m(\Gamma)\le m_{\rm tot}$. Then \cref{enc:assembly-fixed} holds for
  $\Gamma$ with $\ell_0=1$, so every depth is kept, $\mathrm{Fr}(S)$ is the
  split of $S$, of at most $4$ elements, $\mathfrak
  d=\lfloor\log_2B_e\rfloor+1$ and $\sum_k2^k\mathrm{cnt}_k\le4\mathfrak
  d\,m_{\rm tot}$. For every $k$, the number of pairs $(v,p)$ of potential
  vertices with $m(v)<2^k$ that are joined by a path of total weight less
  than $2^{k+1}$ in the graph $\Gamma^{\rm pot}(\mathfrak b)$ defined below
  is at most $\mathrm{pot}_k=(n+2r')2^{c_a2^k\lambda}$ for a constant
  $c_a$; by \cref{enc:assembly-fixed}~(d), every pointer $(p,k)$ of a vertex
  $v$ gives such a pair. The graph $\Gamma^{\rm pot}(\mathfrak b)$ has the vertex set
  $V^{\rm pot}(\mathfrak b)$ and, for every task $v$, the copy edges of the
  path of $v^\circ$ and the permanent ports of $v$ in the fixed order, an
  edge from the last vertex of that path to every potential hosted port of
  $v$, and an edge between every two potential hosted ports of $v$; the
  item edges of the test pairs; an edge from every potential hosted port
  $(i,\rho,y,k,x)$ with $x\ne y$ to $(i,\rho,y,k,y)$; and the dummy edges.
  It is computed from $\mathfrak b$ and contains $\Gamma(\mathfrak
  b,\mathfrak r)$ for every $\mathfrak r\in\mathcal R_{\mathfrak b}$, as
  the issuer of a retained arc is one of its ends (\cref{enc:def-copy}).
\end{lemma}

\begin{proof}
  The first claim is \cref{enc:assembly-fixed}, as $\Gamma$ is connected
  and of maximum degree $3$ (\cref{enc:def-copy}).
  \emph{Universe.} By \cref{enc:def-copy}, a potential hosted port
  $(i,\rho,y,k,v)$ at a task $v$ is given by the level $i$, one of four
  rules $\rho$, the issuer $y\in\mathrm{Ball}_{2\cdot4^i}(v)$ and the local
  position $k\le t_i$; so, by \cref{enc:locality}~(i) and $\log t_i\le2^i+i+1\le3\cdot4^i$,
  there are at most $2^{c_p4^i\lambda}$ potential ports of weight $4^i$ at a
  task, for a constant $c_p\ge2$. The edges of $\Gamma^{\rm pot}(\mathfrak
  b)$ at a vertex $y$ are: copy edges to at most two vertices of the
  fixed path of its task and to potential hosted ports of the same task;
  item edges (a permanent port is joined to the
    port of the same test pair; as the issuer of a retained arc is one of
    its ends, a hosted port $(i,\rho,x',k,x)$ with $x\ne x'$ is joined only
    to the issuer's port $(i,\rho,x',k,x')$, and the issuer's port
    $(i,\rho,x,k,x)$ to ports $(i,\rho,x,k,x'')$ with
  $x''\in\mathrm{Ball}_{2\cdot4^i}(x)$, of weight $4^i$); and at most two
  dummy edges. So for every $y$ and every $\mu$, at most
  $2\cdot2^{c_p\mu\lambda}+5\le2^{(c_p+2)\mu\lambda}$ neighbours of $y$
  have weight $\mu$, as $2^{c_p\mu\lambda}\ge4$. A path $y_0,\dots,y_s$ of total weight less than
  $2^{k+1}$ is fixed by $y_0$, the sequence of the vertex weights of
  $y_1,\dots,y_s$, a sequence of positive integers of sum less than
  $2^{k+1}$, of which there are fewer than $2^{2^{k+1}}$, and the choices
  of the $y_i$, at most $2^{(c_p+2)2^{k+1}\lambda}$ in all. The vertices of
  weight less than $2^k$ are the $n$ anchors, the $2r'$ permanent ports and
  at most $n\sum_{4^i<2^k}2^{c_p4^i\lambda}\le n2^{c_p2^k\lambda+1}$ hosted
  ports. Multiplying, the number of pairs is at most
  $(n+2r')2^{c_p2^k\lambda+2+2^{k+1}+(c_p+2)2^{k+1}\lambda}\le
  (n+2r')2^{c_a2^k\lambda}$ with $c_a=3c_p+8$, as $\lambda\ge2$.
\end{proof}

\paragraph{The local system of the general route.}
Fix $\mathfrak b$, its rows $\mathcal S_{\mathfrak b}$, a class $F$, a case
$(\sigma,E)$ and a candidate $\mathfrak X$ for the vertex weights of
\cref{enc:def-copy} and $B_e=\ell^2$, and write $\Gamma=\Gamma(\mathfrak
b,\mathfrak r)$ for $\mathfrak r\in\mathcal R_{\mathfrak b}$. The
\emph{record} $\mathrm{rec}_x$ of a vertex $x$ of $\Gamma$ is that of
Part~F plus one presence bit for each edge slot (copy edges to the previous
and to the next vertex, item edge; for an anchor, the two dummy edges),
except that the slot of the previous copy edge of a hosted port takes three
values: absent (never, for a vertex of $\Gamma$), the last vertex of the
fixed path of its task, or a hosted port; records have $r_0^G=O(\lambda)$
bits without codes and $r_{\max}^G=O(\ell)$ bits in all. The \emph{node
word} $E_v(S,(r_x)_x)$ is written as for the fixed graph, except that a
newly visited $y$, reached along $xy$, is followed by its \emph{name
relative to $x$}: empty if the slot fixes $y$ (the item partner of a port
  other than the issuer's, the anchor, a permanent port adjacent in the fixed
order, the last vertex of the fixed path, a dummy neighbour), and
otherwise, for a hosted port $y$ of level $i$ reached by a copy edge or by
the item edge from the issuer's port, its task, level, rule, issuer and
local position, written relative to the task of $x$ in at most $c_{\rm
id}m(y)\lambda$ bits for a constant $c_{\rm id}$, as the task and the
issuer are indices in balls of radius $2\cdot4^i$, of $O(4^i\lambda)$ bits
(\cref{enc:locality}~(i)), the rest takes $O(\log(h+1)+2^i)$ bits, and
$m(y)=4^i$. Whether a name is written is read from the slot of $x$ and, for
an item edge, from whether $x$ is the issuer's port; so $E_v$ is parsed
from $v$ on and, as the records determine which edges are present, is
injective; it has at most $\sum_{x\in S}(\lvert
r_x\rvert+3+c_{\rm id}m(x)\lambda)$ bits.

The copy path of a task $v$ joins its last permanent port, or $v^\circ$,
to its first hosted port, if any (\cref{enc:def-copy}); this edge depends
on $\mathfrak r$. If $v$ has a permanent port, the edge joins the port cell
$\delta'_v$ of the last one to $\delta_v$, and the \emph{copy} link
$\delta_v\to\delta'_v$ carries the name of the first hosted port relative
to $v$ (at most $c_{\rm id}4^i\lambda$ bits for level $i$; empty if there
is none), from which $\delta'_v$ reads the presence and the name of that
edge.

The local system $\mathcal L_{\mathfrak b,F,\mathfrak X}$ has the cells and
blocks of \cref{enc:def-blocks}; the fields and checks of
\cref{tab:enc-fields-F,tab:enc-checks-F} for $\Gamma$ (items the retained
  arcs and the test pairs, intervals $I^{\mathfrak b}_v$, vertex weights, and
\cref{enc:assembly} in (C5)--(C7)), with the records and node words above;
and the fields, checks and links of \cref{tab:enc-G,tab:enc-G-links}. A
task cell $\delta_v$ has one slot per potential vertex at $v$, holding
\emph{absent} or the fields of that vertex. The stored node $S_x$ ranges
over the sets of total weight at most $B_e$ containing $x$ and connected in
$\Gamma^{\rm pot}(\mathfrak b)$, with words of at most $r_{\max}^G$ bits
per vertex, and with $\lvert S_x\rvert\ge2$ if $a_x=1$; $\mathrm{ptr}_x$
over none and the pairs $(p,k)$ with $p\ne x$, $1\le
k\le\lfloor\log_2B_e\rfloor$, $(x,p)$ counted by $\mathrm{pot}_k$
(\cref{enc:assembly}) and $m(\mathrm{out}_x)<2^k$, the analogue of the condition $\lvert\mathrm{out}_v\rvert<2^k$ of Part F, which \cref{enc:tree-part}~(i) uses and which the canonical data satisfy by \cref{enc:assembly-fixed}~(d); an instruction list over the words of at most
$W_L=2^{c_L\lambda^3}$ bits; a transcript over the words of at most
$c_{\rm tr}\lambda$ bits; a code over the codes of its test. The additive
quantities are those of $\mathcal L_{F,\mathfrak X}$ (grade, denominator
  exponent and negative-sign indicator of every tree code, at the designated
end of its edge, and $F_x$ at the hosts), at position cells the mark bit
and these three quantities of the prefix codes, and at row cells $\lvert
Y_\varsigma\rvert$, $(\lvert Y_\varsigma\rvert-1)_+$ and $\lvert
Y_\varsigma\rvert\bmod2$. The output is $y_u=\one[\mathrm{oc}_u={<}]$ at
$\delta_u$.

Outer data $o'$ are \emph{admissible} if every channel count is at most
the number of its potential links and every length at most the count times
the largest payload of its type; for every block $g$, the counts on the
channels from $g$, summed over receiving blocks and types, and their
lengths are at most $W_G\lvert\Xi_g\rvert$, and likewise into $g$ (the
\emph{caps per block}); the counts and lengths of each kind sum to at most
the totals of \cref{tab:enc-G-links}; and the counts $\mathrm{cnt}_k$ of
the \emph{assembly}$_k$ links satisfy $\sum_k2^k\mathrm{cnt}_k\le4\mathfrak
d\,m_{\rm tot}$. A candidate is \emph{of bounded format} if it is of bounded
format in the sense of the local system of the fixed graph with the bound
$8m_{\rm tot}/B_e+1$ on the number of hosts, if its hosts have vertex weights at
most $\max\{B_e,4^h\}$, and if its hosts and terminals are potential
vertices of $V^{\rm pot}(\mathfrak b)$. An \emph{outer index} of class $(\mathfrak b,F)$
and case $(\sigma,E)$ is a pair $o=(\mathfrak X,o')$ of a
candidate of bounded format and admissible outer data of $\mathcal
L_{\mathfrak b,F,\mathfrak X}$. It is \emph{kept} if $\mathfrak X$ passes
(E) and the subtotals of $o'$ give: tree grades of total at most $R_{\rm
tr}$ (K1); $\sum_\varsigma\lvert Y_\varsigma\rvert\le Y_{\max}$ (K2);
prefix grades of total at most $R_{\rm pf}$ (K3); fewer than $k_*$ marks;
the case, that is, $E$ equal to the total exponents of the tree and prefix
codes minus $\sum_\varsigma(\lvert
Y_\varsigma\rvert-1)_+$, and $\sigma=(-1)^e$ with $e$ the number of marks plus
$\sum_\varsigma\lvert Y_\varsigma\rvert$ plus the numbers of negative tree
and prefix codes, all modulo~$2$; and total local free count
$F-F_{\rm ext}(\mathfrak X)$. We write $\mathcal Q_o=\mathcal
Q_{o'}(\mathcal L_{\mathfrak b,F,\mathfrak X})$.

For a set $\mathcal S$ of rows as in \cref{enc:trial-sum}, the \emph{trial
system} $\mathcal L^{\rm tr}_{\mathfrak b,\mathcal S}$ has the cells of
\cref{enc:def-blocks} with row cells for the rows of $\mathcal S$; it omits
the fields of $\mathfrak f$ and $T$, the tree codes, the ports, records and
assembly data, the links of kinds \emph{edge}, \emph{copy}, \emph{outcome}
and \emph{assembly}, and the outputs (so $U=\emptyset$ for it, and the cells
without fields have one local value). Its outer indices are its admissible
outer data $o$, with the totals of \cref{tab:enc-G-links} for the
numbers at $\mu'=0$ ($q^0_{\max}$, $Y^0_{\max}$, $R^0_{\rm pf}$ and the
$I_{\max}$ made from them); $o$ is \emph{kept} if its subtotals give the
trial caps of \cref{enc:def-terms}, $\sum_\varsigma\lvert Y_\varsigma\rvert
\le H_{\mathfrak b}+\lvert\mathcal S\rvert$ and prefix grades of total at
most $R^0_{\rm pf}$, exactly $k_*$ marks, and the case, now
with $\sigma=(-1)^e$ for $e$ the sum of $\lvert Y_\varsigma\rvert$ and the
number of negative prefix codes. We write $\mathcal Q^{\rm tr}_o$ for its
instance, which has no variables $y_u$.

\begin{table}[ht]
  \centering\small
  \begin{tabular}{@{}p{0.31\linewidth}p{0.12\linewidth}p{0.13\linewidth}p{0.36\linewidth}@{}}
    \toprule
    Field & Cell & Kind & Checks \\
    \midrule
    order record fields of $v$, certificates, copies
    (\cref{tab:enc-record}) & $\delta_v$ & primary &
    (D1)--(D7), with the \emph{record} links \\
    presence slot of every potential port at $v$ & $\delta_v$ & computed &
    (G0) a slot is present exactly for the ports at $v$ of the retained
    arcs issued at $v$ and for the received \emph{edge} links; an absent
    slot receives no assembly link, and a pointer between two slots of
    $\delta_v$ names a present slot; every potential vertex at $v$ that
    $\mathfrak X$ names as a host or a terminal is present \\
    fields of \cref{tab:enc-fields-F} at a present port & $\delta_v$ &
    primary (issuer's port); computed (other port) & (G0) the issuer's
    port of a retained arc sends its \emph{edge} link with the item's
    fields; (C1) at the issuer's port \\
    records, stored nodes, pointers, local free counts of the vertices of
    the cell & $\delta_v$, port cells & computed & (C5)--(C7) on
    $\Gamma(\mathfrak b,\mathfrak r)$, with vertex weights, \cref{enc:assembly},
    node words with relative names; at $\delta'_v$, the presence and the
    name of the next copy edge are those of the received \emph{copy}
    link \\
    set $Y_\varsigma\subseteq\varsigma$ & $\delta_\varsigma$ & primary &
    (R) $Y_\varsigma\subseteq\varsigma$; a \emph{request} link to every
    position of $Y_\varsigma$ \\
    mark bit $[\mathfrak p\in\mathcal M]$; transcript $\mathfrak q$ of
    $P_{\mathfrak p}$ and its prefix codes & $\delta_{\mathfrak p}$ &
    primary & (T) $\mathfrak q$ present if and only if the mark bit is $1$ or
    a request link is received, and then of at most $c_{\rm tr}\lambda$
    bits and a sequence of claimed outcomes along which $P_{\mathfrak
    p}$ outputs~$1$; a code of the test's width exactly for every prefix
    test; claims and evaluation checks on operands without home \\
    array fields (\cref{enc:paths}) & $\delta_v$ & computed & (L1)--(L4)
    \\
    instruction lists (\emph{Routing}) & $\delta_v$ & computed & (L5) \\
    (none) & home & check & (H) every instruction received as home holds:
    the claimed scalar (a length of a list included), the claimed bit at
    the index, or the evaluation check of the code on the prefix of the
    operand; an instruction on an operand that does not exist at the
    home (an entry beyond the end of its list) fails \\
    \bottomrule
  \end{tabular}
  \caption{Fields and checks of the general route, added to those of
    \cref{tab:enc-fields-F,tab:enc-checks-F}. Each check reads the fields of
    its cell, the payloads it receives, $\mathfrak b$, the rows and the
  outer index only.}
  \label{tab:enc-G}
\end{table}

\begin{table}[ht]
  \centering\small
  \begin{tabular}{@{}p{0.16\linewidth}p{0.3\linewidth}p{0.2\linewidth}p{0.26\linewidth}@{}}
    \toprule
    Kind (types) & Links & Payload & Total count; total length \\
    \midrule
    record$_{i,\rho}$ ($i<h$) & certificate copies from the issuer to
    the homes of the tasks of its pairs; owner notices
    $v\to\mathrm{own}_i(v)$, on which the receiver checks
    $\mathrm{sel}_i=1$ and counts (D1); the copies $\mathrm{cp}_i(u,k)$
    from $u$ to its $k$-th entry and $\mathrm{cp}_i(u,\mathrm w)$ to its
    witness, which the receiver checks against its owner (D4); between
    tasks at distance at most $c'4^i$ &
    $O((i+1)4^i\lambda)$ & $2(i+1)(t_i+2)\lfloor n/P_i\rfloor$; count
    times payload \\
    edge$_i$ ($i<h$) & from the issuer's port of a retained arc of level
    $i$ to its other port & $(j_\varepsilon,b_\varepsilon,\mathrm{mb}_\varepsilon,
    c_\varepsilon)$ & $(2t_i+2)\lfloor n/P_i\rfloor$; length with edge$_{\rm perm}$ \\
    edge$_{\rm perm}$ & test pairs and dummy edges, as in Part~F &
    $(j,b,\mathrm{mb},c)$, $(\mathrm{mb},c)$ & $r'+n-1$; all edge kinds together
    $(m_{\rm ret}+r'+n)(\lceil\log(D+1)\rceil+2)+b_{\rm tr}$ \\
    copy & $\delta_v\to\delta'_v$ for every task $v$ with a permanent port &
    relative name of the first hosted port of $v$, or empty & $n$;
    $c_{\rm id}\lambda m_{\rm host}$ \\
    outcome & as in Part~F & $2$ bits & $r'$; $2r'$ \\
    assembly$_k$ & the pairs of $\mathrm{pot}_k$ (\cref{enc:assembly}) &
    $E_v(\mathrm{out}_v,\cdot)$, less than $2^k(r_{\max}^G+3+c_{\rm
    id}\lambda)$ & $V_{\max}$ (all $k$); $(\mathfrak d+1)(V_{\max}(r^G_0+3)
    +c_{\rm id}\lambda m_{\rm tot}+2b_{\rm tr})$ \\
    request & $\delta_\varsigma\to\delta_{\mathfrak p}$ for $\mathfrak
    p\in\varsigma$ & empty & $Y_{\max}$; $0$ \\
    base$_{\mathsf s}$ & $\delta_{\mathfrak p}\to\delta_{u_0}$,
    $\delta_{\mathfrak p}\to\delta_{v_0}$ & instructions & $2q_{\max}$;
    $I_{\max}$ \\
    array$_{\mathsf s,j}$ ($1\le j\le h$), junction$_{\mathsf s}$ & as in
    \emph{Routing}, to targets at distance less than $4^j$, resp.\ $4^{\bar h}$
    & next entry; instructions & $n$ per type with $j\le \bar h$,
    $\lfloor n/P_{\bar h}\rfloor$ per type with $j>\bar h$, $n$ per junction type;
    $2I_{\max}+B_{\rm arr}$ \\
    \bottomrule
  \end{tabular}
  \caption{Link kinds of $\mathcal L_{\mathfrak b,F,\mathfrak X}$; there
    are $O(\lambda)$ types. Here $I_{\max}=q_{\max}c_I\lambda+2b_{\rm pf}$ bounds the instructions of a term
    (\cref{enc:paths}~(iii)) and $B_{\rm arr}=2n\sum_{j\le \bar h}(2\lambda4^j+1)
    +2\lfloor n/P_{\bar h}\rfloor\sum_{j\le h}(2\lambda4^j+1)$ the entries
    (\cref{enc:paths}~(ii)). The trial system uses the kinds record, request,
  base, array and junction, with the trial numbers.}
  \label{tab:enc-G-links}
\end{table}

\begin{lemma}[payload cap]\label{enc:payload}
  There is a constant $c_W$ such that, with $W_G=2^{c_W\lambda^3}=N^{o(1)}$,
  for every outer index every local value of every cell has at most $W_G$
  bits, and in every locally valid term every cell sends and receives at
  most $W_G$ links, each with a payload of at most $W_G$ bits, and the
  payloads that a cell sends, and those that it receives, have at most
  $W_G$ bits in all. The same holds for the trial systems.
\end{lemma}

\begin{proof}
  We use $\ell\le2^\lambda$, $\log(2\Delta_{\rm s}+1)\le2\lambda$, $4^h<(4\lambda+2)^2$
  and $2^h<4\lambda+2$, so that $t_i\le t_{h-1}\le2^{2^h}=2^{O(\lambda)}$ for
  $i<h$ and $\mathrm{Ball}_{R_{\rm b}4^h}$ has $2^{O(R_{\rm b}\lambda^3)}$
  elements for a constant $R_{\rm b}$ (\cref{enc:locality}~(i)). Every bound
  below is $2^{O(\lambda^3)}$, and $c_W$ is chosen above all of them; as
  $\lambda=O(\log\log N)$, $W_G=N^{o(1)}$.

  \emph{Task cell $\delta_v$, local value.} The record fields of level $i$
  are an owner, a list of at most $t_i$ entries, a threshold, a witness and
  their copies, each of $O(4^i\lambda)$ bits, and the certificates of at
  most $t_i+2$ claims, each of $O((i+1)4^i\lambda)$ bits
  (\cref{enc:locality}~(i)); in all $2^{O(\lambda)}$ bits. There are at most
  $1+\sum_{i<h}2^{c_p4^i\lambda}\le2^{c_p4^h\lambda}$ slots, by the proof of
  \cref{enc:assembly}; a present vertex holds fields and copies of $O(\ell)$
  bits (a single code has at most $6w^G_\nu=O(\ell)$ bits, \cref{enc:codes}),
  a record of at most $r^G_{\max}$ bits, a stored node of total weight at
  most $B_e$ with names and records, of $O(B_e(r_{\max}^G+\lambda))=O(\ell^3)$
  bits, a pointer of $O(\log\lvert V^{\rm pot}(\mathfrak b)\rvert+\lambda)=
  O(\ell+\lambda^3)$ bits and $F_x$ of $O(\log(D\ell^2))$ bits. The array
  fields take $O(4^h\lambda)$ bits (\cref{enc:paths}~(ii)), and each of the
  $4h+2$ instruction lists at most $W_L$ bits, by its domain.

  \emph{Task cell, links.} It sends: record links, at most one per
  potential link, to tasks at distance at most $c'4^h$, so
  $2^{O(\lambda^3)}$ links of $O(h4^h\lambda)$ bits; at most one
  \emph{edge} link per slot and one dummy link; at most one assembly link
  per slot, of less than $B_e(r_{\max}^G+3+c_{\rm id}\lambda)$ bits
  (\cref{tab:enc-G-links}); at most one \emph{copy} link, of
  $O(4^h\lambda)$ bits; and at most $4h+2$ array and junction links,
  each carrying at most one entry and one list. It receives: record links
  and \emph{edge} links, at most one per potential link, from tasks at
  distance at most $c'4^h$, respectively per potential retained arc with
  an end at $v$, so $2^{O(\lambda^3)}$; at most $2$ dummy links; base
  links, one per position at $v$, so at most $2\Delta_{\rm s}$, as the final arc
  set has in- and out-degrees at most $\Delta_{\rm s}$ (\cref{enc:strip}~(iii));
  junction links from the tasks within distance $4^{\bar h}$, at most
  $2(2\Delta_{\rm s}+1)^{4^{\bar h}}=2^{O(\lambda^2)}$; array links from the tasks within
  distance $4^h$, at most $2h(2\Delta_{\rm s}+1)^{4^h}=2^{O(\lambda^3)}$; and
  assembly links. A base link carries the instructions of one transcript,
  at most $I_1=c_I\lambda+24c_0(h+1)w_{\max}=O(h(\lambda^3+\ell))$ bits by (T) and the routing count; a list built
  from base links has at most $2\Delta_{\rm s} I_1$ bits, one built from junction
  links at most $2^{O(\lambda^2)}2\Delta_{\rm s} I_1$ bits; this fixes $W_L$, so
  the true lists lie in the domains. In a locally valid term, an absent
  slot receives no assembly link, by (G0). A vertex
  $x$ with $a_x=0$ receives none, by (A2), checked in (C5),
  and one with $a_x=1$ receives at most $3$, as the senders' sets are distinct
  elements of the split of $S_x$ other than $\{x\}$ by (A3), checked in
  (C6); this holds for every subtree $S_x$ of a forest of maximum degree
  $3$, whether or not $T$ is a tree. So the cell receives at most
  $3\cdot2^{c_p4^h\lambda}$ assembly links.

  \emph{Other cells.} A port cell holds the fields, record and assembly
  data of one vertex, $O(\ell^3)$ bits, sends at most one link of each of
  the kinds \emph{edge}, \emph{outcome} and assembly, and receives at most
  one \emph{edge} link, at most one \emph{copy} link and at most $3$
  assembly links in a locally valid term. A constraint cell receives at most $\max\{B,2\}^2$ relations of two
  bits and a test cell one. A row cell holds $Y_\varsigma$, of
  $\lvert\varsigma\rvert\le\lceil M_0/k_*\rceil\le3\ell^3$ bits (as
  $M_0\le n\Delta_{\rm s}$, $k_*\ge N/\ell$ and $n\le2N+1$), and sends at most
  $\lvert\varsigma\rvert$ request links with empty payloads. A position
  cell holds a mark bit, a transcript of at most $c_{\rm tr}\lambda$ bits
  and at most $2c_0(h+1)$ prefix codes of at most $6w_{\max}=O(\lambda^3+
  \ell)$ bits each (\cref{enc:transcript,enc:final-sum}); it receives at most
  $\mathrm{ld}_{\max}=O(\ell\lambda)$ request links, as the rows of
  $\mathcal S_{\mathfrak b}$, and of every set of rows evaluated for the
  trial counts, have loads at most $\mathrm{ld}_{\max}$ (\cref{enc:rows}~(c)),
  and sends two base links of at most $I_1$ bits.

  The bounds on received assembly links use the checks (A2) and (A3); all others hold for every
  local value, as they come from the domains and the potential links. The
  trial systems have a subset of these cells, fields and links.
\end{proof}

\begin{lemma}[bijection]\label{enc:bijection}
  For every class $(\mathfrak b,F)$, case $(\sigma,E)$ and
  $A\colon\bits^U\to\Z_{\ge0}$, $N_{\sigma,E}(A)=\sum_oZ(\mathcal
  Q_o^A)$ over the kept outer indices $o$ of that class and case, where
  $\mathcal Q_o=\mathcal Q_{o'}(\mathcal L_{\mathfrak b,F,\mathfrak X})$;
  each summand is a nonnegative integer. Likewise, for every set $\mathcal
  S$ of rows as in \cref{enc:trial-sum},
  $N^{\rm tr}_{\sigma,E}=\sum_oZ(\mathcal Q^{\rm tr}_o)$ over the
  kept outer indices of the trial system.
\end{lemma}

\begin{proof}
  Fix a candidate $\mathfrak X$ of bounded format that passes (E). Let
  $\mathcal L^0$ be the local system with the cells and blocks of
  $\mathcal L_{\mathfrak b,F,\mathfrak X}$; the primary fields of
  \cref{tab:enc-G} (the order record at the task cells, with the slots of
    the ports of the retained arcs issued at $v$ and the primary fields at
    these ports, the primary fields of the permanent ports and anchors,
  the sets $Y_\varsigma$, the mark bits, transcripts and prefix codes) and
  the fields $\mathrm{oc}_u$; the links of kinds record, \emph{outcome}
  and request; and the checks (D1)--(D7), (C1)--(C4), (R), (T), and the
  part of (G0) on issued ports. Its locally valid terms are the tuples $x$
  of a record $\mathfrak r\in\mathcal R_{\mathfrak b}$; fields $\mathfrak
  f$ of $\Gamma(\mathfrak b,\mathfrak r)$ passing the direction checks, with
  allowed bound records and $\varpi(\mathfrak f)=1$; an edge set $T$ of
  $\Gamma(\mathfrak b,\mathfrak r)$ containing the copy edges; a code of
  width $w^G_\nu$ for every edge outside $T$; $\mathrm{oc}_u=
  \mathrm{oc}_{(\bot,u)}$; sets $Y_\varsigma\subseteq\varsigma$; a mark set
  $\mathcal M$; at every requested position, and only there, a transcript
  of $P_{\mathfrak p}$ whose claims on operands without home hold, with a
  code exactly for every prefix test. Let $\mathcal V_{\mathfrak X}$ be the
  set of those with the global condition: $T$ is a spanning tree,
  $\mathfrak X(\mathfrak f,T)=\mathfrak X$, $(\mathfrak f,T)$ is
  pin-consistent, every evaluation check of a tree code holds with the names
  $\nu_{T,e}$, every transcript is locally consistent with $\mathfrak r$,
  and every evaluation check of a prefix code holds. We verify the
  hypotheses of \cref{enc:determined} for $\mathcal L^+=\mathcal
  L_{\mathfrak b,F,\mathfrak X}$, whose added fields are the slots of the
  other ports with their copies, the records, stored nodes, pointers and
  local free counts, the array fields and the instruction lists, whose
  added links are those of the other kinds, and whose added checks are the
  rest of (G0), (C5)--(C7), (L1)--(L5) and (H).

  \emph{Soundness.} Let $(x,z)$ be locally valid. By (G0), the issuer's port
  of every retained arc of $\mathfrak r$ sends an \emph{edge} link, and the
  slots present at $\delta_v$ are the ports at $v$ of the retained arcs
  issued at $v$ and of those whose \emph{edge} link $v$ receives; so the
  present vertices are exactly those of $\Gamma(\mathfrak b,\mathfrak r)$,
  and every absent slot holds \emph{absent}. Also by (G0), no absent slot
  receives an assembly link and no pointer within a cell names an absent
  slot, so every pointer of a present vertex names a present vertex and
  every assembly link joins two vertices of $\Gamma(\mathfrak b,\mathfrak
  r)$; and the hosts and terminals of $\mathfrak X$ are vertices of
  $\Gamma(\mathfrak b,\mathfrak r)$. The payload of the \emph{copy} link of
  $v$ is computed from the present slots at $\delta_v$, so it names the
  first hosted port of $v$ in $\Gamma(\mathfrak b,\mathfrak r)$, and the
  records at $\delta'_v$ read the presence and the name of the next copy
  edge from it. So \cref{enc:tree-part}~(i) applies to $\Gamma(\mathfrak
  b,\mathfrak r)$: $T$ is a spanning tree, $\mathfrak X=\mathfrak
  X(\mathfrak f,T)$, $(\mathfrak f,T)$ is pin-consistent and every
  evaluation check of a tree code holds with the names $\nu_{T,e}$. By
  (L1)--(L4) and \cref{enc:paths}~(i), the array fields are the head and
  tail paths, with the second segments started at level $\bar h$. By (L5),
  the instruction lists are those of \emph{Routing}, and a nonempty list
  has a non-null target; so, by \cref{enc:paths}~(i), an instruction of
  side $\mathrm{tl}$ and level $j$ from a position $\mathfrak p=(u_0,v_0)$
  reaches $a^{\rm tl}_j(u_0)=\mathrm{tl}_j(u_0)$ if $j\le\bar h$, and, if
  $j>\bar h$, the junction $w=\mathrm{tl}_{\bar h}(u_0)\in V_{\bar
  h}(\mathfrak r)$ and then $b^{\rm tl}_j(w)=\mathrm{tl}_j(u_0)$; likewise
  for side $\mathrm{hd}$. So every instruction reaches its home and (H)
  holds there; with (T) for the operands without home, every transcript is
  locally consistent with $\mathfrak r$ and every evaluation check of a
  prefix code holds. Hence $x\in\mathcal V_{\mathfrak X}$.

  \emph{Uniqueness.} Let $x\in\mathcal V_{\mathfrak X}$. The checks force
  every added field: (G0) forces the slots, present exactly at the vertices
  of $\Gamma(\mathfrak b,\mathfrak r)$ and \emph{absent} at every other
  potential vertex, so no free field sits at an inactive potential vertex,
  and its other parts hold, as the true pointers and the hosts and
  terminals of $\mathfrak X=\mathfrak X(\mathfrak f,T)$ are vertices of
  $\Gamma(\mathfrak b,\mathfrak r)$; \cref{enc:tree-part}~(ii) forces the copies, records, assembly
  data, stored records and local free counts of the present vertices; the
  array fields are forced by \cref{enc:paths}~(i), the
  second segments outside $V_{\bar h}(\mathfrak r)$ and the entries after a null
  included; and the instruction lists by (L5), given the transcripts and the
  array fields (\cref{enc:paths}~(iii)). These values pass all checks:
  (C5)--(C7) by \cref{enc:tree-part}~(ii), as $x\in\mathcal V_{\mathfrak X}$; (L1)--(L4) by \cref{enc:paths}~(i); (L5) by
  \cref{enc:paths}~(iii), as the transcripts are locally consistent, and the
  lists lie in their domains by the count in the proof of
  \cref{enc:payload}; and (H) as the transcripts are locally consistent and
  the evaluation checks of the prefix codes hold. So $n(x)=1$.

  By \cref{enc:determined}, $(x,z)\mapsto x$ is a bijection from the
  locally valid terms of $\mathcal L_{\mathfrak b,F,\mathfrak X}$ onto
  $\mathcal V_{\mathfrak X}$, with output $y=a_U(\mathfrak f)$ by (C4). The
  additive quantities of $(x,z)$ are the grades, exponents and signs of the
  tree and prefix codes of $x$, its mark bits, the quantities of its sets
  $Y_\varsigma$, and $F_h=F_{\rm loc}(\Pi_h)$ at the hosts, so by
  \cref{enc:exposure}~(vi) the subtotal conditions of a kept outer index say
  that $x$ satisfies (K1)--(K3), has fewer than $k_*$ marks, has the coefficient
  $\sigma2^{-E}$ (the sign of $\mathcal M$ is $(-1)^{\lvert\mathcal
    M\rvert}$, the coefficient of $Y_\varsigma$ is $(-1)^{\lvert
    Y_\varsigma\rvert}2^{(\lvert Y_\varsigma\rvert-1)_+}$ by \cref{enc:parity},
  and a code of exponent $e$ has coefficient $\pm2^{-e}$), and has
  $F(\mathfrak f,T)=F$. An element of $\mathcal V_{\mathfrak X}$ with these
  properties is exactly a valid final term of class $(\mathfrak b,F)$ and
  case $(\sigma,E)$ with $\mathfrak X(\mathfrak f,T)=\mathfrak X$
  (\cref{enc:def-terms}): the requested positions are those of $\mathcal M
  \cup\bigcup_\varsigma Y_\varsigma$, which carry transcripts by (T).

  \emph{Admissibility of real terms.} Let $(x,z)$ be locally valid with $x$
  a valid final term. The bounds per channel hold by the payload maps, and
  the caps per block as in the proof of \cref{enc:bijection-fixed}, as by
  \cref{enc:payload} every cell sends and receives at most $W_G$ links and
  $W_G$ bits. The totals of \cref{tab:enc-G-links}, with $\lvert V_i(\mathfrak
  r)\rvert\le\lfloor n/P_i\rfloor$ and at most $(2t_i+2)\lfloor
  n/P_i\rfloor$ retained arcs of level $i$ (\cref{enc:scan-exact}~(iii)):
  a task of $V_i(\mathfrak r)$ issues at most $t_i+2$ claims
  (\cref{tab:enc-record}), each sending its certificate to the homes of
  at most $2i$ tasks, sends at most one owner notice and at most $t_i+1$
  copies, so at most $2(i+1)(t_i+2)$ record links; one \emph{copy} link per
  task with a permanent port, of total length at most $c_{\rm id}\lambda
  m_{\rm host}$, as the first hosted ports of distinct tasks are distinct
  (\cref{enc:locality}~(ii)); one \emph{edge}$_i$ link per retained arc of
  level $i$, one \emph{edge}$_{\rm perm}$ link per test pair and dummy
  edge, with payloads of $\lceil\log(D+1)\rceil+2$ bits besides the codes,
  which total at most $b_{\rm tr}$ by (K1) and \cref{enc:codes}; one
  \emph{outcome} link per test pair; at most one assembly link per vertex,
  with $\sum_k2^k\mathrm{cnt}_k\le4\mathfrak dm_{\rm tot}$ by
  \cref{enc:assembly-fixed}~(b) (in the form of \cref{enc:assembly}) and,
  as every vertex lies in at most $\mathfrak d+1$ of the sets
  $\mathrm{out}_w$ sent (\cref{enc:assembly-fixed}~(c)), node words of at
  most $(\mathfrak d+1)\sum_y(\lvert\mathrm{rec}_y\rvert+3+c_{\rm
  id}m(y)\lambda)$ bits in all, the records totalling at most $V_{\max}r^G_0+2b_{\rm
  tr}$ and the vertex weights $m_{\rm tot}$; at most $Y_{\max}$ request links by
  (K2); two base links per requested position, at most $q_{\max}$ of them,
  with at most $I_{\max}$ bits (\cref{enc:paths}~(iii)); and one array or
  junction link per segment entry, at most $n$ per type with $j\le\bar h$
  and $\lvert V_{\bar h}(\mathfrak r)\rvert\le\lfloor n/P_{\bar h}\rfloor$
  per type with $j>\bar h$, carrying at most $B_{\rm arr}$ bits of entries
  (\cref{enc:paths}~(ii)) and every instruction at most twice. The candidate
  $\mathfrak X(\mathfrak f,T)$ is of bounded format by
  \cref{enc:exposure}~(i), with total weight $m(\Gamma)\le m_{\rm tot}$: at
  most $8m_{\rm tot}/B_e+1$ pieces, a small piece of weight at most $B_e$ and
  an exposed piece of the weight of one vertex, at most $4^{h-1}$; its hosts
  and terminals are vertices of $\Gamma(\mathfrak b,\mathfrak r)$, so
  potential vertices; and it passes (E) by \cref{enc:exposure}~(ii), as
  $(\mathfrak f,T)$ is pin-consistent.

  Hence \cref{enc:counting} and the sum over $\mathfrak X$ give
  $N_{\sigma,E}(A)$ as in the proof of \cref{enc:bijection-fixed}, as
  every valid final term has exactly one $\mathfrak X$ and one value of
  the outer data,
  a candidate that is no $\mathfrak X(\mathfrak f,T)$ has $\mathcal
  V_{\mathfrak X}=\emptyset$, and $\varpi_A(\mathfrak f)=A(a_U(\mathfrak
  f))$ for $\varpi(\mathfrak f)=1$. Each $Z(\mathcal Q_o^A)$ is a sum of
  values of $A$.

  \emph{Trial system.} The same argument with $\mathcal L^0$ restricted to
  the record fields, the sets $Y_\varsigma$ for $\varsigma\in\mathcal S$,
  the mark bits, transcripts and prefix codes, with the checks (D1)--(D7),
  (R) and (T), and $\mathcal V$ given by the local consistency of the
  transcripts and the evaluation checks of the prefix codes, with the added
  fields of the arrays and lists and the checks (L1)--(L5) and (H), shows
  that the locally valid trial terms with kept outer data correspond to the
  valid trial terms of the case: exactly $k_*$ marks, sign $+1$ for
  $\mathcal M$, no $\varpi$, no tree and no (K1). The loads of $\mathcal S$
  are at most $\mathrm{ld}_{\max}$, which \cref{enc:payload} uses.
\end{proof}

\begin{lemma}[parameters]\label{enc:parameters}
  Every $\mathcal Q_o$ of \cref{enc:bijection}, read over $\Z/2^K\Z$ with
  $K=K_G$ ($K=K^0_G$ for trial instances), is an instance as in \cref{lem:network} with
  $s=O(N\lambda^2+\lambda\mu')$ ($s=O(N\lambda^2)$ for trial instances),
  maximum scope size $d$ and entry exponent $\beta$ at most
  $N^{3/4}W_G\ell^{O(1)}=N^{3/4+o(1)}$, $p=(n_0+\mu')^{O(1)}$, and the
  scopes as in \ref{enc:R-instances}. The outer indices of a class and
  case take $O(N/\ell+N^{1/2}\lambda\log(N+\mu'))$ bits.
\end{lemma}

\begin{proof}
  The scopes are as in \ref{enc:R-instances} by \cref{enc:counting}, and
  the variables other than the $y_u$ have domain $\bits$. Admissible outer
  data have nonempty message domains: a count is at most the number of
  potential links, and a count $0$ has length $0$, as the length is at most
  the count times the largest payload; so \cref{enc:messages} applies per
  type. We use $\mathrm{cnt}\log(e(\mathrm{len}+\mathrm{cnt})/\mathrm{cnt})
  \le(\mathrm{cnt}+\mathrm{len})\log e$, and that $x\log(ea/x)\le a\log e$
  for $x>0$, with $x\log(ea/x)$ increasing for $0<x\le a$. Recall
  $m_{\rm tot},V_{\max},r'=O(N)$, $\mathfrak d=O(\lambda)$,
  $r^G_0=O(\lambda)$, $b_{\rm tr}=O(N\lambda+\mu')$, $q_{\max},Y_{\max}=
  O(N\lambda+\mu')$ and $I_{\max}=O(N\lambda^2+\lambda\mu')$.

  \emph{The number $s$.} Besides the $\lvert U\rvert\le n_0$ variables $y_u$:
  \emph{Record}: a type $(i,\rho)$ has at most $C_i=2(i+1)(t_i+2)n/P_i$
  links among at most $n(2\Delta_{\rm s}+1)^{c'4^i}$ potential ones, of payloads of
  $O((i+1)4^i\lambda)$ bits, so $O(n+C_i(i+1)4^i\lambda)$ variables besides
  $J^2$; by \cref{enc:locality}~(iii), the sum over $i<h$ is $O(n\lambda)$.
  \emph{Edge}: a type $i$ has at most $(2t_i+2)n/P_i$ links among at most
  $n2^{c_p4^i\lambda}$, so $O(n+(2t_i+2)(n/P_i)4^i\lambda)$ rank variables,
  $O(n\lambda)$ over $i$; the permanent type has as many links as potential
  ones; the lengths total $O(N\lambda)+b_{\rm tr}$; so $O(N\lambda+\mu')$.
  \emph{Copy}: at most $n$ links among $n$ potential ones, of total length
  at most $c_{\rm id}\lambda m_{\rm host}$, so $O(N\lambda)$.
  \emph{Outcome}: $O(N)$. \emph{Assembly}: with
  $\mathrm{pot}_k=(n+2r')2^{c_a2^k\lambda}$ (\cref{enc:assembly}), the rank
  terms are at most $\sum_k\mathrm{cnt}_k\log(e(n+2r')/\mathrm{cnt}_k)+
  c_a\lambda\sum_k2^k\mathrm{cnt}_k$. The first sum has at most
  $\lfloor\log_2B_e\rfloor\le2\lambda$ terms with $\sum_k\mathrm{cnt}_k\le
  V_{\max}$ and $n+2r'\le V_{\max}$, so by concavity it is at most
  $V_{\max}\log(2e\lambda)=O(N\log(2\lambda))$; the second is at most
  $4c_a\lambda\mathfrak dm_{\rm tot}=O(N\lambda^2)$ by admissibility. The
  lengths total at most $(\mathfrak d+1)(V_{\max}(r^G_0+3)+c_{\rm
  id}\lambda m_{\rm tot}+2b_{\rm tr})=O(N\lambda^2+\lambda\mu')$.
  \emph{Request and base}: for $\Upsilon\ge1$ we have
  $x\log(ea/x)\le(x+a/\Upsilon)\log(e\Upsilon)$ for $0<x\le a$ (if $x\ge a/\Upsilon$,
    then $\log(ea/x)\le\log(e\Upsilon)$; otherwise use that $x\log(ea/x)$ is
  increasing). The request links are at most $Y_{\max}$ among $L_{\rm
  rows}\le n_{\rm rw}\lceil M_0/k_*\rceil\le3n_{\rm rw}\ell^3$ potential ones, with empty
  payloads; with $\Upsilon=\ell^3$ their ranks take
  $O((Y_{\max}+n_{\rm rw})\log\ell)=O(N\lambda^2+\lambda\mu')$ variables. The base
  links are at most $2q_{\max}$ among $2M_0\le2n\ell^2$ potential ones;
  with $\Upsilon=\ell^2$ their ranks take $O((q_{\max}+n)\log\ell)=
  O(N\lambda^2+\lambda\mu')$ variables, and their lengths total at most
  $I_{\max}$. \emph{Array and junction}:
  \cref{enc:paths}~(ii) for ranks and entries, and $2I_{\max}$ for
  instructions. The terms $J(J-1)$ add $O(\lambda N^{1/2})$ for the
  $O(\lambda)$ types. In all, $s=O(N\lambda^2+\lambda\mu')$. A trial
  instance has no $y_u$, no edge, copy, outcome or assembly links, and the trial
  numbers of \cref{enc:def-terms} are those of $\mu'=0$
  (\cref{enc:trial-sum}), so $s=O(N\lambda^2)$.

  \emph{Scopes and entries.} The scope of the constraint of a block $g$
  consists of the variables of the at most $2J\lvert\mathcal T\rvert=
  O(J\lambda)$ messages from and to $g$ and of the $y_u$ with
  $\delta_u\in\Xi_g$. Every type has at most $2^{O(\ell^2\lambda)}$
  potential links (the largest are the assembly types,
  $\mathrm{pot}_k\le(n+2r')2^{c_aB_e\lambda}$), so by \cref{enc:messages} a
  channel $\gamma$ has at most $\mathrm{cnt}_\gamma O(\ell^2\lambda)+
  (1+\log e)\mathrm{len}_\gamma+1$ variables. By the caps per block, the counts and
  the lengths of the messages from and to $g$ total at most $2W_G\lvert
  \Xi_g\rvert$ each, so the scope has $O(\lvert\Xi_g\rvert W_G\ell^2\lambda)
  +O(J\lambda)+O(N^{3/4})=N^{3/4}W_G\ell^{O(1)}$ variables. A value of the
  constraint is computed by decoding the messages and counting the tuples
  of local values of the $O(N^{3/4}\ell^2)$ cells of $g$, each with at most
  $2^{W_G}$ local values (\cref{enc:payload}), at which the conditions of
  \cref{enc:def-instances} hold; every check is decided in time polynomial
  in $W_G$, $N$ and $2^{w_{\max}}=N^{O(1)}$ (\cref{enc:codes}; a check
  program is computed from $\mathfrak b$ and $\mathfrak p$), so in time
  $2^{O(N^{3/4}\ell^2W_G)}\poly(p)$ and polynomial space; so
  $\beta=O(N^{3/4}\ell^2W_G)$. With $K=K_G=O(N\lambda^2+\lambda\mu')$
  (\cref{enc:final-sum}), $J$ constraints and a description of $\mathcal
  Q_o$ by $\cI_1$, $\mathfrak b$, the rows $\mathcal S_{\mathfrak b}$ (of
  $n_{\rm rw}\lceil M_0/k_*\rceil\lceil\log(M_0+1)\rceil$ bits), $F$,
  $(\sigma,E)$ and $o$, we may take $p=(n_0+\mu')^{O(1)}$.

  \emph{Outer indices.} A candidate of bounded format has $O(m_{\rm
  tot}/B_e+1)=O(N/\ell^2+1)$ hosts and cut edges, hence as many terminals
  and vertices of compressed trees up to a factor $4$; each, with its name
  among the potential vertices ($w^G_\nu=O(\ell)$ bits), its weight, label,
  priority and $2D$ status bits, takes $O(\ell)$ bits, so the candidate
  takes $O(N/\ell+\ell)$ bits. The subtotals per block are integers of
  absolute value $(N+\mu')^{O(1)}$, and so are the counts and lengths of
  the $J(J-1)\lvert\mathcal T\rvert$ messages, at most the totals of
  \cref{tab:enc-G-links}; so $o'$ takes $O(J^2\lambda\log(N+\mu'))=
  O(N^{1/2}\lambda\log(N+\mu'))$ bits, and $\ell\le N^{1/2}$.
\end{proof}

\begin{proof}[Proof of \cref{enc:reduction}]
  The cases $N<N_*$ and $\cI_1$ undefined are handled as in the proof of
  \cref{enc:reduction-fixed}. The exterior branches are enumerated in a fixed order by
  running the strip rounds of \cref{enc:def-strip} with every allowed choice
  and then every set $V_h^{\mathfrak b}$ with its keys. Let $K$ be the
  largest $K_G$ (\cref{enc:final-sum}) over the branches; $K_G$ is computed
  from $\mathfrak b$ and $\mu'$ without choosing rows, and
  $K=O(N\lambda^2+\lambda\mu')$. For each branch $\mathfrak b$, one at a
  time:
  \begin{enumerate}[label=(\arabic*)]
    \item choose the rows $\mathcal S_{\mathfrak b}$ by \cref{enc:rows},
      computing each trial count $C(\mathcal S)$ that it evaluates by
      \cref{enc:trial-sum,enc:bijection} from the values $Z(\mathcal Q^{\rm
      tr}_o)$ over the kept trial outer indices; each lies in $[0,N^{\rm
      tr}_{\sigma,E}]$, below $2^{K^0_G}$, and is computed modulo $2^{K^0_G}$
      by \cref{lem:network}, as \cref{enc:parameters} allows. These instances
      do not involve $A$;
    \item output, for every $F=0,\dots,DV_{\max}$, the class $(\mathfrak b,F)$
      with $H^{\rm out}_{\mathfrak b}=H'_{\mathfrak b}$, and, for every case
      with $\sigma=\pm1$ and $-Y_{\max}\le E\le E_G$ and every pair
      $o=(\mathfrak X,o')$ of a candidate of bounded format and outer data
      whose counts and lengths are at most the totals of
      \cref{tab:enc-G-links} and whose subtotals are at most the bounds of
      the caps and of $E$, in a fixed order, the pair $(\mathcal
      Q_o,\sigma2^{-E})$ if $o$ is kept, and $(\mathcal Q_\emptyset,0)$
      otherwise.
  \end{enumerate}

  \emph{Correctness.} As $F(\mathfrak f,T)\le DV_{\max}$, the classes cover
  every term. \Cref{enc:record-identity}, \cref{enc:final-sum} (with the
  cases of step (2)) and \cref{enc:bijection} (kept outer indices are
  admissible and satisfy the caps, so step (2) enumerates them) give
  \eqref{enc:eq-reduction}, as the pairs with $\mathcal Q_\emptyset$ have
  coefficient $0$. For a kept $o$, $0\le Z(\mathcal Q_o^A)\le
  N_{\sigma,E}(A)<2^{K_G}\le2^K$, as the summands are nonnegative, and
  $Z(\mathcal Q_\emptyset^A)=0$.

  \ref{enc:R-count}: there are $2^{O(n/\ell)}$ exterior branches
  (\cref{enc:strip}~(iv)), $DV_{\max}+1$ classes per branch,
  $2(E_G+Y_{\max}+1)=(N+\mu')^{O(1)}$ cases, and
  $2^{O(N/\ell+N^{1/2}\lambda\log(N+\mu'))}$ outer indices of a class and case
  (\cref{enc:parameters}); as $n\le2N+1$ and $\ell=\Theta(\log N)$, this gives
  \ref{enc:R-count}. \ref{enc:R-instances}: \cref{enc:parameters}, and \cref{enc:notation} for
  $\mathcal Q_\emptyset$.

  \ref{enc:R-time}: per pair, finding the next index, deciding whether it is kept
  and writing $\mathcal Q_o$ take time $(n_0+\mu')^{O(1)}$, with the rows of
  the current branch stored. The rows of a branch are chosen by evaluating
  $2^{\ell^{O(1)}}$ sets (\cref{enc:rows}), each through
  $(N+\mu')^{O(1)}2^{O(N/\ell+N^{1/2}\lambda\log N)}$ trial instances with
  $s=O(N\lambda^2)$, $d,\beta\le N^{3/4+o(1)}$ and $p$ polynomial. By
  \cref{lem:network}, each takes time
  $2^{\beta+O(s/\sqrt{\log(2+s/d)})}\poly(p)$, which is $2^{O(N^{4/5})}$ if
  $s\le N^{4/5}$, and $2^{O(N\lambda^2/\sqrt\ell)}$ otherwise, as then
  $s/d\ge N^{1/20-o(1)}$. With the $2^{O(n/\ell)}$ branches, enumerated also
  for $K$ (the enumeration also visits sequences of choices that end
    without an admissible choice; as the proofs of \cref{enc:strip}~(iii) and
    (iv) count rounds and choices for any choices, there are $2^{O(n/\ell)}$
  of them as well), this is $2^{O(\hat\tau(N))}$ in all, as $N/\ell$, $\ell^{O(1)}$ and
  $N^{1/2}\lambda\log N$ are $O(\hat\tau(N))$; this time is spent on
  contracting, by \cref{lem:network}, the trial instances, which do not
  involve $A$ (step~(1)). Branches, rows (of $n_{\rm
  rw}\lceil M_0/k_*\rceil\lceil\log(M_0+1)\rceil$ bits), trial sums
  (below $2^{K^0_G+1}$ in absolute value, with dyadic coefficients of
  $O(K^0_G)$ bits), classes, cases and outer indices are handled one at a
  time, and \cref{lem:network} runs in polynomial space, so the space is
  $(n_0+\mu')^{O(1)}$.
\end{proof}

\subsection{Tandon's statement}\label{sec:tandon-statement}

This subsection explains how \cref{thm:tandon} also follows from the
statement of the weighted grid theorem of Tandon~\cite[Sec.~2]{Tandon2026},
read on two points that his statement leaves implicit. No result of this
report depends on these readings, since the rest of this appendix proves
\cref{thm:tandon} without them. Let $\cI$, $n_0$, $m_0$, $r$, $B$ and
$C$ be as in \cref{thm:tandon}.

\TandonReading

\subsection{Checks}\label{enc:checks}

Scripts in \texttt{checks/own-encoding/} test the constructions and
identities of this appendix by exhaustive enumeration on small instances,
most also detecting a deliberate change of one rule, and evaluate its
numerical bounds; they test no bound on the running time or the space.

\bibliographystyle{plainurl}
\bibliography{references}
\end{document}